\documentclass[aps,prl,twocolumn,10pt,superscriptaddress,longbibliography,floatfix,footinbib]{revtex4-2}

\usepackage[T1]{fontenc}
\usepackage[utf8]{inputenc}
\usepackage{amsmath,amsthm,mathtools}
\usepackage{newtxtext}
\usepackage{newtxmath}
\usepackage{graphicx}
\usepackage{xcolor}
\usepackage{microtype}
\usepackage{hyperref}
\hypersetup{colorlinks=true,linkcolor=blue!45!black,citecolor=blue!45!black,urlcolor=blue!45!black,
pdfauthor={Weikang Li, Qi Ye, and Dong-Ling Deng},
pdftitle={Absence and Presence of Noise-Robust Quantum Learning Advantage}}
\newtheoremstyle{prlthm}{\topsep}{\topsep}{\normalfont}{\parindent}{\itshape}{}{0pt}{#1\ #2\thmnote{\ (#3)}.{\normalfont---}}
\theoremstyle{prlthm}
\newtheorem{maintheorem}{Theorem}
\theoremstyle{plain}
\newcommand{\prlqed}{\unskip\nobreak\hspace{0.5em plus 1fill}\rule{1.05ex}{1.05ex}}
\newcommand{\norm}[1]{\lVert #1\rVert}
\newcommand{\ket}[1]{\lvert #1\rangle}
\newcommand{\bra}[1]{\langle #1\rvert}
\newcommand{\tr}{\operatorname{tr}}
\newcommand{\wt}{\operatorname{wt}}
\providecommand{\sref}[2]{#1}
\makeatletter
\def\frontmatter@thefootnote{\altaffilletter@sw{\@alph}{\@fnsymbol}{\numexpr\csname c@\@mpfn\endcsname+1\relax}}
\makeatother

\begin{document}
\title{Absence and Presence of Noise-Robust Quantum Learning Advantage}

\newcommand{\AffTsinghua}{Center for Quantum Information, IIIS, Tsinghua University, Beijing 100084, China}
\newcommand{\AffHefei}{Hefei National Laboratory, Hefei 230088, China}
\newcommand{\AffQizhi}{Shanghai Qi Zhi Institute, Shanghai 200232, China}

\author{Weikang Li}
\affiliation{\AffTsinghua}
\affiliation{\AffHefei}

\author{Qi Ye}
\affiliation{\AffTsinghua}
\affiliation{\AffHefei}

\author{Dong-Ling Deng}
\email{dldeng@tsinghua.edu.cn}
\affiliation{\AffTsinghua}
\affiliation{\AffQizhi}
\affiliation{\AffHefei}

\begin{abstract}
\noindent Quantum memory allows a learner to store copies of an unknown state and measure them jointly, offering exponential sample advantages over single-copy strategies, yet shallow depth and decoherence threaten this separation. Whether constant-depth local sources under fixed-rate independent depolarization sustain a superpolynomial sample advantage at polynomial quantum copy cost, and whether it admits polynomial-time postprocessing, have remained open. 
Here, we resolve both questions and rigorously prove a sharp dimensional dichotomy linked to site percolation. In one dimension at any fixed nonzero noise rate, every $n$-qubit output state is trace-norm learnable from polynomially many single-qubit Pauli measurements, ruling out superpolynomial advantages for polynomial-copy quantum learners. By contrast, in two and three dimensions below a constant noise threshold, we construct fully separable states hiding linear-code correlations in unknown local Pauli bases. Distinguishing them from a reference state takes $\exp[\Omega(\sqrt{n}/\log n)]$ and $\exp[\Omega(n^{2/3}/\log^2 n)]$ adaptive single-copy measurements, respectively, whereas pairwise inter-sample Bell tests on $64$ copies succeed by reading all three Pauli parities at once. An explicit two-dimensional code-based construction achieves this separation with constant-copy Bell tests and deterministic polynomial-time postprocessing.
\end{abstract}
\maketitle

\begin{figure*}[!t]
\centering
\includegraphics[width=1\textwidth]{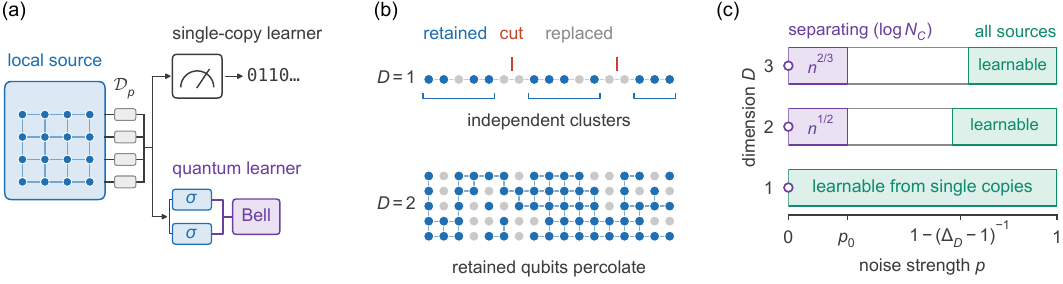}
\caption{%
Dimensional dichotomy for noisy constant-depth local sources.
(a)~Access models: a constant-depth local source and depolarization $\mathcal D_p$ produce an $n$-qubit state $\sigma$. An adaptive single-copy learner measures each copy using only classical memory, whereas a quantum learner stores copies for inter-sample joint measurements, such as two-copy Bell tests.
(b)~Random-replacement decomposition [Eq.~\eqref{eq:main-replace}]: each output is retained with probability $1-p$ (blue) or replaced by $I/2$ with probability $p$ (gray). In $D=1$, $R$ consecutive replacements cut the chain into independent clusters (red ticks mark cuts for $R=2$; brackets mark clusters); in $D=2$ at weak noise, retained qubits can percolate.
(c)~Schematic fixed-depth bounds. Green denotes single-copy learnability for all sources, covering $0<p<1$ in $D=1$ (Theorem~\ref{thm:oned}) and $p>1-(\Delta_D-1)^{-1}$ for maximum light-cone overlap degree $\Delta_D$. Purple marks $D=2,3$ Bell separations ($d\ge d_0$, $0<p<p_0$, $N_Q\le 64$; Theorem~\ref{thm:threed}), showing $\log N_C$ lower bounds up to polylogs. White marks the gap between shown bounds, and open circles mark $p=0$ separations.
}\label{fig:mechanism}
% \vspace{-7pt}
\end{figure*}

\noindent Learning unknown quantum many-body systems from data is central to quantum physics and information science~\cite{Aaronson2018Shadow,Huang2020Predicting,Eisert2020Quantum,Anshu2021Sample,Huang2022Quantum,Huang2022Provably,Cerezo2022Challenges,Elben2023Randomized,Gebhart2023Learning,Anshu2024Survey,Chen2024Tight,Liu2025Quantum,Du2026Artificial,Seif2026Entanglement}. Both conventional and quantum-enhanced learners perform quantum measurements on copies of an unknown state, differing only in access to quantum memory. Without it, each copy is measured upon arrival and only classical outcomes guide later rounds, whereas quantum memory coherently stores copies until subsequent ones arrive for joint entangled measurements [Fig.~\ref{fig:mechanism}(a)]. Such inter-sample SWAP and Bell tests yield exponential sample advantages~\cite{Huang2021Information,Aharonov2022Quantum,Chen2022Exponential} alongside a superconducting demonstration~\cite{Huang2022Quantum}. Yet, under constant-rate local depolarization $0<p<1$, weight-$w$ Pauli signals decay as $(1-p)^w$, driving high-weight Pauli identification and worst-case two-copy tests of input purity to exponential sample cost~\cite{Cotler2026Noisy}. A holographic code preserves the two-copy advantage for testing bulk purity under low-rate independent boundary erasures~\cite{Cotler2026Noisy}, and fault-tolerant uploading below threshold confines unprotected noise to one effective input channel~\cite{Kannan2026Fault}.

Noiseless constant-depth local pure states are single-copy learnable in any fixed dimension~\cite{Huang2024Learning,Kim2024Learning,Landau2025Learning}, while mixed-state methods rely on local reversibility~\cite{Hu2026Learning}, transfer-operator spectra~\cite{Votto2026Learning}, or exponentially decaying one-dimensional (1D) conditional mutual information~\cite{Chen2020Matrix,Liu2026Efficiently} (see also Ref.~\cite{Zhang2024Quantum} for noisy shallow classification). Meanwhile, shallow-circuit depth advantages~\cite{Bravyi2018Quantum} survive noise in two and three dimensions (2D, 3D)~\cite{Bravyi2020Quantum,Caha2026ThreeD,Caha2026Planar}, whereas constant-depth 1D circuits depolarized before each layer admit shallow classical weak simulation~\cite{Koenig2026Parallel}. Unlike simulating a known circuit, learning poses an inverse problem on noisy outputs. Can constant-depth local sources sustain a noise-robust superpolynomial sample advantage at polynomial quantum copy cost, and can it be achieved with polynomial-time postprocessing?

Here, we resolve both questions and prove a sharp dichotomy in spatial dimension, with subcritical percolation providing a sufficient condition for single-copy learnability and code-based constructions demonstrating noise-robust separations in higher dimensions [Figs.~\ref{fig:mechanism}(b) and~\ref{fig:mechanism}(c)]. In 1D at any fixed $0<p<1$, depolarization leaves a mixture dominated by short independent clusters, so polynomially many nonadaptive single-qubit Pauli measurements learn every constant-depth output in trace norm (Theorem~\ref{thm:oned}). In 2D and 3D below a threshold $p_0>0$, constant-depth local sources prepare fully separable $n$-qubit states hiding shifted $m$-bit linear codewords in unknown local Pauli bases alongside classical records; with offline shift estimation, commuting inter-sample Bell observables reading all three Pauli parities at once succeed in $64$ copies, versus $\ge\frac15 e^{m/64}$ adaptive single copies (Theorem~\ref{thm:threed}). On a depth-$9$ planar crossbar, an explicit algebraic-geometry code retains this separation with a constant-copy, deterministic polynomial-time Bell test at fixed noise, while a separate dense code sets an exact eight-copy collective threshold (Theorem~\ref{thm:crossbar}).

\emph{Model and notation.}---To formalize our setting [Fig.~\ref{fig:mechanism}(a)], consider a depth-$d$ circuit $\mathcal C_\theta$ of range-$r$ local channels (diameter $\le r$), indexed by an unknown parameter $\theta$, acting on $N_{\rm sp}\ge n$ qubits on a $D$-dimensional lattice ($O(1)$ qubits per site). Without postselection or nonlocal feedback, $\mathcal C_\theta$ maps $(\ket0\bra0)^{\otimes N_{\rm sp}}$ to an $n$-qubit state $\rho_\theta$ of data and classical-record qubits, discarding $N_{\rm sp}-n$ work qubits. Each output qubit then independently undergoes $\mathcal D_p(X)=(1-p)X+p\tr(X)I/2$ at a fixed known rate $0<p<1$ (flipping record bits at rate $p/2$), yielding $\sigma_\theta=\mathcal D_p^{\otimes n}(\rho_\theta)$. Both learners receive independent copies of $\sigma_\theta$ with unrestricted classical computation. Without quantum memory, an adaptive single-copy learner chooses one $n$-qubit positive operator-valued measure (POVM) per copy from past outcomes. With noiseless or fault-tolerant quantum memory, a quantum learner coherently stores copies for joint measurements. Their minimal copy costs are $N_C$ and $N_Q$, respectively. Here we focus on two tasks: trace-norm learning requires outputting $\hat\sigma$ satisfying $\norm{\hat\sigma-\sigma_\theta}_1\le\varepsilon$ ($\norm{X}_1=\tr|X|$) with probability $\ge 1-\beta$, and promise testing requires distinguishing a null state $\sigma_0$ from $\{\sigma_\theta\}_{\theta\in\Theta}$ with probability $\ge 2/3$ on each state (\sref{Sec.~S1}{si:model}~\footnote{See Supplemental Material for complete proofs, local source constructions, and circuit-level and non-unital noise analyses, including Refs.~\cite{Maslov2018Shorter,Konig1916Graphen,Bravyi2021Hadamard,Knill2005Quantum,VanDenNest2007Fundamentals,Miller1997Separators,Montanaro2017Learning,Bittel2026Adaptivity,Noller2025Infinite,Rajakumar2025Polynomial,Raussendorf2006Fault,Menshikov1986Coincidence,Aizenman1987Sharpness,Christandl2026InputOutput,DuminilCopin2016New,Grimmett1999Percolation,Alm1993Upper,Poenitz2000Improved,Dennis2002Topological,Steane1996Error,Knill1997Theory,Sipser1996Expander}.}).

\emph{1D single-copy learnability.}---In 1D, output depolarization decomposes every constant-depth state into a mixture dominated by short independent clusters, enabling sample-efficient single-copy learning.

\begin{figure*}[!t]
\centering
\includegraphics[width=\textwidth]{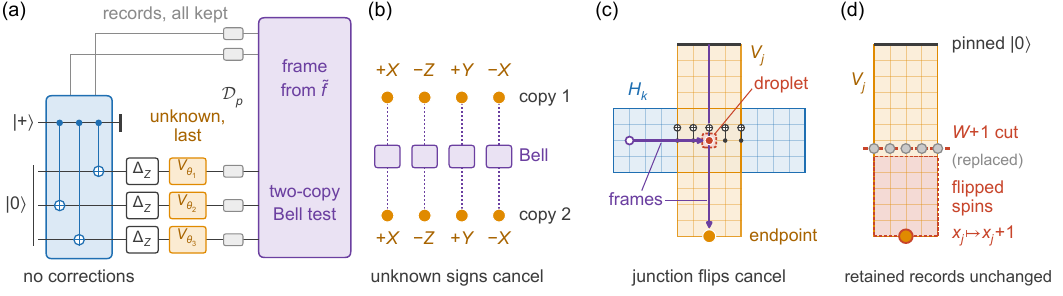}
\caption{%
Constant-depth fault-tolerant local sources without postselection or nonlocal feedback.
(a)~Source circuit: a local circuit for generator matrix $A$ of $\mathsf C$ acts on $\ket+$ controls and $\ket0$ data, keeping ancilla outcomes as records. Controls are discarded, while data are $Z$-dephased ($\Delta_Z$) and rotated by unknown $V_{\theta_i}$ before $\mathcal D_p$ acts on all outputs; the learner decodes $\hat b(\tilde f)$ offline.
(b)~Inter-sample Bell readout: corresponding data qubits of two copies share $P_i=(-1)^{s_i}\alpha_i$; since $XX$, $YY$, and $ZZ$ commute, one Bell measurement reads all three parities at once and cancels $(-1)^{s_i}$ along $\alpha_i$.
(c)~Depth-$9$ planar crossbar (\sref{Sec.~S7}{si:sec-crossbar}): midline controlled-NOT (CNOT) gates couple control strip $H_k$ to vertical edge records of data strip $V_j$ where $A_{kj}=1$; the flipped crossing spin in the red droplet on $H_k$ enters both purple frame paths and cancels in $\hat b_j(\tilde f)$ modulo~$2$.
(d)~Logarithmic-width bound [Eq.~\eqref{eq:main-logwidth}]: replacing all $W+1$ vertical edge records (gray) across a row of width-$W$ $V_j$ lets the shaded spins flip together, toggling endpoint bit $x_j$ while leaving retained records unchanged.
}\label{fig:source}
% \vspace{-7pt}
\end{figure*}

\begin{maintheorem}\label{thm:oned}
For any local source of fixed depth $d\ge1$ and range $r\ge1$ on a 1D chain or ring ($O(1)$ qubits per site) under fixed known depolarization $0<p<1$, nonadaptive random single-qubit Pauli measurements learn $\sigma=\mathcal D_p^{\otimes n}(\rho)$ to trace-norm error $\varepsilon\in(0,2)$ with probability $\ge1-\beta$ ($\beta\in(0,1)$) from $\mathrm{poly}(n,1/\varepsilon,\log(1/\beta))$ copies. Consequently, $\mathrm{poly}(n,T)$ single copies statistically simulate any $T$-copy quantum learner to constant total-variation error, ruling out superpolynomial sample advantages for $N_Q=\mathrm{poly}(n)$.
\end{maintheorem}

\emph{Proof sketch.}---The noisy state expands as
\begin{equation}
 \mathcal D_p^{\otimes n}(\rho)=\sum_{S\subseteq\{1,\dots,n\}}(1-p)^{|S|}p^{\,n-|S|}\,\rho_S\otimes\frac{I_{S^c}}{2^{\,n-|S|}}.
 \label{eq:main-replace}
\end{equation}
In site order, clusters of $S$ over $R=O(rd)$ qubits apart have disjoint backward light cones under Stinespring dilation, so $\rho_S$ factorizes across them [Fig.~\ref{fig:mechanism}(b)]. On a chain, a cluster stops growing rightward after each retained qubit with probability $\ge p^R$ (closing into a ring at most doubles the largest cluster), bounding all sizes by $K=O(p^{-R}\log(n/\varepsilon))$ except with probability $\le\varepsilon/4$. Random Pauli measurements~\cite{Huang2020Predicting} estimate ideal cluster marginals up to size $K$ by dividing weight-$w$ Pauli expectations by $(1-p)^w$. Averaging cluster products over the hidden $S$ approximates $\sigma$. Setting $\varepsilon=O(1/T)$ then simulates any $T$-copy learner (\sref{Sec.~S2}{si:oned}).\prlqed

Physically, Theorem~\ref{thm:oned} rules out superpolynomial 1D shallow advantages at polynomial $N_Q$ through geometric fragmentation rather than amplitude decay alone. Equation~\eqref{eq:main-replace} gives site percolation with retention $1-p$ on the light-cone overlap graph. In 1D, the threshold is $q_c^{\rm site}=1$ and at fixed $0<p<1$ the largest cluster has $O(\log n)$ qubits with high probability. At $p=0$, a constant-depth chain hides global parities for an exponential separation [Fig.~\ref{fig:mechanism}(c), \sref{Sec.~S3.1}{si:logdepth-bare}], and at $0<p<1/30$ stabilizer blocks of depth $\Theta(\log n)$ restore one (\sref{Sec.~S3}{si:logdepth}). Unlike prior shallow-state methods~\cite{Huang2024Learning,Kim2024Learning,Landau2025Learning,Hu2026Learning,Votto2026Learning,Liu2026Efficiently}, noise-driven decoupling needs no extra state assumptions and extends to unknown, even non-unital, independent single-qubit channels sharing a fixed known replacement component $a\tr(\cdot)I/2$ ($a>0$, \sref{Sec.~S2.4}{si:oned-chain}), and to any dimension on periodic overlap graphs whenever $1-p<q_c^{\rm site}$~\cite{Antunovic2008Sharpness} (\sref{Sec.~S2.5}{si:oned-high}). At polynomial $N_Q$, superpolynomial constant-depth noisy advantage thus requires $D\ge2$, where $q_c^{\rm site}<1$ permits percolation for $p\in(0,1-q_c^{\rm site})$.

\emph{2D and 3D learning advantage.}---Why do standard memory separations fail under constant-rate noise? At fixed $0<p<1$, the weight-$m$ Pauli in $(I+P)/2^m$ decays as $(1-p)^m$, forcing exponential $N_Q$ (\sref{Sec.~S3.1}{si:logdepth-bare}). Even a $P$-independent depth-$h$ encoding with $O(1)$-qubit gates caps a weight-$w$ Pauli's trace-norm gap at $\exp[-\Omega_h(w)]$ (\sref{Sec.~S4}{si:erase}). To overcome this decay, we replace one fragile Pauli string with codewords of a known classical linear code $\mathsf C\subseteq\mathbb F_2^m$ whose many parity checks carry the signal. Given $n-m$ ideal record bits $f$ with $\theta$-independent shift $b(f)$, the $m$ data qubits form a uniform $Z$-basis mixture on $\mathsf C+b(f)$. For $\theta=(\alpha,s)\in\{X,Y,Z\}^m\times\mathbb F_2^m$, unknown single-qubit Cliffords $V_{\theta_i}$ rotate $Z$ to $P_i=(-1)^{s_i}\alpha_i=V_{\theta_i}ZV_{\theta_i}^\dagger$, giving $\rho_\theta$ [Fig.~\ref{fig:source}(a)]. The null state $\rho_0$ keeps the same record distribution with $(I/2)^{\otimes m}$ data qubits (Secs.~\sref{S5}{si:family} and~\sref{S7}{si:sec-crossbar}--\sref{S10}{si:planar-extension}).

\begin{maintheorem}\label{thm:threed}
In 2D and 3D, there exist constants $d_0,p_0>0$ and nearest-neighbor source families of depth $\le d_0$ preparing $\rho_0$ and $\rho_\theta$ ($\theta\in\{\pm X,\pm Y,\pm Z\}^m$) on $n_2=\Theta(m^2\log^2 m)$ and $n_3=O(m^{3/2}\log^3 m)$ output qubits. For every fixed $0<p<p_0$ and all sufficiently large multiples $m$ of $16$, promise testing satisfies $N_Q\le 64$ and $N_C\ge\frac15 e^{m/64}$, giving $\log N_C=\Omega(\sqrt{n_2}/\log n_2)$ in 2D and $\Omega(n_3^{2/3}/\log^2 n_3)$ in 3D. Every output is fully separable, and $\min_\theta\norm{\sigma_\theta-\sigma_0}_1\to 2$ as $m\to\infty$.
\end{maintheorem}

\emph{Proof sketch.}---Any single-copy POVM pulls back through $\mathcal D_p^{\otimes n}$. The ideal difference $\rho_\theta-\rho_0$ expands over nonzero parity checks $h\in H=\mathsf C^\perp$ via $P_h=\bigotimes_{i=1}^m P_i^{h_i}$. Uniform sign averaging recovers $\rho_0$ and cancels cross terms. At each record $f$, every trace-normalized record block of the POVM has mean squared Pauli expectation $\le(2/3)^w$ over the $3^w$ axes on any weight-$w$ support. Convexity over records bounds each outcome's prior likelihood-ratio variance by
\begin{equation}
 \nu(H)=\sum_{0\ne h\in H}\Bigl(\frac23\Bigr)^{\wt(h)}.
 \label{eq:main-nu}
\end{equation}
A clipped likelihood-ratio argument~\cite{Chen2022Exponential,Chen2024Optimal} yields $N_C\ge 1/[5\nu(H)]$ under any shared $\theta$-independent channel. For every multiple $m\ge2048$ of $16$, a regular bipartite multigraph~\cite{Gallager1962Low,Bollobas1980Probabilistic,Richardson2008Modern} yields a sparse generator $A$ for $\mathsf C=\operatorname{row}A$ with $r_H=\dim H\ge m/16+1$ and $\nu(H)\le e^{-m/64}$, proving $N_C\ge\frac15 e^{m/64}$.

Conversely, inter-sample Bell measurements on corresponding data qubits read $XX$, $YY$, and $ZZ$ at once [Fig.~\ref{fig:source}(b)]. With $x$ the noisy data bits in the $P_i$ bases, $P_i\otimes P_i=\alpha_i\otimes\alpha_i$ cancels $s_i$ and yields true-axis parity $x^{(1)}+x^{(2)}$. Adding shift estimates $\hat b(\tilde f)$ from noisy records $\tilde f$ gives $U^{(1)}+U^{(2)}$ for $U=x+\hat b(\tilde f)$. By linearity, this sum lies within $2t_m$ of $\mathsf C$ when both summands lie within $t_m=\lfloor m/2048\rfloor$. The test accepts if one of the $3^m$ axis strings puts all $32$ corrected sums within $2t_m$ of $\mathsf C$ ($64$ copies). Under $\sigma_0$, $r_H\ge m/16$ bounds false acceptance by $e^{-\Omega(m)}$; under $\sigma_\theta$, a union bound caps false rejection at $64\varepsilon_m$, where $\varepsilon_m=\max_\theta\Pr_{\sigma_\theta}[\operatorname{dist}(U,\mathsf C)>t_m]$. Our sources achieve $\varepsilon_m\to0$ ($N_Q\le64$), known-$\theta$ readout gives $\min_\theta\norm{\sigma_\theta-\sigma_0}_1\to2$, and $Z$-basis dephasing ensures full separability (Secs.~\sref{S5}{si:family} and~\sref{S6}{si:code}).\prlqed

Strikingly, Theorem~\ref{thm:threed} shows that noise-robust learning advantage needs neither within-copy entanglement nor hard classical sampling: every output is fully separable, and a constant-depth classical circuit samples the ideal records and pre-rotation data bits (\sref{Remark~S13.6}{si:rem-classical-sampler}). Across two copies, the incompatible single-qubit Paulis $X,Y,Z$ yield commuting parities $XX,YY,ZZ$, letting the learner choose which parity to check after the Bell measurement. Confirming this mechanism at weak noise, disclosing unsigned axes collapses single-copy testing to $2$ copies, whereas independent hidden axes force any polynomial-copy sequential learner to hold $\Omega(m)$ persistent memory qubits (\sref{Sec.~S5.4}{si:family-memory}).

\emph{Local sources and spatial optimality.}---For $A\in\mathbb F_2^{M\times m}$, CNOTs map $\ket y\ket{0^m}$ to $\ket y\ket{yA}$, so tracing out controls prepared in $\ket+$ leaves the uniform mixture on $\mathsf C=\operatorname{row}A$. Offline correction of $b(f)$ avoids nonlocal feedback in both sources (Secs.~\sref{S7}{si:sec-crossbar}--\sref{S10}{si:planar-extension}). In 2D, a depth-$9$ planar crossbar realizes any $A$ with one horizontal control strip $H_k$ per row and one vertical data strip $V_j$ per column, each $W$ plaquettes ($W+1$ sites) wide [$n_2=\Theta(mMW^2)$, Fig.~\ref{fig:source}(c)]. Each $V_j$ has a pinned $\ket0$ top boundary and data qubit $j$ at its bottom endpoint. Strip edges record $ZZ$ parities, midline CNOTs add control bits to vertical edge records where $A_{kj}=1$, and summing centerline records along $V_j$ and from each coupled $H_k$ reference spin gives $b_j(f)$.

Replacing a row's $W+1$ vertical edge records lets the spins below flip together, toggling endpoint $j$ without altering retained records [Eq.~\eqref{eq:main-replace}, Figs.~\ref{fig:mechanism}(b) and~\ref{fig:source}(d)]. Just as in 1D fragmentation, each of the $L_y=(M+1)W$ rows in $V_j$ is cut independently with probability $p^{W+1}$. If every $V_j$ is cut, $\rho_\theta$ and $\rho_0$ agree on retained outputs, so a union bound gives
\begin{equation}
 \tfrac12\norm{\sigma_\theta-\sigma_0}_1\ \le\ m\bigl(1-p^{W+1}\bigr)^{L_y}.
 \label{eq:main-logwidth}
\end{equation}
For fixed $0<p<1$ and $M=\Theta(m)$, polynomial-copy testing thus requires $W=\Omega(\log m)$ (\sref{Sec.~S7.1}{si:cb-circuit}). Conversely, ideal records satisfy even-parity plaquette checks coupling strips at active crossings, so planar minimum-weight perfect matching decodes $H_k$ then $V_j$ (\sref{Sec.~S7.2}{si:cb-peierls}). A residual control flip at a crossing enters both frame paths and cancels modulo~$2$ [Fig.~\ref{fig:source}(c)]. For $0<p<p_0^{\rm crossbar}$ and suitable $W=\Theta(\log m)$, a coupled Peierls bound suppresses contours longer than $W$. Including local endpoint errors gives $\varepsilon_m\to0$ for $0<p\le9\times10^{-4}$, hence $N_Q\le64$ and $n_2=\Theta(m^2\log^2 m)$.

In 3D, fault-tolerant buses~\cite{Choe2024Long,Choe2025How} localize the sparse CNOT circuit in $n_3=O(m^{3/2}\log^3 m)$ qubits with $\varepsilon_m\le e^{-\Omega(m)}$ (Secs.~\sref{S8}{si:bus-deferred} and~\sref{S9}{si:bus}), while 1D SWAP routing~\cite{OGorman2019Routing} with a concatenated planar compiler~\cite{Harley2026Planar} achieves $O(m^2\operatorname{polylog}m)$ qubits (\sref{Sec.~S10}{si:planar-extension}). For Theorem~\ref{thm:threed}'s alternatives, endpoint subsets smaller than the dual distance $d(H)=\Omega(m)$ remain uniform given noisy records, yet the corrected string concentrates near $\mathsf C$. Even approximations at trace distance bounded away from $1$ force every binary tree with all output qubits as leaves to contain an edge with $\Omega(m)$ bits of mutual information. Since a depth-$h$ source in $D\ge2$ admits a tree with $O(hN_{\rm sp}^{(D-1)/D})$ bits per cut, $N_{\rm sp}=\Omega((m/h)^{D/(D-1)})$, matching our 2D ($m^2$) and 3D ($m^{3/2}$) powers up to polylogs (\sref{Sec.~S11}{si:geometric-overhead}).

\emph{Efficient Bell testing and collective threshold.}---We show that two crossbar codes improve on Theorem~\ref{thm:threed}: one removes the $3^m$ search and the other sets an exact collective threshold.

\begin{maintheorem}\label{thm:crossbar}
The depth-$9$ planar crossbar realizes two fully separable families (\sref{Sec.~S7.5}{si:cb-ag-dense}):
(i)~\emph{Efficient Bell testing.} Fix $0<p\le10^{-5}$. For all sufficiently large lengths $m$ in the explicit Golay--Garcia--Stichtenoth algebraic-geometry code family~\cite{Garcia1996Asymptotic,Shum2001Low,Stichtenoth2009Algebraic,MacWilliams1977Theory} ($n_2=\Theta(m^2\log^2 m)$), $N_C\ge\frac15 e^{m/64}$ and a Bell test achieves $N_Q\le864$ with deterministic classical postprocessing polynomial in $n_2$.
(ii)~\emph{Exact collective threshold.} For a separate dense code family and any fixed $0<p<p_0^{\rm crossbar}$, a suitable width $W=\Theta(\log m)$ gives $N_Q=8$ and $N_C=e^{\Omega(m)}$ for sufficiently large $m$, while seven collective copies fail even at $p=0$.
\end{maintheorem}

\emph{Proof sketch.}---For~(i), twelve extended-Golay parities map each $24$-bit block to $\mathbb F_{2^{12}}$, and a string lies in $\mathsf C$ precisely when these symbols form an outer algebraic-geometry codeword. Under each alternative, with high probability a locator $E\ne0$ vanishes on every block corrupted in any of the $432$ pairs. Multiplying by $E$ masks errors, and treating products of $E$ with axis bits as free unknowns gives a homogeneous linear system testing $E\ne0$. Under $\sigma_0$, crossbar gauge symmetry (toggling bottom endpoint spins preserves all syndromes) keeps decoded shifts uniform and independent of Bell outcomes, holding false acceptance to $e^{-\Omega(m)}$. For~(ii), after record decoding, the learner applies an information-theoretic projection of the eight data registers onto the span of candidate typical subspaces, whereas Bell tests on corresponding data qubits need seven disjoint pairs ($14$ copies) for $0<p\le9\times10^{-4}$. At $p=0$, a uniform prior on a shared $\theta$ gives $\chi^2=o(1)$ for seven-copy states and six-pair Bell outcomes relative to their respective nulls, proving both thresholds exact (Secs.~\sref{S5.5}{si:family-affine} and~\sref{S7.5}{si:cb-ag-dense}).\prlqed

Theorem~\ref{thm:crossbar} sharpens Theorem~\ref{thm:threed} in two ways. First, part~(i) removes the $3^m$ search at fixed noise via a linear consistency test without recovering hidden axes. Second, in part~(ii)'s dense code, each candidate basis and sign coset constrains all eight copies at once, so the candidate-subspace span accepts every alternative with probability $1-o(1)$ while occupying an exponentially small fraction of the joint data space.

\emph{Circuit-level and non-unital noise.}---Independent local gate faults preserve 1D learnability at fixed output depolarization $0<p<1$ (\sref{Sec.~S13}{si:internal-pauli}). In 2D and 3D, under a shared Pauli fault distribution independent of $\theta$ and measurement outcomes, pre-rotation faults of any strength preserve single-copy hardness, while weak local-stochastic source and Bell-receiver faults preserve the $64$-copy separation at weak output depolarization (Secs.~\sref{S7.3}{si:cb-circuit-noise}, \sref{S9.4}{si:bus-close}, and~\sref{S13}{si:internal-pauli}). For non-unital relaxation, ordering relative to hidden rotations is decisive (\sref{Sec.~S14}{si:sec-nonunital}). On unencoded data qubits, pre-rotation amplitude damping creates a $+Z$ bias rotated onto $P_i$ by $V_{\theta_i}$, exposing the axes, whereas shared post-rotation damping preserves single-copy hardness. With ideal Steane encoding and Bell readout, independent post-rotation damping $\gamma$ and depolarization $p$ on the seven entangled qubits give $O((\gamma+p)^2)$ logical parity error. Yet on a maximally mixed logical qubit, independent weak rate-$\gamma$ pre-rotation damping on all seven qubits leaves a $\Theta(\gamma^3)$ bias after ideal trace-preserving separate-$X$/$Z$ Hamming recovery.

\emph{Discussion.}---Our results tie noisy shallow quantum learning to lattice geometry and percolation. Below the retention threshold on periodic light-cone overlap graphs (all $0<p<1$ in 1D), depolarization fragments correlations for sample-efficient single-copy learning. In 2D and 3D, local parity records sustain constant-copy Bell advantages in fully separable states. One crossbar code gives polynomial-time Bell tests, and another sets an exact eight-copy collective threshold. Theorem~\ref{thm:threed}'s promised family also separates trace-norm state learning: collective hypothesis selection takes $\widetilde O(m^3/\varepsilon^2)$ copies~\cite{Badescu2024Improved}, versus $\exp[\Omega(m)]$ single copies at $\varepsilon=1/2$ (\sref{Sec.~S12}{si:learn-finite}).

Experimentally, the depth-$9$ planar crossbar avoids postselection, mid-circuit measurement, and feedback; in the pairwise Bell tests, coherent storage is needed only for one copy's $m$ endpoints until its partner arrives. Finite-width prototypes on superconducting~\cite{Huang2022Quantum,Seif2026Entanglement} or neutral-atom platforms could test 1D fragmentation, 2D record-protected Bell parities across strip widths, and pre- versus post-rotation relaxation. Open directions include closing the gap to the percolation boundary, achieving fixed-noise polynomial-time testing in 3D $O(m^{3/2}\log^3 m)$ volume or directly for sparse-generator codes (resembling noisy sparse XOR systems~\cite{Alekhnovich2003More}), tolerating internal non-unital relaxation and memory decoherence, and extending geometric strong converses to general separating families.

\begin{acknowledgments}
We thank Weiyuan Gong, Li-Wei Yu, and Zhide Lu for helpful discussions. We acknowledge support from the National Natural Science Foundation of China (T2225008, T24B2002), the Quantum Science and Technology--National Science and Technology Major Project (2021ZD0302203), the Fundamental and Interdisciplinary Disciplines Breakthrough Plan of the Ministry of Education of China (JYB2025XDXM112), the Shanghai Qi Zhi Institute Innovation Program, and the Tsinghua University Dushi Program. We acknowledge the use of GPT-6 Astra and Gemini-4 Neon to assist with theoretical calculations and language polishing. We checked all derivations and take full responsibility for the content.
\end{acknowledgments}

\AddToHookNext{env/thebibliography/begin}{\interlinepenalty=10000\relax}
\bibliography{references}
\end{document}

\title{\texorpdfstring{Supplemental Material:\\Absence and Presence of Noise-Robust Quantum Learning Advantage}{Supplemental Material: Absence and Presence of Noise-Robust Quantum Learning Advantage}}
\hypersetup{pdftitle={Supplemental Material: Absence and Presence of Noise-Robust Quantum Learning Advantage}}

\newcommand{\AffTsinghua}{Center for Quantum Information, IIIS, Tsinghua University, Beijing 100084, China}
\newcommand{\AffHefei}{Hefei National Laboratory, Hefei 230088, China}
\newcommand{\AffQizhi}{Shanghai Qi Zhi Institute, Shanghai 200232, China}

\author{Weikang Li}
\affiliation{\AffTsinghua}
\affiliation{\AffHefei}

\author{Qi Ye}
\affiliation{\AffTsinghua}
\affiliation{\AffHefei}

\author{Dong-Ling Deng}
\affiliation{\AffTsinghua}
\affiliation{\AffQizhi}
\affiliation{\AffHefei}

\maketitle
\noindent Table~\ref{si:tab-roadmap} locates the proofs of the main results. The direct planar proof runs through Secs.~\ref{si:family}, \ref{si:code} and~\ref{si:sec-crossbar}, followed by the three-dimensional bus (Secs.~\ref{si:bus-deferred}--\ref{si:bus}) and the alternative concatenated planar compiler (Sec.~\ref{si:planar-extension}). References in this Supplemental Material are numbered independently at the end of the document.

\begin{table}[h!]
\caption{Roadmap.}
\label{si:tab-roadmap}
\normalsize
\setlength{\tabcolsep}{6pt}
\renewcommand{\arraystretch}{1.28}
\begin{tabular}{@{} >{\raggedright\arraybackslash}p{0.23\textwidth} >{\raggedright\arraybackslash}p{0.185\textwidth} >{\raggedright\arraybackslash}p{\dimexpr0.585\textwidth-4\tabcolsep\relax} @{}}
\toprule
\textbf{Topic / Result} & \textbf{Sections} & \textbf{Scope and key contents}\\
\midrule
Model and notation & Sec.~\ref{si:model} & Shallow local sources, classical records, output depolarization $\mathcal D_p^{\otimes n}$, single-copy vs.\ quantum learners and learning tasks.\\
\addlinespace[5pt]
Theorem~1 and percolation learnability & Sec.~\ref{si:oned} & Cluster tomography in 1D at any fixed $0<p<1$, rings and $O(1)$ qubits per site, independent output channels with a known uniform positive Choi-eigenvalue bound, $T$-copy learner simulation and $D$-dimensional percolation bounds.\\
\addlinespace[5pt]
1D depth boundary and shallow erasure & Secs.~\ref{si:logdepth}, \ref{si:erase} & Bare hidden-Pauli family (Sec.~\ref{si:logdepth-bare}), $O(\log\log n)$- and $\Theta(\log n)$-depth 1D stabilizer-block benchmarks at $0<p<1/30$ (Sec.~\ref{si:logdepth}) and shallow light-cone erasure (Sec.~\ref{si:erase}).\\
\addlinespace[5pt]
Record-coded family and sparse code & Secs.~\ref{si:family}, \ref{si:code} & $64$-copy Bell test, single-copy bound $N_C\ge\frac15e^{m/64}$ and assembly Corollary~\ref{si:cor-source-assembly}, $\Omega(m)$ persistent-memory bound, high-noise converse ($p\ge1-\sqrt{2/3}$) and sparse code from a $(60,64)$-regular configuration model.\\
\addlinespace[5pt]
Theorem~2 in 2D (direct crossbar) & Sec.~\ref{si:sec-crossbar} (\ref{si:cb-circuit}--\ref{si:cb-peierls}) & Depth-$9$ planar gauge crossbar ($n_2=\Theta(m^2\log^2 m)$) with explicit offline frame and no concatenation, logarithmic strip-width necessity $W=\Omega(\log m)$ and Peierls/matching decoding.\\
\addlinespace[5pt]
Theorem~3 (efficient test and $N_Q=8$) & Secs.~\ref{si:family-affine}, \ref{si:cb-poly}--\ref{si:cb-ag-dense} & Prior $\chi^2$ identities, gauge Lemma~\ref{si:cb-lem-gauge}, explicit Golay--algebraic-geometry polynomial-time Bell test ($N_Q\le 864$, $0<p\le 10^{-5}$), and a separate dense family with exact $N_Q=8$ collective ($p<p_0^{\rm crossbar}$) and $7$-pair Bell ($p\le 9\times10^{-4}$) thresholds.\\
\addlinespace[5pt]
Theorem~2 in 3D and planar compiler & Secs.~\ref{si:bus-deferred}--\ref{si:planar-extension} & Deferred Pauli frames (Sec.~\ref{si:bus-deferred}), 3D fault-tolerant bus achieving $n_3=O(m^{3/2}\log^3 m)$ (Sec.~\ref{si:bus}) and concatenated planar compiler with output localization achieving $O(m^2\operatorname{polylog}m)$ (Sec.~\ref{si:planar-extension}).\\
\addlinespace[5pt]
Spatial strong converse and learning & Secs.~\ref{si:geometric-overhead}, \ref{si:learn-finite} & Geometric strong converse $N_{\rm sp}=\Omega((m/h)^{D/(D-1)})$ via local uniformity, entropy deficit and concentration (Sec.~\ref{si:geometric-overhead}) and collective trace-norm learning of the promised family in $\widetilde O(m^3/\varepsilon^2)$ copies (Sec.~\ref{si:learn-finite}).\\
\addlinespace[5pt]
Circuit-level Pauli and non-unital noise & Secs.~\ref{si:cb-circuit-noise}, \ref{si:bus-close}, \ref{si:internal-pauli}, \ref{si:sec-nonunital} & Local-stochastic circuit and Bell-receiver Pauli faults (Secs.~\ref{si:cb-circuit-noise}, \ref{si:bus-close}, \ref{si:internal-pauli}), pre-rotation classical sampler (Remark~\ref{si:rem-classical-sampler}) and external vs.\ pre-rotation amplitude damping with Steane patches (Sec.~\ref{si:sec-nonunital}).\\
\bottomrule
\end{tabular}
\end{table}

\newpage

\section{Sources, noise and learners}
\label{si:model}
We compare the numbers of noisy copies needed by learners with different abilities to retain quantum information between copies. The same local source supplies both learners, preparing each copy through local channels followed by local depolarizing noise on every emitted qubit.

\subsection{Sources and local depolarizing noise}
\label{si:model-source}
A source acts on $N_{\rm sp}\ge n$ qubits placed at the sites of a lattice of fixed dimension $D$ with unit spacing, with a constant number of qubits per site. It prepares an $n$-qubit output state
\begin{equation}
 \rho=\mathcal C\bigl((\ket0\bra0)^{\otimes N_{\rm sp}}\bigr),
 \label{si:eq-source}
\end{equation}
where $\mathcal C$ is a circuit of depth $d$ whose layers consist of local channels, each supported (including its local environment) on a set of sites of lattice diameter at most a fixed integer $r\ge1$ (our explicit two- and three-dimensional sources use nearest-neighbor gates, $r=1$, while the one-dimensional learnability theorem of Sec.~\ref{si:oned} allows any fixed integer range $r\ge1$; purely on-site channels admit the bound $r=1$), followed by discarding the remaining $N_{\rm sp}-n$ spatial wires. Here $N_{\rm sp}$ counts all output qubits together with all work and environment systems that persist between gates, while each gate's local Stinespring dilation acts on its sites and on fresh product-initialized environment qubits (at constant multiplicity per site) that are discarded within that gate and folded into its local channel (as in Sec.~\ref{si:geo-source}). The depth $d$, the spatial qubits $N_{\rm sp}$ and every output qubit count as resources of the source.

A channel may measure some of its qubits and keep the outcome in a \emph{record}, an output qubit diagonal in the computational basis. Records are output qubits like all others and count toward $n$. The source is deterministic and emits the records of each run without postselecting on any outcome. Classical control by a measurement outcome is allowed within one local channel, where it counts toward the depth and the range like any gate. A correction computed from distant records, such as a Pauli frame, is never applied by the source. A learner may compute it from the records after it receives a copy, as in Sec.~\ref{si:bus-deferred}.

A learning problem fixes a known family of sources $\{\mathcal C_\theta\}_{\theta\in\Theta}$ with outputs $\rho_\theta=\mathcal C_\theta((\ket0\bra0)^{\otimes N_{\rm sp}})$. The unknown parameter $\theta$ may change any local channel of the circuit and stays fixed across all copies. It enters through the channels alone, and the circuit always starts from the same product input. The product input and environments ensure that correlations between distant parts of a copy arise only through the circuit.

Each output qubit, records included, then passes through the depolarizing channel
\begin{equation}
 \mathcal D_p(X)=(1-p)X+p\,\tr(X)\,\frac I2
 \label{si:eq-depol}
\end{equation}
with a fixed and known strength $0<p<1$ that does not depend on $n$. The learner receives copies of the noisy output
\begin{equation}
 \sigma_\theta=\mathcal D_p^{\otimes n}(\rho_\theta).
 \label{si:eq-noisy}
\end{equation}
We call $\mathcal D_p^{\otimes n}$ local depolarizing noise and $q=1-p$ the retention probability. Data qubits, records and any further outputs carry the same noise. On a record, $\mathcal D_p$ acts as a bit flip with probability $p/2$. Discarded environments reach no learner. Internal noise with a local product-environment realization is part of $\mathcal C$. Section~\ref{si:internal-pauli} extends the positive constructions to weak circuit-level Pauli noise and states the broader correlated-noise conditions under which their single-copy lower bounds hold, while Sec.~\ref{si:sec-nonunital} treats external non-unital channels, coordinate-factorized noisy Bell receivers and internal pre-rotation relaxation.

\subsection{Learners, tasks and sample complexity}
\label{si:model-learners}
Copies are independent, and $N$ copies form the state $\sigma_\theta^{\otimes N}$. A \emph{single-copy learner} receives the copies one at a time. In round $t$ it applies a positive operator-valued measure (POVM) on all $n$ qubits of the copy, records included, chosen as an arbitrary function of the outcomes of rounds $1,\dots,t-1$, and it keeps the classical outcome. It holds no quantum memory between rounds and has unbounded classical computation. A \emph{quantum learner} may store several copies during training and process them jointly by any quantum operation, after which it keeps classical outcomes and no quantum state. Its processor is noiseless or fault tolerant, and source and interface noise have already acted on the copies it receives. The quantum resources of each positive scheme are stated with that scheme. Both learners receive the same noisy copies. The two classes follow Refs.~\cite{Huang2021Information,Chen2022Exponential,Huang2022Quantum}, and noise at the data interface follows Ref.~\cite{Cotler2026Noisy}. The number of copies measured jointly can itself organize a hierarchy of learning advantages~\cite{Noller2025Infinite}. Here the main $64$-copy promise test of Theorem~2 needs only pairs (while Theorem~3(ii) also establishes an exact eight-copy collective threshold).

We consider three tasks. In \emph{learning in trace norm}, the learner outputs a classical description of a density matrix $\hat\sigma$ with $\norm{\hat\sigma-\sigma_\theta}_1\le\varepsilon$, with probability at least $1-\beta$ for each $\theta$. In a \emph{promise test}, the family consists of a null source with noisy output $\sigma_0$ and alternatives $\sigma_\theta$ with $\theta\in\Theta$. The learner decides between null and alternative and must succeed with probability at least $2/3$ on the null and on each alternative. The null and the alternatives are the noisy states themselves, and a successful test certifies a property of $\sigma_\theta$. In \emph{prediction}, an observable $O_y$ from a known family with $\norm{O_y}\le1$ is announced after training, and the learner estimates $\tr(O_y\sigma_\theta)$ to accuracy $\varepsilon$ with probability at least $1-\beta$. A quantum learner holds no copies when $y$ is announced.

The \emph{sample complexity} $N_C$ of a task is the least number of copies with which some single-copy learner accomplishes it, and $N_Q$ is the same quantity for quantum learners. Both count copies and allow unrestricted classical computation. A single-copy learner is a special quantum learner, hence $N_Q\le N_C$. A family of tasks indexed by $n$ shows a \emph{statistical separation} when $N_Q=\mathrm{poly}(n)$ while $N_C\ge\exp(n^c)$ for a fixed $c>0$ and all sufficiently large $n$. For learning and prediction, separations are taken at accuracy $\varepsilon=1/\mathrm{poly}(n)$ and fixed $\beta$. Such a separation concerns the information accessible from copies and need not give an efficient algorithm. We write $\norm X_1=\tr|X|$ without the factor $1/2$ of the trace distance, and a measurement on two states at trace-norm distance $\delta$ produces outcome distributions at total-variation distance at most $\delta/2$.

\subsection{Noise as a fixed channel}
\label{si:model-pullback}
For a fixed promise test on the parameter label, a parameter-independent channel preserves single-copy sample lower bounds. In particular, local depolarizing noise does not depend on $\theta$, and such lower bounds proved for an ideal family transfer to the noisy family. Let $\mathcal N$ be a channel independent of $\theta$, for instance $\mathcal D_p^{\otimes n}$ or its composition with a known encoding, and let $\mathcal N^\dagger$ be its adjoint with respect to the Hilbert--Schmidt inner product. For a POVM element $M_o$,
\begin{equation}
 \tr\bigl[M_o\,\mathcal N(\rho_\theta)\bigr]=\tr\bigl[\mathcal N^\dagger(M_o)\,\rho_\theta\bigr].
 \label{si:eq-pullback}
\end{equation}
The adjoint $\mathcal N^\dagger$ is completely positive and unital, and $\{\mathcal N^\dagger(M_o)\}_o$ is again a POVM. Local depolarizing noise is self-adjoint, $(\mathcal D_p^{\otimes n})^\dagger=\mathcal D_p^{\otimes n}$. Applied round by round, Eq.~\eqref{si:eq-pullback} maps the whole measurement tree of an adaptive single-copy learner on $\{\mathcal N(\rho_\theta)\}$ to a measurement tree on $\{\rho_\theta\}$ with the same distribution of transcripts for each $\theta$. A lower bound on $N_C$ for the ideal family against adaptive single-copy POVMs therefore holds verbatim for the noisy family, for every task whose success criterion refers only to the parameter label, such as a promise test. For learning in trace norm the target state itself changes with $\mathcal N$, and Sec.~\ref{si:learn-finite} transfers the testing bound through the trace-norm gap of the noisy states instead. The same identity with $\mathcal N^{\otimes T}$ pulls back joint measurements on $T$ copies. Upper bounds, in contrast, are proved on the noisy states themselves, for $N_C$ in Sec.~\ref{si:oned} and for $N_Q$ in Secs.~\ref{si:logdepth}, \ref{si:family}, \ref{si:sec-crossbar}, \ref{si:bus}, \ref{si:planar-extension} and~\ref{si:sec-nonunital}.

\subsection{Range of the results}
\label{si:model-range}
All main theorems hold at fixed noise strength $p$ as $n\to\infty$ (only the sparse-noise corollaries of Secs.~\ref{si:cb-poly} and~\ref{si:sec-nonunital} treat vanishing noise $mp=O(\log m)$ and $m[p_{\rm rec}^2+(\gamma+p)^2]=O(\log m)$). In the main text, $p_0>0$ denotes a common positive threshold below those of Theorems~\ref{si:cb-thm-main}, \ref{si:thm-main} and~\ref{si:planar-theorem}. The planar crossbar extends the certified separation window to $0<p<p_0^{\rm crossbar}$ (Remark~\ref{si:cb-cor-half}(i) and Theorem~\ref{si:cb-thm-dense8}(iii)), while the gap between the certified separation regimes and the subcritical site-percolation boundary $1-q_c^{\rm site}(\mathbb G_\infty)$ (Corollary~\ref{si:cor-percolation}) remains open. Asymptotic bounds refer to $n\to\infty$ at fixed $p$ and fixed success probability, whereas explicit-constant guarantees hold at their stated sizes: $N_C\ge\frac15e^{m/64}$ holds for every $16\mid m\ge2048$, while $N_Q\le64$ holds at every $16\mid m\ge2048$ whenever $\varepsilon_m\le1/1536$ (as in Proposition~\ref{si:prop-3d-markov} and the $m=2048$ crossbar benchmark of Sec.~\ref{si:cb-poly}) and for all sufficiently large $16\mid m$ at the asymptotic thresholds (Theorem~\ref{si:nu-thm-compose}(i) separately gives $N_Q\le128$ for all $16\mid m\ge2048$ under external Steane patching).

\section{Noisy one-dimensional sources are learnable}
\label{si:oned}
At any fixed strength $0<p<1$, local depolarizing noise makes each fixed-depth one-dimensional source learnable in trace norm from polynomially many single-copy measurements. The proof decomposes the noisy state into hidden replacement patterns. Within each pattern, the surviving qubits factorize over clusters, and patterns with a large cluster have small total weight. We first prove a learning bound from this cluster tail, then show that the tail is exponential at every positive noise strength in one dimension. The resulting state estimate also rules out a statistical separation for the other tasks of Sec.~\ref{si:model-learners}.

\subsection{Finite dependence and factorization}
\label{si:oned-graph}
We dilate each local channel of $\mathcal C$, including the preparation of its environments, into a local unitary on system and environment qubits. The source becomes a depth-$d$ circuit $U$ of local unitaries applied to a product input state $\omega$ of all system and environment qubits, followed by discarding the environments. For an output qubit $i$, let $B_i$ be the set of input qubits in its backward light cone.

A \emph{dependence graph} $G$ is a known graph on the $n$ output qubits that contains the edge $ij$ whenever $B_i$ and $B_j$ can intersect. Additional edges are allowed, and constructing $G$ requires no knowledge of the unknown gates or of the exact circuit layout. Suppose that each gate, its environment qubits included, is supported on a set of sites of lattice diameter at most an integer $r\ge1$. After $d$ layers the backward light cone of $i$ lies within lattice distance $rd$ of $i$, and the graph that joins all pairs at lattice distance at most $R=2rd$ is a dependence graph. We write $\Delta$ for the maximum degree of $G$.

\begin{lemma}[Set-level factorization]
\label{si:lem-factor}
Let $S$ be a set of output qubits and let $C_1,\dots,C_t$ be the connected components of the induced subgraph $G[S]$. Then
\begin{equation}
 \rho_S=\rho_{C_1}\otimes\cdots\otimes\rho_{C_t}.
 \label{si:eq-factor}
\end{equation}
\end{lemma}
\begin{proof}
Write $B(C)=\bigcup_{i\in C}B_i$ for the backward light cone of a set $C$ in the input layer. Qubits in different components are not adjacent in $G$, which makes the sets $B(C_1),\dots,B(C_t)$ pairwise disjoint. Take operators $O_a$ on $C_a$ for $a=1,\dots,t$. The Heisenberg-evolved operator $U^\dagger O_aU$ acts on $B(C_a)$ and as the identity elsewhere. Conjugation by a unitary is multiplicative, and $U^\dagger(O_1\otimes\cdots\otimes O_t)U=\prod_aU^\dagger O_aU$ is a product of operators on disjoint sets of input qubits. The product form of $\omega$ then yields
\[
 \tr\bigl[\rho_S\,(O_1\otimes\cdots\otimes O_t)\bigr]=\prod_{a=1}^t\tr\bigl(\omega\,U^\dagger O_aU\bigr)=\prod_{a=1}^t\tr\bigl(\rho_{C_a}O_a\bigr).
\]
Product operators span the operator space on $S$, which proves Eq.~\eqref{si:eq-factor}. The unitary dilation is essential in this argument, since the Heisenberg picture of a channel is not multiplicative.
\end{proof}

The proof needs factorization over sets. Pairwise independence alone would miss, for example, the global constraint in three uniformly random bits of even parity. The results below therefore apply to any state satisfying Eq.~\eqref{si:eq-factor} on a known bounded-degree graph, irrespective of how it was prepared.

\subsection{Random replacement}
\label{si:oned-replace}
Expanding $\mathcal D_p=q\,\mathrm{id}+p\,\tr(\cdot)\,I/2$ on each qubit yields
\begin{equation}
 \mathcal D_p^{\otimes n}(\rho)=\sum_{S\subseteq[n]}q^{|S|}p^{\,n-|S|}\,\rho_S\otimes\frac{I_{S^c}}{2^{\,n-|S|}} .
 \label{si:eq-replace}
\end{equation}
Each qubit belongs to the retained set $S$ independently with probability $q$, and the qubits outside $S$ are replaced by maximally mixed qubits. The connected components of $G[S]$ are the retained clusters, and $\mathrm{cc}(G[S])$ denotes their set. Lemma~\ref{si:lem-factor} turns Eq.~\eqref{si:eq-replace} into
\begin{equation}
 \sigma=\mathbb E_S\Bigl[\Bigl(\bigotimes_{C\in\mathrm{cc}(G[S])}\rho_C\Bigr)\otimes\frac{I_{S^c}}{2^{\,n-|S|}}\Bigr].
 \label{si:eq-convex}
\end{equation}
Each fixed replacement pattern $S$ gives a product over its retained clusters, but the average $\sigma$ need not factorize over any fixed partition. Patterns with large clusters remain in this exact decomposition, and their total probability will control the truncation error. The learner never observes $S$ and uses its known distribution only to describe the output estimate.

\subsection{Cluster tomography}
\label{si:oned-tomo}
Let
\begin{equation}
 b_G(K,q)=\Pr_S\Bigl[\max_{C\in\mathrm{cc}(G[S])}|C|>K\Bigr]
 \label{si:eq-tail-def}
\end{equation}
be the probability of a retained cluster larger than the cutoff $K$. Suppose that for each connected set $C$ of $G$ with $|C|\le K$ we hold a density matrix $\hat\rho_C$ with
\begin{equation}
 \norm{\hat\rho_C-\rho_C}_1\le a .
 \label{si:eq-local-acc}
\end{equation}
The global estimator is
\begin{equation}
 \hat\sigma=\mathbb E_S\Bigl[\Bigl(\bigotimes_{C\in\mathrm{cc}(G[S])}\omega_C\Bigr)\otimes\frac{I_{S^c}}{2^{\,n-|S|}}\Bigr],\qquad
 \omega_C=\begin{cases}\hat\rho_C, & |C|\le K,\\ I_C/2^{|C|}, & |C|>K.\end{cases}
 \label{si:eq-estimator}
\end{equation}
The finite list of matrices $\hat\rho_C$ and the known law of $S$ form a classical description of $\hat\sigma$. Each term of the mixture is a tensor product of density matrices. The estimator $\hat\sigma$ is therefore a density matrix even when the estimates on overlapping clusters disagree on their common marginals.

\begin{lemma}[Global error]
\label{si:lem-global}
Under Eq.~\eqref{si:eq-local-acc},
\begin{equation}
 \norm{\hat\sigma-\sigma}_1\le na+2\,b_G(K,q).
 \label{si:eq-global}
\end{equation}
\end{lemma}
\begin{proof}
We compare Eqs.~\eqref{si:eq-convex} and~\eqref{si:eq-estimator} term by term. When all retained clusters have at most $K$ qubits, a telescoping sum over the clusters, with unit trace norm for each density matrix, bounds the difference of the two tensor products by $a$ times the number of clusters, which is at most $n$. When some cluster is larger, both terms are density matrices and differ by at most $2$ in trace norm. Averaging over $S$ with the convexity of the norm proves Eq.~\eqref{si:eq-global}.
\end{proof}
With $a=\varepsilon/(2n)$ and a cutoff $K$ that satisfies $b_G(K,q)\le\varepsilon/4$, the global error is at most $\varepsilon$.

\emph{Learning clusters from noisy copies.} The learner holds copies of $\sigma$, not of $\rho$. On each copy it measures each qubit in the basis $X$, $Y$ or $Z$, chosen independently and uniformly at random, and records the outcomes $o_i=\pm1$. For a Pauli string $P$ of weight $w$, the single-copy estimator
\[
 X_P=\Bigl(\frac3q\Bigr)^{w}\,\mathbf 1\bigl[\text{the bases agree with $P$ on $\mathrm{supp}\,P$}\bigr]\prod_{i\in\mathrm{supp}\,P}o_i
\]
is the random-Pauli estimator of classical shadows~\cite{Huang2020Predicting} rescaled by $q^{-w}$. Local depolarizing noise multiplies each nonidentity single-qubit Pauli by $q$, hence $\tr(\sigma P)=q^w\tr(\rho P)$ and
\begin{equation}
 \mathbb E X_P=\tr(\rho P),\qquad \mathbb E X_P^2=\Bigl(\frac3{q^2}\Bigr)^{w}\le\Bigl(\frac3{q^2}\Bigr)^{K}\quad\text{for }w\le K.
 \label{si:eq-pauli-moment}
\end{equation}
This is a statistical deconvolution of Pauli coefficients on at most $K$ qubits.

Let $M_{\rm P}$ be the total number of Pauli coefficients of all connected sets $C$ with $|C|\le K$, counted with repetition when two sets share a Pauli string. From the same random-Pauli data, the learner forms a median-of-means estimate $\hat r_P$ of each coefficient $r_P=\tr(\rho P)$, with $O(\log(M_{\rm P}/\beta))$ independent blocks of $O((3/q^2)^K/\eta_c^2)$ copies each. Chebyshev's inequality with Eq.~\eqref{si:eq-pauli-moment} makes each block mean accurate to $\eta_c$ with probability at least $3/4$, and a binomial tail bound controls the median. A union bound over the $M_{\rm P}$ coefficients then shows that, with probability at least $1-\beta$, all coefficients obey $|\hat r_P-r_P|\le\eta_c$ simultaneously.

For a connected set $C$ of $k=|C|$ qubits, the learner assembles the Hermitian matrix $Y_C=2^{-k}\sum_P\hat r_PP$, where $P$ runs over the Pauli strings on $C$ and the identity coefficient is fixed to $1$. It projects $Y_C$ in Hilbert--Schmidt distance onto the closed convex set of density matrices on $C$ and calls the result $\hat\rho_C$. The true state $\rho_C$ lies in this set, and the projection does not increase the distance to it. With $\norm{Y_C-\rho_C}_2^2=2^{-k}\sum_P(\hat r_P-r_P)^2<2^k\eta_c^2$,
\begin{equation}
 \norm{\hat\rho_C-\rho_C}_1\le2^{k/2}\norm{\hat\rho_C-\rho_C}_2\le2^{k/2}\norm{Y_C-\rho_C}_2\le2^k\eta_c .
 \label{si:eq-projection}
\end{equation}
The choice $\eta_c=a/2^K$ turns Eq.~\eqref{si:eq-projection} into Eq.~\eqref{si:eq-local-acc} for each connected $C$ with $|C|\le K$.

The coefficients are counted with $\bar\Delta=\max\{2,\Delta\}$. A connected set of $k$ qubits that contains a qubit $v$ is encoded by a depth-first traversal of one of its spanning trees, a walk of $2k-2$ steps from $v$ along edges of $G$. There are at most $n\bar\Delta^{2k-2}$ connected sets of size $k$, each with $4^k$ Pauli coefficients, and
\begin{equation}
 M_{\rm P}\le nK(4\bar\Delta^2)^K .
 \label{si:eq-count}
\end{equation}

\begin{theorem}[Cluster tomography]
\label{si:thm-tomography}
Let $\rho$ be a state of $n\ge1$ qubits that satisfies Eq.~\eqref{si:eq-factor} for a known dependence graph $G$ of maximum degree $\Delta$, let $\sigma=\mathcal D_p^{\otimes n}(\rho)$ with known $0<q<1$, and fix $0<\varepsilon<2$ and $0<\beta<1$. Suppose there are numbers $A\ge1$ and $\alpha>0$ such that
\begin{equation}
 b_G(K,q)\le A\,n\,e^{-\alpha K}
 \label{si:eq-tail}
\end{equation}
for all $K<n$, and set
\begin{equation}
 K=\min\bigl\{n,\lceil\alpha^{-1}\ln(4An/\varepsilon)\rceil\bigr\}.
 \label{si:eq-cutoff}
\end{equation}
Cluster tomography with single-qubit random Pauli measurements then outputs, with probability at least $1-\beta$, a density matrix $\hat\sigma$ of the form~\eqref{si:eq-estimator} with $\norm{\hat\sigma-\sigma}_1\le\varepsilon$. It uses
\begin{equation}
 N\le c_0\,\frac{n^2}{\varepsilon^2}\Bigl(\frac{12}{q^2}\Bigr)^K\log\frac{2M_{\rm P}}{\beta}
 \label{si:eq-copies}
\end{equation}
copies, where $c_0$ is an absolute constant and $M_{\rm P}$ obeys Eq.~\eqref{si:eq-count}. For fixed $\Delta$, $q$, $A$ and $\alpha$ independent of $n$, the bound~\eqref{si:eq-copies} is polynomial in $n$, $1/\varepsilon$ and $\log(1/\beta)$.
\end{theorem}
\begin{proof}
If $K=n$, no cluster exceeds $K$ and $b_G(K,q)=0$ exactly. Otherwise Eqs.~\eqref{si:eq-tail} and~\eqref{si:eq-cutoff} yield $b_G(K,q)\le\varepsilon/4$. Lemma~\ref{si:lem-global} with $a=\varepsilon/(2n)$ bounds the error by $\varepsilon$ on the event that all $M_{\rm P}$ coefficient estimates are accurate to $\eta_c=a/2^K$, and this event has probability at least $1-\beta$. The learner uses $O(\log(M_{\rm P}/\beta))$ blocks of $O((3/q^2)^K/\eta_c^2)=O((12/q^2)^Kn^2/\varepsilon^2)$ copies, which is Eq.~\eqref{si:eq-copies}. Rounding to integers changes $c_0$ alone. For the polynomial form, Eq.~\eqref{si:eq-cutoff} implies $K\le1+\alpha^{-1}\ln(4An/\varepsilon)$ and
\[
 \Bigl(\frac{12}{q^2}\Bigr)^K\le\frac{12}{q^2}\Bigl(\frac{4An}{\varepsilon}\Bigr)^{\alpha^{-1}\ln(12/q^2)},
\]
while Eq.~\eqref{si:eq-count} implies $\log M_{\rm P}\le\log(nK)+K\log(4\bar\Delta^2)=O(\log(n/\varepsilon))$.
\end{proof}

A Hoeffding bound in place of Chebyshev's inequality replaces the base $12$ by $36$ and leaves each polynomial conclusion unchanged. The exponent $\alpha^{-1}\ln(12/q^2)$ can be large, and the theorem is an asymptotic statement about sample complexity.

The learner enumerates connected clusters only, up to size $K$. The cluster matrices have $M_{\rm P}$ entries in total. Enumeration and dense Hilbert--Schmidt projection take $n\exp[O(K\log\bar\Delta)]$ operations at fixed working precision ($O(8^k)$ arithmetic operations per $k$-qubit projection), polynomial for fixed $\Delta$ and $K=O(\log(n/\varepsilon))$. With half of $\eta_c=\varepsilon/(2n\,2^K)$ reserved for rounding, a uniform fixed-point encoding of the Pauli estimates clipped to $[-1,1]$ uses $\Theta(K+\log(2n/\varepsilon))$ bits per coefficient. Reading the $nN$ basis--outcome pairs and forming the median-of-means estimates are additional costs, with $N$ bounded by Eq.~\eqref{si:eq-copies}. Evaluating $\tr(O\hat\sigma)$ for a general observable $O$ announced later may cost more, and the statistical model of Sec.~\ref{si:model} leaves this cost unbounded.

The theorem uses only the factorization~\eqref{si:eq-factor} and the cluster tail~\eqref{si:eq-tail}. Other learning results rely on locally reversible preparation paths for shallow mixed states~\cite{Hu2026Learning}, exponential decay of conditional mutual information in one-dimensional states and channels~\cite{Chen2020Matrix,Liu2026Efficiently}, or a gapped transfer operator in a matrix-product description~\cite{Votto2026Learning}. Local inversion also enables learning shallow pure states~\cite{Huang2024Learning,Landau2025Learning}. The present reconstruction instead estimates the cluster marginals of the replacement mixture.

Noise-induced fragmentation also underlies classical sampling algorithms for noisy IQP circuits~\cite{Rajakumar2025Polynomial} and noisy one-dimensional shallow circuits~\cite{Koenig2026Parallel}. In particular, Lemmas~3.1--3.3 of Ref.~\cite{Koenig2026Parallel} give a related block decomposition with noise before every layer. Those simulation results start from a circuit description. Here the source is unknown, and the mixture is reconstructed by learning its small-cluster marginals from noisy copies.

\subsection{One dimension at any fixed positive depolarization rate}
\label{si:oned-chain}
On an open chain of $n$ output qubits we take $G$ to be the $R$-th power of the path, in which $i$ and $j$ are adjacent if and only if $0<|i-j|\le R$, where $R\ge1$. Its maximum degree is at most $2R$. If a site carries several output qubits, ordering the qubits site by site embeds the dependence graph into a power of the path with a range larger by a constant factor, and the argument applies with that range. For the explicit formulas involving $R=2rd$ below, we take one output qubit per site. At bounded site multiplicity the enlarged range remains $R=O(rd+1)$, so all polynomial and asymptotic depth conclusions are unchanged.

Order the retained qubits from left to right. Two consecutive retained qubits at distance at most $R$ are adjacent, and a gap larger than $R$ leaves no edge across it. The clusters are therefore the maximal runs of retained qubits without such a gap. Given that a qubit is retained, the next retained qubit to its right lies at distance larger than $R$ with probability $p^R$, the probability that the $R$ following qubits are all replaced. Successive gaps depend on disjoint sets of independent Bernoulli variables. The event that a retained qubit is followed by $K$ further retained qubits of its cluster then has conditional probability at most $(1-p^R)^K$, and the end of the chain can stop this process earlier but never extend it. Each cluster larger than $K$ has a leftmost qubit, which is retained with probability $q$, and a union bound over this qubit yields
\begin{equation}
 b_G(K,q)\le nq(1-p^R)^K\le n\exp(-p^RK),\qquad K<n.
 \label{si:eq-chain-tail}
\end{equation}
This is Eq.~\eqref{si:eq-tail} with $A=1$ and $\alpha=p^R$, and Eq.~\eqref{si:eq-cutoff} becomes
\begin{equation}
 K=\min\bigl\{n,\lceil p^{-R}\ln(4n/\varepsilon)\rceil\bigr\}.
 \label{si:eq-chain-cutoff}
\end{equation}

On a ring we cut the chain between two neighboring qubits and remove the edges across the cut. The retained qubits within distance $R$ of the cut on one side are pairwise adjacent and lie in one cluster of the open chain, and the same holds on the other side. Restoring the edges across the cut merges at most the leftmost and the rightmost clusters of the open chain. The largest cluster on the ring is at most twice the largest cluster on the open chain, and Eq.~\eqref{si:eq-chain-tail} holds on the ring with $K$ replaced by $\lfloor K/2\rfloor$. This is Eq.~\eqref{si:eq-tail} with $A=e^{1/2}$ and $\alpha=p^R/2$, and the cutoff remains $K=O(\log n)$.

\begin{corollary}[One dimension]
\label{si:cor-oned}
Let a source on an open chain or a ring have fixed depth $d\ge0$, fixed integer gate range $r\ge1$ and a fixed number of environment qubits per site, and let $0<p<1$ be fixed. Single-qubit random Pauli measurements learn $\sigma$ to trace-norm error at most $\varepsilon$ with failure probability $\beta$ from a number of copies polynomial in $n$, $1/\varepsilon$ and $\log(1/\beta)$. For $d\ge1$ and one output qubit per site, one may take $R=2rd$ ($R=2d$ for $r=1$). Bounded site multiplicity changes $R$ by a constant factor.
\end{corollary}
\begin{proof}
For $d\ge1$, the dependence graph with $R=2rd$ has maximum degree at most $2R$, and Eq.~\eqref{si:eq-chain-tail} or its version on the ring verifies Eq.~\eqref{si:eq-tail} with constants independent of $n$. Theorem~\ref{si:thm-tomography} applies. A source of depth $d=0$ outputs a product state, which is learned qubit by qubit.
\end{proof}

The same conclusion holds for a broad class of independent local output channels, because each of them contains a fixed replacement component.

\begin{corollary}[Independent output channels with full-rank Choi matrices]
\label{si:cor-choi}
Replace $\mathcal D_p$ on output qubit $i$ by a single-qubit channel $\mathcal N_i$, independently across outputs, whose normalized Choi state $J_i=(\mathrm{id}\otimes\mathcal N_i)(\ket{\Phi^+}\bra{\Phi^+})$, with $\ket{\Phi^+}=(\ket{00}+\ket{11})/\sqrt2$, obeys $J_i\ge\lambda_*I_4$ for a known constant $\lambda_*>0$ independent of $i$ and $n$. Then the conclusion of Corollary~\ref{si:cor-oned} holds for the delivered state $\bigotimes_i\mathcal N_i(\rho)$ of every source in that corollary. The channels may differ across sites, need not be known individually and need not be unital.
\end{corollary}
\begin{proof}
The replacement channel $\mathcal R(X)=\tr(X)I/2$ has normalized Choi state $I_4/4$, and $\tr J_i=1$ gives $\lambda_*\le1/4$. Put $a=2\lambda_*\in(0,1/2]$ and $\mathcal M_i=(\mathcal N_i-a\mathcal R)/(1-a)$. Its Choi matrix $(J_i-aI_4/4)/(1-a)$ is positive semidefinite, and $\mathcal M_i$ is trace preserving because $\mathcal N_i$ and $\mathcal R$ are. Hence $\mathcal M_i$ is a channel, and trace preservation gives $\mathcal R\circ\mathcal M_i=\mathcal R$. Therefore
\begin{equation}
 \mathcal N_i=(1-a)\,\mathcal M_i+a\,\mathcal R\circ\mathcal M_i=\mathcal D_a\circ\mathcal M_i .
 \label{si:eq-choi-split}
\end{equation}
A single-qubit channel has a Stinespring dilation with two environment qubits in a product state. The product $\bigotimes_i\mathcal M_i$ is thus one further on-site layer of the source, which keeps the gate range and a bounded number of environment qubits per site and raises the depth to $d+1$. The delivered state is the output of this enlarged source after $\mathcal D_a^{\otimes n}$ with known $a$, and Corollary~\ref{si:cor-oned} at noise strength $a$ learns it. The learner neither implements nor inverts any $\mathcal M_i$.
\end{proof}
A known lower bound $\lambda_*>0$ uniform in the site and system size suffices for the polynomial estimate above. If the smallest Choi eigenvalue across sites tends to zero with $n$, this proof no longer bounds the polynomial degree uniformly. For example, resetting every site to $\ket0$ gives the known output $\ket0^{\otimes n}$ for every input, although the single-qubit Choi state is singular. The maximally mixed replacement channel $\mathcal R$ has full-rank Choi state $I_4/4$ and is nevertheless noninvertible. Equation~\eqref{si:eq-choi-split} assumes independent output channels.

\begin{corollary}[Depth dependence]
\label{si:cor-depth}
Fix $0<p<1$, the integer gate range $r\ge1$, bounded site multiplicity $s\ge1$ and the failure probability $0<\beta<1$, let $\varepsilon=1/\mathrm{poly}(n)$, and let the depth $d\ge1$ grow with $n$. With one output qubit per site ($s=1$) set $R=2rd$; in general the site-ordered path power has range $R\le s(2rd+1)-1=O(rd+1)$. The number of copies of Corollary~\ref{si:cor-oned} obeys
\begin{equation}
 \log N_C=O_p\bigl(p^{-R}\log n+\log n+\log\log M_{\rm P}\bigr),\qquad \log M_{\rm P}=O\bigl(\log n+K\log(R+1)\bigr),
 \label{si:eq-depth}
\end{equation}
where $O_p$ hides constants that depend on $p$. If $d=o(\log n)$, then $N_C\le\exp(n^{o(1)})$.
\end{corollary}
\begin{proof}
For each $n$, apply the finite-size estimate~\eqref{si:eq-copies} in Theorem~\ref{si:thm-tomography} using the tail bound for the open chain or the ring. In either case Eq.~\eqref{si:eq-cutoff} gives $K=O(p^{-R}\log n)$, and Eq.~\eqref{si:eq-count} with $\bar\Delta\le 2R$ bounds $\log M_{\rm P}$. If $d=o(\log n)$, then $R=o(\log n)$ and $p^{-R}=n^{o(1)}$. Hence $K=n^{o(1)}$, $\log M_{\rm P}=n^{o(1)}$ and $\log N_C=n^{o(1)}$.
\end{proof}

Proposition~\ref{si:prop-simulate} below, with $\varepsilon=1/(12T')$ for $T'=\mathrm{poly}(n)$, extends the same bound to promise tests. Since $\log N_C=O_p(p^{-R}\log n)$, a one-dimensional source with $N_Q=\mathrm{poly}(n)$ and $N_C\ge\exp(n^c)$ for a fixed $c>0$ needs $p^{-R}\log n\ge n^{c-o(1)}$, hence depth $d=\Omega(\log n)$ (with explicit one-output-per-site prefactor $d\ge(c-o(1))\ln n/[2r\ln(1/p)]$). Section~\ref{si:logdepth} constructs a one-dimensional source of depth $O(\log n)$ with $N_Q=O(n/\log n)$ and $N_C=\exp[\Omega(n/\log n)]$ for fixed $0<p<1/30$.

\subsection{Any graph at high noise and subcritical site percolation}
\label{si:oned-high}
Replacing the depth-first walk count by a breadth-first branching domination sharpens the high-noise learnability window on any bounded-degree dependence graph to the Bethe-lattice threshold $(\Delta-1)(1-p)<1$, and percolation theory extends it further on finite subgraphs of fixed infinite periodic lattices.

\begin{proposition}[High noise via branching domination]
\label{si:prop-highnoise}
Let $G$ be a dependence graph of maximum degree $\Delta\ge2$, and let $q=1-p\in(0,1)$. For every vertex $v$ and every integer $k\ge1$,
\begin{equation}
 \Pr_S\bigl[|C_v|\ge k\bigr]\le q\,\Pr\Bigl[\operatorname{Bin}\bigl((\Delta-1)(k-1)+1,\,q\bigr)\ge k-1\Bigr],
 \label{si:eq-high-tail}
\end{equation}
where $C_v$ is the retained cluster of $v$ in $G[S]$ ($|C_v|=0$ when $v\notin S$). Consequently, if
\begin{equation}
 (\Delta-1)(1-p)<1,
 \label{si:eq-high-noise}
\end{equation}
then Eq.~\eqref{si:eq-tail} holds with
\begin{equation}
 (A,\alpha)=\begin{cases}
 \Bigl(1,\ (\Delta-1)\,D\!\bigl(\tfrac1{\Delta-1}\,\big\Vert\,q\bigr)\Bigr), & \Delta\ge3,\\[4pt]
 \bigl(2,\ \tfrac12\ln(1/q)\bigr), & \Delta=2,
 \end{cases}
 \qquad D(x\Vert q):=x\ln\frac xq+(1-x)\ln\frac{1-x}{1-q}>0,
 \label{si:eq-high-rate}
\end{equation}
and Theorem~\ref{si:thm-tomography} learns $\sigma$ from polynomially many single-copy random Pauli measurements.
\end{proposition}
\begin{proof}
Condition on $v\in S$ (probability $q$) and explore $C_v$ by breadth-first search starting from $v$, maintaining the explored set and a queue of discovered retained vertices. Step $1$ pops $v$ and inspects at most $\Delta$ neighbors in $G$, while each step $j\ge2$ pops a vertex reached along an already inspected edge from its parent, so at most $\Delta-1$ previously unqueried vertices of $G$ are inspected at step $j$. Every newly inspected vertex belongs to $S$ independently with probability $q$. If $|C_v|\ge k$, the queue stays nonempty through $k-1$ vertex pops, so at least $k-1$ vertices among the at most $\Delta+(k-2)(\Delta-1)=(\Delta-1)(k-1)+1=:N_k$ newly inspected candidates lie in $S$ (trivially $0\le N_1$ at $k=1$). Padding the sequence of query outcomes to $N_k$ with independent $\mathrm{Bernoulli}(q)$ trials gives Eq.~\eqref{si:eq-high-tail}.

For $\Delta\ge3$, put $x=(\Delta-1)^{-1}\in(0,1/2]$. Under Eq.~\eqref{si:eq-high-noise} we have $0<q<x$, so $t:=\ln\frac{x(1-q)}{(1-x)q}>0$. For $X\sim\operatorname{Bin}(N_k,q)$ with $N_k=(k-1)/x+1$, Markov's inequality on $e^{tX}$ gives, for every $k\ge1$,
\begin{equation}
 \Pr[X\ge k-1]\le e^{-t(k-1)}\bigl(1-q+qe^t\bigr)^{N_k}
 =\frac{1-q}{1-x}\Bigl[e^{-t}\Bigl(\frac{1-q}{1-x}\Bigr)^{1/x}\Bigr]^{k-1}
 =\frac{1-q}{1-x}\,e^{-\alpha(k-1)},
\end{equation}
since $1-q+qe^t=(1-q)/(1-x)$ and $\ln[e^{-t}((1-q)/(1-x))^{1/x}]=-x^{-1}D(x\Vert q)=-\alpha<0$. Because $u\mapsto u(1-u)$ increases on $[0,1/2]$ and $q<x\le1/2$, the prefactor after multiplying by $q$ obeys $q(1-q)/(1-x)<x=(\Delta-1)^{-1}<1$. Taking $k=K+1$ and summing over $v$ gives $b_G(K,q)\le n(\Delta-1)^{-1}e^{-\alpha K}\le ne^{-\alpha K}$.

For $\Delta=2$, Eq.~\eqref{si:eq-high-noise} holds for every $q\in(0,1)$ and $N_k=k$, so $q\,\Pr[\operatorname{Bin}(k,q)\ge k-1]=q^k[k(1-q)+q]$. Using $1-q\le\ln(1/q)$ and $ye^{-y}\le e^{-1}$ at $y=\frac k2\ln(1/q)$ gives $q^{k/2}k(1-q)\le2e^{-1}$, hence $q^k[k(1-q)+q]<(1+2e^{-1})q^{k/2}<2q^{k/2}<2e^{-\frac12\ln(1/q)(k-1)}$, which yields $b_G(K,q)\le2ne^{-\alpha K}$ at $k=K+1$.
\end{proof}

Graphs with $\Delta\le1$ have clusters of at most two qubits and are learnable at all $p$. For $\Delta=2$, every component of $G$ is a path or a cycle: any retained component larger than $K$ contains $K+1$ consecutive retained vertices in path or cyclic order, so summing over at most $n$ starting vertices yields the direct bound $b_G(K,q)\le nq^{K+1}$. When $\Delta^2 q<1$, the depth-first walk rate $-\ln(\Delta^2 q)$ remains available in Theorem~\ref{si:thm-tomography} whenever it exceeds the branching rate of Eq.~\eqref{si:eq-high-rate} (for instance at $\Delta=2$ and $q<1/16$). Likewise, counting connected animals of size $k$ as rooted subtrees of the $\Delta$-regular Bethe lattice refines Eq.~\eqref{si:eq-count} to $M_{\rm P}\le nK[4e(\Delta-1)]^K$ for $\Delta\ge3$.

On finite subgraphs of fixed infinite periodic dependence graphs, subcritical percolation bounds can extend this sufficient learnability range.

\begin{corollary}[Subcritical site percolation on periodic dependence graphs]
\label{si:cor-percolation}
Suppose the dependence graph $G=\mathbb G_{\rm dep}$ embeds as a subgraph of a connected, locally finite, quasi-transitive infinite graph $\mathbb G_\infty$ (such as the range-$R$ backward light-cone overlap graph on $\mathbb Z^D$ for fixed depth $d$ and gate range $r$, with $R=2rd$), and let $q_c^{\rm site}(\mathbb G_\infty)\in(0,1]$ denote the Bernoulli site-percolation critical probability of $\mathbb G_\infty$. For every fixed noise strength $0<p<1$ satisfying
\begin{equation}
 1-p<q_c^{\rm site}(\mathbb G_\infty),
 \label{si:eq-percolation-window}
\end{equation}
there exist constants $A\ge1$ and $\alpha(p)>0$ independent of $n$ such that $b_G(K,1-p)\le Ane^{-\alpha(p)K}$ for all $K\ge1$. Consequently, Theorem~\ref{si:thm-tomography} learns $\sigma$ in trace norm and Proposition~\ref{si:prop-simulate} simulates any polynomial-copy quantum learner from $\mathrm{poly}(n)$ single-copy measurements.
\end{corollary}
\begin{proof}
Couple the retained set $S$ on $V(G)\subseteq V(\mathbb G_\infty)$ to independent Bernoulli($q$) site percolation $S_\infty$ on $\mathbb G_\infty$ with $q=1-p$ by restriction $S=S_\infty\cap V(G)$. Every connected cluster $C_v$ in $G[S]$ is contained in the cluster $C_v^{\infty}$ of $v$ in $\mathbb G_\infty[S_\infty]$. By the sharpness of Bernoulli percolation~\cite{Menshikov1986Coincidence,Aizenman1987Sharpness,DuminilCopin2016New,Grimmett1999Percolation} (specifically the exponential cluster-size tail for subcritical site percolation on quasi-transitive graphs~\cite[Theorems~2--3]{Antunovic2008Sharpness}), the condition $q<q_c^{\rm site}(\mathbb G_\infty)$ yields $\sup_{v\in V(\mathbb G_\infty)}\Pr[|C_v^\infty|\ge k]\le Ae^{-\alpha(p)(k-1)}$ for constants $A\ge1$ and $\alpha(p)>0$ depending only on $\mathbb G_\infty$ and $p$. A union bound over the $n$ vertices of $G$ at $k=K+1$ gives $b_G(K,q)\le Ane^{-\alpha(p)K}$, so Theorem~\ref{si:thm-tomography} and Proposition~\ref{si:prop-simulate} apply.
\end{proof}

Here $\mathbb G_{\rm dep}$ is the range-$R$ circuit dependence graph of Sec.~\ref{si:oned-graph} rather than the bare nearest-neighbor coupling lattice: denoting by $\Delta_\infty\ge2$ the maximum degree of the ambient infinite graph $\mathbb G_\infty$ ($\Delta\le\Delta_\infty$), adding edges as $R=2rd$ grows makes $q_c^{\rm site}(\mathbb G_\infty)$ non-increasing in $R$ (for instance $q_c^{\rm site}(\mathbb G_\infty)=1$ in one dimension for every finite $R$), while always obeying $q_c^{\rm site}(\mathbb G_\infty)\ge(\Delta_\infty-1)^{-1}$~\cite{Grimmett1999Percolation}. Condition~\eqref{si:eq-percolation-window} is a sufficient condition for single-copy learnability via cluster fragmentation. In two or more dimensions at small $p$, giant retained clusters can form on supercritical overlap graphs, and Secs.~\ref{si:sec-crossbar}, \ref{si:bus} and~\ref{si:planar-extension} establish statistical separations below fixed positive noise thresholds ($0<p<p_0^{\rm crossbar}$ for the planar crossbar by Remark~\ref{si:cb-cor-half}(i) and Theorem~\ref{si:cb-thm-dense8}(iii)). The gap between these certified separation regimes and the subcritical site-percolation boundary $1-q_c^{\rm site}(\mathbb G_\infty)$ remains open.

\subsection{Simulating quantum training}
\label{si:oned-simulate}
Trace-norm learning immediately resolves prediction since $|\tr(O_y\hat\sigma)-\tr(O_y\sigma)|\le\norm{\hat\sigma-\sigma}_1\le\varepsilon$ for any $\norm{O_y}\le1$ announced afterward; for promise testing, choosing $\varepsilon=O(1/T')$ simulates any $T'$-copy quantum learner in sample complexity (with unrestricted classical computation).

\begin{proposition}[Simulation of quantum training]
\label{si:prop-simulate}
Under the hypotheses of Theorem~\ref{si:thm-tomography} (with common $G,A,\alpha$), suppose a $T'$-copy quantum learner outputs a correct classical result with probability at least $5/6$ on each family member. Running cluster tomography with $\varepsilon=1/(12T')$ and $\beta=1/12$, then classically sampling the quantum learner's outcome distribution on $\hat\sigma^{\otimes T'}$, succeeds with probability at least $17/24>2/3$ using a number of single copies bounded by Eq.~\eqref{si:eq-copies} (polynomial in $n$ and $T'$ at fixed $\Delta,q,A,\alpha$).
\end{proposition}
\begin{proof}
The quantum learner defines one POVM $\{\Lambda_o\}$ on $T'$ copies with outcome law $P_\xi(o)=\tr(\Lambda_o\xi^{\otimes T'})$. Telescoping across copies gives
\begin{equation}
 \norm{\sigma^{\otimes T'}-\hat\sigma^{\otimes T'}}_1\le T'\norm{\sigma-\hat\sigma}_1\le T'\varepsilon .
 \label{si:eq-simulate}
\end{equation}
On the event $\norm{\hat\sigma-\sigma}_1\le\varepsilon$, $P_{\hat\sigma}$ lies within total-variation distance $T'\varepsilon/2=1/24$ of $P_\sigma$; adding the tomography failure probability $1/12$ leaves success probability at least $5/6-1/24-1/12=17/24$.
\end{proof}
Majority vote over nine independent runs boosts any $2/3$-accurate $T$-copy test to success probability at least $16832/19683>5/6$ with $T'=9T$, yielding $N_C\le\mathrm{poly}(n,N_Q)$ for promise tests alongside $\mathrm{poly}(n,1/\varepsilon,\log(1/\beta))$ single-copy learning and prediction whenever $\Delta,q,A,\alpha$ are fixed.

\section{A matching benchmark at logarithmic depth}
\label{si:logdepth}
A logarithmic increase in source depth suffices to recover a statistical separation on a line. We encode each logical qubit of a hidden-Pauli family into a known stabilizer block of logarithmic length. Decoding then exposes the logical signal to a two-copy rank test, with polynomial quantum and classical processing. The source has depth $O(\log n)$, matching the necessary order in Corollary~\ref{si:cor-depth}, within the access model of Sec.~\ref{si:model}.

\begin{theorem}[Logarithmic-depth benchmark]
\label{si:thm-logdepth}
Fix $0<p<1/30$. For each $m\ge1$ there is a family of one-dimensional nearest-neighbor sources on $n=mk$ qubits, with $k=\Theta(\log m)$ given by Eq.~\eqref{si:eq-block-length}. The family consists of a null source $\rho_0$ and sources $\rho_P$ indexed by $P\in\{X,Y,Z\}^{\otimes m}$, each of depth $d=O(\log n)$ with a constant number of environment qubits per site. The promise test of $\sigma_0$ against $\{\sigma_P\}$ has
\begin{equation}
 N_Q\le4m+24=O\Bigl(\frac n{\log n}\Bigr),\qquad
 N_C\ge\frac23\Bigl(\frac32\Bigr)^{m/2}=\exp\Bigl[\Omega\Bigl(\frac n{\log n}\Bigr)\Bigr],
 \label{si:eq-logdepth}
\end{equation}
where the bound on $N_C$ holds for adaptive single-copy learners with arbitrary POVMs on whole copies. The quantum test uses $\mathrm{poly}(n)$ gates, workspace and classical processing time, and the noisy states obey $\norm{\sigma_P-\sigma_0}_1>0.99$ for each $P$.
\end{theorem}

\subsection{The bare family}
\label{si:logdepth-bare}
On $m$ logical qubits we compare
\begin{equation}
 \xi_0=\frac I{2^m},\qquad \xi_P=\frac{I+P}{2^m},\qquad P\in\{X,Y,Z\}^{\otimes m},
 \label{si:eq-bare}
\end{equation}
with amplitude one and full support. Hidden-Pauli families of this kind underlie the separations between learners with and without quantum memory in Refs.~\cite{Huang2021Information,Chen2022Exponential}.
Without encoding, the state $\xi_P$ is prepared in constant depth. A chain of independent random bits produces a uniformly random string of even parity, and single-qubit Clifford gates map $Z$ to $P_i$ on each qubit. Local depolarizing noise multiplies the coefficient of $P$ in this bare state by $q^m$, and Theorem~\ref{si:thm-erase} extends the exponential decay to all bounded-depth, bounded-arity encodings.

Write $\mathrm{TV}(\pi_1,\pi_2)=\frac12\sum_o|\pi_1(o)-\pi_2(o)|$ for the total-variation distance between outcome distributions. For a learner that measures $T$ copies, let $\mathcal T_P$ and $\mathcal T_0$ be the distributions of its full transcript on $\xi_P$ and on $\xi_0$. The string $P$ is the same for all copies, and the uniform prior over $P$ below is a device of the proof.

\begin{lemma}[Single-copy bound for the bare family]
\label{si:lem-bare}
Let $P$ be uniform over the $3^m$ strings of Eq.~\eqref{si:eq-bare} and let $\gamma=(2/3)^{m/2}$. For any adaptive single-copy learner that measures $T$ copies,
\begin{equation}
 \mathbb E_P\,\mathrm{TV}(\mathcal T_P,\mathcal T_0)\le\frac{T\gamma}2 .
 \label{si:eq-hybrid}
\end{equation}
A promise test that succeeds with probability at least $2/3$ on $\xi_0$ and on each $\xi_P$ needs
\begin{equation}
 N_C\ge\frac23\Bigl(\frac32\Bigr)^{m/2}=\exp[\Omega(m)].
 \label{si:eq-nc-bare}
\end{equation}
\end{lemma}
\begin{proof}
\emph{One round.} Let $\{E_o\}$ be a POVM on one copy and $\Pr\nolimits_0(o)=\tr E_o/2^m$. Elements with $\tr E_o=0$ never fire. For the others, $\mu_o=E_o/\tr E_o$ is a density matrix and $\Pr\nolimits_P(o)=\Pr\nolimits_0(o)[1+\tr(\mu_oP)]$. By orthogonality of Pauli strings, $\sum_Q[\tr(\mu_oQ)]^2=2^m\tr\mu_o^2\le2^m$ over all $4^m$ strings $Q$. Restricting the sum to the $3^m$ strings of full support yields the Pauli Parseval bound $\mathbb E_P[(\tr(\mu_oP))^2]\le(2/3)^m$. With the Cauchy--Schwarz inequality, the one-round distance obeys
\begin{equation}
 \mathbb E_P\,\mathrm{TV}(\Pr\nolimits_P,\Pr\nolimits_0)=\frac12\sum_o\Pr\nolimits_0(o)\,\mathbb E_P|\tr(\mu_oP)|\le\frac\gamma2 .
\end{equation}

\emph{Null-prefix hybrid.} For $0\le t\le T$, the hybrid experiment $\mathcal H_t$ runs the same learner with $\xi_0$ in the first $t$ rounds and $\xi_P$ in the remaining $T-t$ rounds, so that $\mathcal H_0=\mathcal T_P$ and $\mathcal H_T=\mathcal T_0$. The experiments $\mathcal H_t$ and $\mathcal H_{t+1}$ share a null prefix of $t$ rounds, whose distribution does not depend on $P$ and includes the internal randomness of the learner. Given the prefix, round $t+1$ applies a fixed POVM, and the later rounds apply the same $P$-dependent processing in both experiments. Processing does not increase the total-variation distance. The distance between $\mathcal H_t$ and $\mathcal H_{t+1}$ is bounded by the prefix average of the one-round distance. For each fixed prefix, the one-round distance averaged over $P$ is at most $\gamma/2$. The triangle inequality over $0\le t<T$ proves Eq.~\eqref{si:eq-hybrid}.

\emph{Success.} A test that succeeds with probability at least $2/3$ on $\xi_0$ and on $\xi_P$ accepts the two transcripts with probabilities that differ by at least $1/3$, and $\mathrm{TV}(\mathcal T_P,\mathcal T_0)\ge1/3$ for each $P$. Equation~\eqref{si:eq-hybrid} requires $T\gamma/2\ge1/3$, which is Eq.~\eqref{si:eq-nc-bare}.
\end{proof}

We bound the total-variation distance directly because the Kullback--Leibler divergence between $\Pr\nolimits_0$ and $\Pr\nolimits_P$ can be infinite at amplitude one. The strategy in Lemma~\ref{si:lem-bare} may use arbitrary POVMs on whole copies, unlimited classical computation and adaptivity between rounds.

Bell sampling on pairs of copies was used by Montanaro to learn unknown stabilizer states~\cite{Montanaro2017Learning}. The same measurement primitive underlies the hidden-Pauli learning separations of Refs.~\cite{Huang2022Quantum,Chen2022Exponential}. Pure stabilizer states can also be learned with a linear number of adaptive single-copy measurements~\cite{Bittel2026Adaptivity}. Here we instead use Bell outcomes to distinguish the mixed states in Eq.~\eqref{si:eq-bare} from the maximally mixed null.
For $z=(z^x,z^z)\in\mathbb F_2^2$ let $W_z=X^{z^x}Z^{z^z}$ and $\ket{\Phi_z}=(I\otimes W_z)\ket{\Phi^+}$ with $\ket{\Phi^+}=(\ket{00}+\ket{11})/\sqrt2$. A qubitwise Bell measurement of two copies returns $z\in\mathbb F_2^{2m}$. We write $[P,z]\in\mathbb F_2$ for the symplectic product of the binary vector of $P$ with $z$, so that $W_z^\dagger PW_z=(-1)^{[P,z]}P$.

\begin{lemma}[Bell rank test]
\label{si:lem-rank}
The Bell record $z$ is uniform on $\xi_0\otimes\xi_0$, and on $\xi_P\otimes\xi_P$ it has the distribution
\begin{equation}
 \Pr\nolimits_P(z)=4^{-m}\bigl[1+(-1)^{y_P+[P,z]}\bigr],
 \label{si:eq-bell}
\end{equation}
where $y_P$ is the number of factors $Y$ in $P$. Let $\ell=2m+12$, take records $z_1,\dots,z_\ell$ from $\ell$ disjoint pairs of copies, and output ``alternative'' if and only if the vectors $z_i+z_1$, $2\le i\le\ell$, span a subspace of dimension below $2m$. This test is always correct on each $\xi_P$, and on $\xi_0$ it errs with probability at most
\begin{equation}
 (2^{2m}-1)\,2^{-(\ell-1)}<2^{-11}.
 \label{si:eq-rank}
\end{equation}
It uses $T_m=2\ell=4m+24$ copies, $O(m^2)$ Bell gates and $O(m^3)$ classical time.
\end{lemma}
\begin{proof}
Expanding $\xi_P\otimes\xi_P=4^{-m}(I\otimes I+P\otimes I+I\otimes P+P\otimes P)$, the two middle terms vanish in each Bell state, whose marginals are maximally mixed. For one qubit, $\bra{\Phi_z}P_i\otimes P_i\ket{\Phi_z}=(-1)^{[P_i,z]}\bra{\Phi^+}P_i\otimes P_i\ket{\Phi^+}$, and $\bra{\Phi^+}P_i\otimes P_i\ket{\Phi^+}=\tr(P_i^{\mathsf T}P_i)/2$ equals $-1$ for $Y$ and $+1$ for $X$ and $Z$. The product over $i$ yields Eq.~\eqref{si:eq-bell}, and $\xi_0\otimes\xi_0=4^{-m}I$ leads to the uniform distribution.

Under $\xi_P$ each record lies in the affine hyperplane $[P,z]=y_P$, where the binary vector of $P$ is nonzero. The differences $z_i+z_1$ lie in a linear hyperplane of dimension $2m-1$, and the test outputs ``alternative'' with certainty. Under $\xi_0$ the $\ell-1$ differences are independent and uniform given $z_1$. They span a proper subspace if and only if one of the $2^{2m}-1$ nonzero linear functionals vanishes on all of them, an event of probability $2^{-(\ell-1)}$ for each functional. A union bound over the functionals proves Eq.~\eqref{si:eq-rank}. The $\ell$ Bell measurements use $O(m)$ gates each, and Gaussian elimination on the $(\ell-1)\times2m$ matrix takes time $O(m^3)$.
\end{proof}

The rank test replaces enumeration of the $3^m$ candidates for $P$ by linear algebra, and all copies are measured during training. At $p=0$ the constant-depth bare source of Sec.~\ref{si:logdepth-bare} therefore already separates the learners, with $N_Q\le4m+24$ by Lemma~\ref{si:lem-rank} and $N_C\ge\frac23(3/2)^{m/2}$ by Lemma~\ref{si:lem-bare}. A chain embeds in two and three dimensions, so the same noiseless separation holds there. These are the noiseless separations marked at $p=0$ in Fig.~1(c) of the main text.

\begin{remark}[Noisy bare family and relative exponential separation]
Without encoding, noise makes both learners pay exponentially, yet an exponential \emph{relative} separation persists at every fixed $0<p<1$. Under $\mathcal D_p^{\otimes m}$ ($q=1-p$), each alternative becomes $\sigma_P=(I+aP)/2^m$ with $a=q^m$, and the hybrid bound of Lemma~\ref{si:lem-bare} scales to $N_C\ge\frac23a^{-1}(3/2)^{m/2}$ while the trace-norm gap forces $N_Q\ge\frac23a^{-1}$. More sharply, the exact second-moment overlap of $\sigma_P$ and $\sigma_{P'}$ against $\sigma_0=I/2^m$ is $1+a^2\mathbf 1_{P=P'}$; averaging over the uniform prior $P\in\{X,Y,Z\}^{\otimes m}$ across $T$ copies yields $\chi^2(\mathbb E_P\sigma_P^{\otimes T}\,\|\,\sigma_0^{\otimes T})=[(1+a^2)^T-1]/3^m$. Since binary discrimination with error at most $1/3$ on each hypothesis requires $\chi^2\ge1/2$, general joint measurements satisfy $(1+a^2)^T\ge1+\frac12\cdot3^m$ and hence $N_Q=\Omega(m/a^2)$. Conversely, for each $P$ let $\Pi_P$ project onto the spectral subspace where the empirical mean of $P$ across $T$ copies exceeds $a/2$, and let $\Pi_{\rm acc}$ project onto $\operatorname{span}\bigcup_P\operatorname{im}\Pi_P$: Hoeffding's inequality bounds the miss by $e^{-Ta^2/8}$ and rank subadditivity bounds the null error by $3^me^{-Ta^2/8}$, giving $N_Q=\Theta(m/a^2)$ for all $0<a\le1$ (whereas qubitwise Bell pairs achieve $N_Q=O(ma^{-4})$ since their signed parities $(-1)^{y_Q+[Q,z]}$ have mean $a^2$ at $Q=P$ and $0$ on $\xi_0$; for a related noisy two-copy bound on Pauli identification, see Ref.~\cite[Theorem~2.6]{Cotler2026Noisy}). Meanwhile, the clipped likelihood-ratio argument of Theorem~\ref{si:thm-single} with scaled second moment $a^2(2/3)^m$ yields $N_C\ge(3/2)^m/(5a^2)$, so $N_C/N_Q=\Omega((3/2)^m/m)$ grows exponentially at every fixed $0<p<1$ even as both absolute costs are exponential. At the same noise strength, taking $m=\lceil\ln n\rceil$ with $n-m$ idle outputs gives $N_Q=\mathrm{poly}(n)$ and only $N_C/N_Q=n^{\Omega(1)}$, consistent with Corollary~\ref{si:cor-oned} and Proposition~\ref{si:prop-simulate}, which rule out superpolynomial $N_C$ whenever $N_Q=\mathrm{poly}(n)$.
\end{remark}

\subsection{Stabilizer blocks of logarithmic length}
\label{si:logdepth-blocks}
We identify Pauli operators on $k$ qubits, modulo phases, with vectors of $\mathbb F_2^{2k}$. For a stabilizer group $\mathcal S$ of rank $k-1$, the Pauli operators that commute with all of $\mathcal S$ form its symplectic complement $\mathcal S^\perp$, a subspace of dimension $k+1$ that contains $\mathcal S$. A nonzero element of $\mathcal S^\perp$ is either a stabilizer or a nontrivial logical operator of the $[[k,1]]$ code. Write $\mathrm h_2$ for the binary entropy and $D_{\rm Ber}(a\Vert b)=a\ln(a/b)+(1-a)\ln[(1-a)/(1-b)]$ for the Bernoulli divergence. On each physical qubit, local depolarizing noise is the Pauli channel $\mathcal D_p(\varrho)=(1-\bar p)\varrho+\frac p4(X\varrho X+Y\varrho Y+Z\varrho Z)$, which applies a nontrivial Pauli error with probability $\bar p=3p/4$, independently across qubits.

\begin{lemma}[Logarithmic blocks]
\label{si:lem-blocks}
Let $k\ge80$ and let $\mathcal S$ be a uniformly random stabilizer group of rank $k-1$ on $k$ qubits. Then
\begin{equation}
 \Pr\bigl[\exists\,Q\in\mathcal S^\perp\setminus\{I\}:\operatorname{wt}Q\le\lfloor k/8\rfloor\bigr]
 \le2^{2-k}\sum_{j=1}^{\lfloor k/8\rfloor}\binom kj3^j\le4(k+1)\,2^{-k/4}<\frac12 .
 \label{si:eq-union}
\end{equation}
A code with no such $Q$ has distance above $\lfloor k/8\rfloor$, contains no nonidentity stabilizer of weight at most $\lfloor k/8\rfloor$, and corrects all Pauli errors of weight at most $t=\lfloor k/16\rfloor$, where $t\ge k/20$. For $0<p<1/30$ we have $\bar p<1/40$ and $\kappa_p=D_{\rm Ber}(1/20\Vert\bar p)>0$, and the decoding failure probability of one block obeys
\begin{equation}
 \delta_k\le\Pr[\mathrm{Bin}(k,\bar p)>t]\le\exp(-\kappa_pk).
 \label{si:eq-block-fail}
\end{equation}
The block length
\begin{equation}
 k=\max\Bigl\{80,\Bigl\lceil\frac{\ln(100\,mT_m)}{\kappa_p}\Bigr\rceil\Bigr\}
 \label{si:eq-block-length}
\end{equation}
ensures $mT_m\delta_k\le1/100$ and $k=\Theta(\log m)$.
\end{lemma}
\begin{proof}
\emph{Union bound.} The symplectic group acts transitively on nonzero vectors of $\mathbb F_2^{2k}$ and preserves the uniform distribution of $\mathcal S$. A fixed nonzero $Q$ lies in $\mathcal S^\perp$ with probability
\begin{equation}
 \frac{2^{k+1}-1}{4^k-1}<2^{2-k},
\end{equation}
the fraction of nonzero vectors that $\mathcal S^\perp$ contains. There are $\binom kj3^j$ Pauli operators of weight $j$, and a union bound over them proves the first inequality in Eq.~\eqref{si:eq-union}. The sum has at most $k+1$ terms. For $j\le k/8$, the estimates $\binom kj\le2^{k\mathrm h_2(1/8)}$ and $3^j\le3^{k/8}$ bound each term by $2^{k[\mathrm h_2(1/8)+(1/8)\log_23]}$. The strict inequality $\mathrm h_2(1/8)+\frac18\log_23<\frac34$ is equivalent to $3\cdot2^{18}<7^7$, that is, $786432<823543$, which yields the second inequality. For $k\ge80$ the right side is at most $324\cdot2^{-20}<1/2$.

\emph{Correction.} Two distinct errors of weight at most $t$ differ by a nonidentity Pauli operator of weight at most $2t\le\lfloor k/8\rfloor$. This operator lies outside $\mathcal S^\perp$ and anticommutes with some stabilizer, and the two errors have distinct syndromes. The code corrects all errors of weight at most $t$, and $\lfloor k/16\rfloor\ge k/20$ holds for $k\ge80$.

\emph{Failure.} An ideal decoder succeeds on each block that carries at most $t$ errors. Since $t+1>k/20>k\bar p$, Eq.~\eqref{si:eq-block-fail} follows from the Chernoff bound for $\mathrm{Bin}(k,\bar p)$ at the level $k/20$. With Eq.~\eqref{si:eq-block-length}, $\exp(-\kappa_pk)\le1/(100\,mT_m)$. At fixed $p$ and with $T_m=4m+24$, the block length is $\Theta(\log m)$.
\end{proof}

Encoding and ideal decoding act blockwise on any logical input, including inputs entangled with other blocks and with other copies.

\emph{Choosing the code.} We draw a uniformly random Clifford unitary $U_k$ on $k$ qubits and let $\mathcal S$ be generated by $U_kZ_iU_k^\dagger$, $1\le i\le k-1$. Enumerating the Pauli operators of weight at most $\lfloor k/8\rfloor$ checks the condition of Lemma~\ref{si:lem-blocks}, and we redraw on failure. Each draw succeeds with probability above $1/2$, and the expected number of draws is below two. Since $k=O(\log m)$, even an enumeration of all $4^k$ Pauli operators takes time polynomial in $m$, with a degree that depends on $p$. The code, its encoding Clifford $U_k$ and a syndrome table for errors of weight at most $t$ are fixed once for all copies and known to both learners.

\emph{Encoding circuit.} Bravyi and Maslov showed in Sec.~4 of Ref.~\cite{Bravyi2021Hadamard}, following Lemma~8, that any Clifford unitary on $k$ qubits of a line has a nearest-neighbor circuit of two-qubit depth $9k$.
The interleaved single-qubit layers keep the total depth $O(k)$, and the earlier depth $14k-4$ of Ref.~\cite{Maslov2018Shorter} leads to the same order.
The block encoding
\begin{equation}
 \mathcal E_k(\varrho)=U_k\bigl((\ket0\bra0)^{\otimes(k-1)}\otimes\varrho\bigr)U_k^\dagger
 \label{si:eq-block-enc}
\end{equation}
has nearest-neighbor depth $O(k)$. The logical input enters on the last qubit, which the stabilizers $U_kZ_iU_k^\dagger$ with $i\le k-1$ leave free. The decoder applies $U_k^\dagger$, reads the syndrome bits of the first $k-1$ qubits and corrects the anchor, the last qubit, with a table of at most $2^{k-1}$ entries.

\subsection{Layout and depth}
\label{si:logdepth-layout}
The $n=mk$ output qubits form $m$ consecutive blocks of length $k$ on a line. Each block holds a logical anchor at its last position, and its first $k-1$ qubits start in $\ket0$. Between blocks $i$ and $i+1$, for $1\le i\le m-1$, sits an independent uniformly random environment bit $u_i$, and we set $u_0=u_m=0$. A constant number of environment wires per site carry copies of $u_i$ to the anchors of blocks $i$ and $i+1$, over a distance $O(k)$. Anchor $i$ records $x_i=u_{i-1}\oplus u_i$.

The string $x$ is uniform over strings of even parity, which places $(I+Z^{\otimes m})/2^m$ on the anchors. Single-qubit Clifford gates that map $Z$ to $P_i$ turn this state into $\xi_P$, and the $m$ blocks apply $U_k$ in parallel. All environment qubits are discarded, local depolarizing noise acts on the $n$ output qubits, and the source outputs
\begin{equation}
 \rho_P=\mathcal E_k^{\otimes m}(\xi_P),\qquad \sigma_P=\mathcal D_p^{\otimes n}(\rho_P).
 \label{si:eq-logdepth-source}
\end{equation}
Propagation along the wires takes depth $O(k)$, the parity and rotation steps take constant depth, and the encoding takes depth $O(k)$. Since $k=\Theta(\log m)$ and $n=mk$, the total depth is
\begin{equation}
 d=O(k)=O(\log n).
 \label{si:eq-depth-log}
\end{equation}
The source uses a constant number of environment qubits per site, product environments, no shared randomness, no postselection and no nonlocal feedforward. The null source $\rho_0=\mathcal E_k^{\otimes m}(\xi_0)$ draws an independent uniform bit at each anchor and encodes it in the same way. Sources for different $P$ differ in the single-qubit rotations of the bare input, and the encoding channel $\mathcal E_k^{\otimes m}$ does not depend on $P$. Appending qubits in $\ket0$ reaches the remaining values of $n$ and changes neither bound.

\subsection{The noisy test}
\label{si:logdepth-noisy}
The quantum learner decodes each block of each copy and runs the test of Lemma~\ref{si:lem-rank} on the decoded anchors. Whether a block decodes correctly depends on its Pauli error alone. If all $mT_m$ blocks decode correctly, the learner holds exactly $\xi_P^{\otimes T_m}$ or $\xi_0^{\otimes T_m}$, and Eqs.~\eqref{si:eq-block-fail} and~\eqref{si:eq-block-length} bound the probability of any failure by $mT_m\delta_k\le1/100$. The test errs with probability at most $1/100$ on each $\sigma_P$ and at most $1/100+2^{-11}$ on $\sigma_0$, both below $1/3$, and
\begin{equation}
 N_Q\le T_m=4m+24=O(m)=O\Bigl(\frac n{\log n}\Bigr).
\end{equation}
Decoding takes depth $O(k)$ and a table lookup polynomial in $m$, and the rank test adds $O(m^2)$ Bell gates and $O(m^3)$ classical time. The total gate count, workspace and classical processing are $\mathrm{poly}(n)$. Pairs of copies are held coherently during training, and any routing on a one-dimensional processor costs polynomial depth that belongs to the learner, not to the source.

For the single-copy learner, let $\Lambda=\mathcal D_p^{\otimes n}\circ\mathcal E_k^{\otimes m}$, a fixed channel independent of $P$. A POVM $\{E_o\}$ on one noisy copy has outcome probabilities $\tr[E_o\Lambda(\xi)]=\tr[\Lambda^\dagger(E_o)\xi]$, and $\{\Lambda^\dagger(E_o)\}$ is a POVM on the bare input, as in Sec.~\ref{si:model}. Pulling back each node of the adaptive measurement tree turns a single-copy learner for $\{\sigma_P\}$ into one for $\{\xi_P\}$ with the same number of copies and the same transcript distribution. Lemma~\ref{si:lem-bare} applies to the pulled-back learner and proves
\begin{equation}
 N_C\ge\frac23\Bigl(\frac32\Bigr)^{m/2}=\exp[\Omega(m)]=\exp\Bigl[\Omega\Bigl(\frac n{\log n}\Bigr)\Bigr].
 \label{si:eq-nc-log}
\end{equation}

The task is a promise test on the noisy states themselves. Decoding is a fixed channel, and it returns $\xi_P$ or $\xi_0$ whenever all $m$ blocks of the copy decode correctly, an event of probability $\pi_{\rm dec}\ge1-m\delta_k$ that does not depend on the input. The decoded difference is $\pi_{\rm dec}(\xi_P-\xi_0)+(1-\pi_{\rm dec})\Lambda'(\xi_P-\xi_0)$ for some channel $\Lambda'$. Its trace norm is at least $2\pi_{\rm dec}-1$ since $\norm{\xi_P-\xi_0}_1=1$, and by contractivity of the trace norm
\begin{equation}
 \norm{\sigma_P-\sigma_0}_1\ge1-2m\delta_k\ge1-\frac1{50\,T_m}>0.99 .
 \label{si:eq-logdepth-gap}
\end{equation}
The decoder exposes the logical hidden-Pauli signal to the rank test without requiring the estimation of an exponentially small physical Pauli coefficient.

\begin{proof}[Proof of Theorem~\ref{si:thm-logdepth}]
The source of Eq.~\eqref{si:eq-logdepth-source} has the depth of Eq.~\eqref{si:eq-depth-log}. The decoded rank test bounds $N_Q$ with polynomial processing, Eq.~\eqref{si:eq-nc-log} bounds $N_C$, and Eq.~\eqref{si:eq-logdepth-gap} is the trace-norm gap. Lemma~\ref{si:lem-blocks} provides $k=\Theta(\log m)$, and $m=\Theta(n/\log n)$ follows.
\end{proof}

\begin{corollary}[Minimal depth in one dimension]
\label{si:cor-logdepth-match}
Fix $0<p<1/30$. If a task of Sec.~\ref{si:model-learners} (under its inverse-polynomial accuracy convention for learning and prediction) on a family of one-dimensional sources of fixed gate range $r$ and bounded site multiplicity has $N_Q=\mathrm{poly}(n)$ and $N_C=\exp[\Omega(n^c)]$ for a fixed $c>0$, the sources need depth $d=\Omega(\log n)$. Theorem~\ref{si:thm-logdepth} reaches such a separation, for each $c<1$, at depth $O(\log n)$ with polynomial quantum and classical processing. The minimal depth for an exponential statistical separation in one dimension is therefore $\Theta(\log n)$ in this noise window.
\end{corollary}
\begin{proof}
By Corollary~\ref{si:cor-depth}, which holds for each fixed $0<p<1$, single-copy learners learn the output of every one-dimensional source of depth $d$ in trace norm $1/\mathrm{poly}(n)$ from $N_C$ copies with $\log N_C=O_p(p^{-R}\log n)$ where $R=O(rd+1)$, and Proposition~\ref{si:prop-simulate} turns any test with $N_Q=\mathrm{poly}(n)$ into a single-copy test with such $N_C$. A separation $N_C=\exp[\Omega(n^c)]$ therefore forces $p^{-R}\log n=\Omega(n^{c})$, that is, $d=\Omega(\log n)$. The source of Theorem~\ref{si:thm-logdepth} has $d=O(\log n)$, $N_Q=O(n/\log n)$ and $N_C=\exp[\Omega(n/\log n)]$.
\end{proof}

Below logarithmic depth, the same construction still realizes the quasi-polynomial separations that Corollary~\ref{si:cor-depth} leaves open.

\begin{corollary}[Quasi-polynomial separation at doubly logarithmic depth]
\label{si:cor-quasipoly}
Fix $a>1$ and $0<p<1/30$, and let $m=\lceil(\ln n)^a\rceil$. For all sufficiently large $n$, the sources of Theorem~\ref{si:thm-logdepth} on $m$ logical qubits, padded to $n$ outputs with label-independent qubits, have depth $O(\log\log n)$, and their promise test obeys
\begin{equation}
 N_Q\le4m+24=O\bigl((\log n)^a\bigr),\qquad N_C\ge\frac23\Bigl(\frac32\Bigr)^{m/2}=\exp\bigl[\Omega\bigl((\log n)^a\bigr)\bigr].
 \label{si:eq-quasipoly}
\end{equation}
\end{corollary}
\begin{proof}
Theorem~\ref{si:thm-logdepth} uses blocks of length $k=\Theta(\log m)=\Theta(\log\log n)$, so for large $n$ the $mk$ encoded qubits fit within $n$ sites of the line. The remaining $n-mk$ outputs start in $\ket0$ and carry no label, and the source depth is $O(k)=O(\log\log n)$. Every learner can prepare the depolarized padding qubits itself or discard them, so the padding changes neither bound, and Eq.~\eqref{si:eq-logdepth} gives Eq.~\eqref{si:eq-quasipoly}. Conversely, when $N_Q=\mathrm{poly}(n)$, Corollary~\ref{si:cor-depth} and Proposition~\ref{si:prop-simulate} give $\log N_C=O_p(p^{-R}\log n)$ with $R=O(rd+1)$, so depth $d=O(\log\log n)$ permits at most a quasi-polynomial separation.
\end{proof}

\section{Shallow encodings erase bare hidden Pauli strings}
\label{si:erase}
For fixed gate arity, encoding depth and output depolarization rate $0<p<1$, the trace-norm gap for a bare hidden Pauli string of weight $w$ is at most $e^{-cw}$ for some constant $c>0$. Erasing the entire forward light cone of any supported input annihilates the hidden-Pauli signal, and bounded depth leaves many such cones disjoint. The proof allows non-Clifford encodings, output records and discarded environments. Its basic bound needs bounded gate arity but no geometric locality.
Reference~\cite{Cotler2026Noisy} showed that fixed interface depolarization drives standard two-copy purity-testing and hidden-Pauli protocols to exponential sample cost, spoiling their low-copy efficiency, and exhibited a constant-copy purity-testing separation protected by a holographic code under low-rate independent boundary erasures. For hidden Pauli strings of weight $w\ge n^\alpha$ with fixed $\alpha>0$, Corollary~\ref{si:cor-erase-depth} gives a depth lower bound for encodings that permit polynomial-copy testing under fixed depolarization on the $n$ outputs.

On $m$ input qubits we compare
\begin{equation}
 \xi_0=\frac I{2^m},\qquad \xi_{P,a}=2^{-m}(I+aP),
 \label{si:eq-erase-input}
\end{equation}
where $P$ is a nonidentity Hermitian Pauli string of weight $w$ and $0<|a|\le1$. Section~\ref{si:logdepth} uses $a=1$ and $w=m$. The inputs join ancillas in a product state $\omega$, with any number of ancillas and with local dimensions and resources counted as in Sec.~\ref{si:model}. An encoding is a channel
\begin{equation}
 \Phi(\varrho)=\tr_{\rm env}\bigl[U(\varrho\otimes\omega)U^\dagger\bigr],
 \label{si:eq-erase-channel}
\end{equation}
where $U$ is a circuit of depth $h$ whose unitary gates act on at most $g$ qubits each. The gates need not be Clifford, and the outputs may include measurement records held in qubits. A general local channel compiles to this form through local Stinespring dilations, whose depth and arity count toward $h$ and $g$. Local depolarizing noise acts on all $n$ outputs, records included, with no noiseless flags, and
\begin{equation}
 \sigma_0=\mathcal D_p^{\otimes n}\Phi(\xi_0),\qquad \sigma_{P,a}=\mathcal D_p^{\otimes n}\Phi(\xi_{P,a}).
\end{equation}

The forward light cone $F_j$ of input $j$ is the set of outputs that a path of gates in $U$ joins to $j$. Discarded environments lie outside every $F_j$ and need no noise. The overlap graph on $\operatorname{supp}P$ joins $j$ and $j'$ when $F_j\cap F_{j'}\neq\emptyset$. We write $v(h)$ for a bound on $|F_j|$, $j\in\operatorname{supp}P$, and $\chi(h)$ for the number of colors of a proper coloring of the overlap graph. Any circuit admits the choices $v(h)=g^h$ and $\chi(h)=g^{2h}$ (Corollary~\ref{si:cor-erase-depth}).

\begin{theorem}[Light-cone erasure]
\label{si:thm-erase}
Let $J\subseteq\operatorname{supp}P$ be a set of inputs with pairwise disjoint forward light cones. Then
\begin{equation}
 \norm{\sigma_{P,a}-\sigma_0}_1\le|a|\prod_{j\in J}\bigl(1-p^{|F_j|}\bigr).
 \label{si:eq-erase-product}
\end{equation}
If $|F_j|\le v(h)$ for all $j\in\operatorname{supp}P$ and the overlap graph has a proper coloring with $\chi(h)$ colors, then
\begin{equation}
 \norm{\sigma_{P,a}-\sigma_0}_1\le|a|\exp\Bigl[-\frac{w\,p^{v(h)}}{\chi(h)}\Bigr].
 \label{si:eq-erase}
\end{equation}
At fixed $g$, $h$ and $p$, the signal of the bare hidden Pauli relative to its encoded background is $\exp[-\Omega(w)]$.
\end{theorem}
\begin{proof}
\emph{Causality.} Let $\Delta=\xi_{P,a}-\xi_0=aP/2^m$. Then $\norm\Delta_1=|a|$ and $\tr_j\Delta=0$ for each $j\in\operatorname{supp}P$. Let $O$ be an observable on the outputs outside $F_j$. No path of gates joins $j$ to the support of $O$, and the Heisenberg-picture operator $\Phi^\dagger(O)$ acts as the identity on input $j$, say $\Phi^\dagger(O)=I_j\otimes O'$. With $O$ extended by the identity on $F_j$, we find $\tr[O\,\tr_{F_j}\Phi(\Delta)]=\tr[\Phi^\dagger(O)\Delta]=\tr[O'\tr_j\Delta]=0$ for all such $O$, which proves
\begin{equation}
 \tr_{F_j}\Phi(\Delta)=0 .
 \label{si:eq-cone-trace}
\end{equation}
The argument tests expectation values and holds for any channel of the form of Eq.~\eqref{si:eq-erase-channel}, Clifford or not.

\emph{Random replacement.} With $q=1-p$, local depolarizing noise is the exact convex combination
\begin{equation}
 \mathcal D_p^{\otimes n}=\sum_{S}q^{|S|}p^{n-|S|}\mathcal R_{S^c},\qquad
 \mathcal R_{S^c}(\varrho)=\tr_{S^c}(\varrho)\otimes\Bigl(\frac I2\Bigr)^{\otimes S^c},
\end{equation}
of Sec.~\ref{si:oned-replace}, in which each output belongs to the retained set $S$ independently with probability $q$. A term with $F_j\subseteq S^c$ annihilates $\Phi(\Delta)$ by Eq.~\eqref{si:eq-cone-trace}. For $j\in J$ the events $F_j\subseteq S^c$ depend on disjoint sets of independent outputs. They are independent, and each has probability $p^{|F_j|}$. The terms in which none of them occurs carry total weight $\prod_{j\in J}(1-p^{|F_j|})$, and each applies a channel to $\Delta$, with trace norm at most $|a|$. This proves Eq.~\eqref{si:eq-erase-product}. An empty cone makes the right side vanish, and the input carries no signal at all.

\emph{Coloring.} Each color class of the overlap graph is a set of inputs with pairwise disjoint cones, and the largest class contains at least $w/\chi(h)$ inputs. Equation~\eqref{si:eq-erase-product} for this class, with $|F_j|\le v(h)$ and $1-x\le e^{-x}$, implies Eq.~\eqref{si:eq-erase}.
\end{proof}

The proof uses two properties of the input difference, its trace norm and its vanishing partial traces. Let $\Delta$ be any Hermitian operator on the inputs with $\tr_j\Delta=0$ for each $j$ in a set $W$, and let $v(h)$ and $\chi(h)$ refer to the cones and the overlap graph of $W$. The same steps prove
\begin{equation}
 \norm{\mathcal D_p^{\otimes n}\Phi(\Delta)}_1\le\norm\Delta_1\exp\Bigl[-\frac{|W|\,p^{v(h)}}{\chi(h)}\Bigr].
 \label{si:eq-erase-general}
\end{equation}

\begin{corollary}[Copies for joint measurements]
\label{si:cor-erase-copies}
A promise test of $\sigma_0$ against $\sigma_{P,a}$ that measures $T$ copies jointly and succeeds with probability at least $2/3$ on both needs
\begin{equation}
 T\ge\frac2{3|a|}\exp\Bigl[\frac{w\,p^{v(h)}}{\chi(h)}\Bigr].
 \label{si:eq-erase-copies}
\end{equation}
\end{corollary}
\begin{proof}
The telescoping bound $\norm{\sigma_{P,a}^{\otimes T}-\sigma_0^{\otimes T}}_1\le T\norm{\sigma_{P,a}-\sigma_0}_1$ and Eq.~\eqref{si:eq-erase} bound the trace-norm distance between the two $T$-copy states by $T|a|\exp[-wp^{v(h)}/\chi(h)]$. With the trace norm of Sec.~\ref{si:model}, the Helstrom bound requires $\norm{\sigma_{P,a}^{\otimes T}-\sigma_0^{\otimes T}}_1\ge2/3$ for success probability $2/3$ on both states.
\end{proof}

Because the bound controls the $T$-copy states themselves, measurement contractivity extends it to every joint measurement, including quantum learners with ideal processors. For fixed $g$, $h$ and $p$ and a weight $w\ge n^\alpha$ with $\alpha>0$, it implies $N_Q=\exp[\Omega(n^\alpha)]$, which excludes $N_Q=\mathrm{poly}(n)$. When the encoding $\Phi_P$ depends on $P$, Eq.~\eqref{si:eq-erase} holds for each $P$ relative to its own background $\mathcal D_p^{\otimes n}\Phi_P(\xi_0)$. Corollary~\ref{si:cor-erase-copies} applies to the promise test whenever all these backgrounds equal a common null $\sigma_0$.

\begin{corollary}[Depth of geometric encodings]
\label{si:cor-erase-depth}
Fix $0<p<1$ and $\alpha>0$, and suppose $w\ge n^\alpha$ and a promise test succeeds with $T=\mathrm{poly}(n)$ copies. If $U$ consists of nearest-neighbor gates on a $D$-dimensional lattice with constant densities of inputs, outputs and environments, then
\begin{equation}
 v(h)\le c_v(h+1)^D,\qquad \chi(h)\le c_\chi(h+1)^D,
 \label{si:eq-cone-geom}
\end{equation}
with constants $c_v$ and $c_\chi$ that depend on $D$, the densities and the gate range, and the encoding depth obeys
\begin{equation}
 h=\Omega\bigl((\log n)^{1/D}\bigr).
 \label{si:eq-erase-depth}
\end{equation}
On a line such an encoding needs depth $\Omega(\log n)$. For gates of arity $g\ge2$ with arbitrary connectivity, $v(h)\le g^h$, $\chi(h)\le g^{2h}$ and $h\ln g=\Omega(\log\log n)$, so for fixed $g\ge2$ the encoding depth obeys $h=\Omega(\log\log n)$.
\end{corollary}
\begin{proof}
\emph{Cones.} A depth-$h$ nearest-neighbor circuit moves information a distance $O(h+1)$, and $F_j$ lies in a ball of that radius around input $j$, which holds at most $c_v(h+1)^D$ outputs. Two inputs with intersecting cones lie within distance $O(h+1)$ of each other. Each input has fewer than $c_\chi(h+1)^D$ neighbors in the overlap graph, and a greedy coloring uses at most $c_\chi(h+1)^D$ colors.

\emph{Depth.} With $T=\mathrm{poly}(n)$ and $|a|\le1$, Eq.~\eqref{si:eq-erase-copies} requires $wp^{v(h)}/\chi(h)=O(\log n)$. With $w\ge n^\alpha$, the logarithm of this condition reads $v(h)\ln(1/p)+\ln\chi(h)\ge\alpha\ln n-O(\log\log n)$. Equation~\eqref{si:eq-cone-geom} forces $(h+1)^D=\Omega(\log n)$, which is Eq.~\eqref{si:eq-erase-depth}.

\emph{Arbitrary connectivity.} A cone grows by a factor of at most $g$ per layer, and $v(h)\le g^h$. Each output has a backward cone of at most $g^h$ inputs, the cone of an input meets the cones of at most $g^{2h}$ inputs, and greedy coloring achieves $\chi(h)\le g^{2h}$. The same logarithm gives $g^h\ln(1/p)+2h\ln g\ge\alpha\ln n-O(\log\log n)$, forcing $g^h=\Omega(\log n)$, hence $h\ln g=\Omega(\log\log n)$ and $h=\Omega(\log\log n)$ when $g$ is fixed.
\end{proof}

Equation~\eqref{si:eq-erase-depth} is a necessary condition, with constants that depend on $p$, the densities and the gate range. In one dimension the blocks of Sec.~\ref{si:logdepth} meet it in order, since they encode a hidden Pauli of weight $m=\Theta(n/\log n)$ in depth $O(\log n)$.

\begin{remark}[Unknown axes act last]
\label{si:rem-erase-last}
Theorem~\ref{si:thm-erase} constrains sources that prepare a bare hidden Pauli and then apply a shallow encoding independent of $P$. Its proof needs an input difference whose partial trace over every site of the hidden string vanishes, Eq.~\eqref{si:eq-cone-trace}. The planar and three-dimensional constructions instead prepare a known code $\mathsf C\subset\mathbb F_2^m$ and the records of a fault-tolerant compiler, then apply the unknown signed axes by single-qubit rotations on bare endpoints. Conditioned on the records, the alternative-minus-null difference contains all nonzero words of $H=\mathsf C^\perp$. Tracing out a set $E$ of $s$ endpoints retains the words in $\{h\in H:h|_E=0\}$, a subspace of dimension at least $\dim H-s$, since restriction to $E$ has rank at most $s$. Thus tracing out a sufficiently small fraction of endpoints, at fixed records, leaves an extensive space of constraints for $\dim H\ge m/16$. The single-string erasure argument does not apply. This dimension count alone makes no claim about the remaining trace norm.
\end{remark}

\section{Single-copy and two-copy bounds for record-coded families}
\label{si:family}
A known linear code supplies many parity constraints, and unknown signed axes hide them from single-copy measurements. We quantify the difficulty by the code's weighted dual enumerator. In contrast, a Bell measurement across two copies simultaneously reads all three two-copy Pauli parities without knowing the local axes while canceling the unknown signs. For the codes used here, $64$ copies ($32$ pairs) suffice because the decoded records keep the frame-corrected true-axis parity strings close to the code, while the code's large dual dimension makes a false match under the null exponentially unlikely. This section separates that statistical argument from the geometric constructions that establish the required source condition.

\subsection{The family and the source condition}
\label{si:family-def}
Let $\mathsf C\subset\mathbb F_2^m$ be a known binary linear code with dual $H=\mathsf C^\perp$ and dual dimension $r_H=\dim H$. For $x\in\mathbb F_2^m$ we write $\operatorname{wt}(x)$ for the Hamming weight and $\operatorname{dist}(x,\mathsf C)=\min_{c\in\mathsf C}\operatorname{wt}(x+c)$ for the distance to the code. The weighted dual enumerator is
\begin{equation}
 \nu(H)=\sum_{0\ne h\in H}\Bigl(\frac23\Bigr)^{\operatorname{wt}(h)} .
 \label{si:eq-nu}
\end{equation}
The unknown parameter $\theta=(\alpha,s)$ consists of axes $\alpha\in\{X,Y,Z\}^m$ and signs $s\in\mathbb F_2^m$. It assigns to endpoint $i$ the signed axis $P_i=(-1)^{s_i}\alpha_i$, and the parameter set is $\{\pm X,\pm Y,\pm Z\}^m$. For $x\in\mathbb F_2^m$ the product state $\ket x_\theta$ obeys $P_i\ket x_\theta=(-1)^{x_i}\ket x_\theta$ for each $i$, and for $h\in\mathbb F_2^m$ we write $P_h=\bigotimes_{i:h_i=1}P_i$.

A record-coded family consists of the alternatives and the null state
\begin{align}
 \rho_\theta&=\sum_f\pi(f)\,\ket f\bra f\otimes\rho_{\theta|f},\qquad
 \rho_{\theta|f}=\frac1{|\mathsf C|}\sum_{c\in\mathsf C}\ket{c+b(f)}_\theta\bra{c+b(f)}_\theta,
 \label{si:eq-family}\\
 \rho_0&=\sum_f\pi(f)\,\ket f\bra f\otimes\frac{I}{2^m} .
 \label{si:eq-family-null}
\end{align}
The record strings $f$ label $Z$-basis states of output qubits, counted together with the $m$ endpoints. The record distribution $\pi$ and the frame shift $b(f)\in\mathbb F_2^m$ are known and do not depend on $\theta$. The distribution $\pi$ need not be uniform, and $b$ may take any value on records of probability zero. Equation~\eqref{si:eq-family} holds for every noiseless record of positive probability, with no record postselected. Local depolarizing noise acts on all record qubits and on all endpoints, and the learners receive copies of $\sigma_\theta=\mathcal D_p^{\otimes n}(\rho_\theta)$ or $\sigma_0=\mathcal D_p^{\otimes n}(\rho_0)$, where $n$ counts the records as well as the $m$ endpoints. The promise test of Sec.~\ref{si:model} must decide correctly on $\sigma_0$ and on each $\sigma_\theta$ with probability at least $2/3$.

The product projector of $\ket{c+b(f)}_\theta$ equals $\bigotimes_i[I+(-1)^{c_i+b_i(f)}P_i]/2$. Its average over the code, with $|\mathsf C|^{-1}\sum_{c\in\mathsf C}(-1)^{h\cdot c}$ equal to one for $h\in H$ and to zero otherwise, is the Pauli expansion
\begin{equation}
 \rho_{\theta|f}=2^{-m}\sum_{h\in H}(-1)^{h\cdot b(f)}P_h .
 \label{si:eq-expansion}
\end{equation}
The alternatives differ from the null state by the correlators of $P_h$ with $0\ne h\in H$, which involve at least $d(H)$ endpoints, where $d(H)$ is the minimum distance of $H$.

The two-copy Bell test needs records that locate the endpoints near the code after noise. We say that the family satisfies the source condition when there are fixed $D$, $d$, $p_0>0$ and $n=\mathrm{poly}(m)$ with two properties. First, $\rho_\theta$ in Eq.~\eqref{si:eq-family} is the output of a depth-$d$ nearest-neighbor source on a $D$-dimensional lattice in the class of Sec.~\ref{si:model}. Second, for every fixed $0<p<p_0$ a classical function $\hat b$ of the noisy records $\tilde f$ alone satisfies
\begin{equation}
 \Pr\bigl[\operatorname{dist}\bigl(x+\hat b(\tilde f),\mathsf C\bigr)>t_m\bigr]\le\varepsilon_m,\qquad
 t_m=\lfloor\tau m/2\rfloor,\quad \tau=\frac1{1024},\quad \varepsilon_m\le\frac1{1536}
 \label{si:eq-source-condition}
\end{equation}
for sufficiently large $m$, where $\tilde f$ and $x$ are the outcomes of reading one copy of $\sigma_\theta$, the records in the $Z$ basis and the endpoints in the basis $\{\ket x_\theta\}$. This basis serves the analysis alone. A learner neither knows $\theta$ nor measures in that basis, and it evaluates $\hat b$ after receiving a copy, which leaves the source free of feedback based on the records. Sections~\ref{si:sec-crossbar} and~\ref{si:planar-extension} establish Eq.~\eqref{si:eq-source-condition} for planar sources built on the sparse code of Sec.~\ref{si:code}, with $\varepsilon_m\le1/1536$ and $\varepsilon_m\to0$ (Theorem~\ref{si:cb-thm-main} and Proposition~\ref{si:planar-vanishing}). For a three-dimensional source, Proposition~\ref{si:prop-source} establishes an exponentially vanishing tail $\varepsilon_m=e^{-\Omega(m)}$ under layer-wise local-stochastic faults, while Proposition~\ref{si:prop-3d-markov} establishes the constant budget $\varepsilon_m<1/1536$ for all $m\ge2048$ divisible by $16$ at a smaller constant threshold from marginal fault rates alone. In all cases the same source with every endpoint replaced by $I/2$ prepares $\rho_0$ (Secs.~\ref{si:sec-crossbar}, \ref{si:bus-source} and~\ref{si:planar-source}).

\subsection{Single-copy lower bound}
\label{si:family-single}
\begin{theorem}[Single-copy bound]
\label{si:thm-single}
Let $\mathsf C\subset\mathbb F_2^m$ be any known linear code with $H=\mathsf C^\perp\ne\{0\}$, $\pi$ any known record distribution and $b$ any known frame shift, and let $0\le p<1$, where $p=0$ is the ideal family. The promise test between $\sigma_0$ and the alternatives $\sigma_\theta$, $\theta\in\{\pm X,\pm Y,\pm Z\}^m$, has single-copy sample complexity
\begin{equation}
 N_C\ge\max\Bigl\{\frac{2/3}{\sqrt{\nu(H)}},\,\frac{1}{5\,\nu(H)}\Bigr\},\qquad \nu(H)\le\bigl(2^{r_H}-1\bigr)\Bigl(\frac23\Bigr)^{d(H)} .
 \label{si:eq-nc-family}
\end{equation}
The bound holds for arbitrary POVMs on a whole copy, records and endpoints together, chosen adaptively from all earlier outcomes.
\end{theorem}
\begin{proof}
\emph{Noise.} The channel $\mathcal D_p^{\otimes n}$ is fixed and independent of $\theta$. A POVM $\{\Lambda_o\}$ on $\sigma_\theta$ has the outcome law of the POVM $\{(\mathcal D_p^{\otimes n})^\dagger(\Lambda_o)\}$ on $\rho_\theta$, with the same pullback for the null (Sec.~\ref{si:model}). It suffices to treat the ideal states, for arbitrary POVMs.

\emph{One round.} Fix a POVM $\{\Lambda_o\}$ on one copy. Let $\Lambda_{o,f}=(\bra f\otimes I)\Lambda_o(\ket f\otimes I)$ be its block on record $f$, $\mu_o(f)=\tr\Lambda_{o,f}$, and $\varrho_{o,f}=\Lambda_{o,f}/\mu_o(f)$ when $\mu_o(f)>0$. Blocks of zero trace vanish and contribute nothing. The records are $Z$-diagonal, which makes the null law $\Pr\nolimits_0(o)=2^{-m}\sum_f\pi(f)\mu_o(f)$. Equation~\eqref{si:eq-expansion} turns the alternative law into $\Pr\nolimits_\theta(o)=\Pr\nolimits_0(o)[1+\gamma_\theta(o)]$ with
\begin{equation}
 \gamma_\theta(o)=\sum_f\pi_o(f)\sum_{0\ne h\in H}(-1)^{h\cdot b(f)}\tr\bigl(\varrho_{o,f}P_h\bigr),\qquad
 \pi_o(f)=\frac{\pi(f)\mu_o(f)}{\sum_g\pi(g)\mu_o(g)} .
 \label{si:eq-ratio}
\end{equation}
Outcomes with $\Pr\nolimits_0(o)=0$ have $\mu_o(f)=0$ on the support of $\pi$ and $\Pr\nolimits_\theta(o)=0$, and we drop them.

\emph{Second moment.} We average uniformly over $\theta$. With $\alpha_h=\bigotimes_{i:h_i=1}\alpha_i$ we have $P_h=(-1)^{h\cdot s}\alpha_h$, and the deviation splits into signs and axis-dependent coefficients,
\begin{equation}
 \gamma_\theta(o)=\sum_{0\ne h\in H}(-1)^{h\cdot s}c_h(\alpha),\qquad
 c_h(\alpha)=\sum_f\pi_o(f)(-1)^{h\cdot b(f)}\tr\bigl(\varrho_{o,f}\alpha_h\bigr) .
 \label{si:eq-sign-split}
\end{equation}
Independent uniform signs obey $\mathbb E_s(-1)^{(h+h')\cdot s}=0$ for $h\ne h'$. All cross terms vanish, leaving $\mathbb E_s\gamma_\theta(o)^2=\sum_{0\ne h\in H}c_h(\alpha)^2$. Jensen's inequality for the distribution $\pi_o$ bounds $c_h(\alpha)^2\le\sum_f\pi_o(f)\tr(\varrho_{o,f}\alpha_h)^2$. For fixed $f$, let $\varrho_h$ be the reduced state of $\varrho_{o,f}$ on the $k=\operatorname{wt}(h)$ endpoints of $\operatorname{supp}h$. Uniform axes make $\alpha_h$ uniform over $\{X,Y,Z\}^{\otimes k}$. Pauli Parseval gives $\sum_{a\in\{I,X,Y,Z\}^{\otimes k}}\tr(\varrho_ha)^2=2^k\tr\varrho_h^2\le2^k$. Since the sign drops out of $\tr(\varrho_{o,f}P_h)^2=\tr(\varrho_h\alpha_h)^2$, we obtain
\begin{equation}
 \mathbb E_\theta\bigl[\tr\bigl(\varrho_{o,f}P_h\bigr)^2\bigr]
 =3^{-k}\sum_{a\in\{X,Y,Z\}^{\otimes k}}\tr\bigl(\varrho_ha\bigr)^2\le\Bigl(\frac23\Bigr)^{\operatorname{wt}(h)} .
 \label{si:eq-parseval}
\end{equation}
Summing over $f$ and $h$ we obtain, for every outcome $o$,
\begin{equation}
 \mathbb E_\theta\,\gamma_\theta(o)^2\le\nu(H)\le\bigl(2^{r_H}-1\bigr)\Bigl(\frac23\Bigr)^{d(H)} .
 \label{si:eq-second-moment}
\end{equation}

\emph{Hybrid total-variation bound.} With $\mathrm{TV}(p,p')=\frac12\sum_o|p(o)-p'(o)|$ and Cauchy--Schwarz $\mathbb E_\theta|\gamma_\theta(o)|\le[\mathbb E_\theta\gamma_\theta(o)^2]^{1/2}$,
\begin{equation}
 \mathbb E_\theta\,\mathrm{TV}(\Pr\nolimits_\theta,\Pr\nolimits_0)=\frac12\sum_o\Pr\nolimits_0(o)\,\mathbb E_\theta|\gamma_\theta(o)|\le\frac{\sqrt{\nu(H)}}2 .
 \label{si:eq-tv-one}
\end{equation}
For $T$ adaptive rounds (including any private random seed in the transcript), let $Q_\theta^{(j)}$ ($0\le j\le T$) be the transcript law when rounds $1,\dots,j$ receive $\sigma_0$ and rounds $j+1,\dots,T$ receive $\sigma_\theta$, with the same $\theta$. Thus $Q_\theta^{(0)}$ is the alternative law and $Q_\theta^{(T)}=Q_0$ is the null law. Hybrids $j$ and $j+1$ share a $\theta$-independent null prefix of $j$ rounds and differ in round $j+1$, while later rounds act as a common Markov kernel for fixed $\theta$. Conditioning on the prefix, applying Eq.~\eqref{si:eq-tv-one}, exchanging the $\theta$ and prefix averages, and summing over $j$ give
\begin{equation}
 \mathbb E_\theta\,\mathrm{TV}\bigl(Q_\theta^{(0)},Q_0\bigr)\le\frac{T\sqrt{\nu(H)}}2 .
 \label{si:eq-tv-adaptive}
\end{equation}
Success probability at least $2/3$ on $\sigma_0$ and each $\sigma_\theta$ forces $\mathrm{TV}(Q_\theta^{(0)},Q_0)\ge1/3$, hence $T\ge(2/3)/\sqrt{\nu(H)}$.

\emph{Clipped likelihood-ratio bound.} For fixed $\theta$, the likelihood ratio of $Q_\theta^{(0)}$ relative to $Q_0$ through round $t$ is $L_{\theta,t}=\prod_{j=1}^t(1+\gamma_{\theta,j})$, with $L_{\theta,0}=1$. Conditional on the past, $\gamma_{\theta,t}$ has mean zero under $Q_0$ because the selected POVM's outcome laws are normalized. Set $x_t=\frac45 L_{\theta,t}$, write $y_+=\max\{y,0\}$, and put $u=\min\{x_{t-1},1\}\in[0,1]$. Since $1+\gamma_{\theta,t}\ge0$, we have $x_t\ge u(1+\gamma_{\theta,t})$ and therefore $(1-x_t)_+^2\le(1-u-u\gamma_{\theta,t})^2$. The cross term has zero conditional mean under $Q_0$, while $(1-u)^2=(1-x_{t-1})_+^2$ and $u^2\le1$. Summing from $t=1$ to $T$ (starting from $(1-x_0)_+^2=1/25$) and applying Eq.~\eqref{si:eq-second-moment} under the $\theta$-independent null law yield
\begin{equation}
 \mathbb E_\theta\mathbb E_0\bigl[(1-x_T)_+^2\bigr]-\frac1{25}
 \le\sum_{t=1}^T\mathbb E_\theta\mathbb E_0\bigl[\gamma_{\theta,t}^2\bigr]
 \le T\,\nu(H) .
 \label{si:eq-clipped-lr}
\end{equation}
On the event $B$ that the learner declares the null, $Q_0(B)\ge2/3$ and $Q_\theta^{(0)}(B)\le1/3$, so $\mathbb E_0[x_T\mid B]=\frac45 Q_\theta^{(0)}(B)/Q_0(B)\le2/5$. Convexity of $y\mapsto(1-y)_+^2$ and Jensen's inequality give $\mathbb E_0[(1-x_T)_+^2]\ge Q_0(B)(1-2/5)^2\ge\frac23\cdot\frac9{25}=\frac6{25}$ for each $\theta$. Substituting into Eq.~\eqref{si:eq-clipped-lr} yields $T\,\nu(H)\ge\frac6{25}-\frac1{25}=\frac15$, hence $N_C\ge1/[5\nu(H)]$.
\end{proof}
The prior over $\theta$ serves only the lower-bound proof; the same unknown $\theta$ is used in every copy. A single hidden Pauli against a maximally mixed null is an established source of single-copy hardness~\cite{Chen2022Exponential}. The hybrid bound $(2/3)/\sqrt{\nu(H)}$ dominates when $\nu(H)>9/100$, whereas the clipped likelihood-ratio bound $1/[5\nu(H)]$ squares the scaling for exponentially small $\nu(H)$ (giving $N_C\ge e^{m/64}/5$ for the codes of Proposition~\ref{si:prop-code} at every $16\mid m\ge2048$). Under bare-endpoint depolarization $\mathcal D_p^{\otimes m}$, retaining the attenuation $(1-p)^{\operatorname{wt}(h)}$ at each occupied site of $P_h$ directly replaces $\nu(H)$ in Eq.~\eqref{si:eq-nc-family} by $\nu_p(H)=\sum_{0\ne h\in H}[(2/3)(1-p)^2]^{\operatorname{wt}(h)}$. The clipped likelihood-ratio argument transfers verbatim to the single-copy models of Corollary~\ref{si:ip-lower}, Theorem~\ref{si:cb-thm-circuit}(i), and Proposition~\ref{si:nu-prop-pinning}(ii). The optimal tradeoffs for Pauli shadow tomography provide a broader comparison~\cite{Chen2024Optimal}, while the task here is a promise test for record-coded mixed states.

\subsection{Two-copy Bell test}
\label{si:family-bell}
We label the Bell basis of two qubits by $\ket{\Phi_z}=(I\otimes W_z)\ket{\Phi^+}$ with $\ket{\Phi^+}=(\ket{00}+\ket{11})/\sqrt2$ and $z=(z_1,z_2)\in\mathbb F_2^2$. Here $W_z$ is the Hermitian Pauli operator proportional to $X^{z_1}Z^{z_2}$, with $W_{11}=Y$. We identify $X$, $Z$ and $Y$ with the binary vectors $(1,0)$, $(0,1)$ and $(1,1)$ and write $[\alpha,z]=a_1z_2+a_2z_1$ for the symplectic product of $\alpha=(a_1,a_2)$ and $z$, so that $\alpha W_z\alpha=(-1)^{[\alpha,z]}W_z$. Let $\omega(\alpha)=1$ for $\alpha=Y$ and $\omega(\alpha)=0$ for $\alpha\in\{X,Z\}$, which accounts for the transpose $Y^{\mathsf T}=-Y$. The singlet $\ket{\Phi_{11}}$ satisfies $(\alpha\otimes\alpha)\ket{\Phi_{11}}=-\ket{\Phi_{11}}$ for every $\alpha\in\{X,Y,Z\}$. Centering the Bell label on this singlet via $z':=z+(1,1)$ gives the identity $[\alpha,z]+\omega(\alpha)=1+[\alpha,z']$ for all physical axes $\alpha\in\{X,Y,Z\}$ (equivalently $(\alpha\otimes\alpha)\ket{\Phi_z}=(-1)^{[\alpha,z]+\omega(\alpha)}\ket{\Phi_z}=(-1)^{1+[\alpha,z']}\ket{\Phi_z}$). On a product of $\alpha$ eigenstates with eigenvalue bits $u$ and $v$, a Bell outcome $z$ therefore has nonzero probability only if
\begin{equation}
 u+v=[\alpha,z]+\omega(\alpha)=1+[\alpha,z'] .
 \label{si:eq-bell-rule}
\end{equation}

For any integer $P\ge1$, the $P$-pair two-copy Bell test uses $2P$ copies (our main choice below is $P=32$ pairs, or $64$ copies). In each copy the quantum learner reads every record qubit in the $Z$ basis, computes $\hat b(\tilde f)$ and keeps the $m$ endpoints. In the $j$th pair of copies ($j=1,\dots,P$) it measures the two copies of endpoint $i$ in the Bell basis, with outcome $z_{j,i}\in\mathbb F_2^2$ and singlet-centered label $z'_{j,i}=z_{j,i}+(1,1)$, for $i=1,\dots,m$. For a guessed axis string $\alpha\in\{X,Y,Z\}^m$ it forms
\begin{equation}
 \xi_j(\alpha)_i=[\alpha_i,z_{j,i}]+\omega(\alpha_i)+\hat b(\tilde f_{j,1})_i+\hat b(\tilde f_{j,2})_i
 =1+[\alpha_i,z'_{j,i}]+\hat b(\tilde f_{j,1})_i+\hat b(\tilde f_{j,2})_i ,
 \qquad i=1,\dots,m,
 \label{si:eq-bell-statistic}
\end{equation}
where $\tilde f_{j,1}$ and $\tilde f_{j,2}$ are the noisy records of the two copies. The learner reports an alternative if one $\alpha$ satisfies
\begin{equation}
 \operatorname{dist}\bigl(\xi_j(\alpha),\mathsf C\bigr)\le2t_m\qquad\text{for all } j=1,\dots,P ,
 \label{si:eq-bell-accept}
\end{equation}
and the null otherwise. Two-copy Bell measurements are the collective-measurement primitive behind the separations of Refs.~\cite{Huang2022Quantum,Chen2022Exponential}.

\begin{proposition}[Two-copy Bell test]
\label{si:prop-bell}
For any known linear code $\mathsf C$, any function $\hat b$ of the noisy records, and any $P\ge1$, the $P$-pair test of Eq.~\eqref{si:eq-bell-accept} accepts $\sigma_0$ with probability at most
\begin{equation}
 3^m\Bigl[2^{-r_H}\sum_{w\le2t_m}\binom mw\Bigr]^{P}
 \le\exp\Bigl\{m\ln3-Pm\Bigl[\frac{r_H}m-\mathrm h_2(\tau)\Bigr]\ln2\Bigr\},
 \label{si:eq-bell-null}
\end{equation}
where $\mathrm h_2(x)=-x\log_2x-(1-x)\log_2(1-x)$ is the binary entropy. Under the source condition~\eqref{si:eq-source-condition} it rejects $\sigma_\theta$ with probability at most $2P\,\varepsilon_m$ for each $\theta$. For $r_H\ge m/16$ the right side of Eq.~\eqref{si:eq-bell-null} is at most $e^{-c_Pm}$ with
\begin{equation}
 c_P=P\Bigl[\frac1{16}-\mathrm h_2\Bigl(\frac1{1024}\Bigr)\Bigr]\ln2-\ln3 .
 \label{si:eq-bell-exponent}
\end{equation}
In particular, $P=32$ gives $c_{32}\approx0.03984>0$ (and $e^{-c_{32}m}<3.7\times10^{-36}$ already at $m=2048$), while $P=64$ gives $c_{64}\approx1.17829$. For $r_H\ge m/16$, choosing $P=32$ makes both errors at most $1/24$ at every $m\ge2048$ for which $\varepsilon_m\le1/1536$ holds (in particular for all sufficiently large $m$ under the source condition~\eqref{si:eq-source-condition}), giving $N_Q\le64$.
\end{proposition}
\begin{proof}
\emph{Alternatives.} The state $\rho_\theta$ is diagonal in the product of the $Z$ basis of the records and the basis $\{\ket x_\theta\}$ of the endpoints. Local depolarizing noise maps each eigenprojector of a Pauli operator to a mixture of that projector and its complement, and $\sigma_\theta$ remains diagonal in the same basis. A copy of $\sigma_\theta$ is a mixture of states $\ket{\tilde f}\bra{\tilde f}\otimes\ket x_\theta\bra x_\theta$, weighted by the joint law of $(\tilde f,x)$ that enters Eq.~\eqref{si:eq-source-condition}. We apply Eq.~\eqref{si:eq-bell-rule} to each basis state and average over the mixture. For copies in $\ket{x^{(1)}}_\theta$ and $\ket{x^{(2)}}_\theta$, the $\alpha_i$ eigenvalue bits are $x^{(1)}_i+s_i$ and $x^{(2)}_i+s_i$, and the unknown signs cancel in their sum. With the true axes, Eq.~\eqref{si:eq-bell-rule} turns the statistic of Eq.~\eqref{si:eq-bell-statistic} into
\begin{equation}
 \xi_j(\alpha)=\bigl[x^{(1)}+\hat b(\tilde f_{j,1})\bigr]+\bigl[x^{(2)}+\hat b(\tilde f_{j,2})\bigr] .
 \label{si:eq-bell-sum}
\end{equation}
If each bracket lies within distance $t_m$ of $\mathsf C$, the two nearest codewords add to a codeword by linearity, and the two error patterns add to weight at most $2t_m$. A union bound over the $2P$ copies with Eq.~\eqref{si:eq-source-condition} bounds the probability of rejection by $2P\,\varepsilon_m$. This step uses no independence between different endpoints.

\emph{Null.} In $\sigma_0$ the endpoints are maximally mixed and independent of the records, since $\mathcal D_p$ fixes $I/2$. The Bell outcomes $z_{j,i}$ (and hence $z'_{j,i}$) are then independent, uniform on $\mathbb F_2^2$ and independent of all records. For fixed $\alpha_i$ the map $z\mapsto[\alpha_i,z]$ is a nonzero linear form, and $\xi_j(\alpha)$ is uniform on $\mathbb F_2^m$ and independent across $j$, for every $\hat b$. The Hamming balls of radius $2t_m$ around the $2^{m-r_H}$ codewords cover at most a fraction $2^{-r_H}\sum_{w\le2t_m}\binom mw$ of $\mathbb F_2^m$. The power $P$ accounts for the independent pairs and the factor $3^m$ for a union bound over the axis strings, which together bound the null acceptance by the left side of Eq.~\eqref{si:eq-bell-null}. The right side follows from $\sum_{w\le xm}\binom mw\le2^{m\mathrm h_2(x)}$ for $x\le1/2$, with $2t_m\le\tau m$. For $r_H\ge m/16$ the exponent per endpoint is $-c_P$, with $c_P$ from Eq.~\eqref{si:eq-bell-exponent}.

\emph{Copies.} At $P=32$, $\mathrm h_2(1/1024)\approx0.011174$ gives $c_{32}=32[1/16-\mathrm h_2(1/1024)]\ln2-\ln3\approx0.039839>0$, so $e^{-c_{32}m}<3.7\times10^{-36}<1/24$ for every $m\ge2048$. Together with $64\varepsilon_m\le64/1536=1/24$, both errors are at most $1/24$, and the test uses $64$ copies. All three constructions (Secs.~\ref{si:sec-crossbar}, \ref{si:bus} and~\ref{si:planar-extension}) in fact give $\varepsilon_m\to0$, and then both errors vanish as $m$ grows. (Larger $P$, such as $P=64$ with $c_{64}\approx1.17829$, is used in Remark~\ref{si:cb-cor-half} and Sec.~\ref{si:sec-nonunital} to accommodate larger acceptance radii or small non-unital null bias.)
\end{proof}
The quantum part uses $Z$ readouts of the records and $32m$ Bell measurements, holding at most two $m$-qubit endpoint registers at a time. Each Bell measurement has depth $O(1)$ when corresponding endpoints are adjacent in the processor. Constrained routing adds polynomial overhead. The subsequent classical search over $3^m$ axis strings and code neighborhoods takes $\exp[O(m)]$ time (Remark~\ref{si:rem-cost}). The final output is one classical bit.

\begin{remark}[Distance to the code]
\label{si:rem-distance}
The test asks whether $\xi_j(\alpha)$ lies near $\mathsf C$ and never decodes it. Its null error is controlled by the volume of the whole radius-$2t_m$ neighborhood of $\mathsf C$, and the alternatives use the linearity of $\mathsf C$ alone. The test needs no minimum distance of $\mathsf C$ and no unique decoding, and it applies to the sparse code of Sec.~\ref{si:code}, whose minimum distance is at most $64$.
\end{remark}

\begin{corollary}[Near-maximal trace-norm gap]
\label{si:cor-gap}
Assume the source condition~\eqref{si:eq-source-condition} and $r_H\ge m/16$. For each $\theta\in\{\pm X,\pm Y,\pm Z\}^m$,
\begin{equation}
 \norm{\sigma_\theta-\sigma_0}_1\ge2\bigl(1-\varepsilon_m-\beta_m\bigr),\qquad
 \beta_m=2^{-r_H}\sum_{j\le t_m}\binom mj\le2^{-m[1/16-\mathrm h_2(1/2048)]} .
 \label{si:eq-gap}
\end{equation}
In particular $\norm{\sigma_\theta-\sigma_0}_1\ge2-1/768-2\beta_m$, which exceeds $1.99$ for sufficiently large $m$, and $\norm{\sigma_\theta-\sigma_0}_1\to2$ uniformly in $\theta$ whenever $\varepsilon_m\to0$.
\end{corollary}
\begin{proof}
Fix $\theta$. On one copy, read the records in the $Z$ basis and the endpoints in the basis $\{\ket x_\theta\}$, and accept when $\operatorname{dist}(x+\hat b(\tilde f),\mathsf C)\le t_m$. This is a two-outcome POVM $\{\Pi_\theta,I-\Pi_\theta\}$ that depends on $\theta$. Equation~\eqref{si:eq-source-condition} gives $\tr(\Pi_\theta\sigma_\theta)\ge1-\varepsilon_m$. In $\sigma_0$ the endpoints are maximally mixed and independent of the records, so $x$ is uniform given $\tilde f$ in every product basis, and the radius-$t_m$ neighborhood of the $2^{m-r_H}$ codewords gives $\tr(\Pi_\theta\sigma_0)\le\beta_m$. The binomial bound follows from $t_m\le m/2048$ as in Proposition~\ref{si:prop-bell}. Since $0\le\Pi_\theta\le I$ and the difference of two states is traceless, $\norm{\sigma_\theta-\sigma_0}_1\ge2\tr[\Pi_\theta(\sigma_\theta-\sigma_0)]$, which proves Eq.~\eqref{si:eq-gap}.
\end{proof}
\begin{corollary}[Unified statistical separation from the source condition]
\label{si:cor-source-assembly}
Suppose a family of noisy sources $\{\sigma_\theta\}_{\theta\in\{\pm X,\pm Y,\pm Z\}^m}$ and $\sigma_0$ arises either by applying a shared $\theta$-independent product output channel $\mathcal N$ (preserving computational-basis records and diagonality in the original endpoint basis $\{\ket x_\theta\}$ for every $\theta$, such as $\mathcal D_p^{\otimes n}$) to the ideal record-coded family~\eqref{si:eq-family}--\eqref{si:eq-family-null}, or from a shared $\theta$-independent pre-rotation Pauli fault ensemble on a Clifford implementation followed by $\mathcal N$ (Lemma~\ref{si:ip-coset-lemma}), using a linear code $\mathsf C\subseteq\mathbb F_2^m$ with $r_H\ge m/16$ and $\nu(H)\le e^{-m/64}$ (e.g., Proposition~\ref{si:prop-code} for $16\mid m\ge2048$). Then:
\begin{enumerate}
\item[(i)] Every adaptive whole-copy single-copy promise test requires $N_C\ge\frac15e^{m/64}$.
\item[(ii)] All ideal and noisy outputs $\rho_0,\rho_\theta,\sigma_0,\sigma_\theta$ are fully separable.
\item[(iii)] Whenever an offline frame $\hat b(\tilde f)$ satisfies the source condition $\varepsilon_m:=\max_\theta\Pr_{\sigma_\theta}[\operatorname{dist}(x+\hat b(\tilde f),\mathsf C)>t_m]\le1/1536$ ($t_m=\lfloor m/2048\rfloor$), the $32$-pair Bell test of Proposition~\ref{si:prop-bell} achieves null error at most $e^{-c_{32}m}<1/24$ (Eq.~\eqref{si:eq-bell-null}) and alternative error at most $64\varepsilon_m\le1/24$ for every $m\ge2048$, giving $N_Q\le64$ (with both errors vanishing when $\varepsilon_m\to0$), and $\min_\theta\norm{\sigma_\theta-\sigma_0}_1\ge2(1-\varepsilon_m-\beta_m)$ (converging uniformly to $2$ when $\varepsilon_m\to0$).
\end{enumerate}
\end{corollary}
\begin{proof}
Part~(i) follows from Theorem~\ref{si:thm-single} and the channel pullback~\eqref{si:eq-pullback} (or Corollary~\ref{si:ip-lower} with pre-rotation Pauli faults). For~(ii), Eq.~\eqref{si:eq-family} and its Pauli-faulted mixtures are convex combinations of computational-basis records tensored with product endpoint states $\ket x_\theta\bra x_\theta$, and the null is diagonal in records tensored with $(I/2)^{\otimes m}$; local output channels map product states to product states. For~(iii), for each fixed unsigned axis string $\alpha$ averaging $\sigma_{(\alpha,s)}$ over uniform signs $s$ yields the same noisy null $\sigma_0$ (as in Eq.~\eqref{si:eq-sign-average} below); since $\mathcal N$ preserves diagonality in $\{\ket x_\theta\}$ for every $\theta$, each positive-probability record's conditional endpoint state in $\sigma_0$ is diagonal in every product Pauli basis (in particular both the all-$Z$ and all-$X$ bases) and hence equals $(I/2)^{\otimes m}$. Part~(iii) then follows from Proposition~\ref{si:prop-bell} and Corollary~\ref{si:cor-gap}.
\end{proof}

The single-copy radius is $t_m$, whereas the Bell test uses $2t_m$ because it adds two readouts. The $64$-copy test of Proposition~\ref{si:prop-bell} alone would give only $\norm{\sigma_\theta-\sigma_0}_1\ge11/384$ through the telescoping bound $\norm{\rho^{\otimes T}-\rho'^{\otimes T}}_1\le T\norm{\rho-\rho'}_1$. By Corollary~\ref{si:cor-gap}, each alternative is almost perfectly distinguishable from the null by a measurement that knows $\theta$. The challenge is to distinguish the null from every alternative without knowing the signed axes. At fixed unsigned axes $\alpha$, Eq.~\eqref{si:eq-expansion} and $\mathbb E_s(-1)^{h\cdot s}=0$ for $h\ne0$ give the exact identity
\begin{equation}
 2^{-m}\sum_{s\in\mathbb F_2^m}\sigma_{(\alpha,s)}=\sigma_0 .
 \label{si:eq-sign-average}
\end{equation}
Thus no single-copy test has a higher acceptance probability on every sign choice than on the null, although each alternative is far from it. The signs are fixed across copies, and cross-copy readout exploits this.

\subsection{Axis information and persistent quantum memory}
\label{si:family-memory}
The single-copy hardness of Theorem~\ref{si:thm-single} stems from the unknown axes rather than from the unknown signs alone. We first show that disclosing the unsigned axes makes two single copies sufficient. We then bound the quantum memory that a sequential learner must retain between copies. In this subsection $q_{\rm mem}$ counts persistent qubits, whereas $q=1-p$ elsewhere denotes the retention probability. Table~\ref{si:tab-axis} collects the resulting hierarchy, under the source condition~\eqref{si:eq-source-condition} and for the code of Proposition~\ref{si:prop-code} at sufficiently large $m$.

\begin{table}[ht]
\caption{Copies needed for the promise test, by the information disclosed to the learner and by its access to quantum memory.}
\label{si:tab-axis}
\renewcommand{\arraystretch}{1.25}
\begin{tabular}{@{}p{0.22\textwidth}p{0.36\textwidth}p{0.17\textwidth}p{0.18\textwidth}@{}}
\toprule
Disclosed information & Learner & Copies & Result\\
\midrule
Signed axes $\theta=(\alpha,s)$ & One single-copy measurement & $1$ & Corollary~\ref{si:cor-gap}\\
Unsigned axes $\alpha$ & Two separately measured single copies & $2$ & Proposition~\ref{si:prop-disclosed}\\
None & Two-copy Bell measurements on $32$ pairs, storing one copy's $m$ endpoints at a time & at most $64$ & Proposition~\ref{si:prop-bell}\\
None & Adaptive single-copy learner & $\ge\frac15e^{m/64}$ & Theorem~\ref{si:thm-single}\\
None & Sequential learner with $q_{\rm mem}$ persistent qubits & $\ge\frac15\,4^{-q_{\rm mem}}e^{m/64}$ & Theorem~\ref{si:thm-memory}\\
\bottomrule
\end{tabular}
\end{table}

\begin{proposition}[Disclosed axes]
\label{si:prop-disclosed}
Suppose the unsigned axes $\alpha$ are disclosed while the signs $s$ remain hidden. Read the records of two copies in the $Z$ basis and each endpoint in its disclosed axis, and accept when the string $y$ of Eq.~\eqref{si:eq-disclosed} obeys $\operatorname{dist}(y,\mathsf C)\le2t_m$. Under the source condition~\eqref{si:eq-source-condition} the alternative error is at most $2\varepsilon_m$, and the null error is at most
\begin{equation}
 v_m=2^{-r_H}\sum_{w\le2t_m}\binom mw\le2^{-m[r_H/m-\mathrm h_2(\tau)]} .
 \label{si:eq-disclosed-null}
\end{equation}
For $r_H\ge m/16$ two single copies suffice for sufficiently large $m$, although all signs remain unknown.
\end{proposition}
\begin{proof}
Reading endpoint $i$ of $\ket x_\theta$ in the basis of $\alpha_i$ returns the eigenvalue bit $z_i=x_i+s_i$. For two copies with noisy records $\tilde f_1$ and $\tilde f_2$ form
\begin{equation}
 y=z^{(1)}+\hat b(\tilde f_1)+z^{(2)}+\hat b(\tilde f_2)
 =\bigl[x^{(1)}+\hat b(\tilde f_1)\bigr]+\bigl[x^{(2)}+\hat b(\tilde f_2)\bigr],
 \label{si:eq-disclosed}
\end{equation}
in which the shared signs cancel by classical addition. As in Proposition~\ref{si:prop-bell}, $y$ lies within distance $2t_m$ of $\mathsf C$ whenever both brackets lie within $t_m$, and a union bound with Eq.~\eqref{si:eq-source-condition} gives the alternative error. Under the null, the endpoint outcomes are uniform and independent of the records, so $y$ is uniform on $\mathbb F_2^m$, and the volume of the radius-$2t_m$ neighborhood of $\mathsf C$ gives Eq.~\eqref{si:eq-disclosed-null}. Its exponent is negative because $r_H/m\ge1/16>\mathrm h_2(1/1024)$.
\end{proof}
For a common unknown unsigned endpoint axis, apply the test of Proposition~\ref{si:prop-disclosed} to one fresh pair for each of $X,Y,Z$, accepting if any pair passes. For every fixed sign string the correct pair bounds rejection on $\sigma_\theta$ by $2\varepsilon_m$, and a union bound using Eq.~\eqref{si:eq-disclosed-null} bounds acceptance on $\sigma_0$ by $3v_m$, so six single copies suffice for sufficiently large $m$. For the code of Proposition~\ref{si:prop-code}, Theorem~\ref{si:thm-single} gives an exponential lower bound even for adaptive measurements on whole single copies when the hidden axes are unrestricted across sites. The Bell outcomes of a common measurement can instead be tested against all $3^m$ candidate axis strings afterward. The statement concerns copies, and deciding membership in the code neighborhood can still be computationally expensive.

\begin{theorem}[Persistent quantum memory and partially disclosed axes]
\label{si:thm-memory}
Let copies of the family of Sec.~\ref{si:family-def} arrive one at a time. In each round a learner applies an arbitrary quantum instrument to the current copy and its memory, obtains an unlimited classical outcome, and retains at most $q_{\rm mem}$ qubits for the next round. All persistent quantum systems count toward $q_{\rm mem}$, while workspace used within a round is unrestricted. Let the unsigned axes on a fixed set $K\subseteq[m]$ be disclosed, with all other axes and all signs hidden, and put $U=[m]\setminus K$ and
\begin{equation}
 \nu_U(H)=\sum_{0\ne h\in H}\Bigl(\frac23\Bigr)^{|\operatorname{supp}h\cap U|} .
 \label{si:eq-nu-U}
\end{equation}
For each disclosed value of $\alpha_K$, a promise test with success probability at least $2/3$ requires
\begin{equation}
 N_{q_{\rm mem}}(K)\ge\max\Bigl\{\frac23\,\frac{2^{-q_{\rm mem}}}{\sqrt{\nu_U(H)}},\ \frac{1}{5\,4^{q_{\rm mem}}\,\nu_U(H)}\Bigr\} .
 \label{si:eq-memory}
\end{equation}
For the code of Proposition~\ref{si:prop-code} this gives
\begin{equation}
 N_{q_{\rm mem}}(K)\ge\frac15\exp\Bigl[\frac m{64}-2q_{\rm mem}\ln2-|K|\ln\frac32\Bigr] .
 \label{si:eq-memory-code}
\end{equation}
The bounds hold after any channel that is applied to each copy and does not depend on $\theta$, in particular after $\mathcal D_p^{\otimes n}$.
\end{theorem}
\begin{proof}
\emph{Noise.} A $\theta$-independent channel on each copy can be absorbed into the instrument of each round, so it suffices to treat the ideal states $\rho_\theta$ and $\rho_0$. Put $d_{\rm mem}=2^{q_{\rm mem}}$ and pad the memory space to dimension $d_{\rm mem}$.

\emph{Complex signed second moment.} Set $X_\theta:=\rho_0^{-1/2}(\rho_\theta-\rho_0)\rho_0^{-1/2}$ on $\operatorname{supp}\rho_0$, so that Eq.~\eqref{si:eq-expansion} gives
\begin{equation}
 X_\theta=\sum_{f:\pi(f)>0}\ket f\bra f\otimes\sum_{0\ne h\in H}(-1)^{h\cdot(b(f)+s)}\alpha_h .
\end{equation}
Let $M$ be any (not necessarily Hermitian) operator on $\operatorname{supp}\rho_0$ with $\norm{M}_1\le1$. Pinching onto the record blocks $M_f=(\bra f\otimes I)M(\ket f\otimes I)$ satisfies $\sum_f\norm{M_f}_1\le\norm{M}_1\le1$. Putting $w_f=\norm{M_f}_1$ and $B_f=M_f/w_f$ when $w_f>0$, we have $\tr(MX_\theta)=\sum_{0\ne h\in H}(-1)^{h\cdot s}c_h(\alpha)$ with $c_h(\alpha)=\sum_fw_f(-1)^{h\cdot b(f)}\tr(B_f\alpha_h)$. Fix $f$ and $h$, let $T=\operatorname{supp}h\cap U$ ($k=|T|$), and let $A$ be the disclosed Pauli factor of $\alpha_h$ on $\operatorname{supp}h\cap K$, extended by identities on the rest of $T^c$. The partial trace $B_T=\tr_{T^c}[(I_T\otimes A)B_f]$ satisfies, for every operator $Q$ on $T$ with $\norm Q_\infty\le1$,
\begin{equation}
 \bigl|\tr(QB_T)\bigr|=\bigl|\tr[(Q\otimes A)B_f]\bigr|\le\norm{B_f}_1\le1 ,
 \label{si:eq-signed-trace}
\end{equation}
whence $\norm{B_T}_1\le1$ and $\tr(B_T^\dagger B_T)=\norm{B_T}_2^2\le1$. Complex Pauli Parseval on $T$ yields
\begin{equation}
 \mathbb E_{\alpha_U}\bigl|\tr(B_f\alpha_h)\bigr|^2=3^{-k}\sum_{a\in\{X,Y,Z\}^{\otimes k}}\bigl|\tr(B_Ta)\bigr|^2\le3^{-k}2^k\tr(B_T^\dagger B_T)\le\Bigl(\frac23\Bigr)^k .
\end{equation}
Averaging over uniform signs removes cross terms, and convexity of $|\cdot|^2$ with $\sum_fw_f\le1$ gives
\begin{equation}
 \mathbb E_\theta\bigl|\tr(MX_\theta)\bigr|^2\le\nu_U(H) .
 \label{si:eq-signed-moment}
\end{equation}
In particular, if $E\ge0$ and $-E\le\widetilde M\le E$ with $p_E=\tr(E\rho_0)>0$, then $M=\rho_0^{1/2}\widetilde M\rho_0^{1/2}/p_E$ obeys $\norm{M}_1\le\tr(\rho_0^{1/2}E\rho_0^{1/2})/p_E=1$, so Eq.~\eqref{si:eq-signed-moment} implies $\mathbb E_\theta[(\tr[\widetilde M(\rho_\theta-\rho_0)])^2]\le p_E^2\nu_U(H)$, recovering the Hermitian moment bound of Theorem~\ref{si:thm-single} at $K=\varnothing$.

\emph{Hybrid bound.} Condition on the classical history before a round. The memory state is then fixed, and together with the copy it defines an instrument $\{\Phi_z\}_z$ from one copy to a classical outcome $z$ and a $d_{\rm mem}$-dimensional memory output. Put $\Delta_z=\Phi_z(\rho_\theta-\rho_0)$, $E_z=\Phi_z^\dagger(I)$ and $p_z=\tr(E_z\rho_0)$. For every output Pauli operator $Q$ (identity included), positivity of $\Phi_z^\dagger$ gives $-E_z\le\Phi_z^\dagger(Q)\le E_z$, so Eq.~\eqref{si:eq-signed-moment} yields
\begin{align}
 \mathbb E_\theta\tr\Delta_z^2&=d_{\rm mem}^{-1}\sum_Q\mathbb E_\theta\bigl[(\tr(Q\Delta_z))^2\bigr]\le d_{\rm mem}\,\nu_U(H)\,p_z^2 ,\\
 \mathbb E_\theta\sum_z\norm{\Delta_z}_1&\le d_{\rm mem}\sqrt{\nu_U(H)}\sum_zp_z=d_{\rm mem}\sqrt{\nu_U(H)} .
 \label{si:eq-memory-round}
\end{align}
Summing Eq.~\eqref{si:eq-memory-round} across the null-prefix hybrids $0\le j\le N$ bounds the average final trace-norm distance by $Nd_{\rm mem}\sqrt{\nu_U(H)}$; success probability $2/3$ forces trace-norm distance at least $2/3$ for each $\theta$, giving the first entry of Eq.~\eqref{si:eq-memory}.

\emph{Choi-eigenbasis refinement.} Include private randomness in the classical transcript and absorb the final binary decision measurement into the last instrument (with trivial memory output). Fix a round $t\in\{1,\dots,T\}$, a visible coarse prefix $x_{<t}$, and a coarse outcome $z$ of the instrument $\{\mathcal I_z\}$ selected by $x_{<t}$. For any copy state $\rho$, let $J_z(\rho)=(\mathrm{id}\otimes\mathcal E_{z,\rho})(\ket\Omega\bra\Omega)$ be the Choi operator on $\mathbb C^{d_{\rm mem}}\otimes\mathbb C^{d_{\rm mem}}$ of the memory-to-memory CP map $\mathcal E_{z,\rho}(\tau)=\mathcal I_z(\tau\otimes\rho)$, where $\ket\Omega=\sum_{a=1}^{d_{\rm mem}}\ket a\otimes\ket a$. Since $\rho\mapsto J_z(\rho)$ is completely positive and $\rho_\theta\le|H|\rho_0$, we have $0\le J_{\theta,z}:=J_z(\rho_\theta)\le|H|J_{0,z}$, where $J_{0,z}:=J_z(\rho_0)$. Discard outcomes with $J_{0,z}=0$, put $S=\operatorname{supp}J_{0,z}$ ($r=\operatorname{rank}J_{0,z}\le d_{\rm mem}^2$), and take inverses on $S$ and $\operatorname{supp}\rho_0$. Define the whitened unital CP map $\Phi(X):=J_{0,z}^{-1/2}J_z(\rho_0^{1/2}X\rho_0^{1/2})J_{0,z}^{-1/2}$ into $\mathcal B(S)$, and put $D_{\theta,z}:=\Phi(X_\theta)=J_{0,z}^{-1/2}(J_{\theta,z}-J_{0,z})J_{0,z}^{-1/2}$. Because $\Phi$ is unital and CP, its adjoint $\Phi^\dagger$ is trace-preserving and CP and hence contracts trace norm: for any unit vectors $u,v\in S$, $M=\Phi^\dagger(\ket v\bra u)$ satisfies $\norm{M}_1\le\norm{\ket v\bra u}_1=1$, so Eq.~\eqref{si:eq-signed-moment} gives $\mathbb E_\theta|\bra uD_{\theta,z}\ket v|^2=\mathbb E_\theta|\tr(MX_\theta)|^2\le\nu_U(H)$. Summing over an orthonormal basis $\{e_i\}_{i=1}^r$ of $S$ yields the operator inequality
\begin{equation}
 \mathbb E_\theta\bigl[D_{\theta,z}^2\bigr]\preceq r\,\nu_U(H)\,I_S\preceq d_{\rm mem}^2\,\nu_U(H)\,I_S .
 \label{si:eq-choi-op}
\end{equation}

For fixed $\theta$, spectrally decompose $I_S+D_{\theta,z}=\sum_{i=1}^r\lambda_i\ket{f_i}\bra{f_i}$ ($\lambda_i\ge0$). The rank-one Choi operators $C_i=J_{0,z}^{1/2}\ket{f_i}\bra{f_i}J_{0,z}^{1/2}$ define Kraus maps $\mathcal K_i$ refining $\mathcal E_{0,z}=\sum_i\mathcal K_i$ and $\mathcal E_{\theta,z}=\sum_i\lambda_i\mathcal K_i$ simultaneously. Along any fine trajectory $\mathbf y=((x_1,i_1),\dots,(x_t,i_t))$ the unnormalized memory states under $\rho_\theta$ and $\rho_0$ differ only by the scalar likelihood ratio $L_{\theta,t}(\mathbf y)=\prod_{j=1}^t\lambda_{\theta,x_j,i_j}$, and summing over hidden indices $(i_1,\dots,i_t)$ recovers the exact coarse memory states and outcome laws $Q_\theta$ and $Q_0$. Conditional on any fine prefix $\mathbf y_{<t}$ with positive null memory state $\hat\tau$, trace preservation $\sum_{z,i}\lambda_i\tr\mathcal K_i(\hat\tau)=\sum_z\tr\mathcal E_{\theta,z}(\hat\tau)=1$ ensures that $\delta_{\theta,t}=\lambda_{\theta,x_t,i_t}-1$ has conditional mean zero under the fine null law $\widetilde Q_0^{(\theta)}$. Applying the clipped potential $x_t=\frac45 L_{\theta,t}$ of Theorem~\ref{si:thm-single} on the fine space, \emph{before} averaging over $\theta$, gives, for every fixed $\theta$,
\begin{equation}
 \frac15\le\sum_{t=1}^T\mathbb E_{\widetilde Q_0^{(\theta)}}\bigl[\delta_{\theta,t}^2\bigr] .
 \label{si:eq-fine-sum}
\end{equation}
Crucially, because the learner chooses round $t$'s instrument from the coarse prefix $x_{<t}$ alone, $\delta_{\theta,t}$ depends only on $(x_{<t},z,i)$ and not on $(i_1,\dots,i_{t-1})$. Summing the incoming subnormalized fine-null memory states over $(i_1,\dots,i_{t-1})$ therefore yields exactly the $\theta$-independent coarse null memory state $\tau_0^{\rm coarse}(x_{<t})$ (with $\sum_{x_{<t}}\tr\tau_0^{\rm coarse}(x_{<t})=1$). By Choi duality, the round-$t$ cost at $(x_{<t},z)$ equals $\sum_i(\lambda_i-1)^2\tr[\mathcal K_i(\tau_0^{\rm coarse}(x_{<t}))]=\tr[J_{0,z}^{1/2}D_{\theta,z}^2J_{0,z}^{1/2}(\tau_0^{\rm coarse}(x_{<t})^{\mathsf T}\otimes I_{d_{\rm mem}})]$. Averaging Eq.~\eqref{si:eq-fine-sum} over $\theta$ and applying Eq.~\eqref{si:eq-choi-op} yield
\begin{equation}
 \frac15\le d_{\rm mem}^2\,\nu_U(H)\sum_{t=1}^T\sum_{x_{<t},z}\tr\bigl[\mathcal E_{0,z}(\tau_0^{\rm coarse}(x_{<t}))\bigr]=T\,d_{\rm mem}^2\,\nu_U(H),
\end{equation}
which establishes the second bound in Eq.~\eqref{si:eq-memory}. (For general measurable outcome spaces, taking Choi densities relative to the scalar null trace measure $\mu_0(dz)=\tr J_z(\rho_0)$ with a measurable spectral resolution of $D_{\theta,z}$ on $\operatorname{supp}J_{0,z}$ gives the same inequality.) Since each nonzero $h$ loses at most $|K|$ from its weight, $\nu_U(H)\le(3/2)^{|K|}\nu(H)$, and $\nu(H)\le e^{-m/64}$ from Proposition~\ref{si:prop-code} yields Eq.~\eqref{si:eq-memory-code}.
\end{proof}

For $K=\varnothing$, a memory $q_{\rm mem}=o(m)$ still requires $\exp[\Omega(m)]$ copies, and $N\le m^a$ copies require $q_{\rm mem}\ge m/(128\ln2)-(a/2)\log_2m-\frac12\log_25$. Conversely, the test of Proposition~\ref{si:prop-bell} needs only $q_{\rm mem}=m$. It reads all records in the $Z$ basis on arrival and stores them classically, keeps the $m$ endpoints of the first copy of a pair, performs the Bell measurements when the second copy arrives and then clears the memory. The persistent memory necessary for polynomial-copy promise testing is therefore $\Theta(m)$. This matches the order only. We determine neither the optimal constant, nor the full memory--sample tradeoff, nor the memory needed for full-state learning. Memory--sample tradeoffs for Pauli estimation provide the broader context~\cite{Chen2022Exponential,Chen2024Optimal}.

Partial disclosure behaves similarly. For $q_{\rm mem}=0$, Eq.~\eqref{si:eq-memory-code} remains exponential whenever $|K|\le\kappa m$ with fixed $\kappa<1/[64\ln(3/2)]$ (and with $q_{\rm mem}$ persistent qubits, whenever $2q_{\rm mem}\ln2+|K|\ln(3/2)\le(1/64-\kappa')m$ for a fixed $\kappa'>0$). Conversely, if only the $u=|U|$ axes in $U$ are hidden, a learner can discard those endpoints and apply Proposition~\ref{si:prop-disclosed} to the punctured code $\mathsf C_K=\{c|_K:c\in\mathsf C\}$. Deleting coordinates does not increase the distance to the code. The dual of $\mathsf C_K$ consists of the words of $H$ that vanish on $U$, restricted to $K$, and has dimension at least $r_H-u$. The null error is thus at most $2^{-r_H+u}\sum_{w\le2t_m}\binom mw$, and two copies suffice whenever $u/m\le1/16-\mathrm h_2(1/1024)-\eta$ for a fixed $\eta>0$. These are sufficient conditions on both sides, not a sharp disclosure threshold.

\subsection{Polynomial-time Bell processing without noise and exact prior second moments}
\label{si:family-affine}
For the ideal family, singlet-centered Bell measurements and binary linear algebra avoid the exponential axis search using only $O(m/r_H)$ copy pairs (in particular, a constant number of pairs whenever $r_H=\Omega(m)$). Bell sampling combined with binary linear algebra also underlies the learning of stabilizer states~\cite{Montanaro2017Learning}; here the linear system decides between the null and the record-coded alternatives directly.

\begin{proposition}[Noiseless affine test with information-set stabilization]
\label{si:prop-affine}
Let $H=\mathsf C^\perp\ne\{0\}$ have dimension $r_H=\dim H$, and let the exact frame $b(f)$ be computable in polynomial time, as for the Clifford constructions of Secs.~\ref{si:sec-crossbar}, \ref{si:bus} and~\ref{si:planar-extension}. For the ideal family ($p=0$), $2P$ copies ($P$ copy pairs, using $Pm$ two-qubit Bell measurements) with
\begin{equation}
 P\ge\left\lceil\frac{2m+\log_2(1/\beta)}{\lceil 3r_H/4\rceil}\right\rceil
 \label{si:eq-affine-pairs}
\end{equation}
suffice for a deterministic Bell test with zero alternative error, null error at most $\beta$, and $O(Pr_Hm^2+m^3)$ classical bit operations in addition to frame evaluation. In particular, for any code with $r_H\ge m/16$, $P=43$ pairs ($86$ copies) give null error at most $4^m2^{-43\lceil3r_H/4\rceil}\le2^{-m/64}$ (below $1/3$ for every $m\ge1$ upon refining the single case $m=64,r_H=4$ below; for Proposition~\ref{si:prop-code}, where $r_H\ge m/16+1$, this bound sharpens to at most $2^{-33}$ for every $16\mid m$ and $2^{-75}$ at $m=2048$) in $O(m^3)$ post-frame bit operations. Moreover, if the frame sums $b(f_{j,1})+b(f_{j,2})$ are i.i.d.\ uniform on $\mathbb F_2^m$ independently of the Bell labels under $\sigma_0$ (as for the planar crossbar of Sec.~\ref{si:sec-crossbar}), testing direct consistency without projection pruning achieves null error at most $2^{2m-Pr_H}$, so $P=32$ pairs ($64$ copies) give null error at most $2^{-32}$ for every $16\mid m\ge2048$ with $r_H\ge m/16+1$.
\end{proposition}
\begin{proof}
Let $B\in\mathbb F_2^{r_H\times m}$ be a full-row-rank matrix with row space $H$ ($\mathsf C=\ker B$), and fix an information set $I\subseteq[m]$ of $r_H$ linearly independent columns of $B$. For each pair $j=1,\dots,P$, let $z'_j=z_j+(1,1)^m\in(\mathbb F_2^2)^m$ denote its singlet-centered Bell outcomes and $v_j=b(f_{j,1})+b(f_{j,2})$ its frame sum. For formal candidates $a\in(\mathbb F_2^2)^m$ (zero coordinates allowed), set $\ell_a(z')_i=[a_i,z'_i]$, which is $\mathbb F_2$-linear in $a$, and form the affine system
\begin{equation}
 B\,\ell_a(z'_j)=B(\mathbf1+v_j),\qquad j=1,\dots,P.
 \label{si:eq-affine}
\end{equation}
Let $\mathcal S\subseteq(\mathbb F_2^2)^m$ be its affine solution space, with coordinate projections $\mathcal S_i\subseteq\mathbb F_2^2$. The algorithm iteratively stabilizes $\mathcal S$ on $I$: while $\mathcal S\ne\varnothing$, if $\mathcal S_i=\{(0,0)\}$ for some $i\in I$ it rejects; if $\mathcal S_i=\{(0,0),u\}$ (a line through the origin, $u\ne(0,0)$) for some $i\in I$, it appends the linear constraint $a_i=u$ to the system and updates $\mathcal S$. It accepts precisely when stabilization terminates with $\mathcal S\ne\varnothing$ and no coordinate in $I$ forced to $\{(0,0)\}$ or a line through $(0,0)$.

\emph{Alternatives.} For the true physical axes $\alpha\in(\mathbb F_2^2\setminus\{(0,0)\})^m$, Eqs.~\eqref{si:eq-bell-rule} and~\eqref{si:eq-family} give $\ell_\alpha(z'_j)+\mathbf1+v_j\in\mathsf C=\ker B$ for every $j=1,\dots,P$, so $\alpha\in\mathcal S$ initially. Whenever $\mathcal S_i=\{(0,0),u\}$, the constraint $\alpha_i\ne(0,0)$ forces $\alpha_i=u$, so $\alpha$ survives every stabilization step and the test accepts with probability $1$.

\emph{Null.} Condition on arbitrary realized records (and hence arbitrary fixed shifts $v_1,\dots,v_P$, including $b\equiv0$). Suppose the stabilized affine space $\mathcal S\ne\varnothing$ passes. For every $i\in I$, the nonempty affine subspace $\mathcal S_i\subseteq\mathbb F_2^2$ is neither $\{(0,0)\}$ nor a line through $(0,0)$, leaving only nonzero singletons $\{u\}$, lines not containing $(0,0)$, and all of $\mathbb F_2^2$; in each case $\Pr_{a\sim\mathrm{Unif}(\mathcal S)}[a_i\ne(0,0)]\ge3/4$. By linearity of expectation, $\mathbb E_{a\sim\mathrm{Unif}(\mathcal S)}|\operatorname{supp}(a)\cap I|\ge3r_H/4$, so acceptance implies the existence of some $a\in\mathcal S$ with $k:=|\operatorname{supp}(a)\cap I|\ge\lceil3r_H/4\rceil$. For any fixed $a$ with $|\operatorname{supp}(a)\cap I|=k$, under $\sigma_0$ the Bell labels $z'_{j,i}$ are i.i.d.\ uniform on $\mathbb F_2^2$ independently of the records, so the bits $\ell_a(z'_j)_i$ are i.i.d.\ uniform on $\{0,1\}$ for $i\in\operatorname{supp}(a)\cap I$. Because the columns of $B_I$ are linearly independent, $B\ell_a(z'_j)$ takes each value in its affine image with probability at most $2^{-k}$ independently across $j=1,\dots,P$. A union bound over at most $4^m$ candidates $a\in(\mathbb F_2^2)^m$ bounds null acceptance by $4^m2^{-P\lceil3r_H/4\rceil}\le\beta$. For $P=43$ and $r_H\ge\lceil m/16\rceil$, this union bound is strictly below $1/3$ for every $m\ge1$ except $m=64,r_H=4$, where summing the support-dependent bound over candidates with $k\in\{3,4\}$ active coordinates in $I$ gives $\binom433^34^{60}2^{-129}+\binom443^44^{60}2^{-172}=27/128+81\cdot2^{-52}<1/3$. In the uniform-frame case, conditioning instead on all Bell labels leaves $(B(\mathbf1+v_j))_{j=1}^P$ uniform on $\mathbb F_2^{Pr_H}$, so each fixed $a\in(\mathbb F_2^2)^m$ (including $a=0$) passes with probability $2^{-Pr_H}$ and a union bound yields $2^{2m-Pr_H}$.

\emph{Complexity.} Building the $Pr_H\times2m$ system and reducing it to row-echelon form takes $O(Pr_Hm^2)$ bit operations (at most $O(m^3)$ for $P=O(1)$). Scanning the $r_H$ two-bit projections from the affine parametrization costs $O(m^2)$, each imposed constraint adds at most one new pivot in $O(m^2)$ operations, and at most $2m$ pivots can be imposed, giving $O(Pr_Hm^2+m^3)$ total post-frame bit operations.
\end{proof}

At $r_H=1$, Eq.~\eqref{si:eq-affine-pairs} recovers the $O(m)$-pair regime, while for $r_H=\Omega(m)$ it achieves constant copy count and $O(m^3)$ post-frame work across all record-coded families. Under fixed endpoint depolarization, the Bell labels acquire independent additive noise whose projection along any nonzero local axis flips with probability $r_p=[1-(1-p)^2]/2$. Conditioned on ideal labels and observed records, any fixed candidate with $a|_I\ne0$ fails a check touching an active site with probability at least $r_p$ per pair, so a union bound over all $4^m$ candidates bounds the stabilized zero-error test's acceptance probability by $4^m(1-r_p)^P$, which vanishes at fixed $m$ as $P\to\infty$ (and whenever $P\ln\frac1{1-r_p}-m\ln4\to\infty$), rejecting both promise cases. Section~\ref{si:sec-crossbar} overcomes this for the planar crossbar, first at finite size ($P=32$ pairs) and sparse noise ($mp=O(\log m)$) on the sparse code, and then at fixed positive noise ($0<p\le10^{-5}$) on an explicit algebraic-geometry code.

\begin{proposition}[Exact prior $\chi^2$ identity for multi-copy and Bell tests]
\label{si:prop-prior-chi2}
For any linear code $\mathsf C\subset\mathbb F_2^m$ with $H=\mathsf C^\perp$, let $S\subseteq[m]$ include each coordinate independently with probability $1/3$, and write $H_S=\{h\in H:\operatorname{supp}h\subseteq S\}$. For the ideal record-coded family~\eqref{si:eq-family}--\eqref{si:eq-family-null} averaged uniformly over $\theta=(\alpha,s)\in\{\pm X,\pm Y,\pm Z\}^m$, every integer $T\ge1$ satisfies the exact quantum $\chi^2$ identity
\begin{equation}
 1+\chi^2\!\left(\mathbb E_\theta\rho_\theta^{\otimes T}\,\middle\|\,\rho_0^{\otimes T}\right)
 =\mathbb E_S\bigl[2^{(T-1)\dim H_S}\bigr] .
 \label{si:eq-prior-chi2}
\end{equation}
Moreover, the classical outcome distribution of $P\ge1$ disjoint corresponding-endpoint Bell measurements on $2P$ ideal copies (with clean records), averaged uniformly over $\theta$, has exact Pearson $\chi^2$ divergence equal to Eq.~\eqref{si:eq-prior-chi2} at $T=P+1$:
\begin{equation}
 1+\chi^2_{\rm Bell}(P)=\mathbb E_S\bigl[2^{P\dim H_S}\bigr] .
 \label{si:eq-bell-prior-chi2}
\end{equation}
In particular, for $T=2$ collective copies or $P=1$ Bell pair ($2$ copies), $\chi^2=\sum_{0\ne h\in H}3^{-\operatorname{wt}(h)}\le\nu(H)$, so no two-copy quantum test can achieve bounded error whenever $\nu(H)=o(1)$.
\end{proposition}
\begin{proof}
Since $\rho_\theta$ and $\rho_0$ share the same classical record law $\pi(f)$ and $\rho_{0|f}=I/2^m$, the normalized one-copy overlap between two independent draws $\theta=(\alpha,s)$ and $\theta'=(\alpha',s')$ conditioned on any ideal record $f$ is, by Eq.~\eqref{si:eq-expansion} and Pauli orthogonality,
\[
 2^m\tr\bigl(\rho_{\theta|f}\rho_{\theta'|f}\bigr)
 =\sum_{h\in H_S}(-1)^{h\cdot(s+s')}
 =2^{\dim H_S}\mathbf 1_{\{s+s'\in H_S^\perp\}},
\]
where $S=\{i\in[m]:\alpha_i=\alpha'_i\}$ includes each coordinate independently with probability $1/3$ and the frame $b(f)$ cancels. Raising this factor to the $T$th power across $T$ independent copies and averaging over uniform independent signs $s,s'\in\mathbb F_2^m$ (which satisfy $\Pr[s+s'\in H_S^\perp]=2^{-\dim H_S}$) gives $\mathbb E_{s,s'}[(2^{\dim H_S})^T\mathbf 1_{\{s+s'\in H_S^\perp\}}]=2^{(T-1)\dim H_S}$, and averaging over $(\alpha,\alpha')$ yields Eq.~\eqref{si:eq-prior-chi2}. For one ideal Bell pair with clean records $(f_1,f_2)$ and fixed axes $\alpha$, the sign $s$ cancels in Eq.~\eqref{si:eq-bell-rule} and the singlet-centered label $z'$ has conditional law $p_\alpha(z'\mid f_1,f_2)=4^{-m}\sum_{h\in H}(-1)^{h\cdot(\mathbf1+v+\ell_\alpha(z'))}$. Expanding $p_\alpha(z'\mid f_1,f_2)\,p_{\alpha'}(z'\mid f_1,f_2)/4^{-m}$ over $(h,h')\in H^2$ and summing over $z'\in(\mathbb F_2^2)^m$, the $(h,h')$ term vanishes unless $h=h'$ and $\operatorname{supp}h\subseteq S$ (since $[\alpha_i,z'_i]=[\alpha'_i,z'_i]$ identically iff $\alpha_i=\alpha'_i$), leaving $\sum_{h\in H_S}1=2^{\dim H_S}$ per pair; multiplying over $P$ disjoint pairs and averaging over $(\alpha,\alpha')$ gives Eq.~\eqref{si:eq-bell-prior-chi2}. At $P=1$ (or $T=2$), $\mathbb E_S[2^{\dim H_S}-1]=\mathbb E_S[|H_S\setminus\{0\}|]=\sum_{0\ne h\in H}3^{-\operatorname{wt}(h)}\le\nu(H)$, and Cauchy--Schwarz bounds $\mathrm{TV}\le\frac12\sqrt{\chi^2}$.
\end{proof}

\section{Sparse codes with a small weighted dual enumerator}
\label{si:code}
The statistical bounds require a code with many independent constraints but a small weighted sum over all nonzero dual words. A regular configuration model provides such a code while keeping every check and variable degree bounded. The same bounded degrees let us prepare its row code with a constant number of layers of controlled-NOT (CNOT) gates before imposing geometric locality.

\begin{proposition}[Sparse code]
\label{si:prop-code}
For every $m\ge2048$ divisible by $16$ there is a binary $M\times m$ matrix $A$ with $M=15m/16$, row weights at most $64$ and column weights at most $60$, such that $H=\ker A$ and $\mathsf C=\operatorname{row}A=H^\perp$ satisfy $r_H=\dim H\ge m/16+1$ and
\begin{equation}
 \nu(H)=\sum_{0\ne v\in H}\Bigl(\frac23\Bigr)^{\operatorname{wt}(v)}\le e^{-m/64} .
 \label{si:eq-code-enumerator}
\end{equation}
\end{proposition}
The matrix $A$ does not have full rank: because every column in the $(60,64)$-regular configuration below has even degree $60$, all $M$ rows of $A$ sum to zero modulo $2$, so $\operatorname{rank}A\le M-1$ and $r_H\ge m-M+1=m/16+1$. The general Hamming-ball test uses only the conservative bound $r_H\ge m/16$, while the $32$-pair affine tests of Proposition~\ref{si:prop-affine} and Sec.~\ref{si:cb-poly} use the extra parity check $r_H\ge m/16+1$, and Theorem~\ref{si:thm-single} uses $\nu(H)$ directly.

The same weighted enumerator gives an exponentially stronger converse at high output noise. Fix $\theta$ and an ideal record $f$ with $\pi(f)>0$, and let $\Delta_f=\mathcal D_p^{\otimes m}(\rho_{\theta|f}-I/2^m)$. With $q=1-p$, endpoint depolarization multiplies each term indexed by $h$ in Eq.~\eqref{si:eq-expansion} by $q^{\wt(h)}$. For fixed $\theta$, the ideal-record states $\tilde\sigma_\theta=\sum_f\pi(f)\ket f\bra f\otimes\mathcal D_p^{\otimes m}(\rho_{\theta|f})$ and $\tilde\sigma_0=\sum_f\pi(f)\ket f\bra f\otimes I/2^m$ are jointly diagonal in the product basis $\{\ket f\otimes\ket x_\theta\}$, and Pauli orthogonality gives the exact one-copy Pearson $\chi^2$ divergence (and trace-norm bound)
\begin{equation}
 \chi^2(\tilde\sigma_\theta\|\tilde\sigma_0)=\sum_{0\ne h\in H}q^{2\wt(h)},\qquad
 \norm{\Delta_f}_1\le2^{m/2}\norm{\Delta_f}_2=\left(\sum_{0\ne h\in H}q^{2\wt(h)}\right)^{1/2}\le\sqrt{\nu(H)}\le e^{-m/128}
 \label{si:eq-code-high-noise}
\end{equation}
for $q^2\le2/3$ (i.e.\ $p\ge1-\sqrt{2/3}\approx0.1835$), where $\chi^2(\tilde\sigma_\theta\|\tilde\sigma_0)\le\nu(H)\le e^{-m/64}$. Because $1+\chi^2$ multiplies across $T$ independent copies, $1+\chi^2(\tilde\sigma_\theta^{\otimes T}\|\tilde\sigma_0^{\otimes T})=[1+\chi^2(\tilde\sigma_\theta\|\tilde\sigma_0)]^T\le[1+\nu(H)]^T$. Output noise on the records and any $T$-copy collective quantum measurement producing a binary decision with alternative acceptance $u\ge2/3$ and null acceptance $v\le1/3$ obey data processing, while $\chi^2(\mathrm{Bern}(u)\|\mathrm{Bern}(v))=(u-v)^2/[v(1-v)]\ge1/2$ (attained at $u=2/3,v=1/3$). Thus even a collective measurement that knows $\theta$ and receives noiseless records requires
\begin{equation}
 N_Q\ge\frac{\ln(3/2)}{\ln\bigl(1+\nu(H)\bigr)}\ge\ln\!\Bigl(\frac32\Bigr)\,e^{m/64}
 \label{si:eq-high-noise-nq}
\end{equation}
copies at $p\ge1-\sqrt{2/3}$. In this regime, returning the known null also achieves any fixed trace-norm accuracy on the entire promised family without samples for sufficiently large $m$.

\subsection{The configuration model}
\label{si:code-config}
We draw $A$ from the $(60,64)$-regular bipartite configuration model~\cite{Bollobas1980Probabilistic,Richardson2008Modern}, the usual ensemble of regular low-density parity-check codes~\cite{Gallager1962Low,Richardson2008Modern}. Each of the $m$ variable vertices carries $60$ half-edges, each of the $M$ check vertices carries $64$, and a uniformly random perfect matching pairs the $60m=64M$ half-edges of the two sides. Multiple edges are allowed, and the entry $A_{ci}$ is the number of edges between check $c$ and variable $i$ modulo $2$. Row and column weights stay at most $64$ and $60$. Each edge later becomes one CNOT, and an even number of CNOTs between the same two qubits may be kept or canceled.

Fix $v\in\mathbb F_2^m$ of weight $w$ and let $\delta=w/m$. The vector lies in $H$ exactly when each check receives an even number of the $60w$ half-edges of $\operatorname{supp}v$. These half-edges are matched to a uniformly random set of $60w$ among the $60m$ check half-edges. Counting the sets that meet each check in an even number of half-edges, we obtain the exact probability
\begin{equation}
 \Pr[v\in H]=\frac{[x^{60w}]\,g(x)^M}{\binom{60m}{60w}},\qquad g(x)=\frac{(1+x)^{64}+(1-x)^{64}}2 ,
 \label{si:eq-config-exact}
\end{equation}
where $[x^k]$ extracts the coefficient of $x^k$. This is the standard count behind the weight distributions of regular ensembles. For $0<\delta<1$ we bound the coefficient by $g(x)^Mx^{-60w}$ at $x=\delta/(1-\delta)$ (since $g(x)^M$ has nonnegative coefficients), and the binomial coefficient from below by $e^{60m\,h(\delta)}/(60m+1)$, where $h(\delta)=-\delta\ln\delta-(1-\delta)\ln(1-\delta)$ is the entropy in nats. The lower bound uses no Stirling approximation, because in $1=\sum_{j=0}^{60m}\binom{60m}j\delta^j(1-\delta)^{60m-j}$ the consecutive ratio $\frac{60m-j}{j+1}\frac{\delta}{1-\delta}$ makes $j=60w$ a largest summand among the $60m+1$ terms. With $1+x=(1-\delta)^{-1}$ and $1-x=(1-2\delta)(1-\delta)^{-1}$ the entropy factors cancel, and
\begin{equation}
 \Pr[v\in H]\le(60m+1)\,Q(\delta)^M,\qquad Q(\delta)=\frac{1+(1-2\delta)^{64}}2 .
 \label{si:eq-config-bound}
\end{equation}
At $\delta=1$ the bound holds with $Q(1)=1$, as the limit of Eq.~\eqref{si:eq-config-bound} or directly. Every check has even degree, which puts the all-ones vector in $H$ with probability one, and its contribution $(2/3)^m$ to $\nu(H)$ is exponentially small.

With $\binom mw\le e^{m\,h(\delta)}$ vectors of weight $w$, the expected contribution of weight $w$ to $\nu(H)$ obeys
\begin{equation}
 \mathbb E\Bigl[\sum_{v\in H,\ \operatorname{wt}(v)=w}\Bigl(\frac23\Bigr)^{w}\Bigr]\le(60m+1)\,e^{mF(\delta)},\qquad
 F(\delta)=h(\delta)+\delta\ln\frac23+\frac{15}{16}\ln Q(\delta) .
 \label{si:eq-layer}
\end{equation}

\subsection{No light codewords}
\label{si:code-small}
The entropy bound alone is insufficient at very small weights, where we instead count the neighboring checks. Let $\delta_0=1/1024$. If the indicator of a set $S$ of $w$ variables lies in $H$, each check meeting $S$ receives a positive even number of its $60w$ half-edges. Thus $S$ has at most $30w$ neighboring checks. For $w\le\delta_0m$ we have $30w\le M$, and some set $J$ of exactly $30w$ checks contains all of them. The $60w$ half-edges of $S$ then land in the $1920w$ half-edges of $J$. Sampling without replacement, this event has probability at most $[1920w/(60m)]^{60w}=(32w/m)^{60w}$. A union bound over $S$ and $J$, with $\binom mw\le(em/w)^w$ and $\binom M{30w}\le[eM/(30w)]^{30w}=[em/(32w)]^{30w}$, yields
\begin{equation}
 \Pr\bigl[\exists\,v\in H:\operatorname{wt}(v)=w\bigr]\le\binom mw\binom M{30w}\Bigl(\frac{32w}m\Bigr)^{60w}\le\Bigl[\Gamma\Bigl(\frac wm\Bigr)^{29}\Bigr]^w,\qquad \Gamma=e(32e)^{30} .
 \label{si:eq-small-union}
\end{equation}
The constant obeys $r:=\Gamma\delta_0^{29}=e^{31}2^{-140}<2.09\times10^{-29}<1$. For every $1\le w\le w_0:=\lfloor\delta_0m\rfloor$ one has $w/m\le\delta_0$, hence $\Gamma(w/m)^{29}\le r$. Summing Eq.~\eqref{si:eq-small-union} directly as a geometric series gives, uniformly for every $m\ge2048$,
\begin{equation}
 \Pr\bigl[\exists\,v\in H:0<\operatorname{wt}(v)\le\delta_0m\bigr]\le\sum_{w=1}^{w_0}r^w<\frac r{1-r}<2.09\times10^{-29} .
 \label{si:eq-small-vanish}
\end{equation}

\subsection{All other weights}
\label{si:code-high}
\begin{lemma}[Exponent]
\label{si:lem-exponent}
The exponent of Eq.~\eqref{si:eq-layer} obeys $F(\delta)\le-1/32$ for all $\delta\in[\delta_0,1]$.
\end{lemma}
\begin{proof}
We cover $[\delta_0,1]$ by four intervals, on each of which the bound reduces to a strict inequality between explicit numbers.

\emph{(i) $\delta\in[\delta_0,1/128]$.} From $(1-2\delta)^{64}\le e^{-128\delta}$ and $\ln\cosh y\le y^2/2$,
\begin{equation}
 \ln Q(\delta)\le\ln\frac{1+e^{-128\delta}}2=-64\delta+\ln\cosh(64\delta)\le-64\delta+2048\delta^2\le-48\delta ,
 \label{si:eq-interval-one}
\end{equation}
where the last step uses $\delta\le1/128$. The entropy obeys $h(\delta)\le\delta\ln(e/\delta)\le(1+10\ln2)\,\delta<8\delta$ for $\delta\ge2^{-10}$. Together, $F(\delta)<(8+\ln\frac23-45)\,\delta<-37\delta\le-37/1024<-1/32$.

\emph{(ii) $\delta\in[1/128,1/10]$.} The function $Q$ decreases on $[0,1/2]$. The function $h(\delta)+\delta\ln\frac23$ increases for $\delta<2/5$, where its derivative $\ln[(1-\delta)/\delta]+\ln\frac23$ is positive. With $Q(\delta)\le Q(1/128)$ and $(63/64)^{64}\le e^{-1}$ we obtain
\begin{equation}
 F(\delta)\le h\Bigl(\frac1{10}\Bigr)+\frac1{10}\ln\frac23+\frac{15}{16}\ln\frac{1+e^{-1}}2\approx-0.0716<-0.07 .
 \label{si:eq-interval-two}
\end{equation}

\emph{(iii) $\delta\in[1/10,9/10]$.} Here $|1-2\delta|\le4/5$, and the maximum of $h(\delta)+\delta\ln\frac23$ over $[0,1]$ is $\ln(1+\frac23)=\ln\frac53$, attained at $\delta=2/5$. Both facts together yield
\begin{equation}
 F(\delta)\le\ln\frac53-\frac{15}{16}\ln2+\frac{15}{16}\ln\Bigl[1+\Bigl(\frac45\Bigr)^{64}\Bigr]\approx-0.1390<-0.13 .
 \label{si:eq-interval-three}
\end{equation}

\emph{(iv) $\delta\in[9/10,1]$.} Here $Q\le1$, and $h(\delta)+\delta\ln\frac23$ decreases for $\delta>2/5$. With $h(9/10)=h(1/10)$,
\begin{equation}
 F(\delta)\le h\Bigl(\frac1{10}\Bigr)+\frac9{10}\ln\frac23\approx-0.0398<-0.039 .
 \label{si:eq-interval-four}
\end{equation}
All four bounds lie below $-1/32=-0.03125$.
\end{proof}

Let $\nu_{\rm high}(H)$ be the part of $\nu(H)$ from vectors of weight greater than $\delta_0m$. For every $m\ge2048$, the integer weight range $\{\lfloor\delta_0m\rfloor+1,\dots,m\}$ contains at most $m-1<m$ weights, each obeying $\delta=w/m\in[\delta_0,1]$. Summing Eq.~\eqref{si:eq-layer} over these weights with Lemma~\ref{si:lem-exponent} and applying Markov's inequality give
\begin{equation}
 \mathbb E\,\nu_{\rm high}(H)\le m(60m+1)\,e^{-m/32},\qquad
 \Pr\bigl[\nu_{\rm high}(H)>e^{-m/64}\bigr]\le g_{\rm high}(m):=m(60m+1)\,e^{-m/64}.
 \label{si:eq-high}
\end{equation}
For $m\ge2048$, $\frac d{dm}\ln g_{\rm high}(m)=\frac1m+\frac{60}{60m+1}-\frac1{64}<\frac2m-\frac1{64}\le-\frac{15}{1024}<0$, so $g_{\rm high}(m)$ decreases strictly on $[2048,\infty)$ and satisfies $g_{\rm high}(m)\le g_{\rm high}(2048)=2048\times122{,}881\,e^{-32}<3.19\times10^{-6}$.

\begin{proof}[Proof of Proposition~\ref{si:prop-code}]
The weight bounds and $r_H\ge m/16+1$ hold for every configuration. For every $m\ge2048$ divisible by $16$, Eqs.~\eqref{si:eq-small-vanish} and~\eqref{si:eq-high} bound the union probability that $H$ contains a nonzero vector of weight at most $\delta_0m$ or obeys $\nu_{\rm high}(H)>e^{-m/64}$ by $2.09\times10^{-29}+3.19\times10^{-6}<3.20\times10^{-6}<1$. Outside this event $\nu(H)=\nu_{\rm high}(H)\le e^{-m/64}$, so at least one valid configuration exists for every $m\ge2048$ divisible by $16$.
\end{proof}
Fix any qualifying configuration, for example the first in a fixed enumeration of configurations. This finite selection rule determines the matrix, which is then fixed and known to all learners and is specified by its $60m$ edges. The proof does not require an efficient deterministic certificate, and a uniformly random configuration qualifies with probability greater than $1-3.20\times10^{-6}$.

\subsection{Constant-depth preparation}
\label{si:code-prep}
\begin{lemma}[CNOT preparation]
\label{si:lem-cnot}
Prepare $M$ control qubits in $\ket+$ and $m$ data qubits in $\ket0$, apply one CNOT from check control $c$ to variable data qubit $i$ for each edge $\{c,i\}$ of the configuration, and discard the controls. The data qubits are left in
\begin{equation}
 \rho_{\mathsf C}=\frac1{|\mathsf C|}\sum_{c\in\mathsf C}\ket c\bra c .
 \label{si:eq-code-state}
\end{equation}
The circuit has $60m$ CNOTs, arranged in at most $127$ layers of gates on disjoint qubits.
\end{lemma}
\begin{proof}
Each CNOT adds the control bit $y_c$ to data bit $i$, once per edge, and the state before discarding is $2^{-M/2}\sum_{y\in\mathbb F_2^M}\ket y\otimes\ket{yA}$. Discarding the controls leaves $2^{-M}\sum_y\ket{yA}\bra{yA}$. The map $y\mapsto yA$ reaches each vector of $\operatorname{row}A=\mathsf C$ exactly $2^{M-\operatorname{rank}A}$ times, which is Eq.~\eqref{si:eq-code-state}. Controls are never targets and data qubits never controls, and all the CNOTs commute. A layer is a set of edges without a common endpoint. The multigraph has maximum degree $64$, each edge shares an endpoint with at most $2(64-1)=126$ others, and a greedy edge coloring uses at most $127$ colors. K\"onig's edge-coloring theorem for bipartite multigraphs lowers this to $64$ layers~\cite{Konig1916Graphen}. The two bounds are compatible, and Sec.~\ref{si:bus} uses the conservative bound of $127$ CNOT layers.
\end{proof}
The CNOTs couple qubits that are far apart in any fixed-dimensional layout, and the fault-tolerant compilers of Secs.~\ref{si:bus} and~\ref{si:planar-extension} localize them. Each nonzero row of $A$ is a codeword of weight at most $64$. Such low-weight codewords are compatible with the distance-to-code test of Remark~\ref{si:rem-distance}. The dual dimension $r_H\ge m/16+1$ meets the hypotheses of Propositions~\ref{si:prop-bell} and~\ref{si:prop-affine}, where the radius-$\tau m$ neighborhood of $\mathsf C$ covers at most a fraction $2^{-r_H}\sum_{j\le\tau m}\binom mj$ of $\mathbb F_2^m$. Proposition~\ref{si:prop-code} and Theorem~\ref{si:thm-single} together bound the single-copy sample complexity of the record-coded family on this code by
\begin{equation}
 N_C\ge\frac15\,e^{m/64} .
 \label{si:eq-nc-sparse}
\end{equation}

\begin{remark}[Dual-rate ceiling and explicit constructions]
\label{si:rem-code-limits}
(i) For any linear code $\mathsf C\subset\mathbb F_2^m$ with $H=\mathsf C^\perp$, the MacWilliams identity~\cite{MacWilliams1977Theory} gives
\[
 1+\nu(H)=\sum_{h\in H}\Bigl(\frac23\Bigr)^{\operatorname{wt}(h)}
 =2^{r_H}\Bigl(\frac56\Bigr)^m\sum_{c\in\mathsf C}\Bigl(\frac15\Bigr)^{\operatorname{wt}(c)}
 \ge2^{r_H}\Bigl(\frac56\Bigr)^m,
\]
so $\nu(H)=o(1)$ requires $r_H/m\le\log_2(6/5)+o(1)\approx0.26303$. Conversely, for a uniformly random binary matrix $A\in\mathbb F_2^{M\times m}$ of rate $R=M/m>\log_2(5/3)\approx0.73697$, $\mathbb E[\nu(H)]=2^{-M}[(5/3)^m-1]$, approaching this dual-rate ceiling from below (exploited on the planar crossbar in Sec.~\ref{si:cb-ag-dense}).
(ii) Both dimensions admit deterministic polynomial-time code constructions without probabilistic existence arguments: in 2D the planar crossbar accepts any explicit binary linear code directly (including the Golay--algebraic-geometry tower of Sec.~\ref{si:cb-ag-dense}), while in 3D one can start from an explicit bounded-degree expander code $H_0$ of linear minimum distance $\delta m$~\cite{Sipser1996Expander} and append weight-one parity-check rows on an information set of $H_0$ to reduce its dimension to $r_H=\lfloor\epsilon m\rfloor$ with a fixed $0<\epsilon<\liminf_m\dim(H_0)/m$ obeying $\epsilon\ln2<\delta\ln(3/2)$, preserving bounded row/column degrees and yielding $\nu(H)\le e^{-\Omega(m)}$. To match the smaller dual rate in the Bell test, choose $0<\tau<1/2$ with $\mathrm h_2(\tau)<\epsilon$ and a fixed pair count $P$ with $P[\epsilon-\mathrm h_2(\tau)]>\log_2 3$; taking the bus noise threshold sufficiently small makes the one-copy residual exceed $\lfloor\tau m/2\rfloor$ with probability $o(1)$ by the same bounded-degree layer-wise counting as in Sec.~\ref{si:bus-close}, giving constant-copy Bell testing with constants determined by $(\epsilon,\delta)$.
\end{remark}

\section{A task-specific planar gauge crossbar}
\label{si:sec-crossbar}
Because the record-coded family~\eqref{si:eq-family} is dephased in the computational basis before the hidden rotations $V_\theta$ act, internal $Z$ faults commute into that dephasing and need not be corrected coherently. Exploiting this task-specific structure, we construct a single-scale planar gauge crossbar of depth $9$ and output size $n=\Theta(m^2\log^2 m)$ (with total spatial qubits $N_{\rm sp}=\Theta(m^2\log^2 m)$) without concatenation, matching the planar lower bound $\Omega(m^2)$ of Theorem~\ref{si:thm-geometric-overhead} up to $\log^2 m$ (Sec.~\ref{si:planar-extension} later gives an alternative concatenated planar route). We prove explicit thresholds both for output depolarization and for correlated circuit-level Pauli faults with Pauli-noisy Bell receivers, and then establish Theorem~3 of the main text on the same architecture.

\begin{figure}[ht]
\centering
\includegraphics[width=0.82\textwidth]{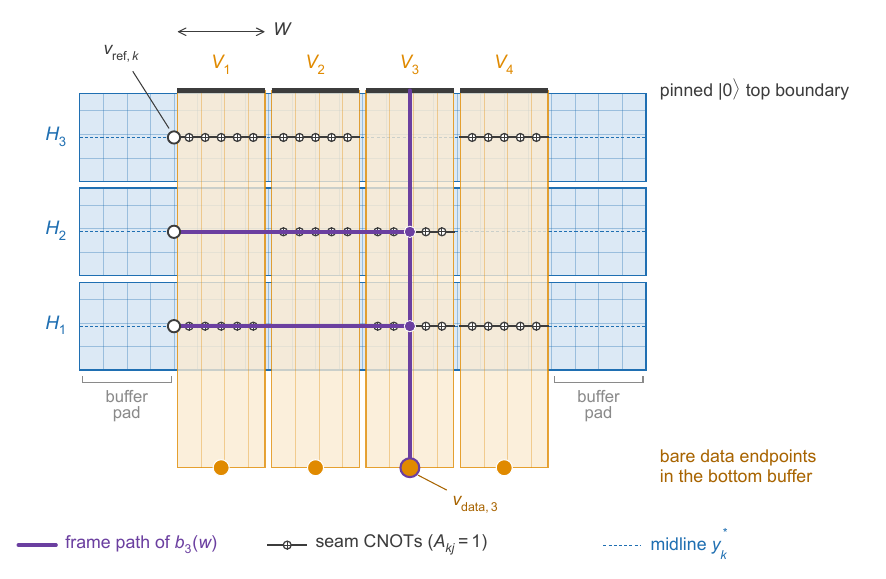}
\caption{Global geometry of the planar gauge crossbar (schematic, with $m=4$ vertical and $M=3$ horizontal strips, where one unit is the strip width $W$). Horizontal strips $H_k$ (Layer~1, blue) span the full width, including the left and right buffer pads. Vertical strips $V_j$ (Layer~2, orange) span the full height, with pinned top boundaries (thick bars) and bare data endpoints $v_{{\rm data},j}$ at the bottom of the bottom buffer. At each active crossing ($A_{kj}=1$), $W+1$ seam CNOTs along the midline $y_k^*$ copy Layer-1 vertex values into the vertical edge records of $V_j$. The purple path is the frame $b_3(w)$ of Eq.~\eqref{si:cb-eq-frame}: the vertical sum along column $x_3^*$ plus one horizontal branch from $v_{{\rm ref},k}$ to the crossing for each active $k$. Telescoping cancels the crossing-vertex values and leaves $x_3+(y_{\rm ref}A)_3$ [Proposition~\ref{si:cb-prop-cohom}(ii)].}
\label{si:fig-crossbar}
\end{figure}

The mechanism has three steps, from local edge records to an offline frame to the cancellation of crossing terms. The free vertex spins start in $\ket+$ and the work vertices are discarded after dephasing, so the computational-basis vertex string is uniformly random. The edge records on each horizontal strip are domain walls of the horizontal strip spins, fixing each horizontal strip up to one global flip, while each vertical edge at an active seam also records the crossing horizontal control bit (Proposition~\ref{si:cb-prop-cohom}(i)). For each column $j$, the offline frame sums records along one vertical path and one horizontal branch for each active crossing ($A_{kj}=1$), so the endpoint bit at the bottom of the vertical strip equals this frame up to a codeword determined by the unknown reference spins (Proposition~\ref{si:cb-prop-cohom}(ii) and (iii) and Fig.~\ref{si:fig-crossbar}). The learner evaluates this frame offline from the noisy records after two-stage planar matching (Sec.~\ref{si:cb-peierls}). A residual droplet that covers a crossing vertex enters both the horizontal branch and the vertical path and cancels modulo $2$ (Lemma~\ref{si:cb-lem-droplet}). The remaining failures are long error contours, controlled by a Peierls count over fixed edge-disjoint witnesses, and local flips near the bottom pads and endpoints (Proposition~\ref{si:cb-prop-peierls}). Section~\ref{si:cb-circuit-noise} repeats the argument for circuit-level faults. Figure~2(c) of the main text shows one crossing, Fig.~2(d) illustrates the horizontal-cut width lower bound (Proposition~\ref{si:cb-prop-logwidth}), and Fig.~\ref{si:fig-crossbar} shows the global geometry.

\begin{theorem}[Planar gauge-crossbar separation]
\label{si:cb-thm-main}
Fix $A_*:=4.20$ and $p_*:=9.0\times10^{-4}$. For every $m\ge2048$ divisible by $16$, let $A\in\mathbb F_2^{M\times m}$ ($M=15m/16$) be the sparse matrix of Proposition~\ref{si:prop-code} and set the even strip width $W(m):=2\lceil\frac12A_*\ln m\rceil$. There is a known family of nearest-neighbor sources $\{\mathcal C_\theta\}$ and $\mathcal C_0$ on the square lattice $\mathbb Z^2$, of constant depth, constant site multiplicity, product initial states, no postselection and no classical feedback, independent of $p$ and emitting
\begin{equation}
 n(m)=\frac{15}{4}A_*^2\,m^2\ln^2m\,\bigl(1+o(1)\bigr)=\Theta(m^2\log^2m)
 \label{si:cb-eq-size}
\end{equation}
qubits ($N_{\rm sp}(m)=\frac{45}{8}A_*^2m^2\ln^2m(1+o(1))$ total spatial qubits including discarded work vertices), such that for every fixed output-depolarization strength $0<p\le p_*$ and all sufficiently large $m$ divisible by $16$,
\begin{equation}
 N_Q\le64,\qquad
 N_C\ge\frac15e^{m/64}=\frac15\exp\Bigl[\frac{c_m}{64}\frac{\sqrt n}{\ln n}\bigl(1+o(1)\bigr)\Bigr],\qquad
 c_m:=\frac{4}{\sqrt{15}\,A_*}\approx0.245904,
 \label{si:cb-eq-main}
\end{equation}
with $\norm{\sigma_\theta-\sigma_0}_1\ge2-O(m^{-1.089}\ln^2m)-e^{-\Omega(m)}\to2$ and fully separable ideal and noisy outputs.
\end{theorem}

\subsection{Buffered bilayer geometry, constant-depth circuit and exact coset cohomology}
\label{si:cb-circuit}
Fix an even strip width $W\ge2$ ($W\ge6$ for the decoding and gauge-symmetry bounds below) and macro-grid dimensions $L_x:=(m+2)W$ and $L_y:=(M+1)W$ on $\Lambda_{\rm 2D}=\{0,\dots,L_x\}\times\{0,\dots,L_y\}$. On Layer~1, for each $k\in\{1,\dots,M\}$, horizontal strip $H_k$ occupies $V(H_k)=\{0,\dots,L_x\}\times\{kW,\dots,(k+1)W\}$ with horizontal and vertical edge sets $E_h(H_k),E_v(H_k)$, midline coordinate $y_k^*:=kW+W/2$, and reference vertex $v_{{\rm ref},k}:=(W,y_k^*,1)$, where $x\in[0,W]$ and $x\in[(m+1)W,(m+2)W]$ form width-$W$ left and right buffer pads while $y\in[0,W]$ contains no horizontal strip. On Layer~2, for each $j\in\{1,\dots,m\}$, vertical strip $V_j$ occupies $V(V_j)=\{jW,\dots,(j+1)W\}\times\{0,\dots,L_y\}$ with edge sets $E_h(V_j),E_v(V_j)$, top boundary path $\partial_{\rm top}V_j$ formed by the vertices $V(\partial_{\rm top}V_j):=\{(x,L_y,2):jW\le x\le(j+1)W\}$ and the horizontal edges $E(\partial_{\rm top}V_j)$ joining consecutive vertices, bottom buffer square $[jW,(j+1)W]\times[0,W]$, and bare data endpoint $v_{{\rm data},j}:=(x_j^*,0,2)$ at $x_j^*:=jW+W/2$. Adjacent strips use disjoint qubit registers; accordingly we form the disjoint unions $V^{(1)}:=\bigsqcup_{k=1}^M V(H_k)$, $V^{(2)}:=\bigsqcup_{j=1}^m V(V_j)$, $V_{\rm free}^{(2)}:=\bigsqcup_{j=1}^m(V(V_j)\setminus V(\partial_{\rm top}V_j))$, $E^{(1)}:=\bigsqcup_{k=1}^M(E_h(H_k)\cup E_v(H_k))$, and $E^{(2)}:=\bigsqcup_{j=1}^m(E_h(V_j)\cup E_v(V_j))$ so that shared strip-border coordinates index distinct physical registers. Co-locating each vertex qubit with its east and north edge-record ancillas on the same square-lattice site $(x,y)\in\Lambda_{\rm 2D}$ places at most $10$ qubits per site across both layers ($5$ per layer at strip-border corners) so that every gate in Steps~1--9 acts on-site or between nearest-neighbor sites.

Starting from $\ket0$ on all registers, $\mathcal C_\theta$ executes nine local steps:
\begin{enumerate}
\item \emph{Step~1 (product initialization):} Apply Hadamard gates to every vertex $v\in V^{(1)}$ (no boundary pinning on Layer~1) and to every free Layer-2 vertex $v\in V_{\rm free}^{(2)}$, leaving $V(\partial_{\rm top}V_j)$ and all edge record ancillas $e\in E^{(1)}\cup E^{(2)}$ in $\ket0$.
\item \emph{Steps~2--5 (intra-strip edge parities):} Across four disjoint directional matchings (left, right, bottom and top endpoints of edges, running Layers~1 and~2 in parallel), apply $\mathrm{CNOT}_{u\to e}$ and $\mathrm{CNOT}_{v\to e}$ for every $e=(u,v)\in E^{(1)}\cup E^{(2)}$.
\item \emph{Steps~6--7 (full-row midline seam CNOTs):} For each $(k,j)$ with $A_{kj}=1$, apply $W+1$ inter-layer CNOTs across the full width of $V_j$ along $y_k^*$,
\begin{equation}
 \mathrm{CNOT}_{(x,y_k^*,1)\to e_v^{(2)}(x,y_k^*)},\qquad jW\le x\le(j+1)W,
 \label{si:cb-eq-seam-cnot}
\end{equation}
where $e_v^{(2)}(x,y_k^*)=((x,y_k^*,2),(x,y_k^*+1,2))\in E_v(V_j)$, scheduling odd $j$ at Step~6 and even $j$ at Step~7 so shared border vertices $x=(j+1)W$ act in at most one gate per step.
\item \emph{Step~8 (dephasing and work disposal):} Dephase all edge records $E^{(1)}\cup E^{(2)}$ and endpoints $\{v_{{\rm data},j}\}_{j=1}^m$ in the $Z$ basis, and discard $(V^{(1)}\cup V^{(2)})\setminus\{v_{{\rm data},1},\dots,v_{{\rm data},m}\}$.
\item \emph{Step~9 (endpoint rotation or null reset):} $\mathcal C_\theta$ applies the hidden rotation $\ket{x_j}\mapsto\ket{x_j}_{\theta_j}$ to $v_{{\rm data},j}$, whereas $\mathcal C_0$ replaces each $v_{{\rm data},j}$ by $I/2$.
\end{enumerate}

Let $r=(r^{(1)},r^{(2)})\in\mathbb F_2^{V^{(1)}}\times\mathbb F_2^{V_{\rm free}^{(2)}}$ be the computational-basis vertex string (with $r^{(2)}\equiv0$ on $V(\partial_{\rm top}V_j)$). Throughout, $(\delta r)_{uv}=r_u+r_v$ denotes the coboundary of a vertex string on the edge $uv$, and $(\mathrm dw)_\square=\sum_{e\in\partial\square}w_e$ denotes the plaquette sum of an edge string, so that $\mathrm d\delta=0$. After Step~7 the noiseless record $w=(w^{(1)},w^{(2)})=\delta_{\rm coupled}(r)$ obeys $w_e^{(1)}=(\delta r^{(1)})_e$, $w_e^{(2)}=(\delta r^{(2)})_e$ off active seams, and $w_{e_v^{(2)}(x,y_k^*)}^{(2)}=r_{(x,y_k^*)}^{(2)}+r_{(x,y_k^*+1)}^{(2)}+A_{kj}r_{(x,y_k^*)}^{(1)}$. On each Layer-1 plaquette $\square$, define $(\mathrm d_{\rm coupled}w)_\square:=(\mathrm dw^{(1)})_\square$, which vanishes identically on $w=\delta_{\rm coupled}(r)$. On any Layer-2 unit plaquette $\square=\square_{(x,y)}^{(2)}$ ($jW\le x<(j+1)W$, $0\le y<L_y$) with $y=y_k^*$ and $A_{kj}=1$, both vertical boundary edges $e_v^{(2)}(x,y_k^*)$ and $e_v^{(2)}(x+1,y_k^*)$ receive Layer-1 CNOTs, whose sum $r_{(x,y_k^*)}^{(1)}+r_{(x+1,y_k^*)}^{(1)}$ equals the public horizontal edge record $w_{e_h^{(1)}(x,y_k^*)}^{(1)}$. Every Layer-2 plaquette therefore satisfies the deterministic five-body gauge identity
\begin{equation}
 (\mathrm d_{\rm coupled}w)_\square:=(\mathrm dw^{(2)})_\square+\sum_{k=1}^{M}\mathbf 1_{\{y=y_k^*\}}A_{kj}\,w_{e_h^{(1)}(x,y_k^*)}^{(1)}=0,
 \label{si:cb-eq-gauge}
\end{equation}
so active seams introduce no unrecorded plaquette defect. Define the linear frame map $b:\mathbb F_2^{E^{(1)}\cup E^{(2)}}\to\mathbb F_2^m$ by
\begin{equation}
 b_j(w):=\sum_{y=0}^{L_y-1}w_{e_v^{(2)}(x_j^*,y)}^{(2)}+\sum_{k:A_{kj}=1}\sum_{x=W}^{x_j^*-1}w_{e_h^{(1)}(x,y_k^*)}^{(1)},\qquad j=1,\dots,m.
 \label{si:cb-eq-frame}
\end{equation}

\begin{proposition}[Exact cohomology and conditional coset uniformity]
\label{si:cb-prop-cohom}
For every binary matrix $A\in\mathbb F_2^{M\times m}$:
\begin{enumerate}
\item[(i)] Fixing the deterministic zero top-boundary records $w_{e_h^{(2)}(x,L_y)}^{(2)}\equiv0$, one has $\ker\mathrm d_{\rm coupled}=\operatorname{im}\delta_{\rm coupled}$ and $\dim\ker\delta_{\rm coupled}=M$.
\item[(ii)] For every $r=(r^{(1)},r^{(2)})$, setting $y_{{\rm ref},k}(r):=r_{(W,y_k^*)}^{(1)}$ and $x_j(r):=r_{(x_j^*,0)}^{(2)}$ gives $x(r)+b(\delta_{\rm coupled}(r))=y_{\rm ref}(r)A\in\mathsf C$.
\item[(iii)] Under $r\sim\operatorname{Unif}(\mathbb F_2^{V^{(1)}\cup V_{\rm free}^{(2)}})$, for every realized record $w\in\operatorname{im}\delta_{\rm coupled}$ the conditional endpoint law is $P(x\mid w)=|\mathsf C|^{-1}\mathbf 1_{\{x\in\mathsf C+b(w)\}}$, so $\mathcal C_\theta$ and $\mathcal C_0$ prepare the exact states $\rho_\theta$ and $\rho_0$ of Eqs.~\eqref{si:eq-family} and~\eqref{si:eq-family-null}.
\end{enumerate}
\end{proposition}
\begin{proof}
(i) If $\kappa=(\kappa^{(1)},\kappa^{(2)})\in\ker\delta_{\rm coupled}$, connectedness of $H_k$ forces $\kappa^{(1)}|_{H_k}\equiv\xi_k\in\mathbb F_2$. On $V_j$, vanishing horizontal coboundaries make $\kappa^{(2)}|_{V_j}$ depend on $y$ alone, and integrating $\kappa_{(x,y)}^{(2)}+\kappa_{(x,y+1)}^{(2)}=\sum_{k=1}^{M}\mathbf 1_{\{y=y_k^*\}}A_{kj}\xi_k$ downward from $\kappa_{(x,L_y)}^{(2)}=0$ fixes $\kappa_{(x,y)}^{(2)}=\sum_{k:A_{kj}=1,\,y_k^*\ge y}\xi_k=:\psi_j(\xi)_y$ uniquely. Conversely, every $\xi\in\mathbb F_2^M$ defines a kernel element $\psi(\xi)$, so $\dim\ker\delta_{\rm coupled}=M$. Ordering plaquettes of $H_k$ upward and plaquettes of $V_j$ downward introduces a fresh horizontal edge at each step, making all $ML_xW+mWL_y$ checks of $\mathrm d_{\rm coupled}$ linearly independent. Letting $E_{\rm nt}:=(E^{(1)}\cup E^{(2)})\setminus\bigsqcup_{j=1}^m E(\partial_{\rm top}V_j)$ denote all non-top edges, subtracting this rank from $|E_{\rm nt}|=M[L_x(W+1)+(L_x+1)W]+m(2W+1)L_y$ gives $|V^{(1)}|+|V_{\rm free}^{(2)}|-M=\dim\operatorname{im}\delta_{\rm coupled}$, hence $\ker\mathrm d_{\rm coupled}=\operatorname{im}\delta_{\rm coupled}$ by $(\mathrm dw^{(1)})_\square=0$ and Eq.~\eqref{si:cb-eq-gauge}.

(ii) Telescoping $w_{e_v^{(2)}(x_j^*,y)}^{(2)}$ from $y=0$ to $L_y-1$ with $r_{(x_j^*,L_y)}^{(2)}=0$ gives $x_j(r)+\sum_{k:A_{kj}=1}r_{(x_j^*,y_k^*)}^{(1)}$, while telescoping $w_{e_h^{(1)}(x,y_k^*)}^{(1)}$ from $x=W$ to $x_j^*-1$ gives $y_{{\rm ref},k}(r)+r_{(x_j^*,y_k^*)}^{(1)}$, and adding the two sums cancels $r_{(x_j^*,y_k^*)}^{(1)}$ at every active crossing and yields $x(r)+b(w)=y_{\rm ref}(r)A$.

(iii) For $w=\delta_{\rm coupled}(r_0)$, the fiber $\delta_{\rm coupled}^{-1}(w)=\{r_0+\psi(\xi):\xi\in\mathbb F_2^M\}$ carries the uniform law over $\xi$. Since $y_k^*>0$ for all $k$, evaluating at $y=0$ gives $x(r_0+\psi(\xi))=b(w)+(y_{\rm ref}(r_0)+\xi)A$. As $\xi$ is uniform on $\mathbb F_2^M$, $u=y_{\rm ref}(r_0)+\xi$ is uniform on $\mathbb F_2^M$, and the surjective homomorphism $u\mapsto uA\in\mathsf C$ has equal-sized fibers of cardinality $2^{M-\operatorname{rank}A}$.
\end{proof}

\begin{proposition}[Logarithmic strip width is necessary on the crossbar]
\label{si:cb-prop-logwidth}
Consider the depth-$9$ planar gauge crossbar of Sec.~\ref{si:cb-circuit} for any binary generator matrix $A\in\mathbb F_2^{M\times m}$, even strip width $W\ge2$, and height $L_y=(M+1)W$, under output depolarization $\mathcal D_p^{\otimes n}$ at fixed $0<p<1$. Then every alternative $\theta\in\{\pm X,\pm Y,\pm Z\}^m$ satisfies
\begin{equation}
 \frac12\norm{\sigma_\theta-\sigma_0}_1\le m\bigl(1-p^{W+1}\bigr)^{L_y}\le m\exp\bigl(-L_y p^{W+1}\bigr).
 \label{si:cb-eq-logwidth}
\end{equation}
In particular, whenever $M=\Theta(m)$ at fixed $0<p<1$, any sub-logarithmic width $W=o(\log m)$ drives the trace distance to zero at most as $m\exp(-m^{1-o(1)})$, so bounded-error distinguishing with polynomially many copies requires $W=\Omega(\log m)$, matching the weak-noise output scaling $n=\Theta(m^2\log^2 m)$ of Theorem~\ref{si:cb-thm-main} up to constant factors within this layout.
\end{proposition}
\begin{proof}
Expand $\sigma_\theta=\mathcal D_p^{\otimes n}(\rho_\theta)$ and $\sigma_0=\mathcal D_p^{\otimes n}(\rho_0)$ by the random-replacement decomposition~\eqref{si:eq-replace} over the retained output set $S=S_{\rm rec}\sqcup S_{\rm end}$, where $S_{\rm rec}\subseteq E^{(1)}\cup E^{(2)}$ and $S_{\rm end}\subseteq\{v_{{\rm data},1},\dots,v_{{\rm data},m}\}$. Call column $j\in[m]$ \emph{cut} in $S$ if there exists a row $y_j\in\{0,\dots,L_y-1\}$ such that all $W+1$ vertical edges $\{e_v^{(2)}(x,y_j):jW\le x\le(j+1)W\}$ of $V_j$ lie in $S^c$. Let $\mathcal E_{\rm cut}$ be the event that every column $j\in[m]$ is cut.

For any fixed $S\in\mathcal E_{\rm cut}$ with witness heights $(y_1,\dots,y_m)$ and any shift $u\in\mathbb F_2^m$, define the involution $\tau_u$ on the free vertex string $r=(r^{(1)},r_{\rm free}^{(2)})$ by leaving $r^{(1)}$ unchanged and shifting $r_{(x,y')}^{(2)}\mapsto r_{(x,y')}^{(2)}+u_j$ for all $j\in[m]$, $jW\le x\le(j+1)W$, and $0\le y'\le y_j$ (every such vertex lies strictly below $\partial_{\rm top}V_j$ at $y'=L_y$, hence in $V_{\rm free}^{(2)}$). Because adjacent vertical strips use disjoint qubit registers, $\tau_u$ leaves all Layer-1 records and all horizontal edges of $V_j$ strictly unchanged; on vertical edges of $V_j$ (including active seams $y'=y_k^*$, where Layer-1 spins are unchanged), both endpoints shift equally for $y'<y_j$ and neither shifts for $y'>y_j$, so only the $W+1$ vertical edges at height $y_j$ toggle, all of which lie in $S^c$. Thus $w(\tau_u(r))_{S_{\rm rec}}=w(r)_{S_{\rm rec}}$ identically, while each endpoint bit $x_j(r)=r_{(x_j^*,0)}^{(2)}$ shifts to $x_j(r)+u_j$. Averaging over $u\sim\operatorname{Unif}(\mathbb F_2^m)$ preserves the uniform law of $r$ and maps the endpoint state on $S_{\rm end}$ to $(I/2)^{\otimes|S_{\rm end}|}$ for every $\theta$ (since $V_{\theta_j}(I/2)V_{\theta_j}^\dagger=I/2$), giving $\rho_{\theta,S}=\rho_{0,S}$ identically whenever $S\in\mathcal E_{\rm cut}$.

By convexity of trace distance in Eq.~\eqref{si:eq-replace}, $\frac12\norm{\sigma_\theta-\sigma_0}_1\le\Pr[S\notin\mathcal E_{\rm cut}]$. For each column $j$, the $L_y$ rows $y\in\{0,\dots,L_y-1\}$ use pairwise disjoint sets of $W+1$ vertical edges, each fully replaced independently with probability $p^{W+1}$, so column $j$ escapes a cut with probability $(1-p^{W+1})^{L_y}$. A union bound over $j\in[m]$ gives Eq.~\eqref{si:cb-eq-logwidth}. By subadditivity of trace distance, $T$-copy distinguishing with error $\le1/3$ requires $T\ge\frac1{3m}\exp(L_y p^{W+1})$, forcing $W=\Omega(\log m)$ whenever $T=\mathrm{poly}(m)$, $M=\Theta(m)$, and $0<p<1$ is fixed.
\end{proof}

\subsection{Two-stage planar matching, droplet cancellation and Peierls bounds}
\label{si:cb-peierls}
Under $\mathcal D_p^{\otimes n}$, each record flips independently with rate $\eta=p/2$, $\tilde w^{(\ell)}=w^{(\ell)}+\epsilon^{(\ell)}$, and each endpoint flips in $\{\ket{x_j}_{\theta_j}\}$ with rate $\eta$, $\tilde x_j=x_j+\epsilon_{{\rm end},j}$. To compute $\hat b(\tilde w)$ without feedback, the learner runs two-stage planar minimum-weight perfect matching (MWPM)~\cite{Dennis2002Topological}:
\begin{enumerate}
\item[(1)] \emph{Stage~1:} On each $H_k$, compute $s^{(1)}=\mathrm d\tilde w^{(1)}$ and find a minimum-weight $\hat\epsilon^{(1)}\subseteq E(H_k)$ with $\mathrm d\hat\epsilon^{(1)}=s^{(1)}$ in the dual graph $G_{H_k}^*$ (all four boundaries open to the exterior sink $v_\infty^*$), setting $\hat w^{(1)}:=\tilde w^{(1)}+\hat\epsilon^{(1)}$.
\item[(2)] \emph{Stage~2:} On each $V_j$, zero the top-boundary records to form $\tilde w^{(2,0)}=w^{(2)}+\epsilon_{\rm int}^{(2)}$ ($\epsilon_{\rm int}^{(2)}|_{E(\partial_{\rm top}V_j)}\equiv0$), compute $s_\square^{\rm corr}:=(\mathrm d\tilde w^{(2,0)})_\square+\sum_{k=1}^{M}\mathbf 1_{\{y=y_k^*\}}A_{kj}\,\hat w_{e_h^{(1)}(x,y_k^*)}^{(1)}$, find a minimum-weight $\hat\epsilon_{\rm int}^{(2)}\subseteq E(V_j)\setminus E(\partial_{\rm top}V_j)$ matching $s^{\rm corr}$ in $G_{V_j}^*$ (left, right and bottom boundaries open to $v_\infty^*$, top boundary $y=L_y$ reflecting), and set $\hat w^{(2)}:=\tilde w^{(2,0)}+\hat\epsilon_{\rm int}^{(2)}$ and $\hat b(\tilde w):=b(\hat w^{(1)},\hat w^{(2)})$.
\end{enumerate}

\begin{lemma}[Cancellation of local Stage-1 seam droplets]
\label{si:cb-lem-droplet}
On every sample path, (i) $\Delta^{(1)}:=\epsilon^{(1)}+\hat\epsilon^{(1)}=\delta\phi^{(1)}$ on each $H_k$ for a vertex field $\phi^{(1)}:V(H_k)\to\mathbb F_2$, (ii) defining $J_{\phi^{(1)}}\subseteq E_v(V_j)$ on $V_j$ by $(J_{\phi^{(1)}})_{e_v^{(2)}(x,y_k^*)}:=A_{kj}\phi_{(x,y_k^*)}^{(1)}$ on midline seam rows ($y=y_k^*$) and $0$ on all other edges gives $s^{\rm corr}=\mathrm d(\epsilon_{\rm int}^{(2)}+J_{\phi^{(1)}})$, and (iii) $\Delta_{\rm eff}^{(2)}:=\epsilon_{\rm int}^{(2)}+J_{\phi^{(1)}}+\hat\epsilon_{\rm int}^{(2)}=\delta\phi^{(2)}$ for a unique $\phi^{(2)}:V(V_j)\to\mathbb F_2$ with $\phi^{(2)}|_{V(\partial_{\rm top}V_j)}\equiv0$, yielding
\begin{equation}
 x_j+\epsilon_{{\rm end},j}+\hat b_j(\tilde w)=(\tilde yA)_j+\phi_{v_{{\rm data},j}}^{(2)}+\epsilon_{{\rm end},j},\qquad
 \tilde y_k:=y_{{\rm ref},k}+\phi_{(W,y_k^*)}^{(1)}.
 \label{si:cb-eq-droplet}
\end{equation}
At each active crossing, the two occurrences of $\phi_{(x_j^*,y_k^*)}^{(1)}$ cancel modulo $2$. The reference-vertex terms add $\sum_{k=1}^{M}\phi_{(W,y_k^*)}^{(1)}A_{k,\cdot}$ to $y_{\rm ref}A$, so $\tilde yA\in\mathsf C$.
\end{lemma}
\begin{proof}
Since $H_k$ is simply connected with free boundaries, $\mathbb F_2$-cohomology $H^1(H_k,\mathbb F_2)=0$ gives $\Delta^{(1)}=\delta\phi^{(1)}$. Substituting $\hat w^{(1)}=w^{(1)}+\delta\phi^{(1)}$ and Eq.~\eqref{si:cb-eq-gauge} into $s_\square^{\rm corr}$ gives $(\mathrm d\epsilon_{\rm int}^{(2)})_\square+\sum_{k=1}^{M}\mathbf 1_{\{y=y_k^*\}}A_{kj}(\phi_{(x,y_k^*)}^{(1)}+\phi_{(x+1,y_k^*)}^{(1)})=\mathrm d(\epsilon_{\rm int}^{(2)}+J_{\phi^{(1)}})_\square$. Since $\Delta_{\rm eff}^{(2)}|_{E(\partial_{\rm top}V_j)}\equiv0$ and $\partial_{\rm top}V_j$ is a connected boundary path, relative cohomology $H^1(V_j,\partial_{\rm top}V_j,\mathbb F_2)=0$ then gives $\Delta_{\rm eff}^{(2)}=\delta\phi^{(2)}$ with $\phi^{(2)}|_{V(\partial_{\rm top}V_j)}\equiv0$. Inserting $\hat w^{(1)}=w^{(1)}+\delta\phi^{(1)}$ and $\hat w^{(2)}=w^{(2)}+J_{\phi^{(1)}}+\delta\phi^{(2)}$ into Eq.~\eqref{si:cb-eq-frame} contributes $\sum_{k:A_{kj}=1}\phi_{(x_j^*,y_k^*)}^{(1)}+\phi_{v_{{\rm data},j}}^{(2)}$ vertically and $\sum_{k:A_{kj}=1}(\phi_{(W,y_k^*)}^{(1)}+\phi_{(x_j^*,y_k^*)}^{(1)})$ horizontally, so adding the two sums cancels $\phi_{(x_j^*,y_k^*)}^{(1)}$ and proves Eq.~\eqref{si:cb-eq-droplet}.
\end{proof}

On an isolated width-$W$ strip, a fixed \emph{contour} (interior simple dual cycle or simple dual arc between open boundaries) of length $\ell\ge W+1$ lies in $\epsilon+\hat\epsilon$ only if $\ge\lceil\ell/2\rceil$ of its edges flip, with probability $\le(2\sqrt{\eta(1-\eta)})^\ell=(\sqrt{2p-p^2})^\ell$. Counting non-backtracking paths ($\mu_{\rm NB}=3$) gives exponential suppression of long contours for $p<1-\frac{2\sqrt2}{3}\approx0.05719$ ($p<1/18$ dropping $1-\eta$), while self-avoiding walk bounds~\cite{Alm1993Upper,Poenitz2000Improved} extend this sufficient range to $p\le0.07226$. Coupled bounds below use $\mu_{\rm NB}=3$.

\begin{proposition}[Coupled bilayer Peierls bound and bottom-pad residual]
\label{si:cb-prop-peierls}
Let $W\ge6$ be even, $\eta=p/2$, and $\tilde\mu(p):=3\sqrt{2p-p^2}$. Let $\mathcal E_1$ be the event that $\Delta^{(1)}$ has a contour of length $\ge W+1$ on some $H_k$. Fix an edge-disjoint contour decomposition $\Delta^{(1)}=\sum_\alpha C_\alpha^*$ on $H_k$: on $\neg\mathcal E_1$, set $\phi^{(1)}:=\sum_\alpha\phi_{C_\alpha^*}$, where $\phi_{C_\alpha^*}:V(H_k)\to\mathbb F_2$ indicates the enclosed pocket (interior cycle) or the component of $H_k\setminus C_\alpha^*$ disjoint from $M_k:=\{(x,y_k^*):W\le x\le(m+1)W\}$ (boundary arc), and fix $\delta\phi^{(1)}=\Delta^{(1)}$ via $\phi_{(0,kW)}^{(1)}=0$ on $\mathcal E_1$. With this $\phi^{(1)}$, let $\mathcal E_2$ be the event that $\Delta_{\rm eff}^{(2)}$ has a contour of length $\ge W+1$ on some $V_j$. For $z>1$ with $x:=z\tilde\mu(p)^2<1$, set
\begin{equation}
 \Lambda_{\rm seam}(p,z):=z\,\Pr[\operatorname{Bin}(4,\eta)\ge2]+\frac{z^2\tilde\mu(p)^6(2-x)}{3(1-x)^2},\qquad
 \mu_{\rm cb}(p,z):=3\Bigl(\frac{1-\eta}{\sqrt z}+\eta\sqrt z\Bigr)e^{\Lambda_{\rm seam}(p,z)}.
 \label{si:cb-eq-mu}
\end{equation}
Whenever $\mu_{\rm cb}(p):=\inf_{1<z<\tilde\mu(p)^{-2}}\mu_{\rm cb}(p,z)<1$ (which holds for all $0<p<p_0^{\rm crossbar}:=\sup\{p\in(0,1):\exists z\in(1,\tilde\mu(p)^{-2}),\ \mu_{\rm cb}(p,z)<1\}\approx0.00324467$, with certified bracket $0.003244<p_0^{\rm crossbar}\le0.00325$),
\begin{equation}
 \Delta_{\rm macro}:=\Pr[\mathcal E_1\cup\mathcal E_2]\le\frac{2M(m+3)W^2}{1-\tilde\mu(p)}\,\tilde\mu(p)^{W+1}+\frac{2m(M+2)W^2}{1-\mu_{\rm cb}(p)}\,\mu_{\rm cb}(p)^{W+1}.
 \label{si:cb-eq-macro}
\end{equation}
For each $j\in\{1,\dots,m\}$, define $F_j^{\rm bot}$ unconditionally as the bottom-pad witness event that some simple dual arc $\gamma^*$ of length $3\le\ell\le W$ in $G_{V_j}^*$ separates $v_{{\rm data},j}$ from $\partial_{\rm top}V_j$ with $|\epsilon^{(2)}\cap\gamma^*|\ge\lceil\ell/2\rceil$. Since $F_j^{\rm bot}$ depends only on $\epsilon^{(2)}|_{V_j}$ inside $[jW,(j+1)W]\times[0,W]$ ($y<W<\frac32W=y_1^*$, free of junctions), $F_1^{\rm bot},\dots,F_m^{\rm bot}$ are unconditionally mutually independent, $\{\phi_{v_{{\rm data},j}}^{(2)}=1\}\subseteq F_j^{\rm bot}$ holds on $\neg(\mathcal E_1\cup\mathcal E_2)$, and $\Pr[F_j^{\rm bot}]\le\eta_{\rm bot}(p)$ with
\begin{equation}
 \eta_{\rm bot}(p):=(3\eta^2-2\eta^3)+2(6\eta^2-8\eta^3+3\eta^4)+\sum_{\ell=5}^\infty\Bigl\lfloor\frac{\ell-1}2\Bigr\rfloor(\ell-2)\,3^{\ell-1}\bigl(4\eta(1-\eta)\bigr)^{\lceil\ell/2\rceil}.
 \label{si:cb-eq-etabot}
\end{equation}
\end{proposition}
\begin{proof}
For counting witnesses, split $v_\infty^*$ into boundary endpoints and stop open-boundary arcs at their first exit, giving $\le3$ non-backtracking interior choices per step and decomposing $\Delta^{(1)}$ into contours via $\mathrm d\Delta^{(1)}=0$. Each contour $C^*\subseteq\Delta^{(1)}$ has $|\epsilon^{(1)}\cap C^*|\ge\lceil|C^*|/2\rceil$ by Stage-1 optimality, and $<2(m+3)W^2\cdot3^\ell$ oriented witnesses of length $\ell\ge W+1$ per $H_k$ bound $\Pr[\mathcal E_1]$ in Eq.~\eqref{si:cb-eq-macro}. Each edge $e_h^{(1)}(x,y_k^*)$ of $M_k$ ($W\le x<(m+1)W$) borders plaquettes $(x,y_k^*-1)$ and $(x,y_k^*)$ at dual distance $\ge W/2$ from $y\in\{kW,(k+1)W\}$ and $\ge W+1$ from $x\in\{0,(m+2)W\}$, so any boundary arc crossing an edge of $M_k$ has length $\ge W/2+1+W/2=W+1$. On $\neg\mathcal E_1$, every $|C_\alpha^*|\le W$, keeping $M_k$ in one component of $H_k\setminus C_\alpha^*$ for each boundary arc so $\phi_{C_\alpha^*}$ is well-defined ($\delta\phi_{C_\alpha^*}=C_\alpha^*$, $\phi_{C_\alpha^*}|_{M_k}\equiv0$) and only interior cycles of even length $2r\in\{4,6,\dots,W\}$ flip vertices of $M_k$ (including $v_{{\rm ref},k}$ and all active seams). An interior cycle $C^*$ of length $2r$ enclosing $s\ge1$ vertices on row $y_k^*$ crosses $\ge2s$ vertical rays and $\ge2$ horizontal seam edges, giving $2r\ge2s+2$ and $w(C^*):=|J_{\phi_{C^*}}\cap E(V_j)|\le s\le r-1$. For fixed $V_j$, let $E_{\rm seam}:=\{e_v^{(2)}(x,y_k^*):A_{kj}=1,\,jW\le x\le(j+1)W\}$ denote its vertical record edges on active seams; for each $e=e_v^{(2)}(x,y_k^*)\in E_{\rm seam}$, let $v_e:=(x,y_k^*,1)\in V(H_k)$ be its Layer-1 control vertex, let $\mathcal L_e(2r)$ be the set of simple dual cycles in $H_k$ of length $2r\in\{4,6,\dots,W\}$ enclosing $v_e$, and set $\mathcal L_e:=\bigcup_{r=2}^{W/2}\mathcal L_e(2r)$ (identifying each dual edge with the primal edge it crosses in edge-set intersections). At fixed $v_e$, $|\mathcal L_e(4)|=1$, and for $r\ge3$ the lowest upward ray crossing at $\Delta y_{\min}\in\{0,\dots,r-2\}$ ($r-1$ choices) and $2r-1$ non-backtracking steps give $|\mathcal L_e(2r)|\le\frac{r-1}{3}9^r$.

For any simple dual cycle or complete dual arc $\Gamma^*\subseteq E(V_j)\setminus E(\partial_{\rm top}V_j)$ between open boundaries of length $L\ge W+1$ witnessing $\mathcal E_2$, Stage-2 optimality gives $|\epsilon^{(2)}\cap\Gamma^*|+Y\ge L/2$, where $Y:=|J_{\phi^{(1)}}\cap\Gamma^*|\le\sum_{C^*\in\mathcal W}w(C^*)$ for the pairwise edge-disjoint set $\mathcal W\subseteq\mathcal L_{\Gamma^*}:=\bigcup_{e\in\Gamma^*\cap E_{\rm seam}}\mathcal L_e$ of realized Stage-1 loops meeting $\Gamma^*$. On each realization in $\neg\mathcal E_1$, the single term indexed by $\mathcal U=\mathcal W$ already dominates $z^Y$ before taking expectation; since the events $\mathcal A(C^*)=\{|\epsilon^{(1)}\cap C^*|\ge|C^*|/2\}$ on pairwise disjoint edge sets are unconditionally mutually independent,
\begin{equation}
 \mathbb E[z^Y\mathbf 1_{\neg\mathcal E_1}]
 \le\sum_{\substack{\mathcal U\subseteq\mathcal L_{\Gamma^*}\\\text{disjoint}}}\prod_{C^*\in\mathcal U}z^{w(C^*)}\Pr[\mathcal A(C^*)]
 \le\prod_{C^*\in\mathcal L_{\Gamma^*}}\bigl(1+z^{w(C^*)}\Pr[\mathcal A(C^*)]\bigr)
 \le e^{L\Lambda_{\rm seam}(p,z)},
 \label{si:cb-eq-subset-mgf}
\end{equation}
where summing $z^{w(C^*)}\Pr[\mathcal A(C^*)]$ over $\mathcal L_e$ gives $\Lambda_{\rm seam}(p,z)$ via $\sum_{r=3}^\infty(r-1)x^r=x^3(2-x)/(1-x)^2$. Multiplying by $z^{-L/2}\mathbb E[z^{|\epsilon^{(2)}\cap\Gamma^*|}]$ and summing over $<2(M+2)W^2\cdot3^L$ oriented witnesses per $V_j$ proves Eq.~\eqref{si:cb-eq-macro}.

On $\neg(\mathcal E_1\cup\mathcal E_2)$, if $\phi_{v_{{\rm data},j}}^{(2)}=1$ then some simple dual arc $\gamma^*\subseteq\Delta_{\rm eff}^{(2)}$ of length $3\le\ell\le W$ separates $v_{{\rm data},j}=(x_j^*,0,2)$ from $\partial_{\rm top}V_j$. Let $y_{\max}$ be the highest dual plaquette row visited by $\gamma^*$. Opposite-side exits require $\ell\ge W+1$ edges, while exits on the same side wall leave the opposite boundary route from $v_{{\rm data},j}$ to $\partial_{\rm top}V_j$ intact. With two bottom exits, climbing to row $y_{\max}$, crossing $x_j^*$ and descending requires $\ell\ge 2y_{\max}+3$; with one side exit and one bottom exit, crossing $x_j^*$ adds at least $W/2+1$ horizontal steps, requiring $\ell\ge y_{\max}+W/2+2$. Since $\ell\le W$, both surviving cases satisfy $y_{\max}\le\lfloor(\ell-3)/2\rfloor<W/2<y_1^*$, where $J_{\phi^{(1)}}\equiv0$, so Stage-2 optimality gives $|\epsilon^{(2)}\cap\gamma^*|\ge\lceil\ell/2\rceil$ and hence $F_j^{\rm bot}$ occurs. Orienting a chosen crossing of $e_v^{(2)}(x_j^*,y)$ from left to right fixes its index $2\le q\le\ell-1$ ($\ell-2$ choices) and height $0\le y\le\lfloor(\ell-3)/2\rfloor$ ($\lfloor(\ell-1)/2\rfloor$ choices), leaving $\ell-1$ non-backtracking steps ($3^{\ell-1}$ choices). For odd $\ell=2k-1$, appending one independent $\mathrm{Bernoulli}(\eta)$ trial gives $\Pr[\operatorname{Bin}(2k-1,\eta)\ge k]\le\Pr[\operatorname{Bin}(2k,\eta)\ge k]\le(4\eta(1-\eta))^k=(4\eta(1-\eta))^{\lceil\ell/2\rceil}$, matching the even-length Chernoff bound. For $\ell\in\{3,4\}$ and $W\ge6$, $W/2+2\ge5>\ell$ forces $y_{\max}=0$ and both exits onto $y=0$ ($1$ arc of length $3$, $2$ of length $4$), yielding Eq.~\eqref{si:cb-eq-etabot}.

Finally, to certify $0.003244<p_0^{\rm crossbar}\le0.00325$, note first that at $p=0.003244$ and $z=11.1776\in(1,\tilde\mu(p)^{-2})$, direct evaluation gives $\mu_{\rm cb}(p,z)<0.999878<1$, whence continuity in $p$ gives $p_0^{\rm crossbar}>0.003244$. For the upper bound, set $p=0.00325$, $\Lambda(z):=\Lambda_{\rm seam}(p,z)$ and $F(z):=9(1-\eta+\eta z)^2[1+2\Lambda(z)+2\Lambda(z)^2]-z$. The quadratic Taylor bound for $e^{2\Lambda(z)}$ gives $z[\mu_{\rm cb}(p,z)^2-1]\ge F(z)$. Since $(2-x)/(1-x)^2=\sum_{k\ge0}(k+2)x^k$, the power series for $F(z)+z$ has nonnegative coefficients and $F$ is convex throughout the feasible interval $(1,\tilde\mu(p)^{-2})$. At $u=447/40\in(1,\tilde\mu(p)^{-2})$, rational evaluation yields $F(u)>1/100$ and $0<F'(u)<1/10000$, so for every feasible $z>1$, $F(z)\ge F(u)+F'(u)(z-u)>1/100-(u-1)/10000>0$ and thus $\mu_{\rm cb}(0.00325,z)>1$. Because $(1,\tilde\mu(p)^{-2})$ shrinks while $\mu_{\rm cb}(p,z)$ increases with $p$, monotonicity yields $p_0^{\rm crossbar}\le0.00325$.
\end{proof}

\begin{proof}[Proof of Theorem~\ref{si:cb-thm-main}]
Proposition~\ref{si:cb-prop-cohom} establishes the exact record-coded family~\eqref{si:eq-family} with the sparse code of Proposition~\ref{si:prop-code}. Counting $2LW+L+W$ edges per $L\times W$ strip gives Eq.~\eqref{si:cb-eq-size} ($18{,}463{,}644{,}928\approx1.85\times10^{10}$ registers per copy at $m=2048,M=1920,W=34$, almost all classical edge records), and Lambert-$W$ inversion of $m\ln m=\sqrt{4n/(15A_*^2)}(1+O(1/\ln n))$ gives $m=c_m(\sqrt n/\ln n)(1+o(1))$. On $(0,p_*]$, $\mu_{\rm cb}(p,45)$ and $\eta_{\rm eff}(p):=p/2+\eta_{\rm bot}(p)$ strictly increase in $p$ ($45\tilde\mu(p_*)^2\approx0.7287<1$, $\sqrt{45}-1/\sqrt{45}>0$), giving $\mu_{\rm cb}(p_*,45)\approx0.479234<1$, $A_*\ln(1/\mu_{\rm cb}(p_*,45))>3.089$ and $\eta_{\rm eff}(p_*)\approx0.00046773<1/2048$ at $p_*=9.0\times10^{-4}$. Since the indicators $Z_j:=\mathbf 1_{F_j^{\rm bot}\cup\{\epsilon_{{\rm end},j}=1\}}$ are independent across $j\in[m]$ ($\mathbb EZ_j\le\eta_{\rm eff}(p_*)$) and $\operatorname{dist}(x+\epsilon_{\rm end}+\hat b(\tilde w),\mathsf C)\le\sum_{j=1}^mZ_j$ on $\neg(\mathcal E_1\cup\mathcal E_2)$ by Proposition~\ref{si:cb-prop-peierls} and Eq.~\eqref{si:cb-eq-droplet}, Eq.~\eqref{si:cb-eq-macro} and Chernoff's bound give $\varepsilon_m:=\Pr[\operatorname{dist}(x+\epsilon_{\rm end}+\hat b(\tilde w),\mathsf C)>t_m]\le\Pr[\mathcal E_1\cup\mathcal E_2]+\Pr[\sum_{j=1}^mZ_j>t_m]\le O(m^{-1.089}\ln^2m)+e^{-\Omega(m)}\to0$. Corollary~\ref{si:cor-source-assembly} immediately yields $N_C\ge\frac15e^{m/64}$ (for all $16\mid m\ge2048$), $N_Q\le64$ for sufficiently large $m$, full separability, and $\norm{\sigma_\theta-\sigma_0}_1\ge2-O(m^{-1.089}\ln^2m)-e^{-\Omega(m)}\to2$. At the explicit finite-size point $m=2048$, $W=34$, $p=10^{-5}$, evaluating Proposition~\ref{si:cb-prop-peierls} at $z=225$ gives $\mu_{\rm cb}(10^{-5},225)<0.2003$, $\eta_{\rm eff}(10^{-5})<5.001\times10^{-6}$, $\Pr[\mathcal E_1\cup\mathcal E_2]<4.1\times10^{-15}$, and $\varepsilon_{2048}<\Pr[\mathcal E_1\cup\mathcal E_2]+\binom{2048}{2}\eta_{\rm eff}^2<5.3\times10^{-5}<1/1536$, certifying $N_Q\le64$ (with $32$-pair physical-axis null acceptance $<2.66\times10^{-54}$ from the exact binomial sum in Eq.~\eqref{si:eq-bell-null}, or $<3.69\times10^{-36}$ from $e^{-2048c_{32}}$) versus $N_C\ge\lceil e^{32}/5\rceil=15{,}792{,}592{,}036{,}537$ (compared with $\lceil\frac23e^{16}\rceil=5{,}924{,}074$ from $(2/3)/\sqrt\nu$ alone); Proposition~\ref{si:cb-prop-finite} below replaces exhaustive search at this benchmark by polynomial-time lookup on the same $64$ copies.
\end{proof}

\begin{remark}[Larger acceptance radii and tightened half-radius upstream interface]
\label{si:cb-cor-half}
(i) Varying the Hamming-ball radius $\tau$ in a $P$-pair Bell test (using $2P$ copies) within $\mathrm h_2(\tau)<1/16$ ($\tau<\tau_{\max}\approx0.00733$), let $c_P(\tau):=P[1/16-\mathrm h_2(\tau)]\ln2-\ln3$ denote the exponent in the bound on false acceptance under the null. Applying the same Hamming-ball bound as in Eqs.~\eqref{si:eq-bell-null}--\eqref{si:eq-bell-exponent} at relative radius $\tau$ for $P$ independent Bell pairs gives $c_P(\tau)$. In both higher-noise windows below, the sufficient strip-width constant $A_*>3/\ln(1/\mu_{\rm cb}(p))$ (making the long-contour exponent $2-A_*\ln(1/\mu_{\rm cb}(p))<-1$ in Eq.~\eqref{si:cb-eq-macro}) must be chosen for the target $p$ rather than keeping the fixed $A_*=4.20$ of Theorem~\ref{si:cb-thm-main}; since the feasible interval $1<z<\tilde\mu(p)^{-2}$ shrinks while both $\mu_{\rm cb}(p,z)$ (at fixed feasible $z$) and $\eta_{\rm eff}(p)$ increase with $p$, a single certified $(z,A_*)$ at an upper endpoint $\bar p$ covers all $0<p\le\bar p$. Specifically, for $P=64$ pairs ($128$ copies, giving $N_Q\le128$), $c_{64}(\tau)>0$ for every strict interior radius $\tau<\tau_{64}\approx0.004014$; taking $\tau=0.004012$ gives $c_{64}(0.004012)>0.000758>0$ and certifies all $0<p\le0.00289$ via $2\eta_{\rm eff}(p)\le2\eta_{\rm eff}(0.00289)<0.004010<\tau$ and $\mu_{\rm cb}(p,12.7437)\le\mu_{\rm cb}(0.00289,12.7437)<0.934195$ (allowing $A_*=45$). Taking $P=96$ pairs ($192$ copies, giving $N_Q\le192$) at $\tau=0.0050$ gives $c_{96}(0.0050)>0.0382>0$ and $2\eta_{\rm eff}(p_0^{\rm crossbar})\le2\eta_{\rm eff}(0.00325)<0.00486<0.0050$, certifying every sub-threshold rate $0<p<p_0^{\rm crossbar}$; in particular, for all $0<p\le0.003244$, $\mu_{\rm cb}(p,11.1776)\le\mu_{\rm cb}(0.003244,11.1776)<0.999878$ (allowing $A_*=24{,}600$, or $A_*=24{,}468$ from the unrounded value).
(ii) For the tightened half-radius $t'_m=\lfloor m/4096\rfloor$ used in Sec.~\ref{si:sec-nonunital}, on the same $A_*=4.20$ architecture at $0<p_{\rm src}\le4.5\times10^{-4}$, setting $z=90$ gives $\mu_{\rm cb}(4.5\times10^{-4},90)\approx0.3307<1$ ($A_*\ln(1/\mu_{\rm cb})>4.64$) and $\eta_{\rm eff}(4.5\times10^{-4})\approx0.00022756<1/4096$ (or $\eta_{\rm bot}(4.5\times10^{-4})\approx2.56\times10^{-6}<1/8192$ when endpoint noise is placed solely in the external post-encoding channel), yielding the polynomial-plus-exponential tail $\Pr[\operatorname{dist}(x+\epsilon_{\rm end}+\hat b(\tilde w),\mathsf C)>t'_m]\le O(m^{-2.64}\ln^2m)+e^{-\Omega(m)}\to0$ ($\le1/3072$ for sufficiently large $m$).
\end{remark}

\subsection{Circuit-level local-stochastic Pauli faults and Pauli-noisy Bell receivers}
\label{si:cb-circuit-noise}
Now endow the $9$-step crossbar sources $\mathcal C_\theta$ and $\mathcal C_0$ with a shared $\theta$-independent, feedback-free Pauli fault law $w(E)$ drawn independently across copies (marginal rate $\le p_{\rm gate}$ per single- or two-qubit gate, idle or reset location across Steps~1--9), terminal output depolarization $\mathcal D_{p_{\rm out}}^{\otimes n}$ (nonidentity Pauli rate $3p_{\rm out}/4$, giving marginal flip rate $p_{\rm out}/2$ in any fixed eigenbasis), state-independent classical record $Z$-readout flips of rate $\le p_{\rm recv}$, and state-independent Pauli faults of rate $\le p_{\rm recv}$ at each of the three Bell-receiver locations ($\mathrm{CNOT}_{1_j\to2_j}$, $X_{1_j}$ readout and $Z_{2_j}$ readout) per coordinate $j$. For part~(iii) below, for each copy pair $r\in[32]$ formed by copies $2r-1$ and $2r$ (sampled independently across pairs), let $\Omega_{\rm all}^{(r)}$ be the combined spacetime location set comprising both copies' preparation, output and record-readout locations together with the pair's $3m$ Bell-receiver locations. Assume that for each fixed axis string $\alpha\in\{X,Y,Z\}^m$, with output locations represented by their effective eigenbasis-flip indicators of parameter $p_\lambda=p_{\rm out}/2$ and all source and receiver locations by their physical fault indicators of parameter $p_\lambda\in\{p_{\rm gate},p_{\rm recv}\}$, the triggered set $\mathcal F\subseteq\Omega_{\rm all}^{(r)}$ obeys the joint local-stochastic bound $\Pr[F\subseteq\mathcal F]\le\prod_{\lambda\in F}p_\lambda$ for all $F\subseteq\Omega_{\rm all}^{(r)}$ (which holds automatically when source and receiver faults jointly obey this bound within each pair and terminal $\mathcal D_{p_{\rm out}}^{\otimes n}$ acts independently of them).

Set $q_1^{(1)}:=8p_{\rm gate}+\frac12p_{\rm out}+p_{\rm recv}$, $q_1^{(2)}:=12p_{\rm gate}+\frac12p_{\rm out}+p_{\rm recv}$, $q_1^{\rm bot}:=8p_{\rm gate}+\frac12p_{\rm out}+p_{\rm recv}$ (numerically equal to $q_1^{(1)}$, but used for different locations, namely in the bottom-pad bound $M_{\rm LS}^{\rm bot}$ below) and $q_{\rm pair}:=14p_{\rm gate}+\frac12p_{\rm out}+p_{\rm recv}$. Here the gate-location counts follow from the $9$-step schedule above after absorbing Steps~1--5 free-vertex flips into $\tilde r$ and assigning each free vertex's Steps~3--5 locations to its multi-edge vertex boxes: for any fixed strip, the remaining single-edge locations across Steps~1--9 number $8$ on any free horizontal edge (steps $1,2,4,5,6,7,8,9$, with Step~3 in the right endpoint's multi-edge box), $7$ on any free vertical edge in $H_k$, the bottom pad, or an odd-$j$/non-seam vertical edge of $V_j$ (steps $1,2,3,6,7,8,9$, with Steps~4--5 in endpoint multi-edge boxes), $8$ on an even-$j$ active seam vertical edge (adding the Layer-1 control vertex's Step-6 location), and $12$ on a Layer-2 vertical edge adjacent to $\partial_{\rm top}V_j$ (adding the pinned top vertex's five Steps~1--5 preparation, idle and CNOT locations, since top-boundary horizontal records are zeroed in Stage~2). Including the at most $6$ Steps~3--5 multi-edge locations of its two free endpoints gives at most $8+6=14$ total gate-fault causes for any bottom-pad edge; all numerical circuit thresholds below refer to this $9$-step gate, idle and reset schedule. Define
\begin{align}
 M_{\rm LS}^{(1)}(z_1)&:=\bigl(1+q_1^{(1)}(z_1-1)\bigr)\bigl(1+p_{\rm gate}(z_1^2-1)\bigr)\bigl(1+p_{\rm gate}(z_1^3-1)\bigr)^{2/3}\bigl(1+p_{\rm gate}(z_1^4-1)\bigr)^{1/2},\\
 M_{\rm LS}^{(2)}(z_2)&:=\bigl(1+q_1^{(2)}(z_2-1)\bigr)\bigl(1+p_{\rm gate}(z_2^2-1)\bigr)\bigl(1+p_{\rm gate}(z_2^3-1)\bigr)^{4/3},
\end{align}
with $M_{\rm LS}^{\rm bot}(z_{\rm bot})$ obtained from $M_{\rm LS}^{(2)}$ by replacing $q_1^{(2)}$ with $q_1^{\rm bot}$. With $\rho_1(z_1):=z_1^{-1/2}M_{\rm LS}^{(1)}(z_1)$, $\tilde\mu_1(z_1):=3\rho_1(z_1)$ and $x_1:=z_2\tilde\mu_1(z_1)^2<1$, set $\Lambda_{\rm seam}^{\rm LS}(z_1,z_2):=z_2\rho_1(z_1)^4+\frac{z_2^2\tilde\mu_1(z_1)^6(2-x_1)}{3(1-x_1)^2}$, $\mu_{\rm cb}^{\rm LS}(z_1,z_2):=3z_2^{-1/2}M_{\rm LS}^{(2)}(z_2)e^{\Lambda_{\rm seam}^{\rm LS}(z_1,z_2)}$, and
\begin{equation}
 \eta_{\rm eff}^{\rm LS}(z_{\rm bot}):=\Bigl(34p_{\rm gate}+\frac12p_{\rm out}\Bigr)+286.5\,q_{\rm pair}^2+\sum_{\ell=7}^\infty\Bigl\lfloor\frac{\ell-1}2\Bigr\rfloor(\ell-2)\,3^{\ell-1}z_{\rm bot}^{-\lceil\ell/2\rceil}\bigl(M_{\rm LS}^{\rm bot}(z_{\rm bot})\bigr)^\ell.
 \label{si:cb-eq-eta-ls}
\end{equation}

\begin{theorem}[Circuit-level crossbar separation with Pauli-noisy Bell receiver]
\label{si:cb-thm-circuit}
Take $m,M,A$ as in Theorem~\ref{si:cb-thm-main}; under the spacetime Pauli fault model above with even $W\ge8$:
\begin{enumerate}
\item[(i)] For arbitrary fault rates $(p_{\rm gate},p_{\rm out},p_{\rm recv})$ and arbitrary intra-copy correlations (even without the local-stochastic bound), $N_C\ge\frac15e^{m/64}$.
\item[(ii)] Under $\sigma_0^{\otimes64}$, state-independent Pauli receiver faults leave all $32m$ Bell outcomes i.i.d.\ uniform on $\mathbb F_2^2$, preserving the $P=32$ null error bound~\eqref{si:eq-bell-null}.
\item[(iii)] Whenever there exist $z_1,z_2,z_{\rm bot}>1$ with $\tilde\mu_1(z_1)<1$, $x_1<1$, $\mu_{\rm cb}^{\rm LS}(z_1,z_2)<1$, $3z_{\rm bot}^{-1/2}M_{\rm LS}^{\rm bot}(z_{\rm bot})<1$ and $2\eta_{\rm eff}^{\rm LS}(z_{\rm bot})+3p_{\rm recv}<1/1024$, setting $W(m)=2\lceil\frac12A_*^{\rm LS}\ln m\rceil$ with $A_*^{\rm LS}>3/\ln(1/\mu_{\rm cb}^{\rm LS}(z_1,z_2))$ achieves $N_Q\le64$ with distinguishing error $o(1)$ as $m\to\infty$. In particular, $(z_1,z_2,z_{\rm bot})=(225,12,625)$ certifies all $p_{\rm gate}\le10^{-10}$, $p_{\rm out}\le4\times10^{-4}$, $p_{\rm recv}\le2\times10^{-5}$ ($\mu_{\rm cb}^{\rm LS}<0.958$, $2\eta_{\rm eff}^{\rm LS}+3p_{\rm recv}<0.000491$) as well as the uniform single-rate regime $0<p_{\rm gate}=p_{\rm out}=p_{\rm recv}\le1.80\times10^{-10}$ ($\mu_{\rm cb}^{\rm LS}<0.9992$), and $(z_1,z_2,z_{\rm bot})=(400,20,625)$ with $A_*^{\rm LS}=10.50$ certifies all $p_{\rm gate}\le10^{-11}$, $p_{\rm out}\le4.5\times10^{-4}$, $p_{\rm recv}\le2\times10^{-5}$ ($\mu_{\rm cb}^{\rm LS}<0.723$).
\end{enumerate}
\end{theorem}
\begin{proof}
(i) Write $E=(E_{\le8},Q_{\rm post})$, and for each free vertex $u\in V^{(1)}\cup V_{\rm free}^{(2)}$ let $\sigma_u^{(\ell)}(E_{\le8})\in\mathbb F_2$ denote the $\mathbb F_2$-sum of post-location $X$ or $Y$ flips on vertex wire $u$ across Steps~1--5. Because vertex wires act solely as CNOT controls and Step~8 applies $Z$-dephasing and traces out work vertices, shifting the free vertex coins by $\tilde r_u^{(\ell)}:=r_u^{(\ell)}+\sigma_u^{(\ell)}(E_{\le8})$ gives $\tilde r\sim\operatorname{Unif}(\mathbb F_2^{V^{(1)}\cup V_{\rm free}^{(2)}})$ independently of $E$ and induces $\theta$-independent shifts $(a_E,x_E)$. The fault $Q_{{\rm post},j}$ flips the eigenvalue of $P_j=(-1)^{s_j}\alpha_j$ exactly when it anticommutes with $\alpha_j$, independently of $s$. Even when $E_{\le8}$ and $Q_{\rm post}$ are correlated across Step~9 (where no completely positive trace-preserving [CPTP] post-channel factorization need exist), expanding directly in the Pauli basis gives $\sigma_{\theta|\tilde w}=2^{-m}\sum_{h\in H}(-1)^{h\cdot s}\lambda_h(\tilde w,\alpha)\alpha_h$ with $|\lambda_h(\tilde w,\alpha)|\le1$ independent of $s$. In the proof of Theorem~\ref{si:thm-single}, averaging over $s$ first eliminates $h\ne h'$ cross terms, pointwise $|\lambda_h|^2\le1$ drops $\lambda_h$ via Jensen's inequality prior to averaging over $\alpha$, and Pauli Parseval together with the clipped likelihood-ratio argument of Theorem~\ref{si:thm-single} gives $N_C\ge\max\{\frac{2}{3\sqrt{\nu(H)}},\,\frac{1}{5\nu(H)}\}\ge\frac15e^{m/64}$. Part~(ii) holds because every two-qubit Pauli maps $I_4/4$ to $I_4/4$.

(iii) Relative to the uniform shifted coins $\tilde r$, any fault on a free vertex $u$ before Step~3 shifts $\tilde r_u$ prior to Steps~3--5 and touches only the Step-2 edge $e_2(u)$, while faults at Step~$t\in\{3,4,5\}$ flip at most $t-1\in\{2,3,4\}$ edges of $\operatorname{star}(u)$ (at most $3$ on any simple dual contour of length $\ge5$, since a contour containing the interior $4$-cycle $\operatorname{star}(u)^*$ must equal it, and $|\operatorname{star}(u)|\le3$ at a free open-boundary vertex). All parity writes into the Layer-1 edge records $E^{(1)}$ finish by Step~5, and Steps~1--5 flips on Layer-1 free vertices are absorbed into the post-Step-5 shifted coins $\tilde r^{(1)}$ (affecting only $E^{(1)}$ and not propagating into the Steps~6--7 seam CNOTs). Consequently, for each fixed vertical strip $V_j$, the Layer-1 residual fault locations $\Omega_{\rm H}$ (including Steps~6--9 idle and dephasing locations on $E^{(1)}$) are disjoint from the Layer-2 locations $\Omega_{{\rm V},j}$ affecting $V_j$ (including the Step-6 location of any Layer-1 seam control used at Step~7); at a shared border a Step-6 seam-gate fault may affect two adjacent vertical strips, which are treated separately in the union bound over $j\in[m]$ below. Let $\mathcal D_{\rm H}$ and $\mathcal D_{{\rm V},j}$ be the complete disjoint box partitions of $\Omega_{\rm H}$ and $\Omega_{{\rm V},j}$, consisting of the $1$-edge boxes (of rates $q_1^{(1)}$, $q_1^{(2)}$, and $q_1^{\rm bot}$ on $y\le L_y-2$) and the singleton Step~3--5 vertex locations. Any family $\mathcal D$ of pairwise disjoint boxes $\beta\subseteq\Omega_{\rm all}^{(r)}$ with $q(\beta)=\sum_{\lambda\in\beta}p_\lambda$ and $a_\beta\ge0$ obeys $\mathbb E[\prod_{\beta\in\mathcal D}(1+a_\beta\mathbf 1_{\{\mathcal F\cap\beta\ne\varnothing\}})]\le\prod_{\beta\in\mathcal D}(1+a_\beta q(\beta))$ by multilinearity and $\Pr[F\subseteq\mathcal F]\le\prod_{\lambda\in F}p_\lambda$, and convexity of $f(k):=\ln(1+p_{\rm gate}(z^k-1))$ with $f(0)=0$ gives the vertex-box factors. For an $L$-edge witness, let $k_{u,t}$ count the witness edges that a Step~$t$ fault at free vertex $u$ can affect. Each primal edge has at most two free endpoints, so $\sum_u k_{u,t}\le2L$ and $k_{u,t}\le c_t$ give $\sum_u f(k_{u,t})\le(2L/c_t)f(c_t)$. Thus the per-edge powers are $2/c_t$ for $(c_3,c_4,c_5)=(2,3,4)$ in $M_{\rm LS}^{(1)}$. For the simple Layer-2 contours of length $\ge W+1$ in $M_{\rm LS}^{(2)}$ and the simple bottom-pad arcs of length $\ge7$ in $M_{\rm LS}^{\rm bot}$, use $(2,3,3)$, giving the combined power $4/3$ for Steps~4 and~5. 

\emph{Long contours.} These events are bounded one strip $H_k$ or $V_j$ at a time and union-bounded over $k\in[M]$ and $j\in[m]$, so shared border Layer-1 seam controls $(jW,y_k^*,1)$ need no cross-column independence: since $\Omega_{\rm H}\cap\Omega_{{\rm V},j}=\varnothing$, for any edge-disjoint Stage-1 loop family $\mathcal U\subseteq\mathcal L_{\Gamma^*}$ ($\Gamma_{\mathcal U}:=\bigcup_{C^*\in\mathcal U}C^*$, $L_1:=|\Gamma_{\mathcal U}|$) and any simple dual cycle or complete open-boundary arc $\Gamma^*$ ($L:=|\Gamma^*|\ge W+1$) witnessing $\mathcal E_2$ on $V_j$, on $\mathcal D_{\rm H}\sqcup\mathcal D_{{\rm V},j}$ this gives $\mathbb E[z_1^{-L_1/2}z_1^{|\epsilon^{(1)}\cap\Gamma_{\mathcal U}|}z_2^{-L/2}z_2^{|\epsilon_{\rm int}^{(2)}\cap\Gamma^*|}]\le\rho_1(z_1)^{L_1}[z_2^{-1/2}M_{\rm LS}^{(2)}(z_2)]^L$ without independence between $\epsilon^{(1)}$ and $\epsilon_{\rm int}^{(2)}$, and weighting by $\prod_{C^*\in\mathcal U}z_2^{w(C^*)}$ and summing over $\mathcal U\subseteq\mathcal L_{\Gamma^*}$ via Eq.~\eqref{si:cb-eq-subset-mgf} gives $\Pr[\mathcal E_1\cup\mathcal E_2]=o(1)$.

\emph{Short bottom-pad arcs.} In the bottom pad ($y<W$, $W\ge8$), any separating arc $\gamma^*$ of length $\ell\le6$ never visits plaquette row $y_p\ge2$ (entering $y_p=0$, rising to $y_p=2$, crossing $x_j^*$ and exiting uses $\ge7$ edges), so every vertex $u$ with $|\operatorname{star}(u)\cap\gamma^*|\ge2$ has $y\in\{0,1\}$. Similarly $|x_{\rm loc}-W/2|\ge3$ forces $\ell\ge7$ to hit $\lceil\ell/2\rceil\ge3$ star edges, confining all single-box triggers of $\ell\le6$ separating arcs to the $5\times2=10$ vertices $\{|x_{\rm loc}-W/2|\le2,\,y\in\{0,1\}\}$ ($30$ Step~3--5 locations, plus $4$ post-Step-5 locations and the output flip on $v_{{\rm data},j}$, giving $34p_{\rm gate}+p_{\rm out}/2$). Counting separating arcs in $y_p\in\{0,1\}$ gives $N_{\rm sep}(3,\dots,6)=(1,2,4,12)$ at $W=8$ and $(1,2,4,10)$ for $W\ge10$ (with $3+1=4$ at $\ell=5$, and $4$ row-$0$ walks, $6$ single-excursion walks to $y_p=1$, plus $2$ side-wall walks at $W=8$ only for $\ell=6$). For each such arc $\gamma^*$, let $\mathcal B(\gamma^*)\subseteq\mathcal D_{{\rm V},j}$ be the set of non-guard boxes from the disjoint partition $\mathcal D_{{\rm V},j}$ that can affect at least one edge of $\gamma^*$, and write $I_\lambda:=\mathbf 1_{\{\lambda\in\mathcal F\}}$. Because no single box in $\mathcal B(\gamma^*)$ triggers $\gamma^*$, on the joint event that no guard location fails yet $\gamma^*$ triggers, at least two distinct (hence disjoint) boxes $\{\beta,\beta'\}\subseteq\mathcal B(\gamma^*)$ fail; bounding each box indicator by $\sum_{\lambda\in\beta}I_\lambda$ yields a nonnegative multilinear witness polynomial $\sum_{\{\beta,\beta'\}\subseteq\mathcal B(\gamma^*)}(\sum_{\lambda\in\beta}I_\lambda)(\sum_{\mu\in\beta'}I_\mu)$ without conditioning. Since each edge of $\gamma^*$ contributes at most one single-edge box (rate $\le q_1^{\rm bot}$) and six Step~3--5 endpoint locations (rate $p_{\rm gate}$ each), $\sum_{\beta\in\mathcal B(\gamma^*)}q(\beta)\le\ell(q_1^{\rm bot}+6p_{\rm gate})=\ell q_{\rm pair}$, so evaluating this witness at the rate bounds gives $\sum_{\{\beta,\beta'\}\subseteq\mathcal B(\gamma^*)}q(\beta)q(\beta')\le\frac12(\sum_{\beta\in\mathcal B(\gamma^*)}q(\beta))^2\le\frac12\ell^2q_{\rm pair}^2$, and summing over all $\ell\le6$ separating arcs contributes at most $\frac12(1\cdot9+2\cdot16+4\cdot25+12\cdot36)q_{\rm pair}^2=286.5\,q_{\rm pair}^2$. 

\emph{Concentration across columns.} For pair $r$, formed by copies $2r-1$ and $2r$, and coordinate $j\in[m]$, let $W_{r,j}\in\{0,1\}$ indicate that Copy~$2r-1$ or~$2r$ suffers $F_j^{\rm bot}\cup\{\epsilon_{{\rm end},j}=1\}$ or a coordinate-$j$ Bell-receiver fault. The guard, two-box and long-arc Chernoff witnesses from both copies, together with the three receiver indicators, give $W_{r,j}\le X_j(\mathbf I)$, where $X_j$ is multilinear in the indicators of the joint local-stochastic model above (using eigenbasis-flip indicators at output locations) with nonnegative coefficients and $X_j(\mathbf p)\le a:=2\eta_{\rm eff}^{\rm LS}+3p_{\rm recv}$ at their rate bounds. The bottom-pad, endpoint and coordinate-$j$ receiver locations used by these witnesses are disjoint across columns, so the joint local-stochastic bound applied term by term gives $\Pr[W_{r,j}=1\ \forall j\in S]\le\prod_{j\in S}X_j(\mathbf p)\le a^{|S|}$ for every $S\subseteq[m]$. Thus $\mathbb E[z^{\sum_j W_{r,j}}]\le[1+a(z-1)]^m$ for $z>1$, and since $a<1/1024$ the unconditional Chernoff bound gives $\Pr[\sum_j W_{r,j}>2t_m]\le e^{-\Omega(m)}$. Adding the long-contour probabilities for both copies shows that the failure probability for each pair is $o(1)$.
\end{proof}
The gap between the certified $p_{\rm gate}\le10^{-10}$ and $p_{\rm out}\le4\times10^{-4}$ in Theorem~\ref{si:cb-thm-circuit}(iii) is an artifact of the analytic Peierls bound rather than a physical gate threshold: in $M_{\rm LS}^{(1)}(z_1)$, the degree-$4$ Step-5 vertex box contributes $(1+p_{\rm gate}(z_1^4-1))^{1/2}$, amplifying $p_{\rm gate}$ by $z_1^4\approx2.56\times10^9$ at $z_1=225$.

\begin{corollary}[Tightened half-radius circuit-level upstream interface]
\label{si:cb-cor-circuit-half}
When Steps~1--8 of the crossbar feed the terminal patch encoder of Sec.~\ref{si:sec-nonunital} under correlated local-stochastic Pauli gate and record-readout faults, $E_{\le8}$ induces a $\theta$-independent shift $(a_E,x_E)$ on the $Z$-dephased wires entering the encoders, yielding $u=x(\tilde r)+\epsilon_{\rm end}^{\le8}$, where $\epsilon_{\rm end}^{\le8}\in\mathbb F_2^m$ collects the residual Steps~6--8 Pauli bit flips on $v_{{\rm data},j}$ after absorbing Steps~1--5 flips into $\tilde r$. Within the certified fault-rate ranges of Theorem~\ref{si:cb-thm-circuit}(iii) for $(225,12,625)$ (including the uniform single-rate range) and $(400,20,625)$, taking $W(m)=2\lceil\frac12A_*^{\rm LS}\ln m\rceil$ with $A_*^{\rm LS}>3/\ln(1/\mu_{\rm cb}^{\rm LS})$ already satisfies $\eta_{\rm eff}^{\rm LS}<1/4096$ (and $\tilde\mu_1<z_2^{-1/2}\le\mu_{\rm cb}^{\rm LS}$ since $x_1<1$). Dropping the Step~9, bare endpoint output and Bell-receiver locations from the disjoint-column majorants of Theorem~\ref{si:cb-thm-circuit}(iii) preserves the one-copy joint bound $\Pr[Z_j=1\ \forall j\in S]\le(\eta_{\rm eff}^{\rm LS})^{|S|}$ for $Z_j:=\mathbf 1_{F_j^{\rm bot}\cup\{\epsilon_{{\rm end},j}^{\le8}=1\}}$, giving $\Pr[\operatorname{dist}(u+\hat b(\tilde w),\mathsf C)>\lfloor m/4096\rfloor]\le O(m^{2-A_*^{\rm LS}\ln(1/\mu_{\rm cb}^{\rm LS})}\ln^2m)+e^{-\Omega(m)}\to0$ ($\le1/3072$ for sufficiently large $m$).
\end{corollary}

\subsection{Bottom-spin gauge symmetry, finite-size lookup and sparse-noise decoding}
\label{si:cb-poly}
Unlike general deferred-frame compilers, the depth-$9$ planar gauge crossbar admits an exact local symmetry that makes every decoded null frame uniform, unlocking deterministic polynomial-time linear-algebraic decoders at finite size, in the sparse-noise scaling $mp=O(\log m)$, and, via an algebraic-geometry (AG) code in Sec.~\ref{si:cb-ag-dense}, at fixed positive noise.

\begin{lemma}[Bottom-spin gauge flip and uniform null frames]
\label{si:cb-lem-gauge}
Consider the $9$-step planar gauge crossbar of Sec.~\ref{si:cb-circuit} for any binary matrix $A\in\mathbb F_2^{M\times m}$ and even width $W\ge6$, under any additive record noise independent of the free vertex coins $r=(r^{(1)},r_{\rm free}^{(2)})$ (in particular $\mathcal D_p^{\otimes n}$ or the Pauli fault law of Sec.~\ref{si:cb-circuit-noise}). Suppose the two-stage MWPM decoder breaks ties deterministically as a function of the syndromes $(s^{(1)},s^{\rm corr})$ alone (independent of the raw edge string $\tilde w$). Then:
\begin{enumerate}
\item[(i)] For every $u\in\mathbb F_2^m$, toggling the data-endpoint coins $r_{v_{{\rm data},j}}^{(2)}\mapsto r_{v_{{\rm data},j}}^{(2)}+u_j$ ($j\in[m]$) leaves both Stage-1 and Stage-2 syndromes $(s^{(1)},s^{\rm corr})$ and matched corrections $(\hat\epsilon^{(1)},\hat\epsilon_{\rm int}^{(2)})$ strictly unchanged, and shifts the decoded frame by $\hat b(\tilde w)\mapsto\hat b(\tilde w)+u$.
\item[(ii)] Consequently $\hat b(\tilde w)\sim\operatorname{Unif}(\mathbb F_2^m)$. Under the null $\mathcal C_0$ (with bare $I/2$ endpoints or terminal $\frac12P_{\rm code}$ patches and any record-independent Bell receiver), conditioned on all Bell labels across $P$ independent pairs, the pair frame sums $v_j:=\hat b(\tilde w^{(2j-1)})+\hat b(\tilde w^{(2j)})$ ($j\in[P]$) are mutually independent and uniform on $\mathbb F_2^m$.
\end{enumerate}
\end{lemma}
\begin{proof}
For each column $j\in[m]$, flipping the single vertex coin $r_{v_{{\rm data},j}}^{(2)}$ at $v_{{\rm data},j}=(x_j^*,0,2)$ toggles precisely its three incident edges in $E(V_j)$ (the two bottom-boundary horizontal edges $e_h^{(2)}(x_j^*-1,0)$, $e_h^{(2)}(x_j^*,0)$ and the vertical edge $e_v^{(2)}(x_j^*,0)$), which form the coboundary $\delta(\mathbf 1_{\{v_{{\rm data},j}\}})$ on $V_j$. Because $W\ge6$, $v_{{\rm data},j}$ touches neither $\partial_{\rm top}V_j$ ($y=L_y\ge2W$) nor any active seam ($y_1^*=3W/2\ge9$). Hence Layer-1 records, top-boundary zeroing and every plaquette sum of $\mathrm d\tilde w^{(2,0)}$ (each of the two bottom plaquettes adjacent to $v_{{\rm data},j}$ flips two boundary edges) are strictly invariant. Syndrome-only tie-breaking therefore preserves $(\hat\epsilon^{(1)},\hat\epsilon_{\rm int}^{(2)})$, while among the edges summed in Eq.~\eqref{si:cb-eq-frame} only $e_v^{(2)}(x_j^*,0)$ is incident to $v_{{\rm data},j}$, shifting $\hat b_j(\tilde w)$ by $u_j$. Since $r$ is uniform on $\mathbb F_2^{V^{(1)}\cup V_{\rm free}^{(2)}}$ independently of the additive noise, averaging over $u\sim\operatorname{Unif}(\mathbb F_2^m)$ shows $\hat b(\tilde w)\sim\operatorname{Unif}(\mathbb F_2^m)$. Under $\mathcal C_0$, the endpoints are reset independently of the records and of any record-independent Bell receiver, so the Bell outcomes are independent of all records and the $P$ pair sums $v_j$ remain i.i.d.\ uniform on $\mathbb F_2^m$ conditioned on all Bell labels.
\end{proof}

\begin{proposition}[Finite-size polynomial-time $64$-copy test at $m=2048$, $W=34$, $p=10^{-5}$]
\label{si:cb-prop-finite}
Fix any sparse code whose existence is guaranteed by Proposition~\ref{si:prop-code} ($r_H\ge m/16+1=129$ at $m=2048$) on the depth-$9$ crossbar with $W=34$ and $p=10^{-5}$ ($n=18{,}463{,}644{,}928$ outputs), using $P=32$ independent Bell pairs ($64$ copies, giving $N_Q\le64$) and syndrome-only MWPM tie-breaking. Let $B\in\mathbb F_2^{r_H\times m}$ have full row rank with $\ker B=\mathsf C$. Given the singlet-centered Bell labels $z'_j\in(\mathbb F_2^2)^m$ and pair frame sums $v_j\in\mathbb F_2^m$ ($j\in[32]$), accept iff there exist $a\in(\mathbb F_2^2)^m$ and residual error vectors $e=(e_1,\dots,e_{32})\in(\mathbb F_2^m)^{32}$ of total Hamming weight $\sum_{j=1}^{32}\operatorname{wt}(e_j)\le1$ satisfying the linear system
\begin{equation}
 B\bigl([a,z'_j]+e_j\bigr)=B(\mathbf1+v_j),\qquad j=1,\dots,32.
 \label{si:cb-eq-finite-sys}
\end{equation}
This test runs in deterministic $O(m^3)$ bit operations post-frame (eliminating the $3^{2048}$ search) and satisfies
\begin{equation}
 \Pr\nolimits_0[\mathrm{accept}]\le\frac{65{,}537}{2^{32}}<1.526\times10^{-5},\qquad
 \Pr\nolimits_\theta[\mathrm{reject}]<0.1405<\frac13,
 \label{si:cb-eq-finite-err}
\end{equation}
against the adaptive single-copy lower bound $N_C\ge\lceil e^{32}/5\rceil=15{,}792{,}592{,}036{,}537$.
\end{proposition}
\begin{proof}
Write $M(z')\in\mathbb F_2^{(32r_H)\times(2m)}$ for the matrix mapping $a\mapsto(B[a,z'_j])_{j=1}^{32}$ and $s:=(B(\mathbf1+v_j))_{j=1}^{32}\in\mathbb F_2^{32r_H}$. Row-reducing $M(z')$ over $\mathbb F_2$ in $O(m^3)$ bit operations yields a parity-check basis $K=[K^{(1)}\ \cdots\ K^{(32)}]\in\mathbb F_2^{d_K\times(32r_H)}$ ($d_K\le32r_H$) for $(\operatorname{im}M(z'))^\perp$. Equation~\eqref{si:cb-eq-finite-sys} has a solution with $\sum_j\operatorname{wt}(e_j)\le1$ iff $Ks=0$ or $Ks$ equals one of the $32m$ columns of $K^{(j)}B$ ($j\in[32]$); computing all $32$ matrix products $K^{(j)}B$ takes $O(m^3)$ bit operations and checking $Ks$ against $0$ and the $32m$ columns takes $O(m^2)$ bit operations.

Under $\sigma_0$, conditioned on all Bell labels $z'$, Lemma~\ref{si:cb-lem-gauge}(ii) makes $v_1,\dots,v_{32}$ i.i.d.\ uniform on $\mathbb F_2^m$, so $s$ is uniform on $\mathbb F_2^{32r_H}$. For each of the $1+32m$ error vectors $e$ with $\sum_j\operatorname{wt}(e_j)\le1$, the affine image $\{M(z')a+(Be_j)_j:a\in(\mathbb F_2^2)^m\}$ has size at most $2^{2m}$, so a union bound gives $\Pr_0[\mathrm{accept}\mid z']\le(1+32m)2^{2m-32r_H}\le65{,}537\cdot2^{4096-32\cdot129}=65{,}537/2^{32}<1.526\times10^{-5}$. Under $\sigma_\theta$, outside the union of the $64$ copies' macro-contour events ($\Pr\le64\Delta_{\rm macro}$), every endpoint residual error in copy $c\in[64]$ at site $i\in[m]$ is covered by the unconditionally independent local witness $Z_{c,i}:=\mathbf 1_{F_{c,i}^{\rm bot}\cup\{\epsilon_{{\rm end},c,i}=1\}}$ of Proposition~\ref{si:cb-prop-peierls} with $\Pr[Z_{c,i}=1]\le\eta_{\rm eff}(p)$. Whenever $\sum_{c,i}Z_{c,i}\le1$, the true physical axis string $a=\alpha$ and the realized residuals $e_j$ satisfy Eq.~\eqref{si:cb-eq-finite-sys} with $\sum_j\operatorname{wt}(e_j)\le1$. Evaluating Proposition~\ref{si:cb-prop-peierls} at $m=2048$, $W=34$, $p=10^{-5}$ and $z=225$ gives $\Delta_{\rm macro}<4.067\times10^{-15}$ and $\eta_{\rm eff}(10^{-5})<5.001\times10^{-6}$ (more tightly $<5.000395\times10^{-6}$), whence $\Pr_\theta[\mathrm{reject}]\le64\Delta_{\rm macro}+\Pr[\operatorname{Bin}(64\cdot2048,\,5.001\times10^{-6})\ge2]<0.1405$.
\end{proof}

\begin{corollary}[Deterministic block-covering decoder for sparse noise]
\label{si:cb-cor-sparse}
On the sparse-code crossbar of Theorem~\ref{si:cb-thm-main} ($16\mid m\ge2048$, $r_H\ge m/16+1$, $A_*=4.20$, $W(m)=2\lceil\frac12A_*\ln m\rceil$, syndrome-only MWPM tie-breaking) with varying output noise $0<p=p(m)\le9\times10^{-4}$, fix $P=33$ pairs ($66$ copies, giving $N_Q\le66$) and set $\mu:=66m\eta_{\rm eff}(p)$. If $\mu\le1/12$, set $t:=0$ and test Eq.~\eqref{si:cb-eq-finite-sys} (for $j\in[33]$) with $e=0$. Otherwise, let $t:=\lceil2e\mu\rceil+3$ and assume $t\le\lfloor m/1024\rfloor$: partition the $33m$ pair-coordinate positions into $kt$ balanced groups with $k:=1056$, enumerate all $\binom{kt}{t}\le(ek)^t$ unions $J$ of $t$ groups (each of size $|J|\le m/32+t$), and accept iff for some $J$ there exist $a\in(\mathbb F_2^2)^m$ and $e$ supported inside $J$ solving $B([a,z'_j]+e_j)=B(\mathbf1+v_j)$ ($j\in[33]$). This deterministic decoder runs in $O(m^3(1056e)^t)$ bit operations post-frame ($O(m^3)$ whenever $mp=O(1)$ and $\mathrm{poly}(m)$ whenever $mp=O(\log m)$), with $\Pr_0[\mathrm{accept}]\le2^{-33-19m/1024}$ and $\Pr_\theta[\mathrm{reject}]\le66\Delta_{\rm macro}+1/12<1/3$ for sufficiently large $m$.
\end{corollary}
\begin{proof}
For $t=0$, $\Pr_\theta[\mathrm{reject}]\le66\Delta_{\rm macro}+\mu\le1/12+o(1)$ and Lemma~\ref{si:cb-lem-gauge}(ii) gives $\Pr_0[\mathrm{accept}]\le2^{2m-33r_H}\le2^{-33-m/16}$. For $1\le t\le\lfloor m/1024\rfloor$, $kt=1056t<33m$, so the $kt$ balanced groups each have size at most $\lfloor33m/(kt)\rfloor+1\le m/(32t)+1$, giving $|J|\le m/32+t$ for every $t$-group union. Every subset of at most $t$ corrupted pair-coordinates falls into at most $t$ groups and is therefore contained in some enumerated mask $J$. Outside the $66$ macro-contour events, the independent local witnesses exceed $t$ with probability at most $(e\mu/(t+1))^{t+1}\le2^{-4}=1/16$ by Chernoff's bound (using $t+1\ge\max\{2e\mu,4\}$), giving $\Pr_\theta[\mathrm{reject}]\le66\Delta_{\rm macro}+1/16$. Under $\sigma_0$ conditioned on $z'$, each fixed mask $J$ spans at most $2m+|J|$ binary dimensions, so Lemma~\ref{si:cb-lem-gauge}(ii) and a union bound over the at most $(ek)^t$ masks yield $\Pr_0[\mathrm{accept}]\le(ek)^t2^{2m+|J|-33r_H}\le2^{-33}(2ek)^t2^{-m/32}\le2^{-33-19m/1024}$, since $\log_2(2e\cdot1056)<13$ and $13t-m/32\le-19m/1024$. Each mask requires one $O(m^3)$ binary elimination.
\end{proof}
For $P=32$ pairs, choose $t$ as above with $\mu:=64m\eta_{\rm eff}(p)$. Fix an integer $k\ge1$ with $2^{32/k}(1-2^{-33})<1$. For $t>0$, form the same masks from $kt$ balanced groups of the $32m$ positions, allowing empty groups. For $t=0$, use only $J=\varnothing$. In either case there are at most $(ek)^t$ masks, each with $|J|\le32m/k+t$. Let $D_0$ count sites $i$ where the first bit of $z'_{j,i}$ vanishes for every $j\in[32]$. Each such site gives a zero column of $M(z')$, so $\operatorname{rank}M(z')\le2m-D_0$. Since $32r_H\ge2m+32$, a fixed mask succeeds under the null with probability at most $2^{-32-D_0+|J|}$ conditioned on $z'$. Under $\sigma_0$, $D_0\sim\operatorname{Bin}(m,2^{-32})$ and $\mathbb E[2^{-D_0}]=(1-2^{-33})^m$, giving $\Pr_0[\mathrm{accept}]\le2^{-32}(2ek)^t[2^{32/k}(1-2^{-33})]^m$. When $mp=O(\log m)$, $\eta_{\rm eff}(p)=O(p)$ gives $t=O(\log m)$, so this bound vanishes. The preceding alternative-error argument gives $\Pr_\theta[\mathrm{reject}]\le64\Delta_{\rm macro}+1/12$, hence $N_Q\le64$ for sufficiently large $m$ with $O(m^3e^{O(t)})$ deterministic post-frame bit operations.

\subsection{Explicit Golay--AG fixed-noise polynomial decoding and the exact eight-copy dense threshold}
\label{si:cb-ag-dense}
Because the depth-$9$ planar gauge crossbar of Sec.~\ref{si:cb-circuit} requires no sparsity of $A$ and guarantees uniform null frames by Lemma~\ref{si:cb-lem-gauge}, substituting two alternative linear codes on the same planar architecture yields (i) deterministic polynomial-time classical Bell decoding at fixed positive noise $0<p\le10^{-5}$, and (ii) a dense-code family whose collective copy complexity is pinned down to exactly $N_Q=8$ (and $7$ disjoint Bell pairs at weak noise).

\begin{theorem}[Fixed-noise polynomial-time Bell decoding via Golay--AG codes]
\label{si:cb-thm-ag}
Set $Q:=2^{12}=64^2$. Along the explicit second Garcia--Stichtenoth tower over $\mathbb F_Q$~\cite{Garcia1996Asymptotic,Stichtenoth2009Algebraic}, each tower level $k\ge1$ furnishes $L=63\cdot64^k$ rational places $P_1,\dots,P_L$ and genus $g=(64^{\lfloor k/2\rfloor}-1)(64^{\lceil k/2\rceil}-1)<L/63$, yielding a binary code $\mathsf C=(T^{\oplus L})^{-1}(\mathcal C(G))\subseteq\mathbb F_2^{m}$ of length $m=24L$ and generator dimension $M=24L-12\lceil6L/25\rceil\le0.88m$ (with evaluation matrices precomputed in $O((L\log L)^3)$ field operations~\cite{Shum2001Low}). Realize $\mathsf C$ on the depth-$9$ planar gauge crossbar (Sec.~\ref{si:cb-circuit}) with $A_*=4.20$, $W(m)=2\lceil\frac12A_*\ln m\rceil$, $n_2=\Theta(m^2\log^2m)$, and syndrome-only MWPM tie-breaking. Then for every sufficiently large tower level $k$ and every fixed output-depolarization strength $0<p\le10^{-5}$, the resulting fully separable family satisfies
\begin{equation}
 N_Q\le864\ \ (P=432\text{ Bell pairs}),\qquad
 N_C\ge\frac15e^{m/64},
 \label{si:cb-eq-ag}
\end{equation}
with a deterministic $O(m^3)$ post-frame classical decoder (in $\mathbb F_Q$-operations, given the precomputed code matrices) and distinguishing error $o(1)$ as $k\to\infty$. Including code-matrix precomputation, reading $O(n_2)$ records per copy, and two-stage planar MWPM across the strips, the classical processing for the $864$-copy test is deterministic and runs in time polynomial in $n_2$.
\end{theorem}
\begin{proof}
\emph{Code construction and single-copy lower bound.} Let $P_\infty$ be the rational place at infinity of the level-$k$ function field $F_k/\mathbb F_Q$, disjoint from $\{P_1,\dots,P_L\}$, and set $r:=\lceil6L/25\rceil$, $G:=(L-r+g-1)P_\infty$ and $D:=d_DP_\infty$ with $d_D:=\lfloor L/8\rfloor$. Since $g<L/63<L/62$, for every $k\ge1$ we have $2g-2<\deg G$ and $\deg(G+D)<L$; hence evaluation at $(P_1,\dots,P_L)$ is injective on $\mathcal L(G)$, $\mathcal L(D)$ and $\mathcal L(G+D)$, and Riemann--Roch gives $\dim_{\mathbb F_Q}\mathcal C(G)=L-r$, $\dim_{\mathbb F_Q}\mathcal C(G+D)=L-r+d_D$, and $d_D-g+1\le\ell(D):=\dim_{\mathbb F_Q}\mathcal C(D)\le d_D+1$, where $\ell(D)\ge(\frac18-\frac1{62})L-O(1)=0.1088709677\ldots L-O(1)$. Fix a full-rank $\mathbb F_2$-linear encoder $T^*:\mathbb F_Q\to\mathbb F_2^{24}$ for the $[24,12,8]$ extended binary Golay code~\cite{MacWilliams1977Theory} and let $T:\mathbb F_2^{24}\to\mathbb F_Q$ be its surjective adjoint under the trace pairing $\operatorname{Tr}_{\mathbb F_Q/\mathbb F_2}(T(u)y)=u\cdot T^*(y)$ ($u\in\mathbb F_2^{24}$, $y\in\mathbb F_Q$). Setting $\mathsf C:=(T^{\oplus L})^{-1}(\mathcal C(G))\subseteq(\mathbb F_2^{24})^L\cong\mathbb F_2^m$, trace duality identifies $H=\mathsf C^\perp=(T^*)^{\oplus L}(\mathcal C(G)^\perp)$. Because $\mathcal C(G)^\perp$ is an $[L,r]$ code over $\mathbb F_Q$ of minimum distance at least $\deg G-2g+2=L-r-g+1$~\cite[Theorems~2.2.7 and~2.2.8]{Stichtenoth2009Algebraic} and every nonzero block under $T^*$ has binary weight at least $8$, we obtain $r_H=\dim_{\mathbb F_2}H=12r$ (so a full-row-rank binary generator matrix $A$ of $\mathsf C$ has $M=m-r_H\le0.88m<15m/16$) and $d(H)\ge8(L-r-g+1)$. Therefore
\begin{equation}
 -\frac{\ln\nu(H)}{m}
 \ge-\frac{\ln\bigl(2^{12r}(2/3)^{8(L-r-g+1)}\bigr)}{24L}
 \ge\Bigl(1-\frac6{25}-\frac1{62}\Bigr)\frac{\ln(3/2)}{3}-\frac3{25}\ln2-O(1/L)
 =0.0173602\ldots-O(1/L)>\frac1{64}
 \label{si:cb-eq-ag-nu}
\end{equation}
for all sufficiently large $k$, whence Theorem~\ref{si:thm-single} yields $N_C\ge1/[5\nu(H)]\ge\frac15e^{m/64}$. Because $M<15m/16$, the macro-contour prefactor in Eq.~\eqref{si:cb-eq-macro} only decreases relative to Theorem~\ref{si:cb-thm-main}, so $A_*=4.20$ and $W(m)=2\lceil\frac12A_*\ln m\rceil$ remain valid throughout $0<p\le10^{-5}$ with $\Delta_{\rm macro}=O(m^{-1.089}\ln^2m)=o(1)$ and $\eta_{\rm eff}(p)\le\eta_{\rm eff}(10^{-5})<5.001\times10^{-6}$.

\emph{Linear-algebraic locator decoder.} Collect $P=432$ independent Bell pairs ($864$ copies), yielding pair frame sums $v_j\in\mathbb F_2^{24L}$ and singlet-centered Bell labels $z'_j\in(\mathbb F_2^2)^{24L}$ ($j\in[432]$). Index physical coordinates by $(i,\ell)\in[L]\times[24]$, let $\mathbf e_\ell\in\mathbb F_2^{24}$ be the $\ell$-th standard basis vector, and form the known field vectors $w_j:=T^{\oplus L}(\mathbf1+v_j)\in\mathbb F_Q^L$. Introduce as unknowns a locator $E\in\mathcal L(D)$ (represented by $\ell(D)$ coordinates in the precomputed basis of $\mathcal L(D)$, with evaluations $E_i:=E(P_i)\in\mathbb F_Q$) together with $48L$ unconstrained field scalars $u_{i,\ell,b}\in\mathbb F_Q$ ($i\in[L],\ell\in[24],b\in\{0,1\}$), shared across all $432$ pairs. Impose the homogeneous $\mathbb F_Q$-linear system
\begin{equation}
 \Bigl(E_i\,w_{j,i}+\sum_{\ell=1}^{24}\sum_{b\in\{0,1\}}u_{i,\ell,b}\,z'_{j,i,\ell,\bar b}\Bigr)_{i=1}^L\in\mathcal C(G+D),
 \qquad j=1,\dots,432,
 \label{si:cb-eq-ag-sys}
\end{equation}
where $\bar b:=1-b$ and $z'_{j,i,\ell,\bar b}\in\{0,1\}\subset\mathbb F_Q$ (enforced by multiplying on the left by a precomputed $(r-d_D)\times L$ parity-check matrix of $\mathcal C(G+D)$). The decoder accepts iff the solution space of Eq.~\eqref{si:cb-eq-ag-sys} projects nontrivially onto the $E$-coordinates (i.e.\ admits a solution $(E,u)$ with $E\ne0$, verified by placing the $u$-columns before the $E$-columns and testing via Gaussian elimination whether at least one $E$-column is non-pivot). Since Eq.~\eqref{si:cb-eq-ag-sys} has $432(r-d_D)=\Theta(L)$ equations and $48L+\ell(D)=\Theta(L)$ unknowns over the fixed field $\mathbb F_Q$, Gaussian elimination runs deterministically in $O(L^3)=O(m^3)$ field operations.

\emph{Completeness.} Under $\sigma_\theta$, on the true physical axes $\alpha_{i,\ell}=(a_{i,\ell,0},a_{i,\ell,1})$ we have $\mathbf1+v_j+[\alpha,z'_j]=c_j+e_j$ with $c_j\in\mathsf C$ and residual pair error $e_j\in\mathbb F_2^{24L}$. Outside the union of the $864$ macro-contour events (probability $\le864\Delta_{\rm macro}=o(1)$), the set $B_{\rm err}\subseteq[L]$ of blocks containing at least one physical error across all $864$ copies has cardinality at most $W_{\rm tot}:=\sum_{c=1}^{864}\sum_{i,\ell}Z_{c,i,\ell}$, a sum of unconditionally independent indicators of mean at most $864\cdot24\cdot5.001\times10^{-6}\,L=0.103700736\,L$. Applying Chernoff's bound to $W_{\rm tot}$ and union-bounding with the macro-contour events yields $\Pr[|B_{\rm err}|\ge0.106\,L]\le864\Delta_{\rm macro}+\Pr[W_{\rm tot}\ge0.106\,L]\le864\Delta_{\rm macro}+e^{-\Omega(L)}=o(1)$, so $|B_{\rm err}|<0.106\,L<\ell(D)$ holds with probability $1-o(1)$ for large $k$. On this event, the $|B_{\rm err}|<\ell(D)$ homogeneous linear equations $E(P_i)=0$ ($i\in B_{\rm err}$) admit a nonzero solution $E\in\mathcal L(D)\setminus\{0\}$. Setting $u_{i,\ell,b}:=E_i\,a_{i,\ell,b}\,T(\mathbf e_\ell)\in\mathbb F_Q$ turns the $i$-th entry of Eq.~\eqref{si:cb-eq-ag-sys} into $E_i\bigl[(T^{\oplus L}(c_j))_i+(T^{\oplus L}(e_j))_i\bigr]=E_i(T^{\oplus L}(c_j))_i$, because $(T^{\oplus L}(e_j))_i=0$ outside $B_{\rm err}$ and $E_i=0$ on $B_{\rm err}$. Since $E\in\mathcal L(D)$ and $T^{\oplus L}(c_j)\in\mathcal C(G)$, their componentwise product lies in $\mathcal C(G+D)$ for every $j\in[432]$. Hence $\Pr_\theta[\mathrm{reject}]=o(1)$.

\emph{Soundness.} Under $\sigma_0$, conditioned on all Bell labels $z'$, Lemma~\ref{si:cb-lem-gauge}(ii) and surjectivity of $T$ make $w_1,\dots,w_{432}$ mutually independent and uniform on $\mathbb F_Q^L$. Fix any $E\in\mathcal L(D)\setminus\{0\}$ and any $u\in\mathbb F_Q^{48L}$, let $Z:=\{i\in[L]:E_i=0\}$ ($|Z|\le\deg D=d_D$), and put $y_{j,i}:=\sum_{\ell,b}u_{i,\ell,b}z'_{j,i,\ell,\bar b}$. For each $j$, Eq.~\eqref{si:cb-eq-ag-sys} restricts the $Z$-coordinates to $y_j|_Z$ while $(E_iw_{j,i}+y_{j,i})_{i\notin Z}$ is uniform on $\mathbb F_Q^{L-|Z|}$. For the divisor $D_Z:=\sum_{i\in Z}P_i$, we have $\deg(G+D-D_Z)=\deg G+d_D-|Z|\ge\deg G>2g-2$, so Riemann--Roch gives $\dim_{\mathbb F_Q}\mathcal L(G+D-D_Z)=\dim_{\mathbb F_Q}\mathcal C(G+D)-|Z|$. Thus the projection of $\mathcal C(G+D)$ onto $Z$ is surjective with every fiber of size $Q^{L-r+d_D-|Z|}$, so pair $j$ passes with exact probability $Q^{L-r+d_D-|Z|}/Q^{L-|Z|}=Q^{-(r-d_D)}$ independently across $j\in[432]$. Union-bounding over all $(Q^{\ell(D)}-1)$ choices of $E\ne0$ and all $Q^{48L}$ choices of $u$ (using $\ell(D)\le d_D+1\le L/8+1$ and $r-d_D\ge0.115L$) yields
\begin{equation}
 \Pr\nolimits_0[\mathrm{accept}\mid z']
 \le(Q^{\ell(D)}-1)\,Q^{48L-432(r-d_D)}
 \le Q^{(1/8+48-432\times0.115)L+1}
 =Q^{-1.555L+1}=e^{-\Omega(L)}.
 \label{si:cb-eq-ag-null}
\end{equation}
This completes the proof.
\end{proof}

\begin{theorem}[Exact collective and Bell copy thresholds for a dense rate-$0.744$ family]
\label{si:cb-thm-dense8}
Fix $M:=\lfloor0.744m\rfloor$ and any constant $0<c<0.744\ln2-\ln(5/3)\approx0.0048758$. For every sufficiently large $m$, there exists a binary generator matrix $A\in\mathbb F_2^{M\times m}$ of full row rank (so $r_H=m-M=\lceil0.256m\rceil$, chosen once independently of $p$) whose record-coded family on the depth-$9$ planar gauge crossbar of Sec.~\ref{si:cb-circuit} has the following properties:
\begin{enumerate}
\item[(i)] \emph{(Single-copy hardness.)} At every $0<p<1$, $\nu(H)\le e^{-cm}$ and $N_C\ge\frac15e^{cm}$.
\item[(ii)] \emph{(Impossibility at $7$ collective copies and $6$ Bell pairs.)} Even at $p=0$ (and hence for every $0\le p<1$), no collective $7$-copy measurement and no $6$-pair disjoint corresponding-endpoint Bell measurement can distinguish $\sigma_0$ from the uniform prior over $\{\sigma_\theta\}$ with total-variation bias $\Omega(1)$ (with ideal divergences $\chi^2_7=\chi^2_{\rm Bell}(6)=o(1)$, yielding $o(1)$ bias under noise by data processing).
\item[(iii)] \emph{(Exact $8$-copy collective upper bound across $0<p<p_0^{\rm crossbar}$.)} For any target $\bar p<p_0^{\rm crossbar}$, choosing $A_*(\bar p)>3/\ln(1/\mu_{\rm cb}(\bar p))$ and $W(m)=2\lceil\frac12A_*(\bar p)\ln m\rceil$ ($n_2=\Theta(m^2\log^2m)$) yields an $8$-copy collective test (typical-subspace span projection after reading records) with distinguishing error $o(1)$ for every fixed $0<p\le\bar p$; choosing instead one width $W(m)$ with $W(m)/\ln m\to\infty$ (size $\Theta(m^2W(m)^2)$) covers every fixed $0<p<p_0^{\rm crossbar}$ simultaneously.
\item[(iv)] \emph{(Exact $7$-Bell-pair upper bound at weak noise.)} With $A_*=4.20$ and $W(m)=2\lceil\frac12A_*\ln m\rceil$ ($n_2=\Theta(m^2\log^2m)$), the Hamming-ball Bell test at $\tau=1/1024$ with $P=7$ disjoint pairs ($14$ copies) succeeds with error $o(1)$ for every fixed $0<p\le9\times10^{-4}$.
\end{enumerate}
\end{theorem}
\begin{proof}
Draw $A\in\mathbb F_2^{M\times m}$ with i.i.d.\ fair binary entries. First, full row rank fails with probability at most $2^{M-m}\le2^{-0.255m}=o(1)$. Second, $\mathbb E_A[\nu(H)]=2^{-M}[(5/3)^m-1]\le2\exp[-m(0.744\ln2-\ln(5/3))]$, so $\nu(H)\le e^{-cm}$ holds with probability $1-o(1)$ by Markov's inequality. Third, by Proposition~\ref{si:prop-prior-chi2}, both the $7$-copy collective chi-square divergence $\chi^2_7(A)$ and the $6$-pair ideal Bell divergence $\chi^2_{\rm Bell}(6;A)$ equal
\begin{equation}
 \chi^2_7(A)=\mathbb E_S[2^{6\dim H_S}]-1
 =\sum_{\substack{(h_1,\dots,h_6)\in H^6\\(h_1,\dots,h_6)\ne0}}3^{-|\bigcup_{r=1}^6\operatorname{supp}h_r|},
\end{equation}
where $S\subseteq[m]$ includes each coordinate independently with probability $1/3$. Viewing a nonzero $6$-tuple as a $6\times m$ binary matrix of rank $d\in\{1,\dots,6\}$, its columns lie in one of $\genfrac{[}{]}{0pt}{}{6}{d}_2$ subspaces $W\subseteq\mathbb F_2^6$ of dimension $d$, each coordinate contributes $1+(2^d-1)/3=(2^d+2)/3$ upon summing over $W$, and $A$ annihilates a rank-$d$ matrix with probability $2^{-Md}$. Hence
\begin{equation}
 \mathbb E_A[\chi^2_7(A)]\le\sum_{d=1}^6\genfrac{[}{]}{0pt}{}{6}{d}_2\,2^{-Md}\Bigl(\frac{2^d+2}{3}\Bigr)^m=e^{-\Omega(m)}=o(1),
 \label{si:cb-eq-dense-chi2}
\end{equation}
because $\max_{1\le d\le6}\frac1d\log_2\frac{2^d+2}{3}=\frac16\log_222\approx0.7432386<0.744$. By Markov's inequality, a single matrix $A$ (independent of $p$) simultaneously obeys $\operatorname{rank}A=M$, $\nu(H)\le e^{-cm}$ and $\chi^2_7(A)=o(1)$ for every sufficiently large $m$. This proves (i) via Theorem~\ref{si:thm-single} and (ii) via Proposition~\ref{si:prop-prior-chi2} and data processing under $\mathcal D_p^{\otimes n}$ (for Bell measurements, single-qubit depolarization acts by independent classical relabeling of Bell outcomes).

For (iii), given $8$ noisy copies, read all edge records and compute the $8$ offline frames $\hat b^{(r)}=\hat b(\tilde w^{(r)})$ ($r\in[8]$). Because shifting $s$ by any codeword of $\mathsf C$ leaves the coset $\mathsf C+b+s$ invariant, there are at most $3^m2^{r_H}$ distinct coset-basis hypotheses $[\theta]=(\alpha,[s])$. Set $\tau_8:=0.0025$ ($t_8:=\lfloor\tau_8m\rfloor$), let $\Pi_{[\theta]}:=\bigotimes_{r=1}^8\sum_{\operatorname{dist}(x+\hat b^{(r)},\mathsf C+s)\le t_8}\ket x_\alpha\bra x_\alpha$ on the $8m$ data endpoints, and measure $\{\Pi_{\rm accept},I-\Pi_{\rm accept}\}$, where $\Pi_{\rm accept}$ projects onto $\operatorname{span}(\bigcup_{[\theta]}\operatorname{ran}\Pi_{[\theta]})$. Under $\sigma_0^{\otimes8}$, conditioned on the records the endpoints are in $(I/2)^{\otimes8m}$, so rank subadditivity gives
\begin{equation}
\begin{aligned}
 \Pr\nolimits_0[\mathrm{accept}]
 &\le2^{-8m}\sum_{[\theta]}\operatorname{rank}(\Pi_{[\theta]})
 \le3^m2^{r_H}\cdot2^{-8m}\bigl(2^{m-r_H}2^{m\mathrm h_2(\tau_8)}\bigr)^8\\
 &\le2^{-m[7(0.256)-8\mathrm h_2(0.0025)-\log_23]}
 <2^{-0.00534m}=e^{-\Omega(m)}.
\end{aligned}
\end{equation}
Because a noisy endpoint string labeled $x_\theta^{(r)}$ in the signed eigenbasis $\{\ket{\cdot}_\theta\}$ of Sec.~\ref{si:family-def} carries unsigned label $y_\alpha^{(r)}=x_\theta^{(r)}+s$ in $\{\ket{\cdot}_\alpha\}$, one has $\operatorname{dist}(y_\alpha^{(r)}+\hat b^{(r)},\mathsf C+s)=\operatorname{dist}(x_\theta^{(r)}+\hat b^{(r)},\mathsf C)$, so under $\sigma_\theta^{\otimes8}$ the acceptance probability is at least $\Pr[\forall r\in[8],\operatorname{dist}(x_\theta^{(r)}+\hat b^{(r)},\mathsf C)\le t_8]$. Since $p<p_0^{\rm crossbar}\le0.00325$, Proposition~\ref{si:cb-prop-peierls} gives $\eta_{\rm eff}(p)\le\eta_{\rm eff}(0.00325)<0.002429<\tau_8$, while either width choice drives $\Delta_{\rm macro}\to0$ ($M<15m/16$), so Chernoff's bound gives $\Pr_\theta[\mathrm{reject}]=o(1)$.

For (iv), at $0<p\le9\times10^{-4}$ with $A_*=4.20$ and $W(m)=2\lceil\frac12A_*\ln m\rceil$, Proposition~\ref{si:cb-prop-peierls} applies to any binary matrix $A\in\mathbb F_2^{M\times m}$: since $M<15m/16$, the macro-contour bound~\eqref{si:cb-eq-macro} only decreases relative to the $M=15m/16$ evaluation at $z=45$ (giving $\Delta_{\rm macro}=O(m^{-1.089}\ln^2m)=o(1)$), while the independent witnesses $Z_j:=\mathbf 1_{F_j^{\rm bot}\cup\{\epsilon_{{\rm end},j}=1\}}$ satisfy $\mathbb EZ_j\le\eta_{\rm eff}(9\times10^{-4})<0.000468<1/2048$, so Eq.~\eqref{si:cb-eq-droplet} and Chernoff's bound give $\varepsilon_m:=\Pr[\operatorname{dist}(x+\epsilon_{\rm end}+\hat b(\tilde w),\mathsf C)>t_m]=o(1)$ for $t_m=\lfloor m/2048\rfloor$. Hence $7$ pairs ($14$ copies) reject $\sigma_\theta$ with probability at most $14\varepsilon_m=o(1)$. Under $\sigma_0$, the $7$-pair Hamming-ball bound at $\tau=1/1024$ is at most $3^m[2^{-r_H}2^{m\mathrm h_2(1/1024)}]^7\le2^{-m[7(0.256-\mathrm h_2(1/1024))-\log_23]}<2^{-0.1288m}=e^{-\Omega(m)}$.
\end{proof}

\section{Deferring every Pauli correction}
\label{si:bus-deferred}
The compilers used below normally correct Pauli errors using measurement records. To fit the local source model, we move these corrections into classical processing by the learner. A Pauli correction propagates through Clifford gates as another Pauli, and through a fixed Pauli measurement as a relabeling of its outcome. This is the usual Pauli-frame bookkeeping~\cite{Knill2005Quantum,Raussendorf2006Fault}. It remains exact with noisy records when the frame is evaluated after the copy has been produced.

A circuit is Pauli-adaptive if it is a time-ordered sequence built from the following four kinds of operation.
\begin{enumerate}
\item preparations of fresh qubits in fixed product states, and discarding of qubits,
\item fixed Clifford unitaries $U$,
\item measurements of fixed Hermitian Pauli operators $P_k$, $k=1,\dots,J$, with projectors $\Pi_y=[I+(-1)^yP_k]/2$, whose outcomes $y\in\mathbb F_2$ are written into records,
\item Pauli corrections $W$, each chosen by a known function of the records written before it.
\end{enumerate}
The planar circuit of Sec.~\ref{si:planar-source}, whose only adaptive operations are final Pauli corrections, and the localized circuit of Lemma~\ref{si:lem-bus}(i) are Pauli-adaptive. The feedback-free version $\mathcal Q'_0$ of a Pauli-adaptive circuit $\mathcal Q'$ omits all corrections and keeps all other operations, records included. Each omitted correction retains an identity time slot, so both circuits use the same fixed set of fault locations. A noise realization consists of Pauli faults inserted between operations and of readout flips $e=(e_1,\dots,e_J)\in\mathbb F_2^J$. The $k$th measurement with raw outcome $y_k$ writes the record $\tilde y_k=y_k+e_k$, and the corrections of $\mathcal Q'$ are evaluated on these flipped records. We run $\mathcal Q'$ and $\mathcal Q'_0$ with the same noise realization. For a record string $g\in\mathbb F_2^J$, we write $\omega(g)$ and $\omega_0(g)$ for the unnormalized output states on the remaining non-record quantum wires of $\mathcal Q'$ and $\mathcal Q'_0$ on the branch indexed by classical records $g$ (so the full classical-quantum outputs are $\sum_g\ket g\bra g\otimes\omega(g)$ and $\sum_g\ket g\bra g\otimes\omega_0(g)$, and $\tr\omega(g)$ is the probability of $g$).

For Pauli operators $F$ and $P$ we set $[F,P]=0$ if they commute and $[F,P]=1$ if they anticommute. Then $F^\dagger PF=(-1)^{[F,P]}P$, and conjugation of the projectors yields the relabeling identity
\begin{equation}
 \Pi_yF=F\,\Pi_{y+[F,P]},
 \label{si:eq-relabel}
\end{equation}
with addition modulo 2. Global phases of Pauli operators play no role and are dropped.

Given a record string $\tilde f=(\tilde y_1,\dots,\tilde y_J)$ of $\mathcal Q'_0$, a pass through the operations in time order defines a Pauli frame $F$ and virtual records $\tilde y_k'$. The frame starts at $F=I$. Each operation updates it by the rules below:
\begin{itemize}
\item a Clifford unitary $U$ maps $F$ to $UFU^\dagger$,
\item the $k$th measurement leaves $F$ unchanged and defines the virtual record $\tilde y_k'=\tilde y_k+[F,P_k]$,
\item a correction $W$, evaluated on the virtual records written before it, maps $F$ to $FW^\dagger$,
\item a preparation extends $F$ by the identity on the new qubit, discarding a qubit removes its tensor factor from $F$, and Pauli faults do not enter the pass.
\end{itemize}
We write $F(\tilde f)$ for the final frame and $\tilde f'=(\tilde y_1',\dots,\tilde y_J')$ for the virtual record string.

\begin{lemma}[Deferred Pauli frame]
\label{si:lem-deferred}
Let $\mathcal Q'$ be a Pauli-adaptive circuit and $\mathcal Q'_0$ its feedback-free version, run with the same noise realization.
\begin{enumerate}
\item[(i)] The maps $\tilde f\mapsto\tilde f'$ and $\tilde f\mapsto F(\tilde f)$ are determined by the circuit. They involve neither the noise realization nor any operation applied after the circuit, and $\tilde f\mapsto\tilde f'$ is a bijection of $\mathbb F_2^J$.
\item[(ii)] For each record string $\tilde f$,
\begin{equation}
 \omega_0(\tilde f)=F(\tilde f)\,\omega(\tilde f')\,F(\tilde f)^\dagger .
 \label{si:eq-deferred}
\end{equation}
In particular, $\mathcal Q'_0$ produces $\tilde f$ with the probability with which $\mathcal Q'$ produces $\tilde f'$.
\end{enumerate}
Equation~\eqref{si:eq-deferred} also holds for the branch operators averaged over a random noise realization drawn in advance from a law that does not depend on the outcomes.
\end{lemma}

\begin{proof}
Fix the noise realization. We show by induction over the operations that after each initial segment of the circuit the branch operators obey $\omega_0=F\omega F^\dagger$. Here $F$ is the current frame, $\omega_0$ is the branch of $\mathcal Q'_0$ with the records written so far, and $\omega$ is the branch of $\mathcal Q'$ whose records are the corresponding virtual records. Both circuits start in the same state, with $F=I$.

\emph{Preparations, discarding and faults.} A fresh qubit in a state $\zeta$ gives $\omega_0\otimes\zeta=(F\otimes I)(\omega\otimes\zeta)(F\otimes I)^\dagger$. For a discarded qubit $q$ we write $F=F_q\otimes F_{\bar q}$. The partial trace over $q$ is cyclic on that qubit, which yields $\tr_q(F\omega F^\dagger)=F_{\bar q}(\tr_q\omega)F_{\bar q}^\dagger$. A Pauli fault $\Gamma$ acts on both circuits, and $\Gamma F\Gamma^\dagger=\pm F$ implies $\Gamma\omega_0\Gamma^\dagger=F(\Gamma\omega\Gamma^\dagger)F^\dagger$.

\emph{Clifford unitaries.} Both circuits apply $U$, and $U\omega_0U^\dagger=(UFU^\dagger)(U\omega U^\dagger)(UFU^\dagger)^\dagger$. The updated frame $UFU^\dagger$ is again a Pauli operator since $U$ is a Clifford unitary.

\emph{Measurements.} Let the $k$th measurement of $\mathcal Q'_0$ return the raw outcome $y_k$. Equation~\eqref{si:eq-relabel} and its adjoint $F^\dagger\Pi_y=\Pi_{y+[F,P_k]}F^\dagger$ give
\begin{equation}
 \Pi_{y_k}\,\omega_0\,\Pi_{y_k}=F\,\Pi_{y_k'}\,\omega\,\Pi_{y_k'}\,F^\dagger,\qquad y_k'=y_k+[F,P_k].
 \label{si:eq-measure-step}
\end{equation}
The right side is the frame applied to the branch of $\mathcal Q'$ in which the same measurement returns $y_k'$. The readout flip $e_k$ is common to both circuits and turns the two raw outcomes into the records $\tilde y_k$ and $\tilde y_k'=\tilde y_k+[F,P_k]$, as in the rule for the virtual records. Readout flips and the relabeling are both additions modulo 2 and commute. The frame is unchanged.

\emph{Corrections.} By the induction hypothesis, the virtual records before a correction are determined by the actual earlier records. The Pauli operator applied by $\mathcal Q'$ is therefore the same $W$ computed in the pass. The circuit $\mathcal Q'_0$ applies nothing, and $\omega_0=F\omega F^\dagger=(FW^\dagger)(W\omega W^\dagger)(FW^\dagger)^\dagger$.

At the end of the circuit the invariant is Eq.~\eqref{si:eq-deferred}, and its trace equates the two probabilities. Each update uses the circuit and records written earlier, but neither the faults nor the flips, which proves the first part of (i). The virtual record $\tilde y_k'$ differs from $\tilde y_k$ by a function of $\tilde y_1,\dots,\tilde y_{k-1}$. The map $\tilde f\mapsto\tilde f'$ is therefore triangular and invertible. Finally, both sides of Eq.~\eqref{si:eq-deferred} are linear in the branch operators, and the maps of (i) do not depend on the noise realization. Averaging over a fault pattern sampled before the run, with no feedback from the outcomes, preserves the identity.
\end{proof}

The resulting frame may be nonlinear in the records because it contains the compiler's decoder. Both learner models allow this function to be evaluated classically after a copy is received, so the source need not evaluate it.

\section{A three-dimensional source with a fault-tolerant bus}
\label{si:bus}
A third spatial dimension reduces the number of outputs needed for the same record-coded family. A fault-tolerant bus localizes the sparse CNOT circuit with $O(m^{3/2}\log^3m)$ qubits, and the bounded control and data degrees keep residual flips sparse. We use these two properties to establish the source condition~\eqref{si:eq-source-condition} and the following separation at constant depth.

\begin{theorem}[Three-dimensional statistical separation]
\label{si:thm-main}
There are constants $d_0$, $p_0>0$ and $m_0$ (one may take $m_0=7\cdot2^{24}$) with the following property. For each $m\ge2048$ divisible by $16$ there is a known family of sources on the cubic lattice $\mathbb Z^3$ with unit spacing, consisting of a null source $\mathcal C_0$ and alternatives $\mathcal C_\theta$ labeled by the signed axes $\theta=(\alpha,s)$, $P_i=(-1)^{s_i}\alpha_i\in\{\pm X,\pm Y,\pm Z\}$, with $n\le N_{\rm sp}=O(m^{3/2}\log^3m)$ output and spatial qubits. Each source acts on $(\ket0\bra0)^{\otimes N_{\rm sp}}$ with constant site multiplicity by at most $d_0$ layers of nearest-neighbor channels (each with a bounded local product-environment dilation), discarding the remaining $N_{\rm sp}-n$ spatial wires, without postselection and without classical feedback. The sources do not depend on $p$. Let each output qubit, records included, pass through $\mathcal D_p$ ($0<p<1$), and let $\sigma_0$ and $\sigma_\theta$ be the noisy outputs. For each fixed $0<p<p_0$ and every $m\ge m_0$ divisible by $16$, the promise test that separates $\sigma_0$ from all $\sigma_\theta$ has
\begin{equation}
 N_Q\le64,\qquad N_C\ge\tfrac15\,e^{m/64}=\exp\bigl[\Omega\bigl(n^{2/3}/\log^2n\bigr)\bigr],
 \label{si:eq-main}
\end{equation}
and $\norm{\sigma_\theta-\sigma_0}_1\ge2-e^{-\Omega(m)}$ for each $\theta$ (Proposition~\ref{si:prop-3d-markov} extends $N_Q\le64$ to every $m\ge2048$ divisible by $16$ for $0<p<p_0^{\rm Markov}$). The lower bound $N_C\ge\tfrac15\,e^{m/64}$ holds for every $m\ge2048$ divisible by $16$, every $0<p<1$, and every single-copy learner with arbitrary adaptive POVMs on whole copies and unlimited classical computation. The quantum learner reads the records qubit by qubit, measures corresponding endpoints of two copies in the Bell basis, outputs one classical bit, and uses $\exp[O(m)]$ classical postprocessing. All ideal and noisy outputs are fully separable.
\end{theorem}

The source localizes the CNOT circuit of Lemma~\ref{si:lem-cnot} with the fault-tolerant bus of Ref.~\cite{Choe2025How}, omits its Pauli corrections, and retains every outcome as a noisy record. The unknown axes act last on bare endpoints. The learner accounts for the omitted corrections through the deferred frame of Lemma~\ref{si:lem-deferred}. Section~\ref{si:bus-resources} combines the code, noise and geometric bounds into the proof of Theorem~\ref{si:thm-main}.

\subsection{The fault-tolerant bus}
\label{si:bus-primitive}
Fault-tolerant quantum buses generate long-range Bell pairs at constant depth using nearest-neighbor operations on a three-dimensional array~\cite{Choe2024Long}. We use the circuit-localization construction of Ref.~\cite{Choe2025How}, which realizes long-range CNOT layers at a constant-factor depth overhead and maps local stochastic noise to local stochastic noise.

A random Pauli operator $\Gamma$ on a set $V$ of qubits is local stochastic with parameter $\lambda$ if
\begin{equation}
 \Pr[S\subseteq\operatorname{supp}\Gamma]\le\lambda^{|S|}\qquad\text{for all }S\subseteq V,
 \label{si:eq-local-stochastic}
\end{equation}
where $\operatorname{supp}\Gamma$ is the set of qubits on which $\Gamma$ acts nontrivially~\cite{Bravyi2020Quantum,Choe2025How}. A circuit runs with local stochastic noise of strength $p$ when a Pauli fault follows each step (including preparation), the fault of each step is local stochastic with parameter $p$ on the locations of that step, and a faulty measurement returns the flipped outcome. The faults of different time steps may be correlated in an arbitrary way.
This definition and this noise model are those of Secs.~3.1 and~3.2 of Ref.~\cite{Choe2025How} (here and below, numbering follows arXiv:2402.13863v1). The corresponding published version uses Secs.~III~A--B. Fault patterns are drawn from a fixed law before the run, and no measurement outcome feeds back into the noise, although the faults may change the recorded outcomes.

\begin{lemma}[Fault-tolerant bus~\cite{Choe2025How}]
\label{si:lem-bus}
There are constants $p_{\rm bus}>0$, $c_1>0$ and $c_2>0$ with the following property. Let $\mathcal Q$ be a circuit on $B$ qubits that starts from a product of $\ket0$ and $\ket+$ states and applies $L$ layers of CNOT gates, each layer acting on disjoint pairs of arbitrary qubits. There is a circuit $\mathcal Q'$ of nearest-neighbor operations on the cubic lattice $\mathbb Z^3$ with the following properties.
\begin{enumerate}
\item[(i)] The circuit $\mathcal Q'$ uses $O(B^{3/2}\log^3B)$ qubits and quantum depth $O(L)$. It consists of preparations of product states, Clifford gates, measurements of fixed Pauli operators and Pauli corrections. The corrections are known, efficiently computable functions of earlier outcomes, and no other operation depends on the outcomes. At the end of $\mathcal Q'$ the $B$ qubits of $\mathcal Q$ sit on bare physical qubits, with no decoding step.
\item[(ii)] Without faults, for each outcome sequence of positive probability, the state of these $B$ qubits at the end of $\mathcal Q'$ is the output of $\mathcal Q$.
\item[(iii)] Let $\mathcal Q'$ run with local stochastic noise of strength $p<p_{\rm bus}$, with its corrections computed from the flipped outcomes. The computational-basis readout of the $B$ qubits, averaged over the outcomes, then has the distribution of the output of $\mathcal Q$ subject to random Pauli faults $\Gamma_0,\dots,\Gamma_L$, where $\Gamma_0$ acts after the preparation, $\Gamma_t$ acts after the $t$th layer, and each $\Gamma_t$ is local stochastic with parameter
\begin{equation}
 \lambda(p)=c_1p^{c_2}.
 \label{si:eq-lambda}
\end{equation}
The faults of different layers may be correlated.
\end{enumerate}
\end{lemma}

Lemma~\ref{si:lem-bus} collects results of Ref.~\cite{Choe2025How}. The fault-tolerant preparation of Bell pairs between bare endpoints is Sec.~3.3 and Theorem~4.1 there, and the teleportation of arbitrary inputs through the bus is Corollary~4.3. The localization of a whole circuit, with $O(B^{3/2}\log^3B)$ qubits on a three-dimensional grid, a constant-factor increase of the quantum depth and the map from noise of strength $p$ to noise of strength $c_1p^{c_2}$ on the original circuit, is Theorem~4.5, the formal version of Theorem~1.1.
Parts (i) and (ii) describe the construction of Secs.~2.4 and~3 of Ref.~\cite{Choe2025How} for a Clifford input circuit rather than a quoted theorem, and (ii) holds because noiseless teleportation with the correct Pauli corrections is exact on every branch. For the fixed CNOT circuit used here, each layer is a predetermined bus transfer, a fixed local CNOT layer and a transfer back. The resource preparations and measurement bases are fixed, and only the Pauli corrections depend on outcomes. In the published version these ingredients are Corollaries~4 and~5 and Theorem~7 (pp.~010357-13 and 010357-19--21), corresponding to Corollaries~3.2 and~4.3 and Theorem~4.5 of arXiv v1. For the 3D routing of Theorem~2.6 used in Theorem~4.5 of Ref.~\cite{Choe2025How}, pad $\mathcal Q$ with $s^2-B$ idle product-state qubits ($s=2\lceil\sqrt{B}/2\rceil$) and discard the idle wires afterward (restricting each effective fault to the original $B$ wires preserves every subset local-stochastic bound). Taking the final computational-basis marginal in Theorem~4.5(v) gives part~(iii), the readout noise map used in Lemma~\ref{si:lem-flips}.

The bus fits the source model because its only adaptive operations are Pauli corrections and its outputs are bare qubits. Lemma~\ref{si:lem-deferred} moves those corrections to the learner. We next identify the ideal record-coded output and bound residual endpoint flips.

\subsection{The source and its ideal output}
\label{si:bus-source}
The source runs the bus without corrections, keeps all records and rotates the bare endpoints by the unknown axes. Its noiseless output is exactly the record-coded family of Eq.~\eqref{si:eq-family}.

Let $A$ be the $M\times m$ matrix of Proposition~\ref{si:prop-code}, with $M=15m/16$, $\mathsf C=\operatorname{row}A$ and $H=\ker A$, and let $\mathcal U_A$ be the circuit of Lemma~\ref{si:lem-cnot}. It starts from $\ket+^{\otimes M}$ on the controls and $\ket0^{\otimes m}$ on the data, applies $L\le L_{\max}=127$ layers of CNOT gates from controls to data, and maps $\ket y\ket0$ to $\ket y\ket{yA}$ for $y\in\mathbb F_2^M$. Lemma~\ref{si:lem-bus} with $\mathcal Q=\mathcal U_A$ and $B=M+m$ provides the localized circuit $\mathcal Q'$ and its feedback-free version $\mathcal Q'_0$. For $\theta=(\alpha,s)$ we let $V_i$ be a single-qubit Clifford unitary with $V_iZV_i^\dagger=P_i=(-1)^{s_i}\alpha_i$, and $\ket x_\theta=\bigotimes_iV_i\ket{x_i}$ is then the product basis in which $P_i$ has eigenvalue $(-1)^{x_i}$. Each Pauli operator on the data equals $X^bZ^a$ up to a phase, for unique $a,b\in\mathbb F_2^m$, and we call $b$ its $X$-part.

The source $\mathcal C_\theta$ implements the following steps.
\begin{enumerate}
\item Prepare all qubits of $\mathcal Q'$ in their product initial states, with the controls in $\ket+$ and the data in $\ket0$.
\item Run $\mathcal Q'_0$. Write each measurement outcome as a computational-basis record on the measured qubit, or by a CNOT on a fresh auxiliary qubit at the same site when $\mathcal Q'_0$ uses the measured qubit again. Keep all records as outputs.
\item Discard the controls and all qubits of $\mathcal Q'$ that are neither data nor records.
\item Dephase each data qubit in the computational basis.
\item Apply $V_i$ to data qubit $i$, for $i=1,\dots,m$.
\end{enumerate}
The null source $\mathcal C_0$ runs steps 1--4 and then replaces each data qubit by $I/2$, an on-site channel that needs no knowledge of $\theta$. The data qubits after step 4 are the bare endpoints, and $\theta$ enters in step 5 alone.

\begin{proposition}[Ideal output]
\label{si:prop-ideal}
Without noise, let $\pi(f)$ be the probability of the record string $f$, and let $b(f)\in\mathbb F_2^m$ be the $X$-part on the data of the frame $F(f)$ of Lemma~\ref{si:lem-deferred}. For each $f$ with $\pi(f)>0$, the endpoints of $\mathcal C_\theta$ are in the state
\begin{equation}
 \rho_{\theta|f}=\frac1{|\mathsf C|}\sum_{c\in \mathsf C}\ket{c+b(f)}_\theta\bra{c+b(f)}_\theta .
 \label{si:eq-ideal}
\end{equation}
The functions $\pi$ and $b$ do not depend on $\theta$, and the outputs of $\mathcal C_\theta$ and $\mathcal C_0$ are exactly the states $\rho_\theta$ and $\rho_0$ of Eqs.~\eqref{si:eq-family} and~\eqref{si:eq-family-null}.
\end{proposition}

\begin{proof}
Lemma~\ref{si:lem-deferred} applies to $\mathcal Q'$ and $\mathcal Q'_0$ with no faults and no flips. The record string $f$ of $\mathcal Q'_0$ occurs with the probability of $f'$ in $\mathcal Q'$, and $\omega_0(f)=F(f)\,\omega(f')\,F(f)^\dagger$. By Lemma~\ref{si:lem-bus}(ii), the normalized state $\omega(f')/\tr\omega(f')$ restricted to the $B$ qubits is the output $2^{-M/2}\sum_{y\in\mathbb F_2^M}\ket y\ket{yA}$ of $\mathcal U_A$. Conditioned on the retained record string $f$, step 3 traces out all remaining work and control qubits other than the data. With $F(f)=F_{\rm d}\otimes F_{\rm r}$ on the data and on the rest, the data are left in $F_{\rm d}\,\omega_{\rm d}\,F_{\rm d}^\dagger$, where
\begin{equation}
 \omega_{\rm d}=2^{-M}\sum_{y\in\mathbb F_2^M}\ket{yA}\bra{yA}=\frac1{|\mathsf C|}\sum_{c\in \mathsf C}\ket c\bra c ,
\end{equation}
since $y\mapsto yA$ maps $\mathbb F_2^M$ onto $\mathsf C$ with fibers of equal size, as in Lemma~\ref{si:lem-cnot}. On a diagonal state the $Z$-part of $F_{\rm d}$ acts trivially and its $X$-part shifts each basis string by $b(f)$. The dephasing of step 4 leaves the resulting state $|\mathsf C|^{-1}\sum_c\ket{c+b(f)}\bra{c+b(f)}$ unchanged. Step 5 maps $\ket x$ to $\ket x_\theta$ up to a phase, because $P_iV_i\ket{x_i}=V_iZ\ket{x_i}=(-1)^{x_i}V_i\ket{x_i}$, which proves Eq.~\eqref{si:eq-ideal}. The records are diagonal in the computational basis, and the output of $\mathcal C_\theta$ is $\sum_f\pi(f)\ket f\bra f\otimes\rho_{\theta|f}$. The distribution $\pi$ and the frame are computed from the known circuit $\mathcal Q'_0$ without reference to $\theta$. The null source shares steps 1--4 with $\mathcal C_\theta$, which yields the same $\pi$ and the state $\rho_0$.
\end{proof}

Every positive-probability record contributes this exact conditional state. The source builds its known code and bus before $\theta$ enters and receives no unknown quantum input, which is the distinction identified in Remark~\ref{si:rem-erase-last}. Noise damps individual high-weight Pauli expectations, while the Bell test combines exponentially many code constraints.

\subsection{Noise on every output}
\label{si:bus-noise}
Local depolarizing noise acts on the records as readout flips, and on the endpoints it can be moved before the unknown rotation. In the analysis, correcting the endpoint readout with the frame computed from the noisy records leaves a codeword of $\mathsf C$ plus sparse residual flips.

For a noisy record string $\tilde f$, let $\hat b(\tilde f)=b(\tilde f)$ be the $X$-part on the data of the frame $F(\tilde f)$ of Lemma~\ref{si:lem-deferred}, evaluated on the noisy records. Let $x\in\mathbb F_2^m$ be the outcome of a measurement of the noisy endpoints in the basis $\{\ket x_\theta\}$. This outcome serves the analysis alone. We write $\mathbf 1_E\in\mathbb F_2^m$ for the indicator vector of a set $E\subseteq[m]$.

\begin{lemma}[Residual flips]
\label{si:lem-flips}
Let $0<p<p_{\rm bus}$. In the noisy output $\sigma_\theta$, the string $x+\hat b(\tilde f)$ has the distribution of $c+\mathbf 1_E$, where $c\in \mathsf C$ and $E\subseteq[m]$ are random and possibly dependent, and
\begin{equation}
 \Pr[S\subseteq E]\le\eta(p)^{|S|}\qquad\text{for all }S\subseteq[m],
 \label{si:eq-flips}
\end{equation}
with
\begin{equation}
 \eta(p)=\min\bigl\{1,\,B_0\,\lambda(p)^{1/[64(L_{\max}+1)]}\bigr\},\qquad B_0=61(L_{\max}+1).
 \label{si:eq-eta}
\end{equation}
The function $\eta$ does not depend on $m$, and $\eta(p)\to0$ as $p\to0$.
\end{lemma}

\begin{proof}
\emph{Records and endpoints.} A record is a computational-basis state, and
\begin{equation}
 \mathcal D_p(\ket y\bra y)=(1-p/2)\ket y\bra y+(p/2)\ket{y+1}\bra{y+1}.
\end{equation}
The noise on the records is therefore an independent flip of each record with probability $p/2$. No operation of $\mathcal Q'_0$ reads a record, which allows us to place each flip at the time of its measurement, where it is a readout flip in the sense of Sec.~\ref{si:bus-deferred}. On an endpoint, $\mathcal D_p$ commutes with $V_i$ by unitary covariance, $\mathcal D_p(VXV^\dagger)=V\mathcal D_p(X)V^\dagger$, and with the dephasing of step 4. Moved before step 4, it acts on the data at the end of $\mathcal Q'_0$ as the Pauli channel that applies $X$, $Y$ or $Z$ with probability $p/4$ each, independently on each endpoint. Discarded qubits are not outputs and receive no noise. The noisy source is therefore $\mathcal Q'_0$ with independent readout flips of probability $p/2$ and independent terminal faults of total probability $3p/4$ per endpoint, followed by noiseless steps 3--5. The faults and readout flips are sampled before the run. Each location of a time step is faulty independently with probability at most $3p/4$, which makes the noise local stochastic of strength $p$ in the sense of Lemma~\ref{si:lem-bus}.

\emph{Deferred frame.} Lemma~\ref{si:lem-deferred} applies to $\mathcal Q'$ and $\mathcal Q'_0$ with this noise. Let $x'$ be the computational-basis readout of the data at the end of $\mathcal Q'$. Given $\tilde f$, the data of $\mathcal Q'_0$ are in $F_{\rm d}\,\omega_{\rm d}\,F_{\rm d}^\dagger$, where $F_{\rm d}$ is the data factor of $F(\tilde f)$ and $\omega_{\rm d}$ is the data state of $\mathcal Q'$ on the branch $\tilde f'$. The operator $F_{\rm d}$ maps $\ket z$ to $\ket{z+\hat b(\tilde f)}$ up to a phase. The computational-basis readout after step 4 coincides with $x$, since $V_i$ maps $\ket{x_i}$ to the corresponding vector of the basis $\{\ket x_\theta\}$. It follows that
\begin{equation}
 \Pr\bigl[x+\hat b(\tilde f)=z,\ \tilde f\bigr]=\Pr\bigl[x'=z,\ \tilde f'\bigr]\qquad\text{for all }z\in\mathbb F_2^m .
\end{equation}
The sum over $\tilde f$, with the bijection of Lemma~\ref{si:lem-deferred}(i), shows that $x+\hat b(\tilde f)$ has the distribution of $x'$.

\emph{Bus.} By Lemma~\ref{si:lem-bus}(iii), $x'$ has the distribution of the data readout of $\mathcal U_A$ subject to Pauli faults $\Gamma_0,\dots,\Gamma_L$, each local stochastic with parameter $\lambda(p)$. We propagate these faults to the end of $\mathcal U_A$. A CNOT maps $X$ on its control to $X$ on control and target and keeps $X$ on its target. The $Z$ components of the faults do not flip the computational-basis data readout and need not be tracked. In $\mathcal U_A$ controls are never targets and data are never controls. The final state is the propagated fault applied to $2^{-M/2}\sum_y\ket y\ket{yA}$, and its data readout is $x'=c+e$, where $c=yA\in \mathsf C$ and $e\in\mathbb F_2^m$ is the $X$-part on the data of the propagated fault. We set $E=\operatorname{supp}e$.

\emph{Counting causes.} We call a location $(q,t)$, with $q$ a qubit of $\mathcal U_A$ and $t\in\{0,\dots,L\}$ a fault slot, a cause of data qubit $j$ if an $X$ or $Y$ fault at $(q,t)$ contributes to $e_j$. By the propagation rule, the causes of $j$ lie on $j$ itself or on the controls of the CNOT gates that target $j$. Each data qubit is the target of at most 60 gates of $\mathcal U_A$ and each control qubit participates in at most 64 gates, as in Lemma~\ref{si:lem-cnot}, with repeated gates on one pair counted with multiplicity. Each of the at most 61 qubits involved has $L+1\le L_{\max}+1$ slots, and $j$ has at most $B_0=61(L_{\max}+1)$ causes. A fault on a data qubit contributes to its own entry of $e$ alone, and a fault on a control contributes to at most 64 entries. Fix $S\subseteq[m]$. The vector $e$ is the sum modulo 2 of the contributions of the faulty locations, and $S\subseteq E$ requires a faulty cause $\phi(j)$ of each $j\in S$. There are at most $B_0^{|S|}$ maps $\phi$. Each location serves as $\phi(j)$ for at most 64 members of $S$. The image $\phi(S)$ then contains at least $|S|/64$ locations, and at least $|S|/[64(L_{\max}+1)]$ of them lie in one slot $t$. For $\lambda(p)\le1$, Eq.~\eqref{si:eq-local-stochastic} for $\Gamma_t$ bounds the probability that all locations of $\phi(S)$ are faulty by $\lambda(p)^{|S|/[64(L_{\max}+1)]}$. The union bound over $\phi$ proves Eqs.~\eqref{si:eq-flips} and~\eqref{si:eq-eta}, and for $\lambda(p)>1$ the bound with $\eta=1$ is trivial. The argument uses the marginal of each $\Gamma_t$ and holds for any correlation between slots. Finally, $\lambda(p)=c_1p^{c_2}\to0$ implies $\eta(p)\to0$.
\end{proof}

The construction needs $\eta(p)\to0$ and no numerical threshold. Propositions~\ref{si:prop-source} and~\ref{si:prop-3d-markov} below adopt the product-input slot convention of Lemma~\ref{si:lem-bus} ($L+1\le L_{\max}+1=128$ slots, with terminal faults already folded into the physical noise strength $p$ of $\mathcal Q'_0$). If a Hadamard layer preparing the controls or a separate terminal fault slot is instead counted explicitly (adding at most two slots), the $64$-layer bipartite edge-coloring schedule already noted in Lemma~\ref{si:lem-cnot} ($L\le64$) gives at most $67<128$ total slots, so the same effective-strength constants ($7808$, $8192$, $\lambda_{\rm layer}^*$ and $\lambda_{\rm Markov}^*$) remain valid, applied to $\lambda_{\rm eff}(p):=\max\{\lambda(p),p\}$ (requiring both $\lambda(p)<\lambda^*$ and $p<\lambda^*$) whenever a terminal slot is separated out. While Eq.~\eqref{si:eq-eta} extracts a $1/[64(L_{\max}+1)]$ root to bound every subset $S\subseteq E$, bounding the fault layers $\Gamma_0,\dots,\Gamma_L$ directly on the $B=31m/16$ wires of $\mathcal U_A$ avoids cause-map enumeration and gives a much sharper constant for the source condition~\eqref{si:eq-source-condition}.

\subsection{Bounds on residual endpoint errors}
\label{si:bus-close}
Layer-wise fault counting gives an exponential tail, and a Markov bound gives a finite-size guarantee for every $m\ge2048$ divisible by $16$. We also give a bound at the smaller source radius $t'_m$ for Sec.~\ref{si:sec-nonunital} and account for Pauli faults in the Bell receiver.

\begin{proposition}[Layer-wise exponential tail for the source condition]
\label{si:prop-source}\label{si:prop-3d-tail}
Let $t_m=\lfloor m/2048\rfloor$ and $k_m=\lceil(t_m+1)/8192\rceil$, and set
\begin{equation}
 \lambda_{\rm layer}^*:=\frac1{4e\cdot31\cdot2^{20}}=\frac1{4e\cdot32{,}505{,}856}\approx2.83\times10^{-9},\qquad
 p_0:=\min\bigl\{p_{\rm bus},\,(\lambda_{\rm layer}^*/c_1)^{1/c_2}\bigr\}.
 \label{si:eq-p0}
\end{equation}
For each $0<p<p_0$ and every $m\ge2048$ divisible by $16$,
\begin{equation}
 \Pr\bigl[\operatorname{dist}\bigl(x+\hat b(\tilde f),\mathsf C\bigr)>t_m\bigr]
 \le\Pr\bigl[|E|>t_m\bigr]
 \le128\binom{31m/16}{k_m}\lambda(p)^{k_m}
 \le\varepsilon_m:=\frac{128\cdot4^{-k_m}}{\sqrt{2\pi k_m}}=e^{-\Omega(m)},
 \label{si:eq-flip-tail}
\end{equation}
which yields
\begin{equation}
 \Pr\bigl[\operatorname{dist}\bigl(x+\hat b(\tilde f),\mathsf C\bigr)>t_m\bigr]\le\varepsilon_m<\frac1{1536}
 \label{si:eq-closed}
\end{equation}
uniformly for all $m\ge7\cdot2^{24}=117{,}440{,}512$ ($k_m\ge8$) divisible by $16$.
\end{proposition}
\begin{proof}
In $\mathcal U_A$ there are $B=M+m=31m/16$ wires and $L+1\le L_{\max}+1=128$ fault slots $\Gamma_0,\dots,\Gamma_L$ (under Lemma~\ref{si:lem-bus}'s product-input convention, or with ample margin below $128$ under the $64$-layer schedule of Lemma~\ref{si:lem-cnot}). Each faulty location in $\Gamma_t$ flips at most $64$ entries of $e$ (at most $64$ for a control wire and $1$ for a data wire), so $|E|\le64\sum_{t=0}^L|\operatorname{supp}\Gamma_t|$. If $|\operatorname{supp}\Gamma_t|\le k_m-1$ for every $t\in\{0,\dots,L\}$, then $|E|\le64\cdot128(k_m-1)=8192(k_m-1)<t_m+1$ by definition of $k_m=\lceil(t_m+1)/8192\rceil$, contradicting $|E|\ge t_m+1$. Thus $|E|>t_m$ forces $|\operatorname{supp}\Gamma_t|\ge k_m$ for some slot $t$. Applying the local-stochastic bound~\eqref{si:eq-local-stochastic} of parameter $\lambda(p)<\lambda_{\rm layer}^*$ to the $\binom{31m/16}{k_m}$ subsets of size $k_m$ in each of the at most $128$ slots gives the first inequality in Eq.~\eqref{si:eq-flip-tail}. Using $k_m\ge(t_m+1)/8192>m/(2048\cdot8192)=m/2^{24}$ gives $\frac{31m/16}{k_m}<31\cdot2^{20}$, and the factorial lower bound $k!\ge\sqrt{2\pi k}(k/e)^k$ ($k\ge1$) yields $\binom N{k}\le\frac{(eN/k)^k}{\sqrt{2\pi k}}$, hence $128\binom{31m/16}{k_m}\lambda(p)^{k_m}\le\frac{128}{\sqrt{2\pi k_m}}\bigl[e\cdot31\cdot2^{20}\lambda_{\rm layer}^*\bigr]^{k_m}=\frac{128\cdot4^{-k_m}}{\sqrt{2\pi k_m}}$. For $m\ge7\cdot2^{24}$ one has $t_m+1>57{,}344$, so $k_m\ge8$ and $\varepsilon_m\le\frac{128\cdot4^{-8}}{\sqrt{16\pi}}<\frac1{3626}<\frac1{1536}$. Finally $\operatorname{dist}(x+\hat b(\tilde f),\mathsf C)\le|E|$ since $x+\hat b(\tilde f)=c+\mathbf 1_E$ with $c\in\mathsf C$.
\end{proof}

\begin{proposition}[Correlation-free Markov source bound for all $m\ge2048$]
\label{si:prop-3d-markov}
Suppose the fault slots $\Gamma_0,\dots,\Gamma_L$ satisfy only the single-location marginal bound $\Pr[q\in\operatorname{supp}\Gamma_t]\le\lambda(p)$, with arbitrary spatial and temporal correlations within and across slots. Put
\begin{equation}
 \lambda_{\rm Markov}^*:=\frac1{2048\cdot1536\cdot7808}=\frac1{24{,}561{,}844{,}224}\approx4.07\times10^{-11},\qquad
 p_0^{\rm Markov}:=\min\bigl\{p_{\rm bus},\,(\lambda_{\rm Markov}^*/c_1)^{1/c_2}\bigr\}.
 \label{si:eq-p0-markov}
\end{equation}
Then for every $0<p<p_0^{\rm Markov}$ and every $m\ge2048$ divisible by $16$, $\Pr[\operatorname{dist}(x+\hat b(\tilde f),\mathsf C)>t_m]<1/1536$, so the $64$-copy Bell test achieves $N_Q\le64$, $N_C\ge\frac15e^{m/64}$ and $\norm{\sigma_\theta-\sigma_0}_1\ge2-\frac1{768}-e^{-\Omega(m)}$ at every $m\ge2048$ divisible by $16$.
\end{proposition}
\begin{proof}
As shown in Lemma~\ref{si:lem-flips}, each data coordinate $j\in[m]$ has at most $B_0=61(L_{\max}+1)=7808$ cause locations $(q,t)$, so $\Pr[j\in E]\le7808\lambda(p)$ and $\mathbb E|E|\le7808m\lambda(p)$ by linearity of expectation, regardless of correlations across locations. Since $|E|>t_m\iff|E|\ge t_m+1$ and $m/(\lfloor m/2048\rfloor+1)<2048$ for every integer $m\ge1$, Markov's inequality gives $\Pr[|E|>t_m]\le\mathbb E|E|/(t_m+1)<2048\cdot7808\lambda(p)<1/1536$. Proposition~\ref{si:prop-code} holds for every $m\ge2048$ divisible by $16$, and at $m\ge2048$ the null acceptance bound in Proposition~\ref{si:prop-bell} obeys $3^m[2^{-m/16}\sum_{j\le2t_m}\binom mj]^{32}\le e^{-c_{32}m}<1/24$ (with $c_{32}=32[\frac1{16}-\mathrm h_2(\frac1{1024})]\ln2-\ln3>0.0398$), while Corollary~\ref{si:cor-gap} gives $\norm{\sigma_\theta-\sigma_0}_1\ge2(1-1/1536-\beta_m)$.
\end{proof}

\begin{corollary}[Tightened half-radius interface and Pauli-noisy Bell receivers]
\label{si:cor-3d-half}
Let $t'_m:=\lfloor m/4096\rfloor$ and $k'_m:=\lceil(t'_m+1)/8192\rceil$.
\begin{enumerate}
\item[(i)] Replacing $(t_m,1/1536)$ by $(t'_m,1/3072)$ for downstream composition in Sec.~\ref{si:sec-nonunital}, Proposition~\ref{si:prop-source} holds at $\lambda(p)<\lambda_{\rm layer}^{\prime*}:=\lambda_{\rm layer}^*/2\approx1.41\times10^{-9}$ with $\Pr[\operatorname{dist}(x+\hat b(\tilde f),\mathsf C)>t'_m]\le\frac{128\cdot4^{-k'_m}}{\sqrt{2\pi k'_m}}=e^{-\Omega(m)}$ ($<1/3072$ for all $16\mid m\ge7\cdot2^{25}$), and Proposition~\ref{si:prop-3d-markov} holds at $\lambda(p)<\lambda_{\rm Markov}^{\prime*}:=\lambda_{\rm Markov}^*/4=\frac1{98{,}247{,}376{,}896}\approx1.02\times10^{-11}$ for all $16\mid m\ge4096$.
\item[(ii)] Suppose that on bare physical outputs the learner's single-qubit $Z$ record measurements suffer extra bit flips obeying a state-independent local-stochastic law of strength $p_{\rm recv}$ across record locations, independent of $\mathcal D_p^{\otimes n}$, and on each copy pair the $3m$ Bell-measurement locations $(\mathrm{CNOT}_{1_i\to2_i}\text{ and }X_{1_i},Z_{2_i}\text{ readouts}, i\in[m])$ suffer state-independent Pauli faults of marginal per-location rate at most $p_{\rm recv}$ (with no independence required between record flips and Bell-receiver faults). By subset expansion $\Pr[S\subseteq E_{\rm rec}^{\rm total}]\le\sum_{T\subseteq S}(p/2)^{|T|}p_{\rm recv}^{|S\setminus T|}=(p/2+p_{\rm recv})^{|S|}$ across record subsets $S$, the combined local-stochastic record-flip strength $p/2+p_{\rm recv}$ enters the effective fault strength $p_{\rm eff}:=\max\{p,\,p/2+p_{\rm recv}\}$ passed to Lemma~\ref{si:lem-bus} when verifying part~(i) via Proposition~\ref{si:prop-source} or~\ref{si:prop-3d-markov}. Under $\sigma_0$, conditioned on the records and any state-independent Pauli fault pattern, the Bell outcomes remain jointly uniform, leaving the null acceptance bound unchanged. Under $\sigma_\theta$, each pair's flipped Bell parities $E_{\rm recv}\subseteq[m]$ satisfy $\mathbb E|E_{\rm recv}|\le3mp_{\rm recv}$ from the marginal rates, and satisfy $\Pr[S\subseteq E_{\rm recv}]\le(3p_{\rm recv})^{|S|}$ when the $3m$ pair locations jointly obey a local-stochastic bound of strength $p_{\rm recv}$. Splitting $2t_m\ge2t'_m+t_m$ ($m\ge4096$) and $1/24=64/3072+32/1536$ preserves $N_Q\le64$ for all $16\mid m\ge4096$ when the $\lambda_{\rm Markov}^{\prime*}$ branch of part~(i) holds at $p_{\rm eff}$ with $3p_{\rm recv}\le(48\cdot32\cdot2048)^{-1}=1/3{,}145{,}728$, and for all sufficiently large $16\mid m$ when the $\lambda_{\rm layer}^{\prime*}$ branch holds at $p_{\rm eff}$ and the $3m$ pair locations are jointly local-stochastic with $3p_{\rm recv}<(4e\cdot2048)^{-1}$ (giving $\Pr[|E_{\rm recv}|>t_m]=e^{-\Omega(m)}$).
\end{enumerate}
\end{corollary}

The constants $p_0$ and $p_0^{\rm Markov}$ are positive and independent of $m$ and $n$.

\subsection{Geometry, depth and resources}
\label{si:bus-resources}
The source uses $B=M+m=31m/16$ computational qubits and $L\le127$ CNOT layers. By Lemma~\ref{si:lem-bus}(i), the circuit $\mathcal Q'$ occupies $O(B^{3/2}\log^3B)=O(m^{3/2}\log^3m)$ sites of the cubic lattice with unit spacing and has quantum depth $O(L)=O(1)$. Step 2 stores each outcome on the measured qubit or on a fresh auxiliary qubit at the same site. The number of time steps is a constant, and each site carries a constant number of qubits. We replace each site that carries several qubits by a cell of fixed size, which makes all gates nearest-neighbor between single-qubit sites and raises the depth by a constant factor. Steps 1, 3, 4 and 5 add a constant depth. A site of the enclosing box that the construction leaves unused may output a qubit in the state $I/2$. Such a qubit is independent of $\theta$, acts as a record with a uniform distribution, and counts toward $n$. All initial states are products, and each site holds a constant number of qubits, so the bus volume and bounded multiplicity bound both the spatial qubits $N_{\rm sp}$ and the retained outputs $n$:
\begin{equation}
 n\le N_{\rm sp}=O(m^{3/2}\log^3m),\qquad D=3,\qquad d=O(1).
 \label{si:eq-geometry}
\end{equation}
The bus and all retained records fit within this volume, bounding $n$, and inverting Eq.~\eqref{si:eq-geometry} with $\log m\le\log n$ gives $m=\Omega(n^{2/3}/\log^2n)$ (for general $n$, taking the largest $16\mid m$ with $n_D(m)\le n$ and $n-n_D(m)$ independent $I/2$ outputs as in Sec.~\ref{si:model-source} preserves $N_Q\le64$ and the $\log N_C$ exponents in 2D and 3D).

The construction uses nearest-neighbor gates at constant depth, product initial resources and bounded local environment density, as required by Sec.~\ref{si:model}. The source emits all records without feedback or postselection, and local depolarization acts on every output. The code, bus and record processing are known. Only the signed axes $\theta$, fixed across copies, are unknown.

\begin{proof}[Proof of Theorem~\ref{si:thm-main}]
For every $16\mid m\ge2048$, Proposition~\ref{si:prop-code} and Lemma~\ref{si:lem-cnot} provide $A$ ($M=15m/16$, $r_H\ge m/16$, $\nu(H)\le e^{-m/64}$) prepared in $L\le127$ CNOT layers. The nearest-neighbor cubic-lattice sources $\mathcal C_\theta,\mathcal C_0$ of Sec.~\ref{si:bus-source} have depth $d_0=O(1)$ and size $n=O(m^{3/2}\log^3 m)$ [Eq.~\eqref{si:eq-geometry}], independent of $p$ and without postselection or feedback, with ideal outputs~\eqref{si:eq-family}--\eqref{si:eq-family-null} by Proposition~\ref{si:prop-ideal}. For $0<p<p_0$, Proposition~\ref{si:prop-source} gives $\varepsilon_m=\frac{128\cdot4^{-k_m}}{\sqrt{2\pi k_m}}=e^{-\Omega(m)}\le1/1536$ for every $16\mid m\ge m_0:=7\cdot2^{24}$ (and Proposition~\ref{si:prop-3d-markov} gives $\varepsilon_m\le1/1536$ already for all $16\mid m\ge2048$ at $0<p<p_0^{\rm Markov}$). Invoking Corollary~\ref{si:cor-source-assembly} yields $N_C\ge\frac15e^{m/64}=\exp[\Omega(n^{2/3}/\log^2n)]$, $N_Q\le64$, $\norm{\sigma_\theta-\sigma_0}_1\ge2-e^{-\Omega(m)}$, and full separability; Remark~\ref{si:rem-cost} accounts for the classical postprocessing.
\end{proof}

\begin{remark}[Separable outputs]
\label{si:rem-separable}
By Corollary~\ref{si:cor-source-assembly}(ii), every ideal and noisy output of our record-coded constructions is a convex combination of product states. Without within-copy entanglement, the inter-sample Bell measurement simultaneously reads all three two-copy Pauli parities ($XX$, $YY$, and $ZZ$) without knowing the local axes, while the shared signs cancel between copies (cf.\ Proposition~\ref{si:prop-disclosed}).
\end{remark}

\begin{remark}[Classical cost of the quantum test]
\label{si:rem-cost}
The quantum learner measures $O(n)$ record qubits and performs $m$ Bell measurements per pair of copies, holding at most two $m$-qubit endpoint registers at a time. Its classical postprocessing evaluates the frames $\hat b(\tilde f)$ with the efficient decoder of Lemma~\ref{si:lem-bus}(i). It then enumerates the $3^m$ axis strings $\alpha$ and the codewords of $\mathsf C$ to find an $\alpha$ that places all 32 strings within distance $2t_m$ of $\mathsf C$, which takes $\exp[O(m)]$ time. Theorem~\ref{si:thm-main} therefore establishes the statistical separation defined in Sec.~\ref{si:model}. For the ideal family without noise, Proposition~\ref{si:prop-affine} replaces this enumeration by binary linear algebra on Bell outcomes from $43$ pairs of copies in $O(m^3)$ post-frame operations ($32$ pairs for uniform frames), whereas Sec.~\ref{si:cb-ag-dense} achieves fixed-$p$ deterministic polynomial-time decoding on the planar crossbar via an explicit Golay--algebraic-geometry code; achieving fixed-noise polynomial-time decoding directly for this sparse code or at the three-dimensional bus volume $O(m^{3/2}\log^3 m)$ remains open.
\end{remark}

\section{A planar source with output localization}
\label{si:planar-extension}
The Bell test tolerates a small density of erroneous endpoints. At fixed $p>0$, unprotected terminal depolarization flips a constant fraction of the $m$ bare outputs, and the whole-circuit guarantee of Ref.~\cite{Harley2026Planar} (Sec.~7.3) does not supply a fixed-noise sufficient threshold as the number of bare outputs grows. We therefore establish the weaker distance-to-code bound that the test needs, for the planar compiler of Harley and K\"onig~\cite{Harley2026Planar}, and realize the record-coded family on a square lattice. Fault-tolerant quantum input/output provides general ways to confine residual noise to bare inputs and outputs~\cite{Christandl2026InputOutput}. For the fixed-depth planar source with retained noisy records, we proceed in two steps. For each fault pattern, we control the joint marginal on the endpoints whose terminal decoders are fault-free (Sec.~\ref{si:planar-truncation}). We then bound the density of damaged endpoints and its tail across the concatenation levels (Secs.~\ref{si:planar-reduction} and~\ref{si:planar-threshold}). Section~\ref{si:sec-crossbar} constructed an explicit task-specific planar source with $n=\Theta(m^2\log^2 m)$; the present alternative route shows that a generic planar Clifford compiler already suffices.

For Harley and K\"onig~\cite{Harley2026Planar}, section and lemma numbers follow arXiv:2604.05870v1. Equation numbers refer to its HTML version. Section, lemma and figure identifiers also locate the PDF arguments. The ideal-boundary reduction and recursion in Lemmas~4.4.1 and~4.4.3 appear on printed pp.~33--36, and the planar unfolding in Sec.~7.3 and Fig.~29 on pp.~65--67.

\begin{theorem}[Planar statistical separation]
\label{si:planar-theorem}
There are constants $d_{\rm pl},p_{\rm pl},C,k>0$ such that, for every sufficiently large $m$ divisible by $16$, there is a family of nearest-neighbor sources on the square lattice with depth at most $d_{\rm pl}$ and
\begin{equation}
 n\le C m^2\log^k m,\qquad N_Q\le64,\qquad
 N_C\ge\tfrac15e^{m/64}
 \ge\exp\!\left[\Omega\!\left(\frac{\sqrt n}{\log^{k/2}n}\right)\right]
 \label{si:planar-complexities}
\end{equation}
for every fixed $0<p<p_{\rm pl}$. The sources do not depend on the actual value of $p$, use no nonlocal classical feedback or postselection, and retain every measurement record as an output. Every output undergoes $\mathcal D_p$. The null and alternative states are fully separable, and $\norm{\sigma_\theta-\sigma_0}_1\to2$ as $m\to\infty$, uniformly over the alternatives. The quantum test uses two-copy Bell measurements and $\exp[O(m)]$ classical processing.
\end{theorem}
Together with the one-dimensional results of Sec.~\ref{si:oned}, this independently confirms two as the minimum spatial dimension for a fixed-depth superpolynomial statistical separation in the model of Sec.~\ref{si:model}, complementing the sharper crossbar of Sec.~\ref{si:sec-crossbar} and the three-dimensional bus of Sec.~\ref{si:bus}.

\subsection{Terminal decoders and causal truncation}
\label{si:planar-truncation}
We first isolate the causal property of terminal decoders in a corrected circuit used only for the analysis. A realized causal noise comb is a sequence of CPTP maps acting at specified faulty locations and on a shared memory initialized in a fixed state. Local stochastic noise of strength $u$ means that any specified set of $s$ locations belongs to its support with probability at most $u^s$. The maps may be non-Pauli and arbitrarily correlated through that memory.

\begin{lemma}[Joint localization at terminal outputs]
\label{si:planar-truncation-lemma}
Let $Q=(\operatorname{Dec}_1\otimes\cdots\otimes\operatorname{Dec}_N)\circ Q_{\rm pre}$, where the terminal CPTP decoder gadgets $\operatorname{Dec}_i$ act on disjoint blocks and have no quantum or classical communication between blocks. Each gadget produces one output qubit and contains at most $g$ fault locations. For a fixed causal noise comb $E$, put
\begin{equation}
 J(E)=\{i:\operatorname{supp}E\cap\operatorname{Loc}(\operatorname{Dec}_i)\ne\varnothing\}.
 \label{si:planar-bad-blocks}
\end{equation}
There is a comb $E^{\rm pre}$ on $Q_{\rm pre}$ with support contained in $\operatorname{supp}E\cap\operatorname{Loc}(Q_{\rm pre})$ such that the outputs of $E\bowtie Q$ and $(\bigotimes_i\operatorname{Dec}_i)\circ(E^{\rm pre}\bowtie Q_{\rm pre})$ have identical joint reduced states on $J(E)^c$. This equality also holds with an arbitrary external reference system. If $E$ is local stochastic of strength $u$, then so is $E^{\rm pre}$, and for any designated set $I$ of outputs,
\begin{equation}
 \mathbb E|J(E)\cap I|\le |I|gu.
 \label{si:planar-bad-mean}
\end{equation}
\end{lemma}
\begin{proof}
Cut time after $Q_{\rm pre}$ and before every terminal decoder. Keep the comb's CPTP maps before this cut, discard its memory at the cut, and omit its later maps. This defines $E^{\rm pre}$ and never introduces a new faulty location. For every set $W$ of prefix locations,
\begin{equation}
 \Pr[W\subseteq\operatorname{supp}E^{\rm pre}]
 \le\Pr[W\subseteq\operatorname{supp}E]\le u^{|W|}.
 \label{si:planar-prefix-strength}
\end{equation}
The construction truncates a terminal time interval while retaining every prefix fault.

Fix the full CPTP comb, including its support, and let $\omega$ be the joint state of all decoder blocks and the noise memory $R$ at the cut. Retain any external reference. On a good block $i\notin J(E)$ the actual suffix applies exactly $\operatorname{Dec}_i$. Every other suffix operation acts on bad blocks and $R$, and these operations together form a trace-preserving map. Tracing their outputs therefore leaves the good blocks unchanged. With $J=J(E)$,
\begin{equation}
 \tr_{J,\mathrm{env}}\rho_{\rm actual}
 =\left(\bigotimes_{i\notin J}\operatorname{Dec}_i\right)
   \left(\tr_{Q_J,R}\omega\right)
 =\tr_J\rho_{\rm clean}.
 \label{si:planar-joint-marginal}
\end{equation}
Block-local measurement outcomes and corrections are included in the CPTP maps $\operatorname{Dec}_i$. Past records no longer used by a decoder can be traced out, and any required local control register belongs to its own decoder block. There are no control lines from another block. Equation~\eqref{si:planar-joint-marginal} follows from the no-signaling property of trace-preserving maps and remains valid for entangled $\omega$.

Equation~\eqref{si:planar-joint-marginal} concerns the full CPTP noise comb, before conditioning on any measurement or syndrome outcome. Finally, the union bound on the at most $g$ locations of $\operatorname{Dec}_i$ gives $\Pr[i\in J(E)]\le gu$. Summing over $i\in I$ proves Eq.~\eqref{si:planar-bad-mean}.
\end{proof}
The localization in Sec.~2.5 of Ref.~\cite{Harley2026Planar} replaces the entire comb by the identity when its support leaves a chosen region. Lemma~\ref{si:planar-truncation-lemma} instead retains every prefix fault and controls the joint marginal of all good outputs.

\subsection{Concatenation and distance to the code}
\label{si:planar-reduction}
Let $C_A$ be a known state-preparation Clifford circuit with no quantum input and $N$ quantum outputs. Use a fixed concatenated code correcting $t\ge1$ errors and its fault-tolerance gadgets. The construction in Eqs.~(4.7), (4.19) and (4.20) of Ref.~\cite{Harley2026Planar} gives
\begin{equation}
 Q_0=C_A,\qquad
 Q_j=\operatorname{Dec}^{\otimes N}\circ(Q_{j-1})^{(1)},
 \quad j=1,\ldots,\ell,
 \label{si:planar-recursion}
\end{equation}
where superscript $(1)$ denotes level-one simulation. The outer decoders form a common terminal time interval and are tensor-product gadgets with their own local syndrome corrections. These are the decoders before commuting corrections into a global final frame.

In the random-comb model of Ref.~\cite[Sec.~2.6, Eq.~(2.22)]{Harley2026Planar}, Lemma~4.4.1 shows that local stochastic noise of strength $u$ on a level-one simulation with ideal outer decoders reduces exactly to local stochastic noise of strength $a u^{t+1}$ on the original circuit, for a fixed $a>0$. We use its quantum-output, zero-quantum-input case. Define
\begin{equation}
 u_*=a^{-1/t},\qquad
 u_r=u_*\left(\frac{u_0}{u_*}\right)^{(t+1)^r},
 \quad r=0,\ldots,\ell,
 \qquad 0<u_0<u_*/2.
 \label{si:planar-noise-levels}
\end{equation}
Starting from strength $u_0$ on $Q_\ell$, truncate the terminal decoder faults by Lemma~\ref{si:planar-truncation-lemma} and apply ideal-boundary level reduction. Repeat on $Q_{\ell-1},\ldots,Q_1$. The $r$th noise ensemble has strength at most $u_r$. Effective lower-level noise may be a general comb, to which the truncation lemma still applies.

\begin{proposition}[Distance to the code]
\label{si:planar-localization}
Designate $m$ of the $N$ outputs as data, and suppose the ideal data $Z$-readout of $C_A$ is supported on a binary code $\mathsf C$. Let $S=|\operatorname{Loc}(C_A)|$, and let $X$ be the data $Z$-readout of noisy $Q_\ell$. For every $w>0$,
\begin{equation}
 \Pr[\operatorname{dist}(X,\mathsf C)>w]
 \le S u_\ell+\frac{2gmu_0}{w},
 \label{si:planar-distance-tail}
\end{equation}
and the expected distance obeys
\begin{equation}
 \mathbb E\operatorname{dist}(X,\mathsf C)
 \le2gmu_0+mS u_\ell.
 \label{si:planar-mean-distance}
\end{equation}
Consequently, for $m\ge4096$ and $t_m=\lfloor m/2048\rfloor$,
\begin{equation}
 \Pr[\operatorname{dist}(X,\mathsf C)>t_m]
 \le S u_\ell+8192gu_0.
 \label{si:planar-distance-bound}
\end{equation}
\end{proposition}
\begin{proof}
At reduction round $r$, let $X_r$ and $Y_r$ be the data readouts before and after prefix truncation, and let $J_r$ contain the faulty terminal data decoders. Thus $X_0$ has the law of $X$. Decoder faults on the other $N-m$ outputs need not be marked, since those outputs are traced out and Eq.~\eqref{si:planar-joint-marginal} preserves the joint marginal of all good data outputs. Moreover, $\mathbb E|J_r|\le mgu_r$.

For $w>0$, define the bounded distance function
\begin{equation}
 f_w(x)=\min\left\{1,\frac{\operatorname{dist}(x,\mathsf C)}{w}\right\}.
 \label{si:planar-distance-potential}
\end{equation}
It takes values in $[0,1]$ and is $1/w$-Lipschitz in Hamming distance. For a fixed full CPTP comb, the readouts $X_r$ and $Y_r$ have the same joint marginal on $J_r^c$. Given that common substring, any two fillings of $J_r$ differ in at most $|J_r|$ coordinates, so their values of $f_w$ differ by at most $|J_r|/w$. Comparing the two conditional classical expectations and then averaging over the comb gives
\begin{equation}
 \left|\mathbb E f_w(X_r)-\mathbb E f_w(Y_r)\right|
 \le\frac{\mathbb E|J_r|}{w}
 \le\frac{mgu_r}{w}.
 \label{si:planar-potential-step}
\end{equation}
Exact level reduction identifies the marginal of $Y_r$ with the next-round data marginal $X_{r+1}$. Telescoping Eq.~\eqref{si:planar-potential-step} therefore yields
\begin{equation}
 \mathbb E f_w(X_0)
 \le\frac{mg}{w}\sum_{r=0}^{\ell-1}u_r
       +\mathbb E f_w(X_\ell)
 \le\frac{2gmu_0}{w}+\mathbb E f_w(X_\ell),
\end{equation}
where the last inequality uses $(t+1)^r\ge r+1$ and $u_0/u_*<1/2$.

At the bottom level, the probability that the noise comb has nonempty support is at most $S u_\ell$. On its complement the circuit is ideal, so $X_\ell\in\mathsf C$ and $f_w(X_\ell)=0$. Since $f_w\le1$, we have $\mathbb E f_w(X_\ell)\le S u_\ell$. Also, $f_w=1$ whenever $\operatorname{dist}(x,\mathsf C)>w$. This proves Eq.~\eqref{si:planar-distance-tail}. Repeating the expectation argument with the $1$-Lipschitz function $x\mapsto\operatorname{dist}(x,\mathsf C)\le m$ proves Eq.~\eqref{si:planar-mean-distance}. Finally, $t_m\ge m/4096$ gives Eq.~\eqref{si:planar-distance-bound}.
\end{proof}
The argument telescopes expectations of successive readout marginals, allowing correlated endpoint errors and different fault ensembles at each level. It bounds distance to the code without assigning a residual local-stochastic Pauli channel or conditioning on measurement branches.

\subsection{Planar geometry, pure branches and noisy records}
\label{si:planar-source}
Use the matrix $A$ of Proposition~\ref{si:prop-code}, with $M=15m/16$, $N=M+m$ and $\mathsf C=\operatorname{row}A$. The known circuit prepares
\begin{equation}
 \ket{\psi_A}=2^{-M/2}\sum_{y\in\mathbb F_2^M}\ket y\ket{yA}.
 \label{si:planar-pure-state}
\end{equation}
The preparation of $\ket+^{\otimes M}\ket0^{\otimes m}$ is part of $C_A$, so there is no bare quantum input to upload. Retain its controls until after the pure-state preparation has been compiled.

All control-to-data CNOTs commute. An odd-even nearest-neighbor SWAP network makes every pair of logical qubits meet within $O(N)$ layers~\cite{OGorman2019Routing}. At each required meeting insert the corresponding CNOT and continue the swaps. The known final reversal is absorbed into the output labels. Thus $C_A$ has one-dimensional width $N=O(m)$, depth $d_A=O(m)$ and $S=O(m^2)$ locations, including waits.

Sections~6--7 of Ref.~\cite{Harley2026Planar}, including the gate-teleportation transformations and time-to-space unfolding, turn the chosen level-$\ell$ realization into a square-lattice circuit of constant depth, with adaptivity only in final Pauli corrections. Its corrected noisy output is represented by that of $Q_\ell$ with strength
\begin{equation}
 u_0(p)=\Lambda p^\kappa,\qquad
 n\le C_0Nd_A e^{C_1\ell},
 \label{si:planar-compiler}
\end{equation}
where $\Lambda,\kappa,C_0,C_1>0$ are fixed. We use these circuit transformations and their noise equivalence at the chosen $\ell$, not the output-count-dependent threshold for complete correctness in Theorem~7.3.1 of that reference. Its Fig.~29 explicitly includes state preparation with zero quantum inputs. The unfolding has depth seven before record retention and the final on-site operations. Each record is the computational-basis output of a terminal measurement on its physical qubit, which is not reused afterward. Keeping these qubits and adding the final data operations costs only constant depth and density. A fixed-size refinement of lattice cells, if needed, gives a constant-density square-lattice source with every record included in $n$.

The constants in Eq.~\eqref{si:planar-compiler} are uniform in $m$ and $\ell$. For the geometry change, the moves in Lemma~5.3.5(iii) of Ref.~\cite{Harley2026Planar} give $\mathsf C^{\rm 1D}\gtrsim\mathsf C^{\rm bilinear}$ in the sense of Definition~5.2.1, by composing Lemmas~5.2.4 and~5.2.5 via Lemma~5.2.2. The noisy source bound uses the corrected data-readout distribution averaged over the records. Deferring the measurement-dependent Pauli corrections is one step of the chain (Sec.~5.1 of Ref.~\cite{Harley2026Planar}): the deferred and adaptive noisy executions are equivalent, and the pulled-back faults are supported within the original fault support. The one-dimensional layout of the chosen level-$\ell$ realization (Sec.~6) and the gate teleportation and time-to-space unfolding into the plane (Sec.~7, including the proofs of Theorems~7.2.1 and~7.3.1) are further steps. The conversion $p\mapsto u_0(p)=\Lambda p^\kappa$ is applied once at the chosen level $\ell$, with $\Lambda$ and $\kappa$ fixed by the gadgets and independent of $m$ and $\ell$. The recursion $u\mapsto au^{t+1}$ of Eq.~\eqref{si:planar-noise-levels} relates consecutive concatenation levels, so the conversion constants do not deteriorate with $\ell$. Concretely, Lemma~6.1.1 of Ref.~\cite{Harley2026Planar} instantiates the two-row realization with $[[7,1,3]]$ gadgets, Lemma~6.2.1 uses one pair of conversion constants for every concatenation level, and Eq.~(7.20) lists the chain of correction deferral, time extension and gate teleportation. We apply the chain to the specific circuit $Q_\ell$ of Eq.~\eqref{si:planar-recursion}. For a fixed target error, the sufficient noise threshold in the whole-circuit guarantee of Theorem~7.3.1 in Ref.~\cite{Harley2026Planar} decreases with the number of outputs. Proposition~\ref{si:planar-localization} tolerates a density of damaged endpoints and needs only the effective strength bound.

In the ideal corrected circuit, the output averaged over all records is the pure state in Eq.~\eqref{si:planar-pure-state}. Since positive branch operators sum to a rank-one operator, every nonzero branch is a multiple of the same pure state. Omit every Pauli correction and keep every outcome. Lemma~\ref{si:lem-deferred} then supplies a known product Pauli frame $F(f)$ for each ideal record, whose $X$-part on the data is $b(f)$. Discarding controls, dephasing data in $Z$, and applying the unknown single-qubit Clifford rotations last gives exactly
\begin{equation}
 \rho_\theta=\sum_f\pi(f)\ket f\bra f\otimes
 \frac1{|\mathsf C|}\sum_{c\in\mathsf C}
 \ket{c+b(f)}_\theta\bra{c+b(f)}_\theta,
 \label{si:planar-ideal-family}
\end{equation}
with $\pi,b$ independent of $\theta$. This remains true if $A$ has dependent rows, since $y\mapsto yA$ has equal-sized fibers. The null source replaces the data by $I/2^m$ after the same preparation. All measurement records are emitted, without selecting their values.

Every output now undergoes $\mathcal D_p$. A record flips with probability $p/2$, and since the source neither reuses nor reads it, its terminal flip can be moved to its measurement time. Endpoint depolarization commutes with the final rotation and with dephasing, so it can be represented as a terminal Pauli fault on the known circuit. Together with the readout flips, these independent faults form local stochastic noise of strength $p$. Lemma~\ref{si:lem-deferred}, applied with these faults and readout flips, implies that
\begin{equation}
 U=x+\hat b(\tilde f)
 \label{si:planar-corrected-string}
\end{equation}
has the data readout law of the corrected noisy circuit. Here $x$ is the readout in the unknown product basis, used only in the analysis, and $\hat b=b$ is evaluated on the actual noisy records. The noise equivalence in Eq.~\eqref{si:planar-compiler} and Proposition~\ref{si:planar-localization} therefore apply to $U$.

The source condition depends only on the unconditional law of $U$, so equivalence of the corrected endpoint marginal suffices for the imported circuit reductions.

\subsection{A fixed threshold and the 64-copy test}
\label{si:planar-threshold}
\begin{proof}[Proof of Theorem~\ref{si:planar-theorem}]
Choose a fixed $p_{\rm pl}>0$ so small that
\begin{equation}
 u_0(p_{\rm pl})<u_*/2,
 \qquad8192gu_0(p_{\rm pl})\le\frac1{3072},
 \label{si:planar-threshold-choice}
\end{equation}
and choose $\ell=\ell(m)$ to be the smallest positive integer for which
\begin{equation}
 S u_*\left(\frac{u_0(p_{\rm pl})}{u_*}\right)^{(t+1)^\ell}
 \le\frac1{3072}.
 \label{si:planar-level-choice}
\end{equation}
Then $\ell=O(\log\log m)$, and Eq.~\eqref{si:planar-compiler} gives $n\le C m^2\log^k m$ for fixed $C,k$. The same source works at every $0<p<p_{\rm pl}$, and Eq.~\eqref{si:planar-distance-bound} gives
\begin{equation}
 \Pr[\operatorname{dist}(x+\hat b(\tilde f),\mathsf C)>t_m]
 \le\frac1{1536}.
 \label{si:planar-source-bound}
\end{equation}
Equation~\eqref{si:planar-ideal-family} supplies the ideal record-coded family with the sparse code of Proposition~\ref{si:prop-code}, and Proposition~\ref{si:planar-vanishing} below upgrades Eq.~\eqref{si:planar-source-bound} to $\varepsilon_m\to0$ at every fixed $0<p<p_{\rm pl}$. Invoking Corollary~\ref{si:cor-source-assembly} establishes $N_C\ge\frac15e^{m/64}$, $N_Q\le64$, full separability, and $\norm{\sigma_\theta-\sigma_0}_1\to2$ uniformly in $\theta$.
\end{proof}

The mean-density bound of Proposition~\ref{si:planar-localization} leaves a constant failure probability. The local stochastic bound also controls the probability that many specified decoders fail together, and this yields a vanishing failure probability for the same source, the same choice of $\ell$ and the same spatial resources.

\begin{proposition}[Vanishing failure probability]
\label{si:planar-vanishing}
Fix $p_{\rm pl}$ as in Eq.~\eqref{si:planar-threshold-choice} and let $\ell(m)$ be the smallest positive integer satisfying Eq.~\eqref{si:planar-level-choice}. Then for every fixed $0<p<p_{\rm pl}$ and $m\ge4096$,
\begin{equation}
 \Pr[\operatorname{dist}(U,\mathsf C)>t_m]
 \le S u_\ell(p)+\sum_{r=0}^{\ell-1}\Bigl(\frac e{3072}\Bigr)^{\lfloor t_m2^{-r-1}\rfloor+1}
 \longrightarrow0\qquad(m\to\infty),
 \label{si:planar-vanishing-bound}
\end{equation}
where $u_\ell(p)$ is given by Eq.~\eqref{si:planar-noise-levels} with $u_0=u_0(p)$.
\end{proposition}
\begin{proof}
We use the rounds of the proof of Proposition~\ref{si:planar-localization}, with readouts $X_r,Y_r$ and the set $J_r$ of faulty terminal data decoders, and put $K_r=|J_r|\le m$. The data decoders occupy disjoint location sets of size at most $g$. If $k$ specified decoders are all faulty, one can choose a faulty location in each, in at most $g^k$ ways, and these $k$ locations are distinct. The local stochastic bound of strength $u_r$ therefore gives, for arbitrarily correlated faults,
\begin{equation}
 \Pr[K_r\ge k]\le\binom mk(gu_r)^k\le\Bigl(\frac{emgu_r}k\Bigr)^k .
 \label{si:planar-damage-tail}
\end{equation}
For a fixed comb, $X_r$ and $Y_r$ have the same joint law on the coordinates outside $J_r$, so they can be coupled to differ only on $J_r$. Since the distance to $\mathsf C$ is $1$-Lipschitz in Hamming distance, every pair $(w,b)$ satisfies $\Pr[\operatorname{dist}(X_r,\mathsf C)>w]\le\Pr[\operatorname{dist}(Y_r,\mathsf C)>w-b]+\Pr[K_r>b]$ after averaging over the comb. Exact level reduction gives $Y_r$ the law of $X_{r+1}$. Take $b_r=t_m2^{-r-1}$ and $w_r=t_m2^{-r}$, so that $w_r-b_r=w_{r+1}$. Iterating from $w_0=t_m$ gives
\begin{equation}
 \Pr[\operatorname{dist}(X_0,\mathsf C)>t_m]\le\Pr[\operatorname{dist}(X_\ell,\mathsf C)>w_\ell]+\sum_{r=0}^{\ell-1}\Pr[K_r>b_r] .
\end{equation}
Since $w_\ell>0$, the first term requires $X_\ell\notin\mathsf C$, which has probability at most $Su_\ell(p)$. For the remaining terms take $k_r=\lfloor b_r\rfloor+1$. The bounds $u_0<u_*/2$ and $(t+1)^r-1\ge r$ give $u_r\le u_02^{-r}$, and $t_m\ge m/4096$ gives $k_r>m2^{-r}/8192$. Hence $emgu_r/k_r\le8192e\,g\,u_0(p)\le e/3072$ by Eq.~\eqref{si:planar-threshold-choice}, since $u_0$ increases with $p$. Equation~\eqref{si:planar-damage-tail} then proves Eq.~\eqref{si:planar-vanishing-bound}, and $U$ has the law of $X_0$ by Sec.~\ref{si:planar-source}.

Since $\ell=O(\log\log m)$, every $k_r$ exceeds $m/\operatorname{polylog}m$, and the sum vanishes. Equation~\eqref{si:planar-level-choice} and $u_0(p)=\Lambda p^\kappa$ give
\begin{equation}
 Su_\ell(p)=Su_*\Bigl(\frac{u_0(p_{\rm pl})}{u_*}\Bigr)^{(t+1)^\ell}\Bigl(\frac{p}{p_{\rm pl}}\Bigr)^{\kappa(t+1)^\ell}\le\frac1{3072}\Bigl(\frac{p}{p_{\rm pl}}\Bigr)^{\kappa(t+1)^\ell},
\end{equation}
which vanishes because $\ell(m)\to\infty$ as $S$ grows.
\end{proof}
The coupling is applied conditionally on each comb and only the unconditional law of $Y_r$ is passed to the next level, so faults may be correlated across levels. The decay is at least polynomial in $m$ at fixed $p<p_{\rm pl}$. Together with Eq.~\eqref{si:eq-bell-null}, both errors of the 64-copy test vanish as $m$ grows.

\begin{remark}[Tightened half-radius source condition]
\label{si:rem-planar-half}
Composing this planar source with external Steane patch decoding in Sec.~\ref{si:sec-nonunital} allocates distance budget $t'_m:=\lfloor m/4096\rfloor$ and per-copy failure probability $1/3072$ to each upstream copy. Increasing $\ell$ suppresses only the bottom-level term $Su_\ell(p)$ and not the $r=0$ terminal decoder density $gu_0(p)$. Instead, for $m\ge8192$ divisible by $16$ one has $t'_m\ge m/8192$, so tightening Eq.~\eqref{si:planar-threshold-choice} to choose $p'_{\rm pl}>0$ with $u_0(p'_{\rm pl})<u_*/2$ and $16{,}384\,g\,u_0(p'_{\rm pl})\le1/6144$ and tightening Eq.~\eqref{si:planar-level-choice} to choose $\ell'(m)=O(\log\log m)$ with $Su_*(u_0(p'_{\rm pl})/u_*)^{(t+1)^{\ell'}}\le1/6144$ yield both $\Pr[\operatorname{dist}(x+\hat b(\tilde f),\mathsf C)>t'_m]\le1/3072$ for all $m\ge8192$ divisible by $16$ and, by the proof of Proposition~\ref{si:planar-vanishing} with $k'_r=\lfloor t'_m2^{-r-1}\rfloor+1>m2^{-r}/16{,}384$ and base $e/6144$, $\Pr[\operatorname{dist}(x+\hat b(\tilde f),\mathsf C)>t'_m]\to0$ as $m\to\infty$ for every fixed $0<p<p'_{\rm pl}$, with $n=O(m^2\log^k m)$ and depth $O(1)$.
\end{remark}

\section{Geometric cost of the noisy code family}
\label{si:geometric-overhead}

The spatial powers $m^2$ in two dimensions and $m^{3/2}$ in three dimensions are forced by correlations in the delivered mixed state itself. Given the records, every small set of data coordinates is uniform, yet the full data carry an extensive entropy deficit. Such a distribution must carry extensive mutual information across some cut of every subcubic tree over the outputs, whereas a shallow local circuit supplies little mutual information across every cut of a suitable subcubic tree. We prove the first statement for classical distributions and the second for local channels, and then apply both to the noisy family. The argument needs neither a recoverable pure intermediate state nor exact preparation. Pure-state arguments based on the Schmidt-rank width~\cite{VanDenNest2007Fundamentals} do not directly yield robustness under approximate mixed-state preparation, because Schmidt rank is defined for pure states and is not continuous. All entropies in this section are in bits, and the preparation error $\epsilon$ is measured in trace distance $\frac12\norm{\cdot}_1$.

\subsection{Local uniformity and information width}
\label{si:geo-width}
Let $P(F,X)$ be a classical law of $m$ binary data coordinates $X$ and arbitrarily many binary records $F$. The corresponding quantum state $\rho_P$ is diagonal in a fixed product basis, which may depend on a fixed parameter label. Suppose that, conditioned on every record value of nonzero probability, every set of at most $t$ data coordinates is uniform, where $1\le t<m$. We write $\mathbb H$ for the Shannon entropy in bits, keeping $H=\mathsf C^\perp$ for the dual code. Define
\begin{equation}
 r_{\rm eff}=m-\mathbb H_P(X\mid F),\qquad a=\Bigl\lfloor\frac{t+1}2\Bigr\rfloor .
 \label{si:eq-reff}
\end{equation}
For a state $\rho$ on all delivered outputs, its mutual-information width is
\begin{equation}
 w_I(\rho)=\min_T\max_{e\in E(T)}I_\rho(L_e:R_e),
 \label{si:eq-info-width}
\end{equation}
where $T$ ranges over subcubic trees whose leaves are the delivered qubits, and $L_e:R_e$ is the leaf bipartition obtained by deleting $e$. Additional outputs beyond the designated records and data are allowed.

\begin{lemma}[Partition of a data tree]
\label{si:lem-tree-partition}
Every subcubic tree with $m$ data leaves can be cut at $k$ edges, with $1\le k\le m/a$, into $k+1$ connected components whose data-leaf sets $S_1,\dots,S_{k+1}$ are nonempty and have at most $t$ elements each.
\end{lemma}
\begin{proof}
Root the tree at a subdivided edge, so that each vertex has at most two children, and give every remaining data leaf unit weight. While the remaining weight exceeds $t$, choose a deepest vertex whose subtree has remaining weight at least $a$. For $a=1$ this vertex may be a leaf. For $a\ge2$ both of its children have weight at most $a-1$, so its subtree carries between $a$ and $2a-2\le t-1$ leaves. In both cases the subtree is a proper part of the remaining tree, since otherwise the remaining weight would be at most $t$, and we remove it by cutting the edge above it. Previously removed subtrees carry no weight, and the remaining tree stays connected with positive weight. We stop when the remaining weight is at most $t$. Each cut removes at least $a$ leaves, which gives $k\le m/a$, and $t<m$ gives $k\ge1$. The two halves of the subdivided root edge induce the same data split, so every cut corresponds to an edge of the original tree.
\end{proof}

\begin{theorem}[Conditional entropy gives information width]
\label{si:thm-info-width}
Under the assumptions above,
\begin{equation}
 w_I(\rho_P)\ge\frac a m\,r_{\rm eff} .
 \label{si:eq-width-exact}
\end{equation}
More generally, let the joint state $\widetilde\rho_{\rm rd}$ of the designated records and data of any state $\widetilde\rho$ lie at trace distance $\epsilon=\frac12\norm{\widetilde\rho_{\rm rd}-\rho_P}_1$ from $\rho_P$.
\begin{enumerate}
\item[(i)] If $\epsilon\le1/2$ and $r_{\rm eff}>2\epsilon m$, then
\begin{equation}
 w_I(\widetilde\rho)\ge a\Bigl(\frac{r_{\rm eff}}m-2\epsilon\Bigr)-3\,\mathrm h_2(\epsilon) .
 \label{si:eq-width-approx}
\end{equation}
\item[(ii)] \emph{(Strong converse under concentration.)} Suppose further that an event $A\subseteq\operatorname{supp}(F)\times\mathbb F_2^m$ satisfies $P(A)\ge1-\delta$ and $|A_f|\le2^{m-b}$ for every record fiber $A_f:=\{x:(f,x)\in A\}$, with $b>0$. Then for $s:=\sum_{(f,x)\in A}\min(P(f,x),Q(f,x))\ge1-\delta-\epsilon$ (where $Q$ is the product-basis readout of $\widetilde\rho_{\rm rd}$) and some cut count $1\le k\le m/a$,
\begin{equation}
 k\,w_I(\widetilde\rho)\ge s\bigl[b-(k+1)\log_2(1/s)\bigr]-\mathrm h_2(s),
 \label{si:eq-width-strong}
\end{equation}
with $0\log_2(1/0):=0$, and consequently
\begin{equation}
 \epsilon\ge1-\delta-\frac{(m/a)\,w_I(\widetilde\rho)+m/a+2}{b} .
 \label{si:eq-width-strong-eps}
\end{equation}
\end{enumerate}
\end{theorem}
\begin{proof}
Fix any subcubic tree on all delivered outputs. Take the minimal subtree spanning the $m$ data leaves (equivalently, iteratively prune all non-data leaves) and suppress vertices of degree two to obtain a subcubic data tree. Every edge of the data tree lifts to a path in the output tree, every edge of which induces the same data split. Choose the $k$ cuts and components of Lemma~\ref{si:lem-tree-partition}.

For any classical law $Q(F,X)$ define the conditional total correlation of the resulting partition,
\begin{equation}
 \mathcal I_Q=\sum_{j=1}^{k+1}\mathbb H_Q(X_{S_j}\mid F)-\mathbb H_Q(X\mid F) .
 \label{si:eq-total-corr}
\end{equation}
Starting from one component and making the selected cuts in turn, each cut splits one current component into parts $A$ and $B$ and increases the entropy sum by exactly $I_Q(X_A:X_B\mid F)$. The parts $A$ and $B$ lie on opposite sides of the corresponding data-tree edge, whose full data split we denote by $T_0:\bar T_0$. Data processing for each fixed record value gives $I_Q(X_A:X_B\mid F)\le I_Q(X_{T_0}:X_{\bar T_0}\mid F)$. For any placement $F=F_LF_R$ of the records across an edge of the lifted path, the chain rule and the nonnegativity of classical conditional mutual information give
\begin{equation}
 I_Q(F_LX_{T_0}:F_RX_{\bar T_0})\ge I_Q(X_{T_0}:X_{\bar T_0}\mid F_LF_R) .
 \label{si:eq-record-split}
\end{equation}
The records may thus be distributed arbitrarily across the cut and are not treated as free shared information. If $Q$ is the law of a product-basis measurement of a quantum state, local measurement and discarding of additional outputs cannot increase the quantum mutual information of an output cut. Therefore $\mathcal I_Q$ is at most $k$ times the largest mutual information of that tree.

For $Q=P$, conditional local uniformity gives $\mathbb H_P(X_{S_j}\mid F)=|S_j|$, so $\mathcal I_P=r_{\rm eff}$, and $k\le m/a$ proves Eq.~\eqref{si:eq-width-exact} after minimizing over trees.

For the approximate state, measure the designated records and data in the product basis of $\rho_P$ and discard all other outputs. The resulting law $Q$ lies at total variation distance $\epsilon'\le\epsilon$ from $P$.

\emph{Part~(i).} Write $P=(1-\epsilon')R+\epsilon'P_1$ and $Q=(1-\epsilon')R+\epsilon'Q_1$ with a common part $R$, and let $J$ flag the component. For a classical variable $Y$ with alphabet $\mathcal Y$, $\mathbb H(Y\mid F)=\mathbb H(Y\mid F,J)+I(Y:J\mid F)$, where the first term differs between $P$ and $Q$ by at most $\epsilon'\log_2|\mathcal Y|$ and the second lies in $[0,\mathrm h_2(\epsilon')]$. Hence
\begin{equation}
 \bigl|\mathbb H_Q(Y\mid F)-\mathbb H_P(Y\mid F)\bigr|\le\epsilon\log_2|\mathcal Y|+\mathrm h_2(\epsilon) ,
 \label{si:eq-cond-continuity}
\end{equation}
since $\mathrm h_2$ increases on $[0,1/2]$. Applying Eq.~\eqref{si:eq-cond-continuity} to the $k+1$ components, whose sizes sum to $m$, and to all data gives $\mathcal I_Q\ge r_{\rm eff}-2\epsilon m-(k+2)\mathrm h_2(\epsilon)$. The largest cut mutual information of the tree is therefore at least
\begin{equation}
 \frac{r_{\rm eff}-2\epsilon m}k-\Bigl(1+\frac2k\Bigr)\mathrm h_2(\epsilon)\ge a\Bigl(\frac{r_{\rm eff}}m-2\epsilon\Bigr)-3\,\mathrm h_2(\epsilon) ,
\end{equation}
where positivity of $r_{\rm eff}-2\epsilon m$ justifies $1/k\ge a/m$, and $k\ge1$ gives the factor three. The bound holds for every subcubic output tree, which proves Eq.~\eqref{si:eq-width-approx}. Continuity is used only after the measurement, so no bound on the number or the probabilities of the records is needed.

\emph{Part~(ii).} Take the output tree attaining $w_I(\widetilde\rho)$ and its $k$ cuts from Lemma~\ref{si:lem-tree-partition}, so that $k\,w_I(\widetilde\rho)\ge\mathcal I_Q$. Note that
\begin{equation}
 1-\epsilon\le1-\epsilon'=\sum_{f,x}\min(P(f,x),Q(f,x))\le s+P(A^c)\le s+\delta,
\end{equation}
hence $s\ge1-\delta-\epsilon$. If $s=0$, then Eq.~\eqref{si:eq-width-strong} is trivial and $1-\delta-\epsilon\le0$ gives $\epsilon\ge1-\delta$, whence Eq.~\eqref{si:eq-width-strong-eps} holds immediately. Assume now $s>0$, and define the probability distribution $R(f,x):=\mathbf 1_A(f,x)\min(P(f,x),Q(f,x))/s$, so that $R\le P/s$ and $sR\le Q$ pointwise. Write $Q=sR+(1-s)Q'$ for a valid distribution $Q'$ (taking $Q'=R$ if $s=1$), and let $J\in\{0,1\}$ flag the mixture with $\Pr[J=1]=s$. For each block $j\in\{1,\dots,k+1\}$, marginalization preserves $R_{F,X_{S_j}}\le P_{F,X_{S_j}}/s$, so the chain rule for relative entropy and conditional uniformity of $P_{X_{S_j}\mid F}$ yield
\begin{equation}
 \log_2(1/s)\ge D(R_{F,X_{S_j}}\|P_{F,X_{S_j}})=D(R_F\|P_F)+|S_j|-\mathbb H_R(X_{S_j}\mid F)\ge|S_j|-\mathbb H_R(X_{S_j}\mid F).
\end{equation}
Since $R$ is supported on $A$ and $|A_f|\le2^{m-b}$ for every $f$, we have $\mathbb H_R(X\mid F)\le m-b$, and therefore
\begin{equation}
 \mathcal I_R=\sum_{j=1}^{k+1}\mathbb H_R(X_{S_j}\mid F)-\mathbb H_R(X\mid F)\ge b-(k+1)\log_2(1/s).
\end{equation}
Conditioning on $J$ does not increase each block entropy, $\mathbb H_Q(X_{S_j}\mid F)\ge s\mathbb H_R(X_{S_j}\mid F)+(1-s)\mathbb H_{Q'}(X_{S_j}\mid F)$, while $\mathbb H_Q(X\mid F)=\mathbb H(X\mid F,J)+I(X:J\mid F)\le s\mathbb H_R(X\mid F)+(1-s)\mathbb H_{Q'}(X\mid F)+\mathrm h_2(s)$. Subtracting and using $\mathcal I_{Q'}\ge0$ gives
\begin{equation}
 k\,w_I(\widetilde\rho)\ge\mathcal I_Q\ge s\mathcal I_R+(1-s)\mathcal I_{Q'}-\mathrm h_2(s)\ge s\bigl[b-(k+1)\log_2(1/s)\bigr]-\mathrm h_2(s),
\end{equation}
which proves Eq.~\eqref{si:eq-width-strong}. Finally, $s\log_2(1/s)\le(e\ln2)^{-1}<0.531$ and $\mathrm h_2(s)\le1$ on $(0,1]$ give $(k+1)s\log_2(1/s)+\mathrm h_2(s)<k+2\le m/a+2$, so dividing by $b>0$ yields $s\le[(m/a)w_I(\widetilde\rho)+m/a+2]/b$ and hence Eq.~\eqref{si:eq-width-strong-eps} from $s\ge1-\delta-\epsilon$.
\end{proof}

\subsection{Information supplied by a shallow geometric source}
\label{si:geo-source}
Let $N_{\rm sp}$ count all spatial qubits of a source, including data, records, padding and work qubits that are eventually discarded. Fresh environments used within a single gate are folded into its local channel. A memory that persists between gates is a work system and counts in $N_{\rm sp}$, and correlated initial resources are not free.

\begin{lemma}[Geometric information width]
\label{si:lem-geometric-width}
A depth-$h$ circuit of bounded-range, bounded-arity channels acting on a product input on a bounded-density $D$-dimensional lattice, $D\ge2$, has an output with
\begin{equation}
 w_I(\widetilde\rho)\le K_D\,h\,N_{\rm sp}^{(D-1)/D} ,
 \label{si:eq-geometric-width}
\end{equation}
where $K_D$ depends only on the dimension, the density, the range, the arity and the local dimension.
\end{lemma}
\begin{proof}
The spatial interaction graph has bounded degree. Fixed-dimensional bounded-density lattices have balanced vertex separators of size $O(s^{(D-1)/D})$ in every induced subgraph of $s$ vertices, a special case of geometric separator bounds~\cite{Miller1997Separators}. Recursively separate the graph, placing separator vertices in their own bounded-degree leaf subtrees. This gives a subcubic tree on the spatial systems whose every cut crosses $O(N_{\rm sp}^{(D-1)/D})$ spatial edges. Indeed, every crossing edge is incident to a separator on the associated recursion path, and the separator sizes along that path sum to a geometric series because the subgraph sizes shrink by a constant factor. Bounded degree converts the vertex count into an edge count, and bounded site multiplicity changes only constants.

Fix a cut $L:R$ of this tree and a gate that crosses it, acting only on the bounded systems $A_0\subseteq L$ and $B_0\subseteq R$, and write $L=L'A_0$ and $R=R'B_0$. Trace preservation keeps the marginal on $L'R'$ unchanged. The quantum chain rule and $I(A:B\mid C)\le2\log_2\dim A$ give
\begin{equation}
\begin{aligned}
 I(L'A_0:R'B_0)_{\rm after}
 &=I(L':R')_{\rm after}+I(L':B_0\mid R')_{\rm after}+I(A_0:R'B_0\mid L')_{\rm after}\\
 &\le I(L:R)_{\rm before}+2\log_2\dim A_0+2\log_2\dim B_0 .
\end{aligned}
 \label{si:eq-gate-increment}
\end{equation}
Each crossing gate therefore increases the mutual information by $O(1)$, and gates within one side cannot increase it. Gates of one layer act on disjoint systems and can be applied in sequence. Starting from zero for the product input, the mutual information across every cut is at most $O(hN_{\rm sp}^{(D-1)/D})$. Restrict the spatial tree to the delivered outputs and suppress vertices of degree two. Each output cut lifts to a spatial cut with the same output partition, and tracing out the work qubits locally cannot increase its mutual information. This proves Eq.~\eqref{si:eq-geometric-width}.
\end{proof}

\subsection{Application to the noisy record-coded family}
\label{si:geo-family}
Let $\mathsf C\subseteq\mathbb F_2^m$ and $H=\mathsf C^\perp$, and fix one alternative $\theta$. Suppose that, given the observed noisy records $F$, the data $X$ read in the product basis $\{\ket x_\theta\}$ are distributed as a mixture of uniform distributions on translates of $\mathsf C$. The coordinate projection of $\mathsf C$ onto any set $S$ with $|S|<d(H)$ is surjective, since otherwise a nonzero dual word would be supported in $S$. Every such marginal is therefore uniform, also after mixing translates, and Theorem~\ref{si:thm-info-width} applies with
\begin{equation}
 t=d(H)-1,\qquad a=\lfloor d(H)/2\rfloor .
\end{equation}
Let $\hat b:\operatorname{supp}(F)\to\mathbb F_2^m$ be a fixed map of the observable records, such as the offline frame decoder of Sec.~\ref{si:family-def}. Write $U=X+\hat b(F)$ and $\zeta=\mathbb E\operatorname{dist}(U,\mathsf C)/m$. Given $F$ and the coset $W=U+\mathsf C$, the law of $U$ is uniform on $W$. Choosing a minimum-weight coset leader $E(W)$ deterministically gives
\begin{equation}
\begin{aligned}
 \mathbb H(X\mid F)&=\mathbb H(U\mid F)=\dim\mathsf C+\mathbb H(W\mid F),\\
 \mathbb H(W\mid F)&=\mathbb H(E(W)\mid F)\le\sum_i\mathrm h_2\bigl(\Pr[E_i=1]\bigr)\le m\,\mathrm h_2(\zeta),
\end{aligned}
\end{equation}
by subadditivity and the concavity of $\mathrm h_2$, for $\zeta\le1/2$. Hence
\begin{equation}
 r_{\rm eff}\ge r_H-m\,\mathrm h_2(\zeta),\qquad r_H=\dim H,
 \label{si:eq-reff-family}
\end{equation}
and Lemma~\ref{si:lem-geometric-width} with Theorem~\ref{si:thm-info-width} yields the necessary condition
\begin{equation}
 K_D\,h\,N_{\rm sp}^{(D-1)/D}\ge a\Bigl[\frac{r_H}m-\mathrm h_2(\zeta)-2\epsilon\Bigr]-3\,\mathrm h_2(\epsilon)
 \label{si:eq-geometric-family}
\end{equation}
whenever the bracket is positive.

\begin{theorem}[Geometric cost and strong converse for the noisy code family]
\label{si:thm-geometric-overhead}
For the conditional coset-mixture family above, assume $r_H\ge m/16$ and $d(H)\ge\delta_0 m$ for fixed $\delta_0>0$, and put $t_m=\lfloor m/2048\rfloor$ and $\delta_m:=\Pr[\operatorname{dist}(U,\mathsf C)>t_m]$. Let $\widetilde\rho$ be the output of any depth-$h$ source of the class in Lemma~\ref{si:lem-geometric-width}, and let $\epsilon:=\frac12\norm{\widetilde\rho_{\rm rd}-\rho_P}_1$ be the trace distance of its designated record-and-data marginal from this target state (including $\sigma_\theta$).
\begin{enumerate}
\item[(i)] \emph{(Constant-error overhead.)} If $\delta_m\le1/1536$ and $\epsilon\le1/128$ (trace-norm distance $\norm{\cdot}_1\le1/64$), then
\begin{equation}
 K_D\,h\,N_{\rm sp}^{(D-1)/D}\ge\frac{\lfloor d(H)/2\rfloor}{64}-3\,\mathrm h_2(1/128)=\Omega(m),
 \qquad\text{hence}\qquad
 N_{\rm sp}=\Omega\bigl((m/h)^{D/(D-1)}\bigr) .
 \label{si:eq-overhead-lower}
\end{equation}
\item[(ii)] \emph{(Strong converse.)} Assume $d(H)\ge2$ (automatic for sufficiently large $m$). For any $\delta_m\in[0,1]$ and any $h,N_{\rm sp}$ (without assuming $\epsilon\le1/128$),
\begin{equation}
 \epsilon\ge1-\delta_m-\frac{128}{7m}\Bigl(\frac{m}{\lfloor d(H)/2\rfloor}\,K_D\,h\,N_{\rm sp}^{(D-1)/D}+\frac{m}{\lfloor d(H)/2\rfloor}+2\Bigr) .
 \label{si:eq-overhead-strong}
\end{equation}
In particular, whenever $h\,N_{\rm sp}^{(D-1)/D}=o(m)$, the trace distance satisfies $\epsilon\ge1-\delta_m-o(1)$, tending to $1$ (trace-norm distance $\to2$) whenever $\delta_m\to0$. Consequently, achieving any nontrivial trace distance bounded strictly below $1$ (as $m\to\infty$ with $\delta_m\to0$) requires $N_{\rm sp}=\Omega((m/h)^{D/(D-1)})$.
\end{enumerate}
If $N_{\rm sp}=O(n)$, the same bounds hold for the number $n$ of delivered outputs. Moreover, since restricting a depth-$h$, range-$r$ circuit to the union of the backward light cones of its $n$ delivered outputs preserves their marginal state using $N'_{\rm sp}=O((1+rh)^D n)$ spatial qubits, under the same approximation conditions, fixed $r\ge1$ and $h\ge1$ directly imply $n=\Omega(m^{D/(D-1)})$ without assuming $N_{\rm sp}=O(n)$.
\end{theorem}
\begin{proof}
For part~(i), the distance to the code is at most $m$, so $\delta_m\le1/1536$ gives
\begin{equation}
 \zeta\le\frac1{2048}+\frac1{1536}=\frac7{6144}<\frac1{512} .
\end{equation}
For $0<x<1$ one has $\mathrm h_2(x)\le x\log_2(e/x)$, and $\mathrm h_2$ increases below $1/2$. Therefore $\mathrm h_2(\zeta)<\mathrm h_2(1/512)\le(9+\log_2e)/512<1/32$, where $e$ is Euler's number. Equation~\eqref{si:eq-reff-family} gives $r_{\rm eff}\ge m/32$. For $\epsilon=1/128$ the bracket in Eq.~\eqref{si:eq-geometric-family} is at least $1/32-1/64=1/64$, and $d(H)\ge\delta_0 m$ makes $\lfloor d(H)/2\rfloor=\Omega(m)$.

For part~(ii), set $A:=\{(f,x):\operatorname{dist}(x+\hat b(f),\mathsf C)\le t_m\}$. Then $P(A)=1-\delta_m$, and for every record $f$ the fiber $A_f$ is contained in a translate of $\mathsf C+B_{t_m}$, so
\begin{equation}
 |A_f|\le|\mathsf C|\sum_{j=0}^{t_m}\binom mj\le2^{m-r_H+m\mathrm h_2(t_m/m)}\le2^{m-b},\qquad b:=r_H-m\,\mathrm h_2(1/2048)\ge\frac{7m}{128},
\end{equation}
using $r_H\ge m/16$ and $\mathrm h_2(1/2048)\le(11+\log_2e)/2048<1/128$. Combining Theorem~\ref{si:thm-info-width}(ii) (with $a=\lfloor d(H)/2\rfloor$) and Lemma~\ref{si:lem-geometric-width} proves Eq.~\eqref{si:eq-overhead-strong}.
\end{proof}

All three positive constructions (Secs.~\ref{si:sec-crossbar}, \ref{si:bus} and~\ref{si:planar-extension}) satisfy the hypotheses, including $\delta_m\le\varepsilon_m\to0$. In the true signed-axis basis, an ideal copy has $x=c+b(f)$ with $c$ uniform on $\mathsf C$ and independent of the ideal record $f$ (Sec.~\ref{si:family-def}). Output depolarization gives bit flips in the record and endpoint eigenbases that are independent of $c$. Conditioned on any noisy record $F$, the data therefore remain a mixture of uniform translates of $\mathsf C$, and the known correction $\hat b(F)$ only relabels these cosets. Since $\sigma_\theta$ is diagonal in the record and true endpoint bases and $\sigma_0$ has the same record law with independent maximally mixed endpoints, their von Neumann entropy gap is $S_{\rm vN}(\sigma_0)-S_{\rm vN}(\sigma_\theta)=m-\mathbb H(X\mid F)=r_{\rm eff}\ge m/32$ (by Eq.~\eqref{si:eq-reff-family} and the proof of Theorem~\ref{si:thm-geometric-overhead}). No independence of the effective endpoint errors is needed. The code of Proposition~\ref{si:prop-code} has $r_H\ge m/16+1$, and a minimum-weight nonzero word contributes to $\nu(H)$, so
\begin{equation}
 \Bigl(\frac23\Bigr)^{d(H)}\le\nu(H)\le e^{-m/64},\qquad d(H)\ge\frac m{64\ln(3/2)} .
\end{equation}
The tail condition is the source condition~\eqref{si:eq-source-condition}, so Theorem~\ref{si:thm-geometric-overhead} applies throughout the $64$-copy source-condition noise range of each construction (Secs.~\ref{si:sec-crossbar}, \ref{si:bus} and~\ref{si:planar-extension}), with no further restriction. At fixed depth the costs are $\Omega(m^2)$ in two dimensions and $\Omega(m^{3/2})$ in three. The constructions use $O(m^2\operatorname{polylog}m)$ (sharpened to $\Theta(m^2\log^2 m)$ by the planar gauge crossbar of Sec.~\ref{si:sec-crossbar}) and $O(m^{3/2}\log^3m)$ spatial qubits, so their powers are optimal up to polylogarithmic factors, even against direct preparation of the noisy mixed target to trace distance at most $1-\eta$ for any fixed $\eta>0$. Neither conditional local uniformity nor a linear parity deficit $r_H=\Omega(m)$ alone suffices to guarantee this conclusion: a deterministic single codeword has distance zero and $r_{\rm eff}=m$ yet zero mutual information across every cut, while a single even-parity check ($r_H=1$, $d(H)=m$) lies within distance $1$ of $\mathsf C$ yet comes within $(1-p)^m$ of the product null in trace norm under fixed depolarization. The theorem does not assume that the source is a Clifford circuit or that it passes through the pure state $\ket{\psi_A}$. The same strong converse~\eqref{si:eq-width-strong-eps} extends immediately to any concentration radius $\tau m$ with $0\le\tau<1/2$, provided conditional local uniformity with $d(H)=\Omega(m)$, $1-o(1)$ concentration at radius $\tau m$, and $b:=r_H-m\,\mathrm h_2(\tau)=\Omega(m)$ hold: for instance, at the higher-noise radius $\tau=0.0025$ used on the crossbar in Sec.~\ref{si:cb-ag-dense}, $\mathrm h_2(0.0025)<0.0253<1/16$, so $b=r_H-m\,\mathrm h_2(0.0025)>0.0372m=\Omega(m)$ remains linear for every code with $r_H\ge m/16$ (and likewise for the rate-$0.744$ dense family with $r_H\ge0.256m$).

\begin{remark}[Scope of the statistical exponent]
\label{si:rem-geometric-exponent}
A known family of $|\Theta|$ alternatives at trace-norm distance at least $g>0$ from a known null can be tested with $O(|\Theta|g^{-2}\log(|\Theta|/\beta))$ single copies at failure probability $\beta$. For each alternative, measure its Helstrom projector against the null on a separate batch. The expectation gap is at least $g/2$, and the test accepts the alternative case if any empirical mean exceeds its null expectation by $g/4$. Hoeffding bounds and a union bound control the null error, and the batch for the true alternative controls the alternative error. The processing is unrestricted, as in our model. Proposition~\ref{si:prop-disclosed}, applied to each of the $3^m$ unsigned axis strings with $32$ fresh pairs, gives the sharper explicit bound $N_C\le64\cdot3^m$.

Here $|\Theta|\le6^m$ and $g\ge1$ for large $m$ by Corollary~\ref{si:cor-gap}, so $\log N_C=\Theta(m)$ for this family. Together with Eq.~\eqref{si:eq-overhead-lower}, this gives $\log N_C=O(hN_{\rm sp}^{(D-1)/D})$ for every geometric source of the family. It does not establish a universal exponent bound for all geometrically local mixed sources, nor a sharp bound on the polylogarithmic factors.
\end{remark}

\section{Learning the finite family in trace norm}
\label{si:learn-finite}
The finite family admits polynomial-copy state learning by general quantum hypothesis selection. Its constant trace-norm gap from the null transfers the single-copy testing lower bound to state learning. All three geometric constructions (Secs.~\ref{si:sec-crossbar}, \ref{si:bus} and~\ref{si:planar-extension}) satisfy these conditions.

\begin{corollary}[State learning]
\label{si:learn-cor}
Fix the known source construction and noise strength, and let
\begin{equation}
 \mathcal F_{m,p}
 =\{\sigma_0\}\cup
 \{\sigma_\theta:\theta\in\{\pm X,\pm Y,\pm Z\}^{m}\}.
 \label{si:learn-family}
\end{equation}
Let $g_m=\min_\theta\norm{\sigma_\theta-\sigma_0}_1$, and suppose that $g_m>1$ and that the single-copy promise test requires at least $\frac15e^{m/64}$ copies, as obtained from Theorem~\ref{si:thm-single}, Proposition~\ref{si:prop-code} and Corollary~\ref{si:cor-gap}, which gives $g_m\ge1.99$ for large $m$. For every $0<\varepsilon<g_m/2$, in particular every $\varepsilon\le1/2$, learning each state in $\mathcal F_{m,p}$ to trace-norm error at most $\varepsilon$, with probability at least $2/3$, satisfies
\begin{equation}
 N_C^{\mathrm{learn}}(\varepsilon,1/3)
 \ge \frac15 e^{m/64},
 \qquad
 N_Q^{\mathrm{learn}}(\varepsilon,1/3)
 \le \widetilde O\!\left(\frac{m^3}{\varepsilon^2}\right).
 \label{si:learn-bounds}
\end{equation}
Here the second argument is the failure probability, and $\widetilde O$ suppresses logarithmic factors in $m$ and $1/\varepsilon$. The quantum learner outputs a classical description of a candidate state and may use general collective measurements.
\end{corollary}

\begin{proof}
The family has $|\mathcal F_{m,p}|\le1+6^m$ distinct members. Apply the quantum hypothesis-selection theorem of B\u{a}descu and O'Donnell~\cite[Theorem~1.5]{Badescu2024Improved}. Their convention is $d_{\mathrm{tr}}(\rho,\varphi)=\norm{\rho-\varphi}_1/2$, and their guarantee is $d_{\mathrm{tr}}(\rho,\varphi_j)\le3.01\min_{\varphi\in\mathcal F_{m,p}}d_{\mathrm{tr}}(\rho,\varphi)+a$. In our promised family the minimum vanishes. Taking their accuracy parameter $a=\varepsilon/2$ and failure probability $1/3$ gives $\norm{\rho-\varphi_j}_1\le\varepsilon$ from $\widetilde O((\log^3|\mathcal F_{m,p}|)/\varepsilon^2)$ copies, proving the quantum bound. The returned index $j$, together with the known source and noise description, is a classical description of $\varphi_j$. Neither uniqueness of the parameter label nor pairwise separation among the alternatives is required.

For the single-copy lower bound, run any single-copy learner meeting the stated guarantee on the whole family, including $\sigma_0$. Given its output $\hat\sigma$, declare alternative precisely when $\norm{\hat\sigma-\sigma_0}_1>g_m/2$. On the learning-success event, a null input gives a distance of at most $\varepsilon<g_m/2$, whereas an alternative gives
\begin{equation}
 \norm{\hat\sigma-\sigma_0}_1
 \ge \norm{\sigma_\theta-\sigma_0}_1
      -\norm{\hat\sigma-\sigma_\theta}_1
 \ge g_m-\varepsilon>g_m/2 .
 \label{si:learn-reduction}
\end{equation}
Thus the same copies solve the promise test with success probability at least $2/3$ on every input. This reduction allows arbitrary whole-copy POVMs, adaptation and unlimited classical computation, and also allows $\hat\sigma$ to lie outside the candidate family. Computing the distance to additive error $(g_m/2-\varepsilon)/2$ suffices, so no exact comparison is needed. The testing lower bound completes the proof.
\end{proof}

General hypothesis selection bounds sample complexity while leaving classical processing and collective measurement complexity unrestricted. The $64$-copy Bell procedure solves the promise test without recovering the signed axes. At inverse-polynomial accuracy in $n$, hypothesis selection yields a polynomial-copy quantum learner with the same exponential single-copy lower bound; the learning target is the state in trace norm, and the learner need not identify the parameter label.

\section{Pauli noise throughout the source}
\label{si:internal-pauli}
Internal Pauli faults preserve the code-coset structure underlying the single-copy lower bound, even at arbitrary strength and with correlations. Weak local-stochastic faults also preserve detectability by the Bell test. Together these statements extend the separation to internal noise, and independent local Pauli gate faults recover the dimensional dichotomy within the original source model. Section~\ref{si:cb-circuit-noise} already established explicit circuit-level thresholds for the direct planar crossbar of Sec.~\ref{si:sec-crossbar}; here we treat the deferred-frame compilers of Secs.~\ref{si:bus} and~\ref{si:planar-extension} together with the one-dimensional dichotomy.

\subsection{Fault model and preservation of code cosets}
\label{si:ip-model}
Consider the correction-free sources of Secs.~\ref{si:bus} and~\ref{si:planar-extension}, before the final unknown rotations $V_\theta=\bigotimes_i V_i$. Their known operations are fixed Clifford gates, preparation of product stabilizer states, fixed-basis Pauli measurements, dephasing, resets and discarding. No measurement outcome controls a later source operation. Each such channel has a fixed Clifford Stinespring implementation. A Pauli measurement is rotated to the $Z$ basis and copied by CNOTs to a fresh record and to a fresh environment qubit, which is discarded and dephases the record in the $Z$ basis. If the measured qubit is reused, undo the basis rotation after copying the outcome. Dephasing copies to an environment that is discarded, and a reset swaps with a freshly prepared qubit. All environments may be retained until the end for the analysis. This changes local density and depth by constants only.

A fault pattern $E$ specifies Pauli operators at the locations of this fixed implementation, including any record readout flips. The pattern is drawn from a law $w(E)$ that depends neither on $\theta$ nor on any measurement outcome. The faults may change the recorded outcomes, but no outcome feeds back into the noise. Patterns may have arbitrary spatial and temporal correlations. Each copy uses an independent draw from the same law. The null and alternatives use the same fault law on their common preparation circuit. Faults after the last unknown rotation are allowed when they constitute a common, parameter-independent output channel, such as the original $\mathcal D_p^{\otimes n}$. Noise depending on the hidden gate labels or on measurement outcomes is not included in this definition.

\begin{lemma}[Internal Pauli faults preserve the hidden code]
\label{si:ip-coset-lemma}
Suppose the ideal known preparation has the record-coded output of Eq.~\eqref{si:eq-family} after applying $V_\theta$. For every fixed internal Pauli pattern $E$, there are record and data shifts $a_E$ and $x_E$, independent of $\theta$, such that its output before any further common output channel is
\begin{equation}
 \rho_\theta^{E}
 =\sum_f\pi(f+a_E)\ket f\bra f\otimes
 \frac1{|\mathsf C|}\sum_{c\in\mathsf C}
 \ket{c+b(f+a_E)+x_E}_\theta
 \bra{c+b(f+a_E)+x_E}_\theta.
 \label{si:ip-fixed-pattern}
\end{equation}
The null obtained from the same faulty preparation by replacing its data with $I/2^m$ is
\begin{equation}
 \rho_0^E=\sum_f\pi(f+a_E)\ket f\bra f\otimes I/2^m.
 \label{si:ip-fixed-null}
\end{equation}
Consequently, for the averaged states $\rho_\theta^{\rm int}=\sum_E w(E)\rho_\theta^E$, every record-conditioned data state is a mixture of uniform cosets of the same code $\mathsf C$. Its Pauli expansion has the form
\begin{equation}
 \rho_{\theta|f}^{\rm int}
 =2^{-m}\sum_{h\in H}\lambda_h(f)P_h,
 \qquad \lambda_0(f)=1,\qquad |\lambda_h(f)|\le1,
 \quad H=\mathsf C^\perp,
 \label{si:ip-fourier}
\end{equation}
where the record distribution and all coefficients are independent of $\theta$.
\end{lemma}
\begin{proof}
Let $W$ be the fixed Clifford unitary implementing the entire known source on its system, record and environment wires. For a fixed pattern, commute each inserted Pauli through all later Clifford gates. Up to a global phase, the faulty unitary equals $Q_EW$ for a product Pauli $Q_E$ on the final wires. Pauli factors on discarded wires disappear under the partial trace. On the retained wires this gives exact conjugation of the ideal output by the remaining Pauli factors.

The record state is diagonal in $Z$, so a record Pauli flips a fixed subset of its bits, represented by $a_E$. The data have been dephased in $Z$, so the data Pauli has only its bit-shift effect $x_E$. Applying $V_\theta$ afterward therefore gives Eq.~\eqref{si:ip-fixed-pattern}. The null's final replacement discards all correlations with the data and yields Eq.~\eqref{si:ip-fixed-null}. This replacement can itself be implemented by preparing a local Bell pair and retaining one half, and Pauli faults in this fixed Clifford implementation leave its retained marginal maximally mixed.

Write $\bar\pi(f)=\sum_E w(E)\pi(f+a_E)$. For $\bar\pi(f)>0$, the conditional mixture weights are $w(E)\pi(f+a_E)/\bar\pi(f)$ and
\begin{equation}
 \lambda_h(f)=\frac{1}{\bar\pi(f)}
 \sum_Ew(E)\pi(f+a_E)
 (-1)^{h\cdot[b(f+a_E)+x_E]}.
 \label{si:ip-coefficients}
\end{equation}
Equation~\eqref{si:eq-expansion} gives Eq.~\eqref{si:ip-fourier}, in which each coefficient is an average of signs. Records of zero probability can be assigned arbitrary conditional states. Conditioning on a record changes the mixture weights but does not introduce any Pauli word outside $H$.
\end{proof}

The fixed-pattern argument uses a classical Pauli fault law drawn without feedback from measurement outcomes. Conditioning instead on a branch of a general quantum noise comb could bias individual data bits and create low-weight terms absent from Eq.~\eqref{si:ip-fourier}.

\begin{corollary}[Single-copy hardness at arbitrary internal Pauli strength]
\label{si:ip-lower}
Under Lemma~\ref{si:ip-coset-lemma}, the promise test after any further common, parameter-independent output channel has
\begin{equation}
 N_C\ge\max\Bigl\{\frac{2}{3\sqrt{\nu(H)}},\,\frac{1}{5\nu(H)}\Bigr\}.
 \label{si:ip-lower-bound}
\end{equation}
The bound applies to internal Pauli faults of arbitrary strength and arbitrary spatial and temporal correlation. The statistical separation below additionally requires weak internal and output noise.
\end{corollary}
\begin{proof}
In the analysis, give the entire classical pattern $E$ to the learner as an additional noiseless record. The augmented record is $(E,f)$, its distribution is $w(E)\pi(f+a_E)$, and its shift is $b(f+a_E)+x_E$. This is precisely a record-coded family with the same code, so Theorem~\ref{si:thm-single} at $p=0$ applies. The actual states follow by discarding $E$ and applying the common output channel. Pulling every adaptive POVM back through this channel proves Eq.~\eqref{si:ip-lower-bound}. The extra record only strengthens the learner and is not part of the physical source. Equivalently, one may repeat the sign-average, Parseval and clipped likelihood-ratio proof of Theorem~\ref{si:thm-single} using Eq.~\eqref{si:ip-fourier} and $|\lambda_h(f)|\le1$.
\end{proof}

\subsection{Circuit-level statistical separation}
\label{si:ip-separation}
For the following joint statement, impose a local-stochastic bound on the full set of wire-time locations, under which any specified set of $s$ locations is faulty with probability at most $(p')^s$. This implies the per-time-step condition of Lemma~\ref{si:lem-bus} and supplies the spacetime condition used by the planar compiler. A standard constant-arity gate-fault convention can be converted to this convention by changing $p'$ to a fixed constant times a fixed positive power of $p'$. These constants are independent of the system size and the concatenation level. The independent output depolarization remains present on every emitted qubit, records included.

\begin{theorem}[Separation with internal Pauli faults]
\label{si:ip-theorem}
For the three- and two-dimensional compiler sources of Theorems~\ref{si:thm-main} and~\ref{si:planar-theorem}, there are constants $p'_0,p_0>0$ such that the following holds. Add internal stochastic Pauli noise of strength $p'<p'_0$ as in Sec.~\ref{si:ip-model}, satisfying the local-stochastic bound, and independent output depolarization of fixed strength $0<p<p_0$. For every sufficiently large $m$ divisible by $16$, the same geometries and code family admit the two-copy Bell test on 64 copies, whereas every adaptive single-copy learner needs at least $\frac15e^{m/64}$ copies. In particular,
\begin{equation}
 \begin{aligned}
 &n_2=O(m^2\operatorname{polylog}m),\qquad
 n_3=O(m^{3/2}\log^3m),\\
 &N_Q\le64,\qquad N_C\ge\tfrac15 e^{m/64},
 \qquad \norm{\sigma_\theta-\sigma_0}_1\ge2-\tfrac1{768}-e^{-\Omega(m)} .
 \end{aligned}
 \label{si:ip-separation-bounds}
\end{equation}
The sources retain all records and use no feedback. Their choices may depend on the fixed threshold pair $(p'_0,p_0)$, but not on the actual smaller noise strengths. The outputs remain fully separable. The exhaustive classical postprocessing analyzed here remains exponential in $m$.
\end{theorem}
\begin{proof}
Lemma~\ref{si:ip-coset-lemma}, Corollary~\ref{si:ip-lower} and Proposition~\ref{si:prop-code} give the lower bound, with no small-noise assumption needed for this part.

For the quantum upper bound, internal Pauli faults and terminal depolarization form a valid circuit-level Pauli fault ensemble. Combining the independent terminal faults with the internal ensemble, and changing between fixed-size location conventions if necessary, bounds its strength by a function $p_{\rm tot}(p,p')$ independent of $m$ and the concatenation level, with $p_{\rm tot}(p,p')\to0$ as $p+p'\to0$. One can take $p_{\rm tot}(p,p')=c(p+p')^a$ for fixed constants $c,a>0$. Record depolarization is represented by terminal readout flips. Lemma~\ref{si:lem-deferred} applies pattern by pattern to these internal faults and flips, and the frame evaluated on the actual noisy records gives the data-readout marginal of the corrected circuit.

In two dimensions, the noise pullback of Sec.~\ref{si:planar-source}, including its uniform strength conversion to $Q_\ell$, applies to the same ensemble. Proposition~\ref{si:planar-localization} then bounds the corrected data's distance from $\mathsf C$. Choose the concatenation level using the fixed threshold pair so that the bottom-level failure and mean decoder-damage terms together are at most $1/1536$. The level remains $O(\log\log m)$, so the two spatial resource bounds do not change. This use of the compiler concerns the corrected endpoint channel, not the full retained-record instrument. In three dimensions, use the circuit-level guarantee of Lemma~\ref{si:lem-bus} at strength $p_{\rm tot}(p,p')$, then the fault propagation and counting argument of Lemma~\ref{si:lem-flips}. Choosing $p_0,p'_0$ sufficiently small gives Eq.~\eqref{si:eq-source-condition}.

Invoking Corollary~\ref{si:cor-source-assembly} (via Lemma~\ref{si:ip-coset-lemma}) directly yields $N_C\ge\frac15e^{m/64}$, $N_Q\le64$, the trace-norm gap~\eqref{si:ip-separation-bounds}, and full separability. Section~\ref{si:sec-crossbar} (Theorem~\ref{si:cb-thm-circuit}) separately proves a self-contained circuit-level separation with explicit threshold constants on the planar gauge crossbar of size $n_2=\Theta(m^2\log^2 m)$, and Proposition~\ref{si:prop-source} directly bounds the compiled three-dimensional fault layers.
\end{proof}

\begin{corollary}[Dimensional dichotomy with independent local Pauli gate faults]
\label{si:ip-dichotomy}
Augment the model of Sec.~\ref{si:model} by independent local stochastic Pauli gate and preparation faults, while retaining fixed positive independent output depolarization on every output. Every fixed-depth one-dimensional source remains learnable from polynomially many single-copy measurements. At sufficiently small fixed gate and output error strengths, the two-dimensional sources of Theorem~\ref{si:ip-theorem} exhibit the stretched-exponential statistical separation. Thus the minimum spatial dimension remains two in this circuit-level noise model.
\end{corollary}
\begin{proof}
Each independent local gate-noise channel can be absorbed into the corresponding local source channel, or implemented in one additional local layer using fresh product environments. The depth, range and environment density remain bounded. Corollary~\ref{si:cor-oned} therefore proves the one-dimensional statement, with no smallness requirement on the internal gate noise. Theorem~\ref{si:ip-theorem} supplies the two-dimensional example at small strengths.
\end{proof}

The one-dimensional conclusion applies to faults with a bounded-depth local realization and product environments. Arbitrarily correlated faults allowed by the lower-bound lemma and the higher-dimensional local-stochastic guarantee can violate this assumption through a shared nonlocal noise seed. For any fixed known fault law covered by the theorem, Corollary~\ref{si:learn-cor} applies to the resulting finite family because the number of labels is unchanged and the minimum trace-norm gap from the null remains greater than one for sufficiently large $m$.

\begin{remark}[Non-Pauli internal relaxation]
\label{si:rem-damping}
Arbitrarily weak local relaxation can reveal the hidden axis at a single endpoint and destroy the separation. Apply the same amplitude-damping channel $\mathcal E_{\rm AD}^{(\gamma)}$ of fixed known strength $0<\gamma\le1$ to one fixed endpoint of both sources, after the common dephasing. Its marginal $I/2$ becomes $(I+\gamma Z)/2$. The alternative then applies $V_i$, whereas the null replaces the endpoint by $I/2$, so after output depolarization the two marginals are $(I+aP_i)/2$ and $I/2$ with $a=(1-p)\gamma$. If the damaged site is known, measure $X$, $Y$ and $Z$ there on separate batches and compare the largest absolute sample mean with $a/2$. This gives constant error with $O(a^{-2})$ single copies. If the site is fixed across copies but undisclosed, measure all endpoints in each batch and apply the same threshold to the largest of the $3m$ absolute sample means. Hoeffding's inequality and a union bound give error at most $\delta$ with $O(a^{-2}\log(6m/\delta))$ single copies. The damping is independent of the label, but it acts before the two sources diverge, so it is not a common channel on the delivered outputs as in Sec.~\ref{si:model-pullback}. If the damaged site is known, discarding it in both sources leaves the joint marginal of the other outputs unchanged under the local damping and costs at most one independent constraint. Similarly, at a known post-dephasing endpoint slot with calibrated rate $\gamma<1/2$, resetting to $\ket1$ with probability $\gamma/(1-\gamma)$ immediately before $\mathcal E_{\rm AD}^{(\gamma)}$ (or bracketing the slot with a private random $X$ before and after without calibrating $\gamma$) symmetrizes the damping into a binary symmetric channel of rate $\gamma$ (or $\gamma/2$), preserving the single-copy lower bound and the Bell test whenever the resulting effective endpoint flip rate remains below threshold. Whether fixed-depth local sources can keep matching low-order marginals while protecting the code constraints against relaxation at unknown locations and times remains open. Section~\ref{si:sec-nonunital} analyzes the dichotomy between external post-rotation non-unital relaxation (where $[[7,1,3]]$ Steane patch encoding restores quadratic suppression while keeping $N_C\ge\frac15e^{m/64}$) and internal pre-rotation relaxation (quantifying the residual leakages under passive encoding, public syndromes and private-ancilla CPTP recovery).
\end{remark}

\begin{remark}[Classical samplability of the pre-rotation source]
\label{si:rem-classical-sampler}
Before the hidden rotations, the ideal source is a Clifford circuit followed by computational-basis readout, so its records and dephased data are uniform on an affine subspace with local generators, and a constant-depth local classical circuit samples them. In detail, include all environment wires and absorb the product stabilizer preparations into $W$, so the state is $W\ket{0^L}$. Let $B$ have columns $a_j$ marking the $X$ or $Y$ factors of $WZ_jW^\dagger$, and put $r=\operatorname{rank}B$. The $L-r$ independent diagonal stabilizers restrict the computational-basis support to at most $2^r$ strings, while the generators preserve the probabilities under translation by every column of $B$. Thus the readout is uniform on $z_0+\operatorname{im}B$ for any supported string $z_0$. Hardwire one such $z_0$ for the known circuit and sample $z_0+BR$ using independent fair bits $R_j$. Each output depends only on bits in its bounded backward light cone, so the XORs can be implemented locally in constant depth. Keeping the record and data coordinates, preparing the sampled bits and applying the endpoint rotations reproduces the original ideal output and hence its depolarized state. The internal fault bounds of this section refer to the specified Clifford implementation.
\end{remark}

\section{External non-unital noise, noisy Bell receivers and pre-rotation relaxation}
\label{si:sec-nonunital}
Non-unital dissipation such as amplitude damping $\mathcal E_{\rm AD}^{(\gamma)}(\rho)=K_0\rho K_0^\dagger+K_1\rho K_1^\dagger$, with $K_0=\ket0\bra0+\sqrt{1-\gamma}\ket1\bra1=c_+I+c_-Z$ ($c_\pm:=\frac12(1\pm\sqrt{1-\gamma})$) and $K_1=\sqrt\gamma\ket0\bra1$ ($\gamma\in[0,1]$), maps the maximally mixed state $I/2$ to $(I+\gamma Z)/2$. Its effect on the statistical separation depends on whether it acts \emph{after} the hidden rotations (external interface noise) or \emph{before} them (internal relaxation). Table~\ref{si:tab-noise-order} summarizes the effect of damping before and after the hidden rotations, both for bare endpoints and for terminal $[[7,1,3]]$ Steane patches~\cite{Steane1996Error}.

\begin{table}[ht]
\caption{Effect of (generalized) amplitude damping at rate $\gamma$, together with output depolarization $p$, by its position relative to the hidden rotations, for bare endpoints and for ideal Steane encoders. The Steane entries use ordinary amplitude damping, while the pre-rotation bare-endpoint entry also covers generalized amplitude damping whenever $a=\gamma(1-2N)(1-p)\ne0$. The public-syndrome and private-recovery entries refer to the separate noise and readout settings of Sec.~\ref{si:nu-internal}, where whether a single-patch bias also decides the promise test depends on the placement of the null.}
\label{si:tab-noise-order}
\renewcommand{\arraystretch}{1.25}
\begin{tabular}{@{}p{0.17\textwidth}p{0.38\textwidth}p{0.40\textwidth}@{}}
\toprule
Noise position & Bare endpoints & Ideal $[[7,1,3]]$ Steane encoders\\
\midrule
After the hidden rotations (external) & Single copies: $N_C\ge\frac15e^{m/64}$ is preserved by the pullback~\eqref{si:eq-pullback}. Ideal Bell readout gives $N_Q\le128$ for sufficiently large $m$ divisible by $16$ if $2\gamma+p<1/4096$ and the upstream string lies within $\lfloor m/4096\rfloor$ of $\mathsf C$ with probability at least $1-1/3072$ (Sec.~\ref{si:nu-dichotomy}). & Single copies: $N_C\ge\frac15e^{m/64}$ (Proposition~\ref{si:nu-prop-pinning}). Bell test: decoded logical parity error $O((\gamma+p)^2)$ for ideal receivers (Theorem~\ref{si:nu-thm-kraus}) and $O((\gamma+p+q_{\rm recv}+\delta_{\rm recv}^2)^2)$ for coordinate-factorized noisy receivers (Corollary~\ref{si:nu-cor-recv}).\\
Before the hidden rotations (internal) & Each endpoint acquires the biased marginal $\frac12(I+aP_i)$ with $a=\gamma(1-2N)(1-p)\ne0$, and $O(a^{-2}\log m)$ single copies identify the signed axes (Proposition~\ref{si:nu-prop-bare}). The same measurements distinguish a null reset after damping. & Without recovery, every wire is biased. Damping on one wire with public syndromes leaks the unsigned axes for $\gamma\in(0,1)$ and $p<1$. Independent damping on all seven wires leaves a $\Theta(\gamma^3)$ logical bias at the output of the fixed noiseless private recovery. Subsequent output depolarization multiplies this bias by $(1-p)^7$, so the signed axes remain identifiable for fixed $p<1$ and $\gamma\in(0,0.20]$ (Sec.~\ref{si:nu-internal}).\\
\bottomrule
\end{tabular}
\end{table}

\subsection{Noise-ordering dichotomy and bare-endpoint collapse}
\label{si:nu-dichotomy}
When any $\theta$-independent channel $\Phi_{\rm ext}$ acts on delivered outputs after $\mathcal C_\theta$ and $\mathcal C_0$ diverge, the adjoint pullback~\eqref{si:eq-pullback} preserves $N_C\ge\frac15e^{m/64}$ automatically. For bare endpoints, let $U=u+\hat b(\tilde f)$ be the corrected label of $\ket u_\theta$ before the external channel $(\mathcal D_p\circ\mathcal E_{\rm AD}^{(\gamma)})^{\otimes m}$, applied independently on each copy and independently of the source and record readout. With ideal Bell readout, the true-axis parity error per coordinate is at most $2[(1-p)\gamma+p/2]\le2\gamma+p$, and the null biases $(0,0,a^2)$ for $(XX,YY,ZZ)$, with $a=(1-p)\gamma$, give $\Pr\nolimits_0[\mathrm{accept}]\le e^{-m[c_{64}-64\ln(1+a^2)]}$ (where $c_{64}$ denotes the $P=64$ exponent of Eq.~\eqref{si:eq-bell-exponent}) by the counting argument in the proof of Lemma~\ref{si:nu-lem-nullbias}. If each alternative satisfies $\Pr[\operatorname{dist}(U,\mathsf C)>t'_m]\le1/3072$ with $t'_m=\lfloor m/4096\rfloor$, the distance split in the proof of Theorem~\ref{si:nu-thm-compose}(ii) and a Chernoff bound conditional on the input strings give $\Pr\nolimits_\theta[\mathrm{reject}]\le1/24+64e^{-\Omega(m)}$ for fixed $2\gamma+p<1/4096$, hence $N_Q\le128$ for sufficiently large $m$ divisible by $16$. When ordinary amplitude damping $\mathcal E_{\rm AD}^{(\gamma)}$ instead acts inside the source before the unknown Clifford rotations $V_i$, it polarizes $I/2$ along $+Z$ before $V_i$ rotates $+Z$ into $P_i=(-1)^{s_i}\alpha_i$, revealing the signed axes across all bare endpoints (and collapsing single-copy hardness against a reset null). Let $\mathcal E_{\rm GAD}^{(\gamma,N)}=(1-N)\mathcal E_{\rm AD}^{(\gamma)}+N\,X\mathcal E_{\rm AD}^{(\gamma)}(X\,\cdot\,X)X$ ($\gamma\in(0,1]$, $N\in[0,1]$, $N\ne1/2$) denote finite-temperature generalized amplitude damping, which maps $I/2$ to $\frac12[I+\gamma(1-2N)Z]$.

\begin{proposition}[Bare-endpoint collapse under pre-rotation relaxation]
\label{si:nu-prop-bare}
Suppose $\mathcal E_{\rm GAD}^{(\gamma,N)}$ acts on each dephased bare endpoint immediately before its hidden rotation $V_i$ (Step~5 of Sec.~\ref{si:bus-source}, Step~9 of Sec.~\ref{si:cb-circuit}), while $\mathcal C_0$ replaces each endpoint by $I/2$ after $\mathcal E_{\rm GAD}^{(\gamma,N)}$ and before output depolarization $\mathcal D_p^{\otimes n}$ (as in Remark~\ref{si:rem-damping}). Then each noisy endpoint $i\in[m]$ of $\sigma_\theta$ has single-qubit marginal $\frac12(I+aP_i)$ with known $a:=\gamma(1-2N)(1-p)\ne0$, and for any $0<\delta<1$ single-qubit Pauli measurements on $N_C\le3\lceil8a^{-2}\ln(6m/\delta)\rceil=O(\gamma^{-2}(1-2N)^{-2}(1-p)^{-2}\log(m/\delta))$ single copies identify the entire signed-axis vector $\theta\in\{\pm X,\pm Y,\pm Z\}^m$ (and distinguish $\sigma_\theta$ from $\sigma_0$) with error probability at most $\delta$.
\end{proposition}
\begin{proof}
Before damping, each dephased bare endpoint has marginal $I/2$ since every nonzero dual word $h\in H$ has $\operatorname{wt}(h)>m/1024\ge2$. Applying $\mathcal E_{\rm GAD}^{(\gamma,N)}$, then $V_i$ ($V_iZV_i^\dagger=P_i$), and finally $\mathcal D_p$ yields $\frac12(I+aP_i)$. Measuring all $m$ endpoints in $X^{\otimes m}$, $Y^{\otimes m}$ and $Z^{\otimes m}$ on three batches of $B=\lceil8a^{-2}\ln(6m/\delta)\rceil$ single copies gives empirical means $\hat\mu_{i,W}$ with $\mathbb E\hat\mu_{i,\alpha_i}=(-1)^{s_i}a$ and $\mathbb E\hat\mu_{i,W}=0$ for $W\ne\alpha_i$, so Hoeffding's inequality $\Pr[|\hat\mu_{i,W}-\mathbb E\hat\mu_{i,W}|\ge|a|/2]\le2e^{-Ba^2/8}\le\delta/(3m)$ and a union bound over the $3m$ estimators select every $(\alpha_i,s_i)$ correctly with probability at least $1-\delta$. Under the reset null $\sigma_0$, all $3m$ means vanish, so thresholding $\max_{i,W}|\hat\mu_{i,W}|$ at $|a|/2$ gives false acceptance at most $\delta$ by the same Hoeffding union bound.
\end{proof}

\subsection{Terminal planar Steane patches and external single-copy hardness}
\label{si:nu-steane}
To shield the two-copy Bell test against external non-unital noise without leaking $\theta$, replace each bare data endpoint $i\in[m]$ prior to $V_i$ by a $7$-qubit $[[7,1,3]]$ Steane CSS patch~\cite{Steane1996Error}. Let $C_{\rm Ham}\subset\mathbb F_2^7$ be the $[7,4,3]$ Hamming code with parity-check columns $1,\dots,7$ in binary, $C_{\rm even}\subset C_{\rm Ham}$ its weight-$4$ even subcode ($C_{\rm even}^\perp=C_{\rm Ham}$), and $C_{\rm odd}=C_{\rm Ham}\setminus C_{\rm even}$. With
\[
 \ket{\bar0}=8^{-1/2}\sum_{x\in C_{\rm even}}\ket x,\qquad
 \ket{\bar1}=8^{-1/2}\sum_{x\in C_{\rm odd}}\ket x,\qquad
 P_{\rm code}=\ket{\bar0}\bra{\bar0}+\ket{\bar1}\bra{\bar1}=\frac1{64}\sum_{S\in\mathcal S}S,
\]
the resulting code has distance $d=3$ and dual distance $d^\perp:=\min_{I\ne S\in\mathcal S}\operatorname{wt}(S)=4$. Placing qubits $(q_0,\dots,q_6)$ on the seven sites $((2,1),(1,2),(0,2),(1,1),(2,0),(0,1),(1,0))$ of a $3\times3$ square-lattice tile with $\ket{v_i}$ entering at $q_3=(1,1)$ and $\ket0^{\otimes6}$ on the other six sites, the $10$-layer nearest-neighbor $\{\mathrm H,\mathrm{CNOT},\mathrm{SWAP}\}$ schedule implements $\ket{v_i}_{q_3}\ket0^{\otimes6}\mapsto\ket{\bar v_i}$ in place without extra ancillas using the layers (1)~$\mathrm{CNOT}_{3\to6},\mathrm H_2,\mathrm H_4$, (2)~$\mathrm{CNOT}_{3\to1},\mathrm{CNOT}_{4\to0}$, (3)~$\mathrm{SWAP}_{3,5},\mathrm{CNOT}_{2\to1},\mathrm{CNOT}_{4\to6}$, (4)~$\mathrm H_3,\mathrm{CNOT}_{2\to5}$, (5)~$\mathrm{CNOT}_{3\to5},\mathrm{SWAP}_{4,6}$, (6)~$\mathrm{CNOT}_{3\to0},\mathrm{SWAP}_{2,1}$, (7)~$\mathrm{SWAP}_{3,0}$, (8)~$\mathrm{CNOT}_{1\to3},\mathrm{CNOT}_{0\to4}$, (9)~$\mathrm{SWAP}_{6,3},\mathrm{SWAP}_{2,5}$ and (10)~$\mathrm{CNOT}_{3\to5}$ ($20$ layers in pure $\{\mathrm H,\mathrm{CNOT}\}$ upon expanding each $\mathrm{SWAP}$ into three CNOTs). Because $\bar X=X^{\otimes7}$, $\bar Z=Z^{\otimes7}$ and $Y^{\otimes7}=(iXZ)^{\otimes7}=i^7\bar X\bar Z=-i\bar X\bar Z=-\bar Y$, the exact depth-$1$ transversal gates $\bar V_{\theta_i}=\tilde V_{\theta_i}^{\otimes7}$ mapping $\bar Z\mapsto P_i\in\{\pm\bar Z,\pm\bar X,\pm\bar Y\}$ choose $\tilde V_{\theta_i}\in\{I,X,\mathrm H,\mathrm HX,S^\dagger\mathrm H,S\mathrm H\}$ for $(+\bar Z,-\bar Z,+\bar X,-\bar X,+\bar Y,-\bar Y)$ respectively (where $(S^\dagger\mathrm H)Z(S^\dagger\mathrm H)^\dagger=-Y$ gives $(-Y)^{\otimes7}=+\bar Y$), while $\mathcal C_0$ prepares $\frac12P_{\rm code}$ on each patch. Each encoded patch is $7$-qubit entangled internally while the global output remains separable across the record register and the $m$ patches.

\begin{proposition}[Local marginals and the single-copy lower bound]
\label{si:nu-prop-pinning}\label{si:nu-prop-single}
\begin{enumerate}
\item[(i)] For any $[[n_0,k_0,d]]$ stabilizer code with code distance $d>t$ and dual distance $d^\perp>t$, every state $\rho_{\rm L}$ supported on the code space has $t$-qubit physical marginals $\tr_{[n_0]\setminus A}(\rho_{\rm L})=I_2^{\otimes t}/2^t$ ($|A|=t$). Both inequalities are necessary, as shown in the proof. On $[[7,1,3]]$ ($d=3,d^\perp=4$), all $1$- and $2$-qubit physical marginals of every encoded patch after any product channel $\bigotimes_{j=1}^7\mathcal E_j$ are identical across all $\theta_i$ and the null, and under any common product of single-qubit channels on the $7m$ physical data qubits (with any $\theta$-independent record channel), every nonzero physical Pauli correlator distinguishing $\sigma_\theta^{\rm enc}$ from $\sigma_0^{\rm enc}$ has physical data support greater than $3m/1024$ for the code of Proposition~\ref{si:prop-code}.
\item[(ii)] Let $\mathcal V_{\rm enc}=I_{\rm rec}\otimes\bigotimes_{i=1}^m W_i$ be the $\theta$-covariant patch isometry ($\bar V_{\theta_i}W_i=W_iV_{\theta_i}$, $W_i(I/2)W_i^\dagger=\frac12P_{\rm code}$) and $\Phi_{\rm ext}$ any $\theta$-independent CPTP map acting on the encoded patches and records. Against arbitrary adaptive single-copy POVMs on all $7m$ data qubits and all records jointly, distinguishing $\sigma_\theta^{\rm enc}=\Phi_{\rm ext}(\mathcal V_{\rm enc}\rho_\theta\mathcal V_{\rm enc}^\dagger)$ from $\sigma_0^{\rm enc}=\Phi_{\rm ext}(\mathcal V_{\rm enc}\rho_0\mathcal V_{\rm enc}^\dagger)$ requires $N_C\ge\max\{\frac{2}{3\sqrt{\nu(H)}},\,\frac{1}{5\nu(H)}\}\ge\frac15e^{m/64}$ (also with arbitrary upstream Pauli faults by Corollary~\ref{si:ip-lower}).
\end{enumerate}
\end{proposition}
\begin{proof}
(i) For any Pauli $O_A$ with $1\le\operatorname{wt}(O_A)\le t<d$, Knill--Laflamme error detection~\cite{Knill1997Theory} gives $P_{\rm code}O_AP_{\rm code}=c(O_A)P_{\rm code}$, and $2^{k_0}c(O_A)=2^{-(n_0-k_0)}\sum_{S\in\mathcal S}\tr(SO_A)=0$ because $\tr(O_A)=0$ and every $S\ne I$ has $\operatorname{wt}(S)\ge d^\perp>t\ge\operatorname{wt}(O_A)$. Since $\mathcal V_{\rm enc}(\rho_\theta-\rho_0)\mathcal V_{\rm enc}^\dagger$ expands in $\bar P_h$ with $0\ne h\in H$ ($\operatorname{wt}(h)\ge d(H)>m/1024$ for Proposition~\ref{si:prop-code}) and each block factor in $\bar P_i\mathcal S$ has weight $\ge d=3$, and the adjoint of each single-qubit channel fixes $I$ so pulling back a physical Pauli cannot enlarge its support, any distinguishing physical Pauli correlator requires support on at least $3d(H)>3m/1024$ physical data qubits. Both conditions are necessary for the marginal statement whenever $t\le n_0$. If $d\le t$, some nontrivial logical Pauli $\bar L$ has weight at most $t$, and a code state that is an eigenstate of $\bar L$ has $\tr(\rho_{\rm L}\bar L)=\pm1$, so its marginal on any $t$ qubits containing the support of $\bar L$ is not maximally mixed. If $d^\perp\le t$, a nontrivial stabilizer $S$ of weight at most $t$ has $\tr(\rho_{\rm L}S)=1$ on every code state, with the same conclusion. For example, $\mathcal C_{[[4,2,2]]}\otimes\ket0\bra0$ has $d=2>1$ but $d^\perp=1$, and its fifth qubit is in $\ket0\bra0$. (ii) For any single-copy POVM $\{\Lambda_o\}$, $\{\mathcal V_{\rm enc}^\dagger\Phi_{\rm ext}^\dagger(\Lambda_o)\mathcal V_{\rm enc}\}$ is a valid POVM on the bare source because $\Phi_{\rm ext}^\dagger$ is CP and unital and $\mathcal V_{\rm enc}^\dagger\mathcal V_{\rm enc}=I$, reducing the transcript law to Theorem~\ref{si:thm-single}.
\end{proof}

\subsection{Transversal Bell decoding, non-perturbative Kraus bound and noisy Bell receivers}
\label{si:nu-bell}
Across a pair of copies $(1,2)$, on each patch $i\in[m]$ the quantum learner applies $\overline{\mathrm{CNOT}}_{1\to2}=\bigotimes_{j=1}^7\mathrm{CNOT}_{1_j\to2_j}$, measures each control qubit in the $X$ basis and each target qubit in the $Z$ basis, retaining the two strings $r_X,r_Z\in\mathbb F_2^7$, applies single-error Hamming syndrome lookup $e(H_{\rm Ham}r)\in\mathbb F_2^7$ independently to $r_Z$ and $r_X$ to extract decoded logical parities $\bar z_{i,1}=\sum_{j=1}^7(r_{Z,j}+e(H_{\rm Ham}r_Z)_j)$ and $\bar z_{i,2}=\sum_{j=1}^7(r_{X,j}+e(H_{\rm Ham}r_X)_j)$, and sets $\bar z_i=(\bar z_{i,1},\bar z_{i,2})\in\mathbb F_2^2$. Since $\bar Y^{(1)}\otimes\bar Y^{(2)}=(-Y^{\otimes7})\otimes(-Y^{\otimes7})=+(Y\otimes Y)^{\otimes7}$ and $7$ is odd, noiseless measurement satisfies $[\alpha_i,\bar z_i]+\omega(\alpha_i)=x_i^{(1)}+x_i^{(2)}$ across all $24$ signed-axis basis pairs, matching Eq.~\eqref{si:eq-bell-rule}.

\begin{theorem}[Non-perturbative Kraus logical error and ideal-receiver null bias]
\label{si:nu-thm-kraus}
On each copy the external channel $\mathcal N_1^{\otimes7m}$ acts on the patch qubits independently of the upstream preparation, records and record readout noise. The channel $\mathcal N_1=\mathcal D_p\circ\mathcal E_{\rm AD}^{(\gamma)}$ ($\gamma,p\in[0,1]$) has Kraus operators $A_0=\sqrt{1-3p/4}\,K_0=a_II+a_ZZ$ ($a_I=\sqrt{1-3p/4}\,c_+$, $a_Z=\sqrt{1-3p/4}\,c_-$) and $\{A_1,\dots,A_7\}=\{\sqrt{p/4}\,\sigma K_0\}_{\sigma\in\{X,Y,Z\}}\cup\{\sqrt{1-3p/4}\,K_1\}\cup\{\sqrt{p/4}\,\sigma K_1\}_{\sigma\in\{X,Y,Z\}}$. Set $q_{\rm fault}(\gamma,p):=1-(1-3p/4)^2(1-\gamma)^2\le2\gamma+3p/2$.
\begin{enumerate}
\item[(i)] For every $\theta_i\in\{\pm X,\pm Y,\pm Z\}$ and $(x_1,x_2)\in\mathbb F_2^2$, the decoded logical Bell parity error obeys
\begin{equation}
 \varepsilon_{\rm B}^{\rm ideal}(\gamma,p)\le B(\gamma,p):=21\,q_{\rm fault}(\gamma,p)^2+7\,q_{\rm fault}(\gamma,p)\bigl(1-c_+^{12}\bigr)^2+441\bigl(1-c_+^2\bigr)^4=O\bigl((\gamma+p)^2\bigr).
 \label{si:nu-eq-kraus}
\end{equation}
\item[(ii)] On the noisy null block pair $[\mathcal N_1^{\otimes7}(\frac12P_{\rm code})]^{\otimes2}$ with ideal Bell readout, the decoded parity biases $\beta_{\rm null}^{(\alpha)}(\gamma,p):=\mathbb E_{\rm null}[(-1)^{[\alpha,\bar z_i]+\omega(\alpha)}]$ equal $\beta_{\rm null}^{(X)}=\beta_{\rm null}^{(Y)}=0$ and
\begin{equation}
 \beta_{\rm null}^{(Z)}(\gamma,p)=\frac74(1-p)^6\gamma^6-\frac34(1-p)^{14}\gamma^6\bigl[\gamma^4+7(1-\gamma)^4\bigr]^2=O(\gamma^6).
 \label{si:nu-eq-null-exact}
\end{equation}
For the record-coded null $\sigma_0^{\rm enc}$ with pre-external state $\rho_0^{\rm rec}\otimes(\frac12P_{\rm code})^{\otimes m}$ per copy, $r_H\ge m/16$ and $t_m=\lfloor m/2048\rfloor$, this yields $64$-pair null acceptance at most $e^{-c(\gamma,p)m}$ with $c(\gamma,p):=c_{64}-64\ln(1+|\beta_{\rm null}^{(Z)}(\gamma,p)|)$ and $c_{64}:=64[\frac1{16}-\mathrm h_2(\frac1{1024})]\ln2-\ln3\approx1.17829$.
\end{enumerate}
\end{theorem}
\begin{proof}
(i) Let $\Pi_{\rm fail}$ project onto the $14$-qubit Bell eigenstates decoding to $[\alpha_i,\bar z_i]+\omega(\alpha_i)\ne x_1+x_2$. Any operator $M_{\le1}$ acting non-trivially on at most one coordinate $j\in[7]$ expands into two-qubit Paulis at coordinate $j$, which flip at most bit $j$ of $r_X$ and $r_Z$ and are corrected by Hamming decoding, so $\Pi_{\rm fail}M_{\le1}\ket{\bar x_1}_{\theta_i}\ket{\bar x_2}_{\theta_i}=0$ identically. Partition the $64^7$ Kraus strings $\mathbf r=((r_{1,j},r_{2,j}))_{j=1}^7$ by $S(\mathbf r):=\{j:(r_{1,j},r_{2,j})\ne(0,0)\}$ and set $P_j:=(A_0^\dagger A_0)^{\otimes2}$ and $Q_j:=I_4-P_j\preceq q_{\rm fault}I_4$. On $|S(\mathbf r)|\ge2$, Poisson--binomial domination gives $\sum_{|S|\ge2}\bigotimes_{j\in S}Q_j\otimes\bigotimes_{j\notin S}P_j\preceq\binom72q_{\rm fault}^2I$. On $|S(\mathbf r)|=1$ ($S=\{j_0\}$), writing $B_0:=A_0\otimes A_0=a_I^2I_4+E_0$ ($\norm{E_0}_\infty=(1-3p/4)(1-c_+^2)$) and subtracting the $1$-coordinate term $a_I^{12}I_{4^6}$ annihilated by $\Pi_{\rm fail}$ leaves $\norm{B_0^{\otimes6}-a_I^{12}I}_\infty=(1-3p/4)^6(1-c_+^{12})\le1-c_+^{12}$, contributing $\le7q_{\rm fault}(1-c_+^{12})^2$. On $|S(\mathbf r)|=0$, $\Pi_{\rm fail}$ annihilates the $|T|\le1$ terms of $(a_I^2I_4+E_0)^{\otimes7}$ while the $|T|\ge2$ terms have norm $\le\binom72\norm{E_0}_\infty^2(a_I^2+\norm{E_0}_\infty)^5\le21(1-c_+^2)^2$, squaring to $441(1-c_+^2)^4$.

(ii) Since $\mathcal N_1^{\otimes7}$ is covariant under conjugation by $\bar Z=Z^{\otimes7}$ and $\bar Z$ stabilizes $\frac12P_{\rm code}$, conjugating by $\bar Z_1\otimes I_2$ flips $\bar z_{i,2}$ while fixing $\bar z_{i,1}$, forcing $\beta_{\rm null}^{(X)}=\beta_{\rm null}^{(Y)}=0$. For $\alpha=Z$, $r_Z=a+b$ is the $\mathbb F_2^7$ convolution of independent computational-basis draws from $\mathcal N_1^{\otimes7}(\frac12P_{\rm code})$, whose Walsh transform $\hat q(u)=\tr(Z^u\rho_{\rm null})$ equals $(1-p)^3\gamma^3$ on the $7$ weight-$3$ Fano lines of $C_{\rm odd}$ (Walsh weight $+\frac14$ of $(-1)^{\bar z_{i,1}}$) and $(1-p)^7[\gamma^7+7\gamma^3(1-\gamma)^4]$ on $u=1^7$ (Walsh weight $-\frac34$), giving Eq.~\eqref{si:nu-eq-null-exact} by Parseval convolution. Conditioning on the full observed record transcript and applying the counting argument of Lemma~\ref{si:nu-lem-nullbias} with $r_H\ge m/16$ and $t_m=\lfloor m/2048\rfloor$ yields the $64$-pair bound.
\end{proof}

\begin{corollary}[Coordinate-factorized noisy transversal Bell receiver]
\label{si:nu-cor-recv}
Suppose that on each block pair $(r,i)\in[64]\times[m]$, in addition to external $(\mathcal N_1\otimes\mathcal N_1)^{\otimes7}$, the noisy transversal $\mathrm{CNOT}$ and readout implementation before the ideal single-qubit measurements ($X$ on each control and $Z$ on each target) acts as a product $\bigotimes_{j=1}^7\mathcal E_{{\rm recv},j}$ across coordinates $j\in[7]$, with pulled-back fault channels $\widetilde{\mathcal F}_j:=\operatorname{Ad}_{U_j^\dagger}\circ\mathcal E_{{\rm recv},j}$ ($U_j:=\mathrm{CNOT}_{1_j\to2_j}$), Kraus operators $\{F_{j,s}\}_{s\ge0}$, $q_{\rm recv}:=\max_j\norm{I_4-F_{j,0}^\dagger F_{j,0}}_\infty$, and $\delta_{\rm recv}:=\max_j\inf_{|f_{j,I}|\le1}\norm{F_{j,0}-f_{j,I}I_4}_\infty$. Put $Q_{\rm tot}:=1-(1-q_{\rm fault})(1-q_{\rm recv})\le q_{\rm fault}+q_{\rm recv}$ and $\delta_{\rm tot}:=(1-3p/4)[(1-c_+^2)+\delta_{\rm recv}]$. Then, in the pulled-back picture, any error operator supported on at most one transversal coordinate of the block pair produces zero decoded parity error, and for all $24$ signed-axis input pairs,
\begin{equation}
 \varepsilon_{\rm B}\le21\,Q_{\rm tot}^2+252\,Q_{\rm tot}\delta_{\rm tot}^2+441\,\delta_{\rm tot}^4=O\bigl((\gamma+p+q_{\rm recv}+\delta_{\rm recv}^2)^2\bigr).
 \label{si:nu-eq-recv}
\end{equation}
\end{corollary}
\begin{proof}
Set $G_{j,0}:=F_{j,0}B_0^{(j)}$ and let $\{G_{j,u}\}_{u\ge1}$ denote the remaining Kraus operators in this product representation of $\widetilde{\mathcal F}_j\circ(\mathcal N_1\otimes\mathcal N_1)$. Loewner monotonicity gives $G_{j,0}^\dagger G_{j,0}\succeq(1-q_{\rm recv})(1-q_{\rm fault})I_4=(1-Q_{\rm tot})I_4$, so in the shared eigenbasis of $\widetilde P_j=G_{j,0}^\dagger G_{j,0}$ and $\widetilde Q_j=I_4-\widetilde P_j$ the $|S(\mathbf u)|\ge2$ stratum is at most $21Q_{\rm tot}^2$. Writing $G_{j,0}=g_jI_4+\widetilde E_j$ ($|g_j|\le1$, $\norm{G_{j,0}}_\infty\le1$, $\norm{\widetilde E_j}_\infty\le\delta_{\rm tot}$), hybrid operator telescoping gives $\norm{\bigotimes_{j\ne j_0}G_{j,0}-(\prod_{j\ne j_0}g_j)I}_\infty\le6\delta_{\rm tot}$ on $|S(\mathbf u)|=1$ (giving $7Q_{\rm tot}(6\delta_{\rm tot})^2=252Q_{\rm tot}\delta_{\rm tot}^2$) and groups the terms with $|T|\ge2$ in $\bigotimes_{j=1}^7(g_jI_4+\widetilde E_j)$ by their two smallest indices into $21$ terms of norm $\le\delta_{\rm tot}^2$ on $|S(\mathbf u)|=0$ (giving $(21\delta_{\rm tot}^2)^2=441\delta_{\rm tot}^4$).
\end{proof}

The $\delta_{\rm recv}^2$ term in Eq.~\eqref{si:nu-eq-recv} is necessary. At $\gamma=p=0$, applying $e^{-i\epsilon Z}$ at coordinates $1$ and $2$ of Copy~1 before the ideal Bell circuit gives $q_{\rm recv}=Q_{\rm tot}=0$ and $\delta_{\rm recv}=|\sin\epsilon|$, and the decoded parity fails with probability $\sin^4\epsilon=\delta_{\rm recv}^4>0$ on $\ket{\bar0}_{+X}^{\otimes2}$. By contrast, $\delta_{\rm recv}^2=O(q_{\rm recv})$ holds for Pauli receiver noise (with the identity Kraus branch) and for independent readout amplitude damping (with the no-jump branch).

With damping at rate $\gamma_{\rm meas}$ on both wires after the CNOT and control Hadamard, immediately before $Z$ readout, and with all other operations ideal, the decoded $X$ and $Z$ null biases both equal $-\tfrac72\gamma_{\rm meas}^3+O(\gamma_{\rm meas}^4)$. With external damping ($\gamma>0$, $p=0$), independent random $\mathrm H\otimes\mathrm H$ faults before the ideal CNOTs can induce a nonzero decoded $X$ null bias. Rather than assuming special receiver symmetries under $\sigma_0^{\rm enc}$, the next lemma bounds the null biases and false acceptance directly from any uniform decoded parity-error bound $\varepsilon_{\rm B}$.

\begin{lemma}[Noisy-receiver null parity bias and false-acceptance exponent]
\label{si:nu-lem-nullbias}
Consider the record-coded null $\sigma_0^{\rm enc}$ whose pre-external state factors as $\rho_0^{\rm rec}\otimes(\frac12P_{\rm code})^{\otimes m}$ on each copy. Suppose the external and Bell-receiver patch channels act independently of upstream preparation, records and record readout noise, factorize independently across coordinates $j\in[7]$, blocks $i\in[m]$ and pairs $r\in[64]$ as $\bigotimes_{r=1}^{64}\bigotimes_{i=1}^m\bigotimes_{j=1}^7\mathcal G_{r,i,j}$, and satisfy $\Pr[[\alpha,\bar z_{r,i}]+\omega(\alpha)\ne x_1+x_2]\le\varepsilon_{\rm B}<1/2$ across all $\alpha\in\{X,Y,Z\}$ and $(x_1,x_2)\in\mathbb F_2^2$ (e.g.\ via Eq.~\eqref{si:nu-eq-recv}). Then on $(\frac12P_{\rm code})^{\otimes2}$, every candidate axis $\alpha\in\{X,Y,Z\}$ satisfies $|\beta_{\rm null,recv}^{(\alpha)}|\le2\varepsilon_{\rm B}$, and for $r_H\ge m/16$ and $t_m=\lfloor m/2048\rfloor$ the $64$-pair Bell test accepts $\sigma_0^{\rm enc}$ with probability at most
\begin{equation}
 \Pr\nolimits_0[\text{accept}]\le3^m\left[2^{-r_H}\sum_{w=0}^{2t_m}\binom mw(1+2\varepsilon_{\rm B})^m\right]^{64}\le e^{-c_{\rm recv}(\varepsilon_{\rm B})m},\qquad
 c_{\rm recv}(\varepsilon_{\rm B}):=c_{64}-64\ln(1+2\varepsilon_{\rm B}),
 \label{si:nu-eq-null-recv}
\end{equation}
which obeys $c_{\rm recv}(\varepsilon_{\rm B})>1.14>0$ whenever $\varepsilon_{\rm B}\le1/4096$ and $c_{\rm recv}(\varepsilon_{\rm B})>1.11>0$ whenever $\varepsilon_{\rm B}\le1/2048$.
\end{lemma}
\begin{proof}
Fix any candidate axis $\alpha\in\{X,Y,Z\}$ and expand $(\frac12P_{\rm code})^{\otimes2}=\frac14\sum_{x_1,x_2\in\mathbb F_2}\ket{\bar x_1}_\alpha\bra{\bar x_1}_\alpha\otimes\ket{\bar x_2}_\alpha\bra{\bar x_2}_\alpha$ in its orthonormal logical $\alpha$-eigenbasis. Here $R:=x_1+x_2$ is fair Bernoulli($1/2$), while $Y:=[\alpha,\bar z]+\omega(\alpha)$ obeys $\Pr[Y\ne R\mid x_1,x_2]\le\varepsilon_{\rm B}$ on each of the four branches, hence $\Pr[Y\ne R]\le\varepsilon_{\rm B}$. Since $\mathbb E[(-1)^R]=0$ and $|(-1)^Y-(-1)^R|=2\mathbf 1_{\{Y\ne R\}}$, $|\beta_{\rm null,recv}^{(\alpha)}|=|\mathbb E[(-1)^Y]|\le2\Pr[Y\ne R]\le2\varepsilon_{\rm B}$, so $\max_{y\in\{0,1\}}\Pr[Y=y]\le\frac12(1+2\varepsilon_{\rm B})$. Condition on the full observed record transcript $(\tilde f_{r,1},\tilde f_{r,2})_{r=1}^{64}$. The frame shifts $\hat b_i(\tilde f_{r,1})+\hat b_i(\tilde f_{r,2})$ are then fixed, while the decoded parity bits remain independent across $i\in[m]$ and $r\in[64]$. Adding a fixed bit modulo $2$ permutes $\{0,1\}$, so each string in the radius-$2t_m$ neighborhood of $\mathsf C$ occurs with probability at most $2^{-m}(1+2\varepsilon_{\rm B})^m$; summing over the Hamming neighborhoods (with $r_H\ge m/16$ and $2t_m\le m/1024$) and averaging over the records proves Eq.~\eqref{si:nu-eq-null-recv} from $c_{64}>1.17828$.
\end{proof}

\subsection{Combining upstream, external and receiver noise}
\label{si:nu-composition}
\begin{theorem}[Composition with planar and three-dimensional upstream sources]
\label{si:nu-thm-compose}
Take the record-coded family of Eqs.~\eqref{si:eq-family}--\eqref{si:eq-family-null} (Sec.~\ref{si:family-def}) with the code $\mathsf C$ of Proposition~\ref{si:prop-code}. Replace each endpoint rotation by an ideal Steane encoder followed by the transversal hidden rotation, $\bigotimes_{i=1}^m(\bar V_{\theta_i}\circ\mathcal U_{\rm enc}^{\rm 2D})$, so that on each copy the pre-external null state factors as $\rho_0^{\rm rec}\otimes(\frac12P_{\rm code})^{\otimes m}$. Assume a common, $\theta$-independent external patch channel acts separately on each delivered copy while the paired Bell receiver acts only in the $64$-pair Bell test; both act independently of upstream preparation, records and record readout noise and together satisfy the coordinate/block/pair factorization and uniform parity-error bound $\varepsilon_{\rm B}$ of Lemma~\ref{si:nu-lem-nullbias}. Let $u\in\mathbb F_2^m$ be the alternative's $Z$-dephased string entering the encoders, $\tilde f$ the records available to the learner, and $U:=u+\hat b(\tilde f)$ the offline-corrected string used in the analysis.
\begin{enumerate}
\item[(i)] \emph{Clean upstream source ($16\mid m\ge2048$):} Assume $U\in\mathsf C$ a.s.\ (e.g.\ $\tilde f=f$, $\hat b=b$). Then $N_C\ge\frac15e^{m/64}$, and $N_Q\le128$ for $16\mid m\ge2048$ when $\varepsilon_{\rm B}\le(12\cdot64\cdot1360)^{-1}=1/1{,}044{,}480$ ($\max_{16\mid m\ge2048}m/(2t_m+1)=1360$ at $m=4080$, or $\varepsilon_{\rm B}\le1/786{,}432$ if $2048\mid m$, e.g.\ $\gamma+p\le1.061\times10^{-4}$ at $q_{\rm recv}=\delta_{\rm recv}=0$) and as $m\to\infty$ for $\varepsilon_{\rm B}<1/2048$ ($c_{\rm recv}>1.11$).
\item[(ii)] \emph{Pauli-noisy upstream sources ($16\mid m\ge4096$):} Assume the upstream implementation satisfies the Clifford coset and shared $\theta$-independent, feedback-free Pauli fault hypotheses of Lemma~\ref{si:ip-coset-lemma} and Corollary~\ref{si:ip-lower} (including Steps~1--8 of the crossbar, as in Corollary~\ref{si:cb-cor-circuit-half}), giving $N_C\ge\frac15e^{m/64}$ at arbitrary upstream Pauli strength. If each alternative also satisfies $\Pr[\operatorname{dist}(U,\mathsf C)>t'_m]\le1/3072$ ($t'_m=\lfloor m/4096\rfloor$), then $N_Q\le128$ holds for all $16\mid m\ge4096$ when $\varepsilon_{\rm B}\le(24\cdot64\cdot2048)^{-1}=1/3{,}145{,}728$ (e.g.\ $\gamma+p\le6.115\times10^{-5}$ at $q_{\rm recv}=\delta_{\rm recv}=0$), and for all sufficiently large $16\mid m$ when $\varepsilon_{\rm B}<1/4096$ ($c_{\rm recv}(\varepsilon_{\rm B})>1.14$ by Lemma~\ref{si:nu-lem-nullbias}, or $c(\gamma,p)\approx1.17829-O(\gamma^6)$ at $q_{\rm recv}=\delta_{\rm recv}=0$ by Theorem~\ref{si:nu-thm-kraus}). Sections~\ref{si:sec-crossbar}, \ref{si:bus} and~\ref{si:planar-extension} (Remark~\ref{si:cb-cor-half}(ii), Corollary~\ref{si:cb-cor-circuit-half}, Corollary~\ref{si:cor-3d-half}(i) and Remark~\ref{si:rem-planar-half}) satisfy both hypotheses in their respective rate and size ranges.
\end{enumerate}
\end{theorem}
\begin{proof}
Proposition~\ref{si:nu-prop-single}(ii) gives $N_C\ge\frac15e^{m/64}$ via the common per-copy external channel (with Corollary~\ref{si:ip-lower} in~(ii)), and Lemma~\ref{si:nu-lem-nullbias} bounds null error by $e^{-c_{\rm recv}m}$. On the true axes $\alpha$, for $r\in[64]$ pair $(2r-1,2r)$ yields $\hat y^{(r)}=U^{(2r-1)}+U^{(2r)}+e_{\rm Bell}^{(r)}$ with Bell error $e_{\rm Bell}^{(r)}\in\mathbb F_2^m$. Conditioned on both encoder-input strings $(u^{(2r-1)},u^{(2r)})$ and observed records $(\tilde f^{(2r-1)},\tilde f^{(2r)})$ of pair $r$, the coordinates of $e_{\rm Bell}^{(r)}$ are independent with error rate at most $\varepsilon_{\rm B}$ uniformly in the conditioning, so the Markov and Chernoff bounds below survive averaging over the upstream state and records. In~(i), $U^{(s)}\in\mathsf C$ a.s.\ gives $\operatorname{dist}(\hat y^{(r)},\mathsf C)\le\operatorname{wt}(e_{\rm Bell}^{(r)})$, so rejection is $\le64m\varepsilon_{\rm B}/(2t_m+1)\le1/12$ ($64e^{-\Omega(m)}$ for $\varepsilon_{\rm B}<1/2048$). In~(ii), $\operatorname{dist}(\hat y^{(r)},\mathsf C)\le\operatorname{dist}(U^{(2r-1)},\mathsf C)+\operatorname{dist}(U^{(2r)},\mathsf C)+\operatorname{wt}(e_{\rm Bell}^{(r)})$ and $2t'_m+t_m\le2t_m$, so $\operatorname{dist}(\hat y^{(r)},\mathsf C)>2t_m$ requires $\operatorname{dist}(U^{(s)},\mathsf C)>t'_m$ ($s\in\{2r-1,2r\}$) or $\operatorname{wt}(e_{\rm Bell}^{(r)})\ge t_m+1$, giving rejection $\le128/3072+64m\varepsilon_{\rm B}/(t_m+1)\le1/24+64\cdot2048\varepsilon_{\rm B}\le1/12$ ($1/24+64e^{-\Omega(m)}$ for $\varepsilon_{\rm B}<1/4096$). Strong or correlated persistent memory decoherence, longer multi-copy storage, and non-transversal noisy receivers remain open.
\end{proof}

\begin{corollary}[Zero-bias crossbar--Steane composition and finite-size radius-zero affine test]
\label{si:nu-cor-crossbar-steane}
Take the depth-$9$ planar gauge crossbar (Sec.~\ref{si:cb-circuit}) with the sparse code of Proposition~\ref{si:prop-code} ($r_H\ge m/16+1$) and syndrome-only MWPM tie-breaking feeding terminal ideal $[[7,1,3]]$ Steane patches, together with any record-independent coordinate-factorized external/receiver patch channel obeying $\varepsilon_{\rm B}<1/2$ as in Lemma~\ref{si:nu-lem-nullbias}.
\begin{enumerate}
\item[(i)] \emph{(Zero null bias and $64$-copy Hamming-ball test.)} Under $\sigma_0^{\rm enc}$, Lemma~\ref{si:cb-lem-gauge}(ii) makes the $P$ pair frame sums $v_j$ mutually independent and uniform on $\mathbb F_2^m$ independently of all singlet-centered decoded logical Bell labels $\bar z'_j:=\bar z_j+(1,1)^m$. Consequently, each frame-corrected candidate parity string $\mathbf1+v_j+[\alpha,\bar z'_j]$ is exactly uniform on $\mathbb F_2^m$ for every $\alpha\in\{X,Y,Z\}^m$ (zero null bias), reducing Theorem~\ref{si:nu-thm-compose}(ii) to $P=32$ pairs ($N_Q\le64$, null exponent $c_{32}$) whenever the upstream crossbar meets Remark~\ref{si:cb-cor-half}(ii) or Corollary~\ref{si:cb-cor-circuit-half} and $\varepsilon_{\rm B}\le1/3{,}145{,}728$ (or $\varepsilon_{\rm B}<1/4096$ asymptotically).
\item[(ii)] \emph{(Finite-size radius-zero affine solver and sparse-noise scaling.)} At $m=2048$, $W=34$, record depolarization $p_{\rm rec}=10^{-5}$, and external patch noise $p=\gamma=10^{-5}$ (ideal patch encoders and Bell receivers, counting each patch qubit's depolarization once inside $B$), Theorem~\ref{si:nu-thm-kraus}(i) gives $B(10^{-5},10^{-5})<2.573\times10^{-8}$ and Proposition~\ref{si:cb-prop-peierls} gives $\Delta_{\rm macro}<4.067\times10^{-15}$ and $\eta_{\rm bot}(10^{-5})<3.945\times10^{-10}$. For a parity-check matrix $H_{\rm chk}$ of $\mathsf C$, running the deterministic $O(m^3)$ radius-zero affine test $H_{\rm chk}(\mathbf1+v_j+[a,\bar z'_j])=0$ ($j\in[32]$, $e=0$) achieves $\Pr_0[\mathrm{accept}]\le2^{2m-32r_H}\le2^{-32}$ and
\begin{equation}
 \Pr\nolimits_\theta[\mathrm{reject}]\le64\Delta_{\rm macro}+64m\,\eta_{\rm bot}(10^{-5})+32m\,B(10^{-5},10^{-5})<0.001738,
 \label{si:nu-eq-cb-finite}
\end{equation}
against $N_C\ge\lceil e^{32}/5\rceil=15{,}792{,}592{,}036{,}537$. More generally, suppose the only upstream noise is independent record depolarization of strength $p_{\rm rec}$. With $W(m)=2\lceil2.10\ln m\rceil$, the block covering of Corollary~\ref{si:cb-cor-sparse} gives a deterministic polynomial-time test using $P=33$ pairs ($66$ copies) for all sufficiently large $m$ divisible by $16$ whenever $m[p_{\rm rec}^2+\varepsilon_{\rm B}]=O(\log m)$ (in particular $m[p_{\rm rec}^2+(\gamma+p)^2]=O(\log m)$ in the ideal-receiver model of Theorem~\ref{si:nu-thm-kraus}(i)).
\end{enumerate}
\end{corollary}
\begin{proof}
Part~(i) follows directly from Lemma~\ref{si:cb-lem-gauge}(ii): adding the independent uniform shift $v_j$ modulo $2$ cancels any raw logical Bell bias $\beta_{\rm null,recv}^{(\alpha)}$, restoring the uniform null bound $e^{-c_{32}m}$ of Proposition~\ref{si:prop-bell}, while the $32$-pair alternative rejection budget $64/3072+32\cdot2048\varepsilon_{\rm B}\le1/24$ matches Corollary~\ref{si:cor-3d-half}(ii). For~(ii), the radius-zero affine system has at most $2^{2m}$ solutions among $2^{32r_H}$ equiprobable null syndromes by Lemma~\ref{si:cb-lem-gauge}(ii), giving false acceptance $\le2^{2m-32r_H}\le2^{-32}$. Under $\sigma_\theta^{\rm enc}$, outside the $64$ macro-contour events, zero bottom-pad witnesses across $64m$ copy-columns and zero logical Bell parity errors across $32m$ pair-patches guarantee exact satisfaction at $a=\alpha$; a union bound gives Eq.~\eqref{si:nu-eq-cb-finite}. For the asymptotic sparse-noise regime, set $Z:=\sum_{c=1}^{66}\sum_{i=1}^m\mathbf 1_{F_{c,i}^{\rm bot}}+\sum_{r=1}^{33}\operatorname{wt}(e_{\rm Bell}^{(r)})$. Outside the union of the $66$ macro-contour events, the true-axis pair residuals have total weight at most $Z$. Proposition~\ref{si:cb-prop-peierls} and the uniform conditional Bell error bound give $\mathbb E_\theta Z\le\Lambda:=66m\,\eta_{\rm bot}(p_{\rm rec})+33m\,\varepsilon_{\rm B}$. Taking $t:=\lceil12\Lambda\rceil$, Markov's inequality yields $\Pr_\theta[Z>t]\le\Lambda/(t+1)\le1/12$. In the stated regime, $\eta_{\rm bot}(p_{\rm rec})=O(p_{\rm rec}^2)$ gives $t=O(\log m)$ (hence $t\le\lfloor m/1024\rfloor$ for sufficiently large $m$), and $p_{\rm rec}\to0$ gives $\Delta_{\rm macro}=o(1)$ via the uniform $z=45$ estimate in the proof of Theorem~\ref{si:cb-thm-main} (with $\Delta_{\rm macro}=0$ at $p_{\rm rec}=0$). Conditioned on all $\bar z'_r$, the syndromes $H_{\rm chk}(\mathbf1+v_r)$ are independent and uniform on $\operatorname{im}H_{\rm chk}$ by Lemma~\ref{si:cb-lem-gauge}(ii). The masks of Corollary~\ref{si:cb-cor-sparse} (the empty mask at $t=0$) therefore give $\Pr_0[\mathrm{accept}]\le2^{-33-19m/1024}$, $\Pr_\theta[\mathrm{reject}]\le66\Delta_{\rm macro}+1/12<1/3$, and deterministic $O(m^3(1056e)^t)=\mathrm{poly}(m)$ post-frame bit operations.
\end{proof}

\begin{remark}[Encoder-boundary dichotomy]
\label{si:nu-rem-encoder}
Theorem~\ref{si:nu-thm-compose} places the internal-to-external boundary at the $Z$-dephased input of $\mathcal U_{\rm enc}^{\rm 2D}$. If Pauli gate/preparation faults of rate $p_{\rm enc}$ act inside $\mathcal U_{\rm enc}^{\rm 2D}$ before $\bar V_{\theta_i}$, they conjugate $\frac12P_{\rm code}$ by $7$-qubit Paulis without reducing stabilizer weights ($d^\perp=4$), so all $\le3$-qubit physical marginals remain identically $I_2^{\otimes t}/2^t$, yet asymmetric CNOT propagation can populate weight-$4$ $X$, $Y$ and $Z$ syndrome sectors unequally and create $\Theta(p_{\rm enc})$ block trace distance against $7$-qubit POVMs: on $A=\{q_0,q_2,q_4,q_6\}$, support-depolarizing $\ket0$ preparations and $10$-layer gates (Sec.~\ref{si:nu-steane}) scaling nonidentity support Paulis by $1-p_{\rm enc}$ map $X^A\mapsto Z_5$ ($9$ gates, $1$ ancilla) and $Z^A\mapsto Z_0Z_6$ ($15$ gates, $2$ ancillas) backward, so $\bar V_{+X}=\mathrm H^{\otimes7}$ swaps $\langle X^A\rangle=(1-p_{\rm enc})^{10}$ with $\langle Z^A\rangle=(1-p_{\rm enc})^{17}$ to give $\langle Z^A\rangle_{(+X)}-\langle Z^A\rangle_{(+Z)}=7p_{\rm enc}+O(p_{\rm enc}^2)$. By the $O(Tmp_{\rm enc}(m))$ hybrid bound across $m$ patches, $p_{\rm enc}(m)=m^{-\omega(1)}$ preserves $N_C=m^{\omega(1)}$ and $p_{\rm enc}(m)\le e^{-am}$ ($a>0$) preserves $N_C=\exp[\Omega(m)]$, whereas constant-rate fault-tolerant patch encoding remains open.
\end{remark}

\subsection{Internal pre-rotation relaxation: syndrome leakage, CPTP recovery and barriers}
\label{si:nu-internal}
Finally, consider amplitude damping $\mathcal E_{\rm AD}^{(\gamma)}$ acting inside a Steane patch \emph{before} $\bar V_{\theta_i}=\tilde V_{\theta_i}^{\otimes7}$:
\begin{enumerate}
\item \emph{Passive encoding and postselection:} Without post-rotation recovery, pre-rotation $\mathcal E_{\rm AD}^{(\gamma)\otimes7}$ maps each physical wire's $I/2$ marginal to $\frac12(I+\gamma Z)$, which $\tilde V_{\theta_i}$ rotates into $\frac12(I+\gamma\tilde V_{\theta_i}Z\tilde V_{\theta_i}^\dagger)$ ($\norm{\rho_{{\rm passive},j}^{(\theta_i)}-I/2}_1=\gamma$ before output depolarization, attenuated to $(1-p)\gamma$ after $\mathcal D_p^{\otimes7}$), revealing $\theta$ in $O((1-p)^{-2}\gamma^{-2}\log m)$ single copies for $\gamma>0$ and $0\le p<1$, while discarding nonzero syndromes is non-trace-preserving and excluded by Sec.~\ref{si:model-source}.
\item \emph{Public post-rotation syndromes leak unsigned axes at weak damping:} Under $\mathcal E_{\rm AD}^{(\gamma)}$ on wire $j=1$ ($h_1=001$) of $\frac12P_{\rm code}$ before $\bar V_{\theta_i}$ and public post-rotation syndromes $\{\Pi_{s_X,s_Z}\}$, $P_{\rm code}QP_{\rm code}=0$ for every $Q\in\{X_1,Y_1,Z_1\}$, since each of them has a nonzero Steane syndrome. For distinct $E,F\in\{I,X_1,Y_1,Z_1\}$ the product $E^\dagger F$ equals one of these three operators up to a phase, so the four subspaces $E\,\operatorname{ran}(P_{\rm code})$ are mutually orthogonal sectors. Measuring the syndrome therefore projects out the cross terms between distinct sectors and gives $(p_{(0,0)},p_{\rm aligned},p_{\perp,1},p_{\perp,2})=(c_+^2,\,c_-^2,\,\frac\gamma4,\,\frac\gamma4)$, with $c_-^2=\frac14(1-\sqrt{1-\gamma})^2=\frac{\gamma^2}{16}+O(\gamma^3)$ at $(h_1,0)$, $(0,h_1)$ or $(h_1,h_1)$ for $\alpha_i=Z,X,Y$. For $\gamma\in(0,1)$ and $\alpha_i\ne\alpha'_i$, $\mathrm{TV}(P_{\rm syn}^{(\alpha_i)},P_{\rm syn}^{(\alpha'_i)})=\frac\gamma4-c_-^2>0$ ($\Theta(\gamma)$ at small $\gamma$, $0$ at $\gamma=1$), and under $\mathcal D_p^{\otimes6}$ ($0\le p<1$), swaps of syndrome pairs at Hamming distance $1$ or $2$ give $\mathrm{TV}_{\rm rec}=(1-p)(\frac\gamma4-c_-^2)>0$ (and $\ge(1-p)(\frac\gamma4-c_-^2)$ for any wire $j\in[7]$ by single-bit projection), revealing $\alpha\in\{X,Y,Z\}^m$ in $O((1-p)^{-2}\gamma^{-2}\log m)$ single copies at small $\gamma$. Since single-wire damping stays in weight-$\le1$ sectors, applying $U_{s_X,s_Z}=X^{e(s_Z)}Z^{e(s_X)}$ from the noiseless syndrome $(s_X,s_Z)$ ($p=0$, or locally before output depolarization, whereas depolarized syndromes at $p>0$ inject $O(p)$ flips) restores the ideal rotated patch state at the recovery output ($\varepsilon_m=0$ at $p=0$ with a noiseless upstream source). Whenever the delivered logical readout and available records satisfy Eq.~\eqref{si:eq-source-condition}, Proposition~\ref{si:prop-disclosed} completes the test in $2$ extra copies against its stated null (or any null whose shift-corrected string~\eqref{si:eq-disclosed} is uniform on $\mathbb F_2^m$ for each $\alpha$).
\item \emph{Private-ancilla CPTP recovery and higher-order Fano bias:} Writing $s=(s_X,s_Z)\in\mathbb F_2^3\times\mathbb F_2^3$ and $U_{s_X,s_Z}:=X^{e(s_Z)}Z^{e(s_X)}$ (with $e(0)=0$ and weight-$1$ Hamming lookup $e(s)\in\mathbb F_2^7$ for $s\ne0$), define the $64$-sector CSS recovery $\mathcal R_{\rm CSS}(\rho):=\sum_s U_s\Pi_s\rho\Pi_sU_s^\dagger$ with private syndrome ancillas. Applied after $\bar V_{\theta_i}$, ideal CSS recovery exactly corrects any single-wire pre-rotation channel on the code space. Under multi-location rate-$\gamma$ damping, however, $O(\gamma^2)$ and $\Theta(\gamma^3)$ biases persist across three regimes:
\begin{enumerate}
\item[(a)] \emph{Damping inside recovery:} On input $\frac12P_{\rm code}$ with wire-$1$ pre-rotation $\mathcal E_{\rm AD}^{(\gamma)}$ and $\mathcal E_{\rm AD}^{(\gamma)\otimes7}$ inserted between $\{\Pi_s\}$ and $U_s$, the pre-rotation jump puts $X_1$ or $Z_1$ into a nonzero syndrome sector whose correction $U_s$ flips the sign of the post-syndrome damping bias on wire~$1$ differently for $+X$ and $+Z$, leaving $\langle Z_1\rangle_{(+X)}-\langle Z_1\rangle_{(+Z)}=\frac12\gamma^2+O(\gamma^3)$.
\item[(b)] \emph{Codeword input:} On $\ket{\bar0}\bra{\bar0}$ under pre-rotation $\mathcal E_{\rm AD}^{(\gamma)\otimes7}$ and noiseless $\mathcal R_{\rm CSS}$, weight-$2$ cross-syndromes miscorrect differently along $\bar Z$ and $\bar Y$, inducing $\langle\bar Z\rangle_{(+Z)}-\langle\bar Y\rangle_{(+Y)}=-\frac{21}{4}\gamma^2+O(\gamma^3)$.
\item[(c)] \emph{Mixed logical input and exact Fano bias:} On $\frac12P_{\rm code}$ under pre-rotation $\mathcal E_{\rm AD}^{(\gamma)\otimes7}$ and noiseless $\mathcal R_{\rm CSS}$, define $F_P:=-\frac34 I+\frac14\sum_{0\ne u\in\mathbb F_2^3}P^{H_{\rm Ham}^{\mathsf T}u}$ for $P\in\{X,Y,Z\}$, where $H_{\rm Ham}$ is the $[7,4,3]$ Hamming check matrix and $2\,\mathbf 1_{\{s_P=0\}}-1$ expands into $F_P$ (with $s_Y:=s_X+s_Z$). Since $U_s^\dagger\bar Z U_s=(2\,\mathbf 1_{\{s_Z=0\}}-1)\bar Z$ and $U_s^\dagger\bar Y U_s=(2\,\mathbf 1_{\{s_X=0\}}-1)(2\,\mathbf 1_{\{s_Z=0\}}-1)\bar Y$, the adjoint recovery map gives
\begin{equation}
 \mathcal R_{\rm CSS}^\dagger(\bar Z)=\bar Z F_Z,\qquad
 \mathcal R_{\rm CSS}^\dagger(\bar Y)=\bar Y F_X F_Z .
 \label{si:nu-eq-rcss-adj}
\end{equation}
Set $\lambda:=1-\gamma$, $A_\gamma:=\gamma^7+7\lambda^4\gamma^3$, and $\mu_\alpha(\gamma):=\tr[\bar\alpha\,\mathcal R_{\rm CSS}(\bar V_{+\alpha}\mathcal E_{\rm AD}^{(\gamma)\otimes7}(\tfrac12P_{\rm code})\bar V_{+\alpha}^\dagger)]$. Because $\mathcal E_{\rm AD}^{(\gamma)\dagger}(Z)=\lambda Z+\gamma I$ and $\mathcal E_{\rm AD}^{(\gamma)\dagger}(X,Y)=\sqrt\lambda(X,Y)$, in $\mathcal E_{\rm AD}^{(\gamma)\otimes7}(\tfrac12P_{\rm code})$ each of the $7$ weight-$3$ Fano lines $Z^{\mathbf 1+H_{\rm Ham}^{\mathsf T}u}$ ($u\ne0$) has expectation $\gamma^3$ while $Z^{\mathbf 1}$ has expectation $A_\gamma$, giving $\mu_Z(\gamma)=\frac74\gamma^3-\frac34A_\gamma$ (and $\mu_X=\mu_Z$ by CSS $X/Z$ symmetry, with $O(\gamma^2)$ canceling across even and odd codewords). For $+\bar Y$, pulling $\bar Y F_X F_Z$ back through $\bar V_{+Y}=(S^\dagger\mathrm H)^{\otimes7}$ gives $\bar Z F_Y F_X$: the identity product contributes $\frac{9}{16}A_\gamma$, the $14$ single-stabilizer terms each contribute $-\frac{3}{16}\lambda^2\gamma^3$, the $7$ equal-support products each contribute $+\frac{1}{16}\gamma^3$, and the $42$ unequal-support products vanish, giving $\mu_Y(\gamma)=\frac{9}{16}A_\gamma-\frac{21}{8}\lambda^2\gamma^3+\frac{7}{16}\gamma^3$. Expanding yields the exact degree-$7$ logical Bloch biases
\begin{equation}
 \mu_X(\gamma)=\mu_Z(\gamma)=-\frac72\gamma^3+21\gamma^4-\frac{63}{2}\gamma^5+21\gamma^6-6\gamma^7,\qquad
 \mu_Y(\gamma)=\frac74\gamma^3-\frac{21}{2}\gamma^4+21\gamma^5-\frac{63}{4}\gamma^6+\frac92\gamma^7.
 \label{si:nu-eq-fano-bias}
\end{equation}
Because $\bar V_{-\alpha}$ differs from $\bar V_{+\alpha}$ by a logical Pauli commuting with $\mathcal R_{\rm CSS}$ and negating $\bar\alpha$, every $\theta_i=(-1)^{s_i}\alpha_i$ has aligned logical expectation $\tr[\bar\alpha_i\,\rho_i^{(\theta_i)}]=(-1)^{s_i}\mu_{\alpha_i}(\gamma)$. Both orthogonal logical expectations vanish identically: $\frac12P_{\rm code}$ commutes with $\bar Z=Z^{\otimes7}$; $\mathcal E_{\rm AD}^{(\gamma)\otimes7}$ is covariant under conjugation by $\bar Z$ because $ZK_0Z=K_0$ and $ZK_1Z=-K_1$; $\bar V_{\theta_i}$ maps $\bar Z$ to $(-1)^{s_i}\bar\alpha_i$; and $\mathcal R_{\rm CSS}$ is covariant under logical Paulis because $\bar\alpha_i$ commutes with every $\Pi_s$ and commutes or anticommutes with every Pauli $U_s$. Hence $\bar\alpha_i\,\rho_i^{(\theta_i)}\,\bar\alpha_i=\rho_i^{(\theta_i)}$, forcing $\tr[\bar\beta\,\rho_i^{(\theta_i)}]=0$ for both $\beta\in\{X,Y,Z\}\setminus\{\alpha_i\}$. Although $\mu_{X,Z}(\gamma)$ has an isolated root at $\gamma_*\approx0.24044$ (where $\mu_Y(\gamma_*)\approx0.00327>0$), on $(0,0.20]$ both $-\mu_{X,Z}(\gamma)/\gamma^3$ and $\mu_Y(\gamma)/\gamma^3$ are strictly decreasing with right-endpoint values $251/625$ and $232/625$, respectively, giving uniform $\Theta(\gamma^3)$ aligned biases and zero orthogonal biases. Post-recovery depolarization $\mathcal D_p^{\otimes7}$ ($0\le p<1$) scales all three weight-$7$ logical expectations by $(1-p)^7$ while keeping orthogonal expectations zero, so measuring $\bar X$, $\bar Y$, and $\bar Z$ in three separate batches identifies every signed local axis $\theta_i$ from $O((1-p)^{-14}\gamma^{-6}\log m)$ single copies at any fixed $0\le p<1$ and $\gamma\in(0,0.20]$, breaking single-copy axis hiding. Whether single-patch marginals alone also collapse the promise test depends on null placement: a post-rotation $\frac12P_{\rm code}$ null has zero logical bias and differs from every $\theta$ at $\gamma\in(0,0.20]$, whereas if $\mathcal C_0$ undergoes the same pre-rotation $\mathcal E_{\rm AD}^{(\gamma)\otimes7}$ and $\mathcal R_{\rm CSS}$ with $\bar V_0=I^{\otimes7}$, its single-patch marginal coincides with the marginal for $\theta_i=+Z$. For this fixed seven-qubit Steane recovery, increasing patch code distance is a possible route to suppressing residual bias, while constant-depth local private recovery with controlled leakage remains open.
\end{enumerate}
\end{enumerate}

\AddToHookNext{env/thebibliography/begin}{\interlinepenalty=10000\relax}
\bibliography{references}